\documentclass[AER]{AEA}

\usepackage{natbib}
\usepackage{subcaption}
\usepackage{comment}

\draftSpacing{1.5}

\usepackage{amsmath,amssymb,mathtools}
\usepackage[colorlinks=true,linkcolor=black,citecolor=black,urlcolor=black]{hyperref}
\usepackage{algorithm}
\usepackage{algpseudocode}
\usepackage{enumitem}
\usepackage{booktabs}
\usepackage{array}
\usepackage{tabularx}
\usepackage{graphicx}
\usepackage{microtype}
\usepackage{todonotes}

\newcommand{\E}{\mathbb{E}}
\newcommand{\Pp}{\mathbb{P}}
\newcommand{\1}{\mathbf{1}}
\newcommand{\Var}{\mathrm{Var}}
\newcommand{\Cor}{\mathrm{Cor}}

\newcommand{\Phinv}{\Phi^{-1}}
\newcommand{\Del}{\Delta}
\newcommand{\g}{\mathsf{g}}

\newtheorem{assumption}{Assumption}
\newtheorem{definition}{Definition}
\newtheorem{theorem}{Theorem}

\newtheorem{corollary}{Corollary}
\newtheorem{remark}{Remark}
\newtheorem{proposition}{Proposition}

\makeatletter
\def\ps@headings{%
  \leftskip=0pt\rightskip=0pt
  \let\@oddfoot\@empty
  \let\@evenfoot\@empty
  \def\@oddhead{{\small\textit{\MakeUppercase{\hfil\@shortTitle\hfil\thepage}}}}%
  \def\@evenhead{{\small\textit{\MakeUppercase{\thepage\hfil\@shortTitle\hfil}}}}}
\makeatother

\begin{document}

\title{Sensitivity Analysis for Treatment Effect Varieties\\
       with Application to Difference-in-Differences}
\shortTitle{Sensitivity for Treatment Effect Varieties}
\author{Philipp Bach, Victor Chernozhukov, Sven Klaassen, Jannis Kueck, Mara Mattes, Martin Spindler\thanks{Bach: School of Business \& Economics, Freie Universität Berlin (philipp.bach@fu-berlin.de);
Chernozhukov: Department of Economics, Massachusetts Institute of Technology (vchern@mit.edu);
Klaassen: Institute for Statistics and Econometrics, Kiel University (s.klaassen@stat-econ.uni-kiel.de);
Kueck: Düsseldorf Institute for Competition Economics, Heinrich Heine University Düsseldorf (kueck@dice.hhu.de);
Mattes: Düsseldorf Institute for Competition Economics, Heinrich Heine University Düsseldorf (mattes@dice.hhu.de);
Spindler: Chair of Statistics with Application in Business Analytics, University of Hamburg Business School (martin.spindler@uni-hamburg.de).}
}
\date{December 2026}

\begin{abstract}
Unobserved confounding threatens the credibility of causal results from observational studies.
Sensitivity analysis quantifies the possible bias under explicit restrictions on the strength of the confounding.
In this paper, we address two challenges that existing approaches face in complex causal settings.
First, the definition and interpretation of the sensitivity parameters depend on the causal model and on the target parameter, such as the average treatment effect (ATE), the ATE on the treated (ATT) or the ATE on the untreated (ATU).
Sensitivity conclusions are therefore hard to compare across targets.
Second, commonly targeted causal parameters are aggregates, that is, weighted averages of effects for subgroups or periods.
For aggregates across cohorts and periods, a formal derivation of the omitted variable bias and inference for the resulting bounds are missing.
As a leading example, we consider event-study estimands in staggered-adoption difference-in-differences (DiD) designs and provide sensitivity bounds for violations of the parallel-trends assumption.
Building on \citet{BiasBounds}, we introduce a quasi-Gaussian calibration that summarizes selection on unobservables by a single parameter with the same interpretation for what we call treatment effect varieties, such as the ATE, the ATT and the ATU.
We propose a stacking construction that yields bias bounds and inference for weighted averages of the effects of single cohorts and periods.
We derive Neyman-orthogonal scores for debiased machine learning, report simulation evidence and apply the method to the effect of hospitalizations on out-of-pocket medical spending.
\end{abstract}

\maketitle


\ \\
Drawing causal conclusions from observational data requires identifying assumptions that cannot be tested.
Studies that adjust for observed covariates assume that treatment assignment is as good as random given these covariates, and difference-in-differences (DiD) studies assume that treated and control groups would have followed parallel trends in the absence of the treatment.
Unobserved confounders are variables that affect both the treatment and the outcome.
They can violate either assumption and threaten the causal interpretation of empirical findings.
Sensitivity analysis quantifies how large the bias could be under explicit and interpretable restrictions on the strength of the confounding relationships.
In existing approaches to omitted variable bias (OVB), the sensitivity parameters are defined and interpreted separately for each target parameter.
For aggregates of many DiD effects, a formal derivation of the bias and inference for the bias bounds are missing.
In this paper, we extend the sensitivity framework of \citet{BiasBounds} to address both issues.
We consider target parameters such as the average treatment effect (ATE), the ATE on the treated (ATT) and the ATE on the untreated (ATU), which we refer to as treatment effect varieties.
For the treatment effect varieties, we propose a quasi-Gaussian calibration that summarizes selection on unobservables by a single sensitivity parameter with a common interpretation.
For aggregates of many effects, such as event-study estimands in staggered-adoption DiD designs, we propose a stacking construction that yields bias bounds and inference.

The framework of \citet{BiasBounds} covers causal estimands that can be written as linear functionals of a regression function through the so-called Riesz representation \citep{chernozhukov2022automatic,chernozhukov2022riesz}.
This class includes the aforementioned treatment effect varieties, average partial derivatives and policy effects of covariate shifts.
In this framework, the omitted variable bias equals the covariance of two components.
The first component, which we call the outcome channel of confounding, reflects the additional explanatory power of the omitted confounder for the outcome.
The second component reflects the additional explanatory power of the omitted confounder for the Riesz representer of the estimand.
The Riesz representer defines the weights that express the target parameter as the expectation of the weighted outcome.
For the ATE, these are the familiar inverse propensity weights, whereas the ATT and the ATU require different weights.
Because the representer is a function of the treatment, the second component captures the treatment channel of confounding.
A Cauchy--Schwarz argument then yields a bound on the bias that depends on one $R^2$-type sensitivity parameter for each channel and on the correlation of the two components, which the analyst bounds in absolute value or sets to its worst case.
The framework separates estimation from the sensitivity analysis.
The observed data identify the short estimand, which conditions only on the observed covariates, and the scale factor that maps the sensitivity parameters into units of the estimand.
Debiased machine learning (DML) \citep{ChernozhukovEtAl2018DML} estimates both with flexible nuisance estimators and cross-fitting, and the sensitivity analysis adds only transparent, low-dimensional restrictions on the omitted confounder.
To apply the framework, analysts specify these restrictions as plausible values of the sensitivity parameters, which express how strongly they believe the unobserved confounder affects the outcome and the treatment.

Existing approaches face two challenges, which we address in this paper.
First, the interpretation of the treatment-side sensitivity parameter depends on the target parameter through the definition of its Riesz representer.
Statements about the strength of confounding are therefore hard to compare across treatment effect varieties, and analyzing several varieties together requires a separate value for each of them.
Second, applied studies often report aggregated effect measures, which are weighted sums of many parameters.
The leading example is the event-study aggregation of group-time average treatment effects in staggered-adoption DiD designs \citep{CALLAWAY2021200,SANTANNA2020101}.

Our first contribution is a quasi-Gaussian calibration that replaces the separate choice of the treatment-side parameter for each estimand with a single scalar.
We posit a latent-index model for treatment assignment on the probit scale, in which the propensity score $p(X)=\Pp(D=1\mid X)$ given the observed covariates $X$ is held fixed and the omitted confounder $A$ enters the latent index with loading $\mu$.
The model implies the long propensity score
\[
  p(X,A;\mu)
  = \Phi\!\left(\frac{\Phinv(p(X))-\mu A}{\sqrt{1-\mu^2}}\right),
\]
which preserves the observed propensity score, because integrating out $A$ returns $p(X)$. $\Phi$ denotes the standard normal cumulative distribution function. 
With the variance of the latent index given $X$ normalized to one, the parameter $\mu^2$ corresponds to the share of this variance that the omitted confounder explains.
For example, if the covariates explain $50\%$ of the total variance of the latent index, as measured by the $R^2$ of \citet{McKelvey01011975}, a confounder with $\mu^2=0.10$ explains a further $5\%$ of this variance.
The value $\mu^2=0$ means no selection on unobservables beyond $X$, and larger values mean stronger selection on unobservables.
Given $p(X)$ and $\mu^2$, the long propensity score determines the Riesz representer of each treatment effect variety, and with it the treatment-side sensitivity parameter.
A single value of $\mu^2$ thus fixes the treatment-side parameters of the treatment effect varieties at the same strength of selection on unobservables.
The probit model serves only to calibrate the sensitivity input, and the true assignment mechanism need not follow it.
The bias bound holds whenever the treatment-side confounding implied by $\mu^2$ is at least as strong as the true one (Remark~\ref{rem:probit_interpretability}).
Theorem~\ref{thm:dml_calibrated_bounds_intro} extends the debiased machine learning inference of \citet{BiasBounds} to the calibrated bound endpoints and yields confidence intervals for the identified set.

Our second contribution addresses these aggregates in the multi-period DiD setting with staggered adoption of \citet{CALLAWAY2021200}.
As a running example, consider an event study of a policy that units adopt at staggered dates, with the panel outcome model
\begin{align}
  Y_{it} = \alpha_i + \lambda_t + f_t(X_i) + \tau_{it}\, D_{it} + L_{it}\, A_i + \varepsilon_{it}, \label{eq:panel}
\end{align}
with unit and time fixed effects $\alpha_i$ and $\lambda_t$, possibly time-varying effects $f_t(X_i)$ of observed covariates, a treatment indicator $D_{it}$ whose heterogeneous effect $\tau_{it}$ is the object of interest, and idiosyncratic noise $\varepsilon_{it}$.
The changes of the noise have conditional mean zero given the covariates, the treatment path, the unobserved factor $A_i$ and its loadings $L_{it}$,
\[
  \E\big[\varepsilon_{it}-\varepsilon_{is}\mid X_i,D_{i1},\dots,D_{iT},A_i,L_{i1},\dots,L_{iT}\big]=0
  \quad\text{for all periods } s,t,
\]
so that the term $L_{it}A_i$ is the only source of a violation of parallel trends conditional on $X_i$.
More generally, $A_i$ may be a vector of unobserved factors.
Parallel trends can fail if the loadings vary over time and the treatment group assignment depends on $A_i$ or on the loadings, for example, through self-selection.
The data are a random sample of $n$ units observed over $T$ periods, that is, the vectors $(Y_{i1},\dots,Y_{iT},D_{i1},\dots,D_{iT},X_i)$, $i=1,\dots,n$, are independent and identically distributed.

Let $ATT(\mathrm{g},t)$ denote the average treatment effect in period $t$ on the cohort $\mathrm{g}$ of units that adopt the treatment in period $\mathrm{g}$, the group-time average treatment effect of \citet{CALLAWAY2021200}.
It is identified by comparing the cohort with a control group between a base period and period $t$, and we call this comparison a cohort--time cell.
Event-study estimands and other summaries are aggregates
\begin{equation*}
  \sum_{\mathrm{g}\in\mathcal{G}}\sum_{t=2}^{T} \omega(\mathrm{g},t)\, ATT(\mathrm{g},t)
\end{equation*}
with aggregation weights $\omega(\mathrm{g},t) \ge 0$ summing to one, which may depend on the population shares of the cohorts.
Throughout the paper, we index a cell by $k=(\mathrm{g},t_0,t_1,c)$, which collects all information that specifies the comparison.
The index consists of the cohort $\mathrm{g}$, the base period $t_0$, the evaluation period $t_1$ and the control group $c$, for example, the never-treated or the not-yet-treated units.
We write $\theta_k$ for the ATT of cell $k$, the cellwise parameter, so that the aggregates above take the form
\begin{equation*}
  \theta_{\mathrm{agg}} = \sum_{k\in\mathcal{K}} w_k\,\theta_k
\end{equation*}
with aggregation weights $w_k \ge 0$ summing to one.
We derive bias bounds both for the cellwise parameters $\theta_k$ and for their aggregates $\theta_{\mathrm{agg}}$.
The same unobserved component $L_{it}A_i$ can affect many cells at once, and therefore every aggregate that combines them.
For the sensitivity analysis, each cell is a binary-treatment problem once the outcome is written as a pre--post difference, and the framework applies cell by cell without new machinery.
A stacking construction extends it to aggregates.
We introduce an auxiliary index that selects a cell at random according to the aggregation weights, and we treat this index as an additional observed covariate.
In the stacked data, the aggregate becomes a single weighted binary-treatment estimand.
Its representer is the representer of the selected cell, and the second moments that determine the bias bound are averages of the cellwise second moments with the aggregation weights.
The bias bound for an aggregate therefore requires only the cellwise ingredients and the aggregation weights, and its sensitivity parameters have the same interpretation as in a single comparison.
The quasi-Gaussian calibration applies within each cell, where a cellwise value $\mu_k^2$ determines the long propensity score in the representer of cell~$k$.
Standard errors and confidence intervals for the endpoints of the aggregated identified set must account for units that enter several cells and for aggregation weights that are estimated from the cohort shares.
Proposition~\ref{prop:agg_inference} derives scores over units that account for both.

Our paper contributes to the literature on sensitivity analysis for omitted variable bias, which quantifies how strong unobserved confounding would have to be to change a conclusion.
\citet{cinelli2020} express the omitted variable bias of linear regression through partial $R^2$ values and benchmark them against observed covariates.
\citet{BiasBounds} extend this approach to the class of linear functionals described above.
They mention a Gaussian calibration of the treatment-side parameter only briefly, and we develop it into the quasi-Gaussian calibration and extend their bounds to aggregates of cellwise parameters.

For DiD designs, our paper also relates to recent approaches to sensitivity analysis for violations of parallel trends.
Most of them use the observed pre-trends to restrict the size of the post-treatment violation.
\citet{rambachan2023more}, building on \citet{manski2018right}, bound the post-treatment violation by a multiple of the largest pre-treatment violation or by smoothness restrictions and construct confidence sets for the implied identified set.
\citet{arora2026trading} combine these bounds with post-selection inference to target the cohorts with credible parallel trends in staggered-adoption designs.
\citet{harmon2026approximately} treat the outcome path of the control group as a local approximation to the counterfactual path and account for the approximation error in inference.
\citet{leavitt2026beyond} also exploits post-treatment information and bounds the violation by a multiple of the discrepancy between the post-treatment change of the control group and the pre-treatment changes of both groups.
These approaches require pre-treatment periods, and their conclusions depend on how informative the pre-treatment dynamics are about the post-treatment violation.
Tests for pre-trends can have low power against relevant violations \citep{roth2022pretest}, and with time-varying covariates, pre-treatment parallel trends are informative about only part of the identifying assumptions \citep{knaus2026causal}.
Our bounds restrict the strength of the unobserved confounder instead of the size of the post-treatment violation.
They therefore apply also when no pre-treatment periods are available, and when such periods are available, analysts can use them to inform plausible confounding scenarios.

A second line of work models the violation of parallel trends as the omitted variable bias induced by an unobserved confounder and provides asymptotic bias bounds.
\citet{bach2025sensitivity} and \citet{wang2026omitted} use the framework of \citet{BiasBounds} to derive formulas for the omitted variable bias of the ATT in the canonical $2\times2$ design, which also apply to the group-time average treatment effects $ATT(\mathrm{g},t)$ in staggered-adoption designs.
In these papers, the treatment-side sensitivity parameter measures the additional explanatory power of the unobserved confounder for selection into treatment, and \citet{wang2026omitted} express it as the relative increase in the average odds of treatment among the treated units.
Both approaches allow the analyst to specify plausible confounding scenarios by benchmarking against observed covariates and by using information from pre-treatment periods.
Relative to these papers, we calibrate the treatment-side parameter of the treatment effect varieties with the single scalar $\mu^2$, and the stacking construction yields bias bounds and inference for aggregates of cellwise parameters.

The remainder of the paper proceeds as follows.
Section~\ref{sec:setup} specializes the framework of \citet{BiasBounds} to binary treatments and the common weighted estimands.
Section~\ref{sec:calibration} introduces the quasi-Gaussian calibration.
Section~\ref{sec:did} applies the framework and the calibration to staggered-adoption DiD designs and develops the stacking construction for aggregates.
Section~\ref{sec:mc_sim} reports Monte Carlo evidence on the coverage of confidence intervals for the bound endpoints.
Section~\ref{sec:app_dobkin} revisits the study of \citet{dobkin2018} on the effect of hospitalizations on out-of-pocket medical spending.
We extend the sample by never-hospitalized individuals, who enter the control group, which makes parallel trends less plausible than in the original sample of eventually hospitalized individuals.
We then assess how robust the estimates of the cellwise $ATT(\mathrm{g},t)$ and their event-study aggregates are to unobserved confounding.
Our sensitivity analysis suggests that the instantaneous effect is robust to considerably stronger unobserved confounding in the extended sample than in the sample of the earlier studies, whereas the smaller effects in later waves are mostly not statistically different from zero.
Diagnostics of the nuisance estimates help to judge the risk of unobserved confounding in the application.


\section{Setup and OVB Bounds for Treatment Effect Varieties}
\label{sec:setup}

This section focuses on the representer-based sensitivity framework of \citet{BiasBounds} for binary treatments and weighted estimands commonly encountered in applied work.
We introduce notation and review the results of \citet{BiasBounds} that underpin our contributions in Sections~\ref{sec:calibration} and~\ref{sec:did}.
The same objects carry over, essentially unchanged,
to the staggered-adoption DiD setting and the aggregation of treatment effects considered in Section~\ref{sec:did}.

\subsection{Targets, long and short regressions, and omitted variable bias}
\label{subsec:targets_ovb}

Let $D\in\{0,1\}$ denote treatment status and let $Y(1)$ and $Y(0)$ be potential outcomes with and without treatment.
The observed outcome is
\[
  Y = D\,Y(1) + (1-D)\,Y(0).
\]
We observe covariates $X$ and allow for an omitted confounder $A$ that may affect both treatment assignment and outcomes. Further, to simplify notation let $Z:=(D,X,A)$ and $Z_s:=(D,X)$ contain all (observed) variables.

We focus on weighted average treatment effects.
Let $\ell(Z_s)\ge 0$ be a weight function, based on the observed variables $Z_s$, normalized so that $\E[\ell(Z_s)]=1$.\footnote{The normalization is convenient but not essential.
Multiplying $\ell$ by a constant multiplies both the target and the bound by the same constant.}
The weight is known up to this normalization, $\ell(Z_s)=\tilde\ell(Z_s)/\E[\tilde\ell(Z_s)]$ for a known function $\tilde\ell\ge0$.
The causal target is
\begin{equation}
  \theta := \E\big[(Y(1)-Y(0))\,\ell(Z_s)\big].
  \label{eq:theta_po_weighted}
\end{equation}
Standard choices include the average treatment effect (ATE), the average treatment effect on the treated (ATT), and the average treatment effect on the untreated (ATU):
\[
  \text{ATE: }\ell(Z_s)=1,\qquad
  \text{ATT: }\ell(Z_s)=\frac{\1(D=1)}{p},\qquad
  \text{ATU: }\ell(Z_s)=\frac{\1(D=0)}{1-p},
\]
where $p=\Pp(D=1)$ is computed in the analysis population.
These correspond to $\tilde\ell(Z_s)=1$, $\1(D=1)$ and $\1(D=0)$, so the normalizing constant is a population share.
Identification and the bias bounds below hold at its population value. Its estimation by the sample share affects only inference, see Theorem~\ref{thm:dml_calibrated_bounds_intro}.

To connect \eqref{eq:theta_po_weighted} to regressions, suppose that conditional ignorability holds after conditioning on the observed covariates and the omitted confounder,
\[
  (Y(1),Y(0)) \ \perp\!\!\!\perp\ D \ \big|\ X,A,
\]
together with overlap, $0<\Pp(D=1\mid X,A)<1$ almost surely.
Under (conditional) ignorability, the long regression
\[
  g(d,x,a):=\E[Y\mid D=d,X=x,A=a]
\]
equals the conditional mean of the potential outcome $Y(d)$ given $X$ and $A$.
The corresponding long regression contrast is
\[
  \tau(x,a):=g(1,x,a)-g(0,x,a).
\]
Substituting this contrast into \eqref{eq:theta_po_weighted} yields the long statistical estimand
\begin{equation}
  \theta=\E\big[\tau(X,A)\,\ell(Z_s)\big].
  \label{eq:theta_weighted_ate}
\end{equation}

In the data, $A$ is not observed.
A common empirical strategy is to proceed as if conditioning on $X$ were sufficient.
This leads to the short regression
\[
  g_s(d,x):=\E[Y\mid D=d,X=x],
\]
the short regression contrast
\[
  \tau_s(x):=g_s(1,x)-g_s(0,x),
\]
and the short statistical estimand
\begin{equation}
  \theta_s := \E\big[\tau_s(X)\,\ell(Z_s)\big].
  \label{eq:theta_s_weighted}
\end{equation}
The quantity of interest for sensitivity analysis is the gap between the long and short targets,
\[
  \theta-\theta_s,
\]
which is the omitted-variable bias induced by ignoring $A$.

\begin{table}[t]
\caption{Notation for the long and short objects.}
\centering
\small
\setlength{\tabcolsep}{6pt}
\renewcommand{\arraystretch}{1.25}
\begin{tabular}{lcc}
\toprule
Object & Long, using both $X$ and $A$ & Short, using only $X$ \\
\midrule
Outcome regression &
$g(d,x,a)=\E[Y\mid D=d,X=x,A=a]$ &
$g_s(d,x)=\E[Y\mid D=d,X=x]$ \\
Regression contrast &
$\tau(x,a)=g(1,x,a)-g(0,x,a)$ &
$\tau_s(x)=g_s(1,x)-g_s(0,x)$ \\
Weighted estimand &
$\theta=\E[\tau(X,A)\,\ell(Z_s)]$ &
$\theta_s=\E[\tau_s(X)\,\ell(Z_s)]$ \\
Representer form &
$\theta=\E[Y\,\alpha(Z)]$ &
$\theta_s=\E[Y\,\alpha_s(Z_s)]$ \\
\bottomrule
\end{tabular}
\begin{tablenotes}
The weighting function $\ell(Z_s)$ is known up to its normalization $\E[\ell(Z_s)]=1$.
\end{tablenotes}
\label{tab:notation_long_short}
\end{table}

\subsection{Representers for weighted average treatment effects}

The long and short targets can each be written as the expectation of the observed outcome multiplied by a weight, as in inverse-propensity weighting.
The weight depends on the omitted confounder for the long target and on $(D,X)$ alone for the short target.
By \citet[Lemma~1]{BiasBounds}, under weak overlap,\footnote{Weak overlap means $\E[\ell(Z_s)^2/\{\Pp(D=1\mid X,A)\,\Pp(D=0\mid X,A)\}]<\infty$ \citep[Appendix~A, Example~2]{BiasBounds}.} there exist functions $\alpha(Z)$ and $\alpha_s(Z_s)$ with $\E[\alpha(Z)^2]<\infty$ and $\E[\alpha_s(Z_s)^2]<\infty$ such that
\begin{equation}
  \theta=\E\big[g(Z)\,\alpha(Z)\big]=\E\big[Y\,\alpha(Z)\big],
  \qquad
  \theta_s=\E\big[g_s(Z_s)\,\alpha_s(Z_s)\big]=\E\big[Y\,\alpha_s(Z_s)\big].
  \label{eq:theta_product_form}
\end{equation}
Lemma~1 of \citet{BiasBounds} rests on the Riesz--Fr\'echet representation theorem, which also implies that the first equality for $\theta$ holds with $g$ replaced by any function $f$ with $\E[f(Z)^2]<\infty$,
\[
  \E\big[\ell(Z_s)\{f(1,X,A)-f(0,X,A)\}\big]=\E\big[f(Z)\,\alpha(Z)\big],
\]
and that the first equality for $\theta_s$ holds with $g_s$ replaced by any function $f_s(Z_s)$ with $\E[f_s(Z_s)^2]<\infty$.
The functions $\alpha$ and $\alpha_s$ are therefore rules for reweighting observed outcomes that do not depend on the outcome regressions.
These properties determine them uniquely, and \citet{BiasBounds} call them the long and short Riesz representers.
Since $\theta-\theta_s=\E[g\,\alpha]-\E[g_s\,\alpha_s]$, the omitted variable bias depends on how the omitted confounder changes both the outcome regression and the representer.

For the weighted treatment-effect class in \eqref{eq:theta_weighted_ate}, the representers have a familiar inverse-propensity form.
Write the long and short propensity scores
\[
  p(X,A):=\Pp(D=1\mid X,A),
  \qquad
  p(X):=\Pp(D=1\mid X).
\]
Define the conditional weight averages
\begin{equation}
  \bar\ell(X,A):=\E[\ell(D,X)\mid X,A],
  \qquad
  \bar\ell(X):=\E[\ell(D,X)\mid X].
  \label{eq:barl_def}
\end{equation}
Since $D$ is Bernoulli given $X$ and $A$, these have the closed forms
\begin{align}
  \bar\ell(X,A)&=\ell(1,X)p(X,A)+\ell(0,X)\{1-p(X,A)\},\quad \text{and}\label{eq:barl_closed}\\
  \qquad
  \bar\ell(X)&=\ell(1,X)p(X)+\ell(0,X)\{1-p(X)\}.\notag
\end{align}
Define the inverse-propensity contrast
\begin{equation}
  \iota(q;D) := \frac{D}{q}-\frac{1-D}{1-q}.
  \label{eq:iota_def}
\end{equation}
Then the long and short representers are
\begin{equation}
  \alpha(Z) = \bar\ell(X,A)\,\iota\big(p(X,A);D\big),
  \qquad
  \alpha_s(Z_s) = \bar\ell(X)\,\iota\big(p(X);D\big).
  \label{eq:binary_representers_compact}
\end{equation}
The estimand affects the representers only through $\ell$ and its conditional averages.

\begin{table}[t]
\caption{Lookup table for common binary-treatment estimands.}
\centering
\small
\setlength{\tabcolsep}{6pt}
\renewcommand{\arraystretch}{1.25}
\begin{tabular}{lccc}
\toprule
Estimand & $\ell(D,X)$ & $\bar\ell(X,A)$ & $\bar\ell(X)$\\
\midrule
ATE &
$1$ &
$1$ &
$1$\\
ATT &
$ \frac{\1(D=1)}{p}$ &
$ \frac{p(X,A)}{p}$ &
$ \frac{p(X)}{p}$\\
ATU &
$ \frac{\1(D=0)}{1-p}$ &
$ \frac{1-p(X,A)}{1-p}$ &
$ \frac{1-p(X)}{1-p}$\\
GATE &
$ \frac{\1((D,X) \in G)}{\Pp((D,X) \in G)}$ &
$ \frac{\Pp((D,X) \in G\mid X,A)}{\Pp((D,X) \in G)}$&
$ \frac{\Pp((D,X)  \in G\mid X)}{\Pp((D,X) \in G)}$\\
\bottomrule
\end{tabular}

\begin{tablenotes}
Here $p:=\Pp(D=1)$ is computed in the analysis population. In estimation, $p$ and $\Pp((D,X)\in G)$ are replaced by sample shares, see Theorem~\ref{thm:dml_calibrated_bounds_intro}.
GATE is the ATE for the units with $(D,X)\in G$, where $G$ is a set of values of $(D,X)$.
Given $\bar\ell$, plug into \eqref{eq:binary_representers_compact} to obtain the representers.
\end{tablenotes}
\label{tab:lookup_binary}
\end{table}

\subsection{The OVB formula and the bias bound}
\label{subsec:bias-envelope}

The omitted-variable bias in this class of problems admits a simple and transparent representation.
To state the formula, define the short-regression residual scale and the short-representer scale,
\begin{equation}
  \sigma_s^2 = \E\big[(Y-g_s(Z_s))^2\big],
  \qquad
  \nu_s^2 = \E\big[\alpha_s(Z_s)^2\big],
  \qquad
  S := \sqrt{\sigma_s^2\,\nu_s^2}.
  \label{eq:scales}
\end{equation}
The product $S$ scales the bias in the same units as the estimand.
It is large when the short regression leaves substantial residual variation in outcomes or when the short representer is highly variable.

Next define the sensitivity inputs,\footnote{
Throughout, $R^2_{U \sim V}$ denotes the coefficient of determination from the orthogonal linear projection of the random variable $U$ on the random variable $V$.
Since $\alpha_s=\E[\alpha\mid Z_s]$ \citep[Lemma~1]{BiasBounds}, this coefficient equals the ratio $R^2_{\alpha\sim\alpha_s}$ in equation~\eqref{eq:R2_def}.
}
\begin{equation}
R^2_{Y-g_s \sim g-g_s}
  := \frac{\E\big[(g-g_s)^2\big]}{\sigma_s^2},
  \qquad
R^2_{\alpha \sim \alpha_s}
  := \frac{\E\big[\alpha_s^2\big]}{\E\big[\alpha^2\big]},
  \qquad
\rho := \Cor\big(g-g_s,\ \alpha-\alpha_s\big).
  \label{eq:R2_def}
\end{equation}
The outcome-side quantity $R^2_{Y-g_s \sim g-g_s}$ measures how much of the short-regression residual variation in $Y$ could be explained if the regression were allowed to depend on the omitted confounder.
The treatment-side quantity $R^2_{\alpha \sim \alpha_s}$ measures how much the representer changes when treatment assignment is allowed to depend on the omitted confounder.
The parameter $\rho$ governs whether these two channels reinforce each other.
A conservative benchmark for bounding the bias is the upper bound $|\rho|=1$.

\begin{theorem}[OVB formula; {\citealp[Theorem~2]{BiasBounds}}]
\phantomsection\label{thm:ovb_identity}
Let $\theta$ and $\theta_s$ be the long and short statistical estimands in equations~\eqref{eq:theta_weighted_ate} and~\eqref{eq:theta_s_weighted}, and let $\alpha$ and $\alpha_s$ be the long and short Riesz representers in equation~\eqref{eq:theta_product_form}.
If $\E[Y^2]<\infty$, $\E[\alpha^2]<\infty$ and $S>0$, then $R^2_{\alpha\sim\alpha_s}>0$ and
\begin{equation}
  \theta-\theta_s
  = \E\big[(g-g_s)(\alpha-\alpha_s)\big]
  = \rho\,
    \sqrt{R^2_{Y-g_s \sim g-g_s}}\,
    \sqrt{\frac{1-R^2_{\alpha \sim \alpha_s}}{R^2_{\alpha \sim \alpha_s}}}\,
    S.
  \label{eq:ovb_identity}
\end{equation}
\end{theorem}

Equation \eqref{eq:ovb_identity} is a specialization of the general omitted-variable-bias result in \citet{BiasBounds}.
The finite-second-moment condition on $\alpha$ corresponds to a weak form of overlap.
The formula separates bias into two necessary channels.
The omitted confounder must alter the conditional mean of outcomes, so that $g-g_s$ is not identically zero.
It must also alter the weights that recover the counterfactual average, so that $\alpha-\alpha_s$ is not identically zero.
If either channel is absent, the bias vanishes.

The operational implication is immediate.
From data on $(Y,D,X)$, one can estimate the short target $\theta_s$ and the scale $S$.
Sensitivity analysis enters through the choice of $(R^2_{Y-g_s \sim g-g_s}, R^2_{\alpha \sim \alpha_s}, \rho)$.
For chosen inputs, the right-hand side of equation~\eqref{eq:ovb_identity} with $|\rho|$ in place of $\rho$ is the bias bound.
In applications, $R^2_{Y-g_s \sim g-g_s}$ is often benchmarked using observed covariates, while $R^2_{\alpha \sim \alpha_s}$ is supplied directly or obtained through a calibration device, such as the quasi-Gaussian construction developed next.

\section{Quasi-Gaussian Calibration}
\label{sec:calibration}

\subsection{The calibration device}

The bias bound depends on the treatment-side multiplier
$\sqrt{(1-R_{\alpha \sim \alpha_s}^2)/R_{\alpha \sim \alpha_s}^2}$.
Choosing $R_{\alpha \sim \alpha_s}^2$ directly can be difficult because it is defined using the long representer $\alpha$, and $\alpha$ depends on the estimand through the conditional expectation of the weights $\bar\ell$ in \eqref{eq:binary_representers_compact}.
A calibration device is useful when we want a single, portable way to translate a belief about selection on unobservables into $R_{\alpha \sim \alpha_s}^2$ values for many targets.
Here, we develop the quasi-Gaussian device.\footnote{The device is briefly mentioned in  \citet{BiasBounds} in a footnote, without being developed there, and is used by \citet{bjelac2026automatic} to calibrate confounding in a sample selection model. It has not been developed yet for treatment-side confounding, where a single parameter can be interpreted in the same way across models and estimands.}
It is best viewed as a one-parameter mapping from a scalar confounding-strength index to an implied long propensity score.
It preserves the observed propensity score $p(X)$ when averaging over the omitted confounder, and it therefore perturbs selection on unobservables while holding the short treatment model fixed.

\begin{definition}[Quasi-Gaussian calibration device]
\phantomsection\label{def:qg}
The quasi-Gaussian calibration device represents treatment assignment by the latent index
\begin{equation}
  D = \1(D^\ast>0),
  \qquad
  D^\ast = \Phinv\!\big(p(X)\big) - \mu A - \sqrt{1-\mu^2}\,\varepsilon_D,
  \label{eq:qg_latent_index}
\end{equation}
where $A$ and $\varepsilon_D$ are independent standard normal variables, both independent of $X$.
The scalar $\mu^2\in[0,1)$ indexes the strength of selection on unobservables.
\end{definition}

Two points are useful for interpretation. Conditional on the observed covariates $X$, the latent index $D^\ast$ is normalized to unit variance, $\Var(D^\ast\mid X)=1$, and $\mu^2$ is the fraction of this conditional variance contributed by the omitted confounder: $\mu^2 = \eta^2_{D^\ast\sim A\mid X}$, the partial $R^2$ of $A$ in the latent index given $X$. The latent index $D^\ast$ and its Gaussian variable $A$ need not describe the true omitted confounder, because the validity of the bounds depends only on the implied violation strength, see Remark~\ref{rem:probit_interpretability}. For simplicity, we denote both variables by $A$, which is the Gaussian variable of~\eqref{eq:qg_latent_index} in all expressions that depend on $\mu$.

\begin{remark}[The probit link is an interpretability device]
\phantomsection\label{rem:probit_interpretability}
The latent-index representation in Definition~\ref{def:qg} is best read as a calibration device rather than as a claim about the true assignment mechanism.
Its purpose is to give the treatment-side sensitivity input an interpretable scale, so that $\mu^2$ can be read as the share of the latent index's conditional (given $X$) variance attributable to the omitted confounder, a quantity an analyst can reason about directly.
What enters the omitted-variable-bias bound of Theorem~\ref{thm:ovb_identity} is the implied violation strength $R^2_{\alpha\sim\alpha_s}(\mu^2)$ in \eqref{eq:ralpha_mu}, not the probit link itself.
The bound therefore does not require treatment to follow a probit model.
On the treatment side, it holds if $R^2_{\alpha\sim\alpha_s}(\mu^2)$ is at most the true $R^2_{\alpha\sim\alpha_s}$ of the target, so that the confounding implied by $\mu^2$ is at least as strong as the true confounding.
The Gaussian construction supplies only a transparent and portable map from a confounding-strength belief to that input.
\end{remark}

Definition~\ref{def:qg} implies the long propensity score
\begin{equation}
  p(X,A;\mu)
  := \Pp(D=1\mid X,A)
  = \Phi\!\left(
      \frac{\Phinv(p(X))-\mu A}{\sqrt{1-\mu^2}}
    \right).
  \label{eq:qg_long_propensity}
\end{equation}
Averaging over $A$ recovers the observed propensity score, so $\E[p(X,A;\mu)\mid X]=p(X)$.
This property makes $\mu^2$ convenient for sensitivity analysis because it shifts the long treatment model without changing the fitted short model.

Given $\mu^2$, we obtain an estimand-specific long representer by plugging \eqref{eq:qg_long_propensity} into \eqref{eq:binary_representers_compact}.
Denote the result by $\alpha(Z;\mu)$.
We then map $\mu^2$ into the treatment-side sensitivity input
\begin{equation}
  R_{\alpha \sim \alpha_s}^2(\mu^2)
  := \frac{\E[\alpha_s(Z_s)^2]}{\E[\alpha(Z;\mu)^2]}.
  \label{eq:ralpha_mu}
\end{equation}
The numerator is identified from data because it depends only on $p(X)$ and $\ell$.
The denominator depends on $p(X)$, $\ell$ and $\mu^2$ and can be computed by integrating over $A\sim N(0,1)$, independent of $X$.
Thus a single choice of $\mu^2$ pins down the treatment-side multiplier in the bias bound in Theorem~\ref{thm:ovb_identity} for ATE, ATT, ATU, and other weighted targets.
In Section~\ref{sec:did}, the device is applied cell by cell, with a cell-level $\mu_k^2$ for each cohort--time cell before the cells are aggregated.

\begin{figure}[t]
    \centering
    \IfFileExists{figures/calibration/qg_calibration_curves.pdf}{
      \includegraphics[width=0.62\linewidth]{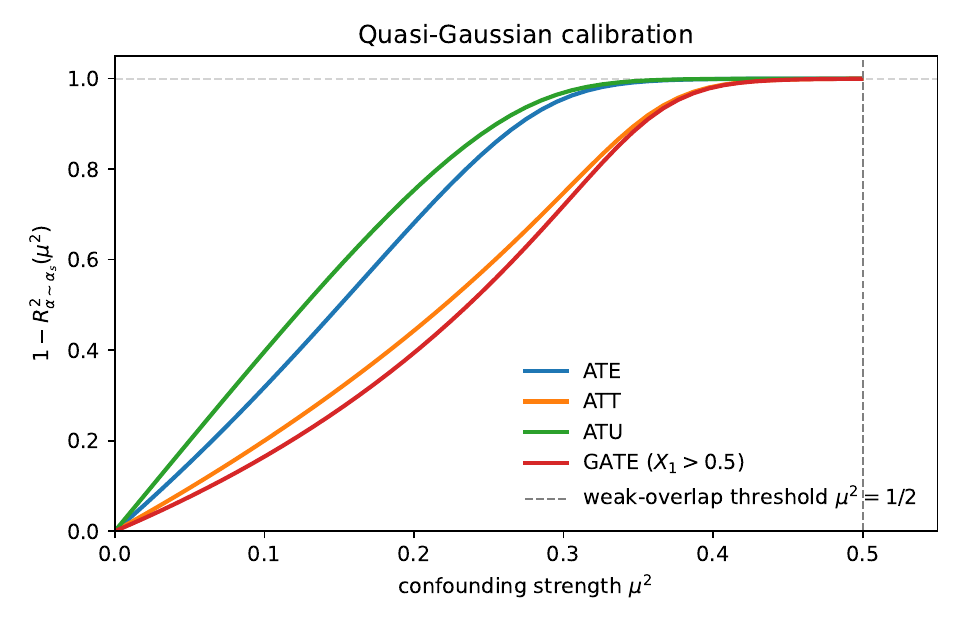}
    }{
      \fbox{\parbox{0.62\linewidth}{\centering\vspace{1em}Figure placeholder.\vspace{1em}}}
    }
    \caption{Illustration of quasi-Gaussian calibration for ATE, ATT, ATU and a GATE in a synthetic example: $D \sim \mathrm{Bernoulli}(p(X)),
p(X)=\mathrm{logistic}(-1+\beta^T X),\quad \beta=(0.8, -0.5, 0.3, 0.6, -0.4),
X \sim \mathcal{N}(0, I_5).$}
    \label{fig:qg_calibration_example}
\end{figure}

\subsection{Properties and interpretation}
\label{sec:qg_properties}

The quasi-Gaussian calibration device replaces estimand-specific treatment-side inputs by the single scalar $\mu^2$, which can be held fixed across targets.
For a fixed weight function $\ell(Z_s) \geq 0$, let $\alpha(Z;\mu)$ be the long representer obtained by plugging the calibrated propensity score in equation \eqref{eq:qg_long_propensity} into the representer formula in equation \eqref{eq:binary_representers_compact}, and set $\alpha_s = \alpha(Z; 0)$ for the corresponding short representer. For the calibrated propensity score $p(X,A;\mu)$ from Definition~\ref{def:qg} the quasi-Gaussian calibration has the following four properties.

The first property is exact calibration to the estimated propensity score. For every value of the observed covariates $X$, the long propensity score $p(X,A;\mu)$ integrates back to the observed propensity score $p(X)$, i.e. $\mathbb{E}[p(X,A;\mu)|X]=p(X)$.
Thus varying $\mu^2$ perturbs only the dependence of treatment assignment on the omitted confounder, while leaving the fitted short treatment model unchanged. In sensitivity analysis, this separation is essential. It guarantees that changes in the bound reflect assumptions about unobservables rather than re-estimation of identified objects.

The second property is the interpretation of $\mu^2$ as a latent variance share. Under the probit latent-index representation, the treatment indicator is generated by thresholding a normalized index whose variance is one, $\Var(D^*|X)=1$. By construction, the omitted confounder accounts for $\Var(\mathbb{E}[D^*| X,A]|X)=\mu^2$ of this latent-index variance. The parameter $\mu^2$ is then exactly the fraction of this index variance attributable to the omitted confounder. The case $\mu^2=0$ corresponds to no additional selection on unobservables beyond $X$, while larger values correspond to progressively stronger selection on unobservables. As a variance share, $\mu^2$ has a natural scale and the same meaning in every application. How large $\mu^2$ plausibly is and how much bias it allows still depend on the application.

The observed covariates provide a reference point on this scale.
By Definition~\ref{def:qg}, the latent index has the total variance $1+\Var(\Phinv(p(X)))$, of which $X$ explains the share
\begin{equation}
  \eta^2_{D^\ast\sim X}=\frac{\Var(\Phinv(p(X)))}{1+\Var(\Phinv(p(X)))}.
  \label{eq:mz_r2}
\end{equation}
This share is the McKelvey--Zavoina $R^2$ for a probit model \citep{McKelvey01011975}, and the omitted confounder explains the share $\mu^2$ of the remaining variance.

A third property is monotonicity. Increasing $\mu^2$ produces a mean-preserving spread of the long propensity score conditional on $X$. Holding $p(X)$ fixed, larger values of $\mu^2$ shift probability mass toward values of the propensity closer to zero and one, while preserving the conditional mean. Therefore, expectations of convex functions of the propensity score increase with $\mu^2$. For weighted average treatment effects with nonnegative weights, the second moment of the long representer is an expectation of a convex function of the propensity score. As a consequence, the long representer second moment $E[\alpha(Z;\mu)^2]$ is nondecreasing in $\mu^2$, and the treatment-side quantity $R^2_{\alpha \sim \alpha_s}(\mu^2)$ is nonincreasing. Increasing $\mu^2$ therefore widens the bound in a predictable and interpretable way. 

The fourth property is a weak overlap threshold at $\mu^2=1/2$. Suppose that the target parameter places positive weight on at least one treatment state with positive probability, $P(\ell(1,X)^2+\ell(0,X)^2>0) > 0$. Then, the second moment of the long representer becomes infinite, $\mathbb{E}[\alpha(Z;\mu)^2] = \infty$, once $\mu^2 > 1/2$ and consequently $R^2_{\alpha \sim \alpha_s}(\mu^2) = 0$. This includes the ATT and the ATU, whose weights are positive in only one treatment state. Only at $\mu^2=1/2$ itself does the shape of the weights matter: there the second moment is infinite for targets that weight both treatment states, while for the ATT and the ATU it depends on the values taken by $p(X)$. Conversely, for $\mu^2 < 1/2$, the second moment remains finite under a tail condition on the propensity index. This condition is satisfied under strict overlap, that is, when the index $\Phi^{-1}(p(X))$ is bounded. Under the tail condition, $\mu^2 = 1/2$ is therefore a sharp threshold. Above the threshold, the induced long propensity score places enough mass near zero and one that the inverse-propensity-type terms $\iota(p(X,A;\mu);D)$ in the long representer formula in Equation \eqref{eq:binary_representers_compact} make the second moment of the long representer infinite. The threshold is a consequence of the Gaussian tails of $A$. As $A\to\pm\infty$, the odds of the long propensity score grow like $\exp\{\mu^2A^2/(2(1-\mu^2))\}$, and they outgrow the decay $\exp(-A^2/2)$ of the density of $A$ exactly when $\mu^2>1/2$.
In Appendix~\ref{app:qg_properties}, we state these properties formally in Proposition~\ref{prop:qg_calibration_properties} and provide the proofs.

\subsection{Orthogonal scores and debiased ML inference on bound endpoints}
\label{sec:intro_orth_scores}

The bias bounds in this paper depend on a small set of identified moments that can be estimated by cross-fitted debiased machine learning.
This subsection records Neyman-orthogonal scores for those moments and for the resulting calibrated bound endpoints.
The same scores apply in the binary-treatment case and, cell by cell, in the staggered-adoption DiD case of Section~\ref{sec:did}.
Inference for aggregated DiD effects combines the cellwise scores over units, see Appendix~\ref{app:agg_scores}.

Let $W=(Y,D,X)$ with $D\in\{0,1\}$.
The identified components of the bias bound are the short target $\theta_s$, the residual scale $\sigma_s^2$, the representer scale $\nu_s^2$, and their product $S$.
Under quasi-Gaussian calibration, the treatment-side sensitivity quantity $r(\mu^2)=R^2_{\alpha\sim\alpha_s}(\mu^2)$ is also estimated, so its influence must be carried through to inference on the bound endpoints.
Appendix~\ref{app:no_scores_R2mu} provides the orthogonal score for $r(\mu^2)$.

Fix sensitivity inputs $(|\rho|,R^2_{Y-g_s\sim g-g_s})$ and a calibration choice $\mu^2$.
Write
\begin{align*}
    C_Y:=\sqrt{R^2_{Y-g_s\sim g-g_s}},
\qquad
r(\mu^2):=R^2_{\alpha\sim\alpha_s}(\mu^2),
\\
C_D(r):=\sqrt{\frac{1-r}{r}},
\qquad
C_D'(r)=-\frac{1}{2r^2 C_D(r)}.
\end{align*}

Then the calibrated bound endpoints can be written as
\begin{equation}
\theta_\pm
=
\theta_s
\pm
|\rho|\,C_Y\,C_D\!\big(r(\mu^2)\big)\,S.
\label{eq:intro_bound_endpoints_mu}
\end{equation}
The interval $[\theta_-,\theta_+]$ is the identified set under these inputs.

Table~\ref{tab:orth_scores_bounds_intro} lists the Neyman-orthogonal scores for the bound components and, by the delta method, for the endpoints in \eqref{eq:intro_bound_endpoints_mu}.

\begin{table}[t]
\caption{Orthogonal scores for the identified components of the calibrated bias bounds and for the bound endpoints.}
\centering
\small
\setlength{\tabcolsep}{6pt}
\renewcommand{\arraystretch}{1.6}
\begin{tabular}{l >{\raggedright\arraybackslash}p{0.63\linewidth}}
\toprule
Object & Neyman-orthogonal score $\psi(\cdot)$ with $\E[\psi]=0$ \\
\midrule
Short target $\theta_s$
&
$\psi_{\theta_s}(W)
:=
\bar\ell(X)\{g_s(1,X)-g_s(0,X)\}
+
\{Y-g_s(Z_s)\}\alpha_s(Z_s)
+
\{\ell(1,X)-\ell(0,X)\}\{g_s(1,X)-g_s(0,X)\}\{D-p(X)\}
-
\theta_s\,\ell(Z_s).$
\\[3pt]
Residual scale $\sigma_s^2$
&
$\psi_{\sigma_s^2}(W)
:=
\{Y-g_s(Z_s)\}^2-\sigma_s^2.$
\\[3pt]
Representer scale $\nu_s^2$
&
$\psi_{\nu_s^2}(W)
:=
\frac{\bar\ell(X)^2}{p(X)\{1-p(X)\}}
+
\left\{\dfrac{\ell(1,X)^2}{(1-p(X))^2}-\dfrac{\ell(0,X)^2}{p(X)^2}\right\}\{D-p(X)\}
-\nu_s^2\{2\ell(Z_s)-1\}.$
\\[3pt]
Sensitivity $r(\mu^2)=R^2_{\alpha\sim\alpha_s}(\mu^2)$
&
$\psi_{r}(W;\mu)$ as in Appendix~\ref{app:no_scores_R2mu}.
\\[3pt]
Product scale $S=\sqrt{\sigma_s^2\nu_s^2}$
&
$\psi_{S}(W)
:=
\frac{1}{2S}\Big\{\nu_s^2\,\psi_{\sigma_s^2}(W)+\sigma_s^2\,\psi_{\nu_s^2}(W)\Big\}.$
\\[3pt]
Bound endpoints $\theta_\pm$
&
$
\psi_{\theta_\pm}(W)
:=
\psi_{\theta_s}(W)
\pm
|\rho|\,C_Y\Big[
C_D\!\big(r(\mu^2)\big)\,\psi_S(W)
+
S\,C_D'\!\big(r(\mu^2)\big)\,\psi_r(W;\mu)
\Big].$
\\
\bottomrule
\end{tabular}
\begin{tablenotes}
In the staggered-adoption DiD application, the scores apply to each cell $k$ on its population $I_k=1$, with $(\Delta Y_k,D_k)$ in place of $(Y,D)$, see Section~\ref{sec:did}. The scores for aggregated effects are given in Table~\ref{tab:orth_scores_bounds_agg} in the appendix.
The centering terms $\theta_s\,\ell(Z_s)$ and $\nu_s^2\{2\ell(Z_s)-1\}$ account for estimating the normalizing share of $\ell$ by its sample mean. For the ATE, $\ell\equiv1$ and they reduce to $\theta_s$ and $\nu_s^2$.
\end{tablenotes}
\label{tab:orth_scores_bounds_intro}
\end{table}

Let $(W_i)_{i=1}^n$ be an i.i.d.\ sample.
Estimate the nuisance functions $g_s$ and $p$ by cross-fitting with $L$ folds and form cross-fitted scores by plugging the fold-specific learners into Table~\ref{tab:orth_scores_bounds_intro}.
In the weights, the normalizing share $\E[\tilde\ell(Z_s)]$ is replaced by its sample mean.
Let $\hat\theta_s$, $\hat\sigma_s^2$, $\hat\nu_s^2$, and $\hat r(\mu^2)$ be the resulting DML estimators obtained by averaging the corresponding cross-fitted scores.
Define $\hat S:=\sqrt{\hat\sigma_s^2\,\hat\nu_s^2}$ and
\[
\hat\theta_\pm
:=
\hat\theta_s
\pm
|\rho|\,C_Y\,C_D\!\big(\hat r(\mu^2)\big)\,\hat S,
\]
with $(|\rho|,R^2_{Y-g_s\sim g-g_s},\mu^2)$ treated as fixed sensitivity inputs.
The following result extends the DML confidence bounds of \citet{BiasBounds} to the estimated calibration ratio $r(\mu^2)$ and to estimated normalizing shares.

\begin{theorem}[DML inference for calibrated bound endpoints]
\phantomsection\label{thm:dml_calibrated_bounds_intro}
Work in the setup above with $\mu^2<1/2$.
Assume that
\begin{enumerate}[label=(\roman*)]
\item $p(X)$ and the cross-fitted $\hat p(X)$ take values in $[\underline p,1-\underline p]$ for some $\underline p\in(0,1/2)$, and the weights $\ell(1,X)$ and $\ell(0,X)$ are bounded,
\item the cross-fitted learners satisfy $\|\hat g_s-g_s\|_{L^2(P)}=o_p(n^{-1/4})$ and $\|\hat p-p\|_{L^2(P)}=o_p(n^{-1/4})$, and the regularity conditions of \citet[Assumptions 3.1 and 3.2]{ChernozhukovEtAl2018DML} hold for the scores in Table~\ref{tab:orth_scores_bounds_intro},
\item $S>0$.
\end{enumerate}

Then, the estimators $(\hat\theta_s,\hat\sigma_s^2,\hat\nu_s^2,\hat r(\mu^2))$ are asymptotically linear and jointly asymptotically normal, with influence functions $\psi_{\theta_s}$, $\psi_{\sigma_s^2}$ and $\psi_{\nu_s^2}$ from Table~\ref{tab:orth_scores_bounds_intro} and $\psi_r$ from \eqref{eq:psir_def}.
Consequently, for each fixed choice of sensitivity inputs, the calibrated endpoint estimators $\hat\theta_\pm$ are asymptotically linear and normal,
\[
\sqrt{n}\Big\{\hat\theta_\pm-\theta_\pm\Big\}
=
\frac{1}{\sqrt{n}}\sum_{i=1}^n \psi_{\theta_\pm}(W_i)+o_p(1),
\]
where $\psi_{\theta_\pm}$ is given in Table~\ref{tab:orth_scores_bounds_intro}. If $\mu^2=0$, then $\hat r(\mu^2)=r(\mu^2)=1$ and $\hat\theta_\pm=\hat\theta_s$ in every sample, and the bias part of $\psi_{\theta_\pm}$ is set to zero.
An asymptotically valid standard error for $\hat\theta_\pm$ is obtained from the empirical second moment of the cross-fitted estimates of $\psi_{\theta_\pm}(W_i)$.
\end{theorem}

The proof is given in Appendix~\ref{app:proof_dml_bounds}.
The weights of all estimands in Table~\ref{tab:lookup_binary} are bounded.
Since $\psi_{\sigma_s^2}$ is quadratic in the residual, the moment condition in \citet[Assumption 3.2]{ChernozhukovEtAl2018DML} requires $\E[|Y-g_s(Z_s)|^q]<\infty$ for some $q>4$.
Strict overlap in (i) is sufficient but not necessary.

\begin{remark}[Reduction to the efficient ATT score]
\phantomsection\label{rem:att_reduction}
For the ATT, where $\ell(1,X)=1/p$ and $\ell(0,X)=0$, the score $\psi_{\theta_s}$ of Table~\ref{tab:orth_scores_bounds_intro} collapses across treatment arms to
\[
\psi_{\theta_s}(W)
=
\frac{1}{p}\left[\frac{D-p(X)}{1-p(X)}\,\big\{Y-g_s(0,X)\big\}-D\,\theta_s\right].
\]
The treated-regression terms cancel, leaving only the control regression $g_s(0,X)$, and the last term comes from the centering $\theta_s\,\ell(Z_s)$, which accounts for estimating $p$.
This is the efficient influence function for the ATT \citep{hahn1998role}, and with $\Del Y$ as the outcome it coincides with the doubly-robust difference-in-differences score of \citet{SANTANNA2020101} used in the stacking construction of Section~\ref{sec:did}.
\end{remark}


\section{Application: Event-Study DiD via Stacking}
\label{sec:did}

This section extends the binary-treatment sensitivity analysis from Sections~\ref{sec:setup} and~\ref{sec:calibration} to multi-period difference-in-differences with staggered adoption.
Modern DiD analyses often proceed in two steps.
First, they form a collection of $2\times 2$ cohort--time comparisons.
Second, they aggregate those comparisons into a headline effect, an event-study profile, or other summaries.

This section highlights that representer-based sensitivity analysis carries over with essentially no new algebra. Reconsider the running example from the introduction:
\[
  Y_{it} = \alpha_i + \lambda_t + f_t(X_i) + \tau_{it}\, D_{it} + L_{it}\, A_i + \varepsilon_{it}.
\]
Each cohort--time comparison is a binary-treatment problem once the outcome is written as a pre--post difference, and the omitted confounder is the differenced footprint of the latent factor $L_{it}A_i$.
A simple stacking construction then implies that aggregation introduces no additional sensitivity ingredients.

\subsection{Staggered-adoption setup and cells as binary problems}

We first set up the standard staggered-adoption design. The running example is a special case, but the construction does not require it.
We observe units $i=1,\dots,n$ over periods $t=1,\dots,T$.
Let $G_i\in\{2,\dots,T,\infty\}$ denote the first treated period, with $G_i=\infty$ for never-treated units, and define the absorbing treatment indicator
\[
D_{it}=\1(t\ge G_i).
\]
Since the treatment path is determined by $G_i$, the random-sampling assumption of the running example states that $(Y_{i1},\dots,Y_{iT},X_i,G_i)$, $i=1,\dots,n$, are i.i.d.
For exposition, suppress the unit index and write $(Y_1,\dots,Y_T,X,G)$ for a generic draw from the population, with expectations taken under that population law.

We study a finite collection of DiD comparisons indexed by $k\in\mathcal{K}$, where
\begin{align*}
  k&=(\g,t_0,t_1,c),\qquad \g\in\{2,\dots,T\},\\
  t_0&<\g\le t_1\ \text{or}\ \max(t_0,t_1)<\g,\ t_0\ne t_1,
  \qquad
  c\in\{\text{never},\text{nyt}\}.
\end{align*}
Here $\g$ is the treated cohort, $t_0$ is the base period, $t_1$ is the evaluation period, and $c$ selects the control group.
A cell with $t_1\ge\g$ is a post-treatment cell.
A cell with $\max(t_0,t_1)<\g$ is a pre-treatment cell.
Its base period is either the period before the evaluation period, $t_0=t_1-1$, or the last period before adoption, $t_0=\g-1$, as in the short and the long differences of \citet{CALLAWAY2021200}.
The base period $t_0=\g-1$ is called the universal base period.
When $c=\text{nyt}$, the controls are units that remain untreated through period $\max(\g,t_1)$, so the control group includes both never-treated units and cohorts treated after $\max(\g,t_1)$.

Fix a cell $k=(\g,t_0,t_1,c)$.
Define the pre--post outcome difference and the cohort indicator
\begin{equation}
  \Del Y_k := Y_{t_1}-Y_{t_0},
  \qquad
  D_k := \1(G=\g).
  \label{eq:cell_outcome_treat}
\end{equation}
Within cell $k$, $D_k$ plays the role of a binary treatment indicator.

To encode the admissible controls, define
\begin{equation}
  C_k :=
  \begin{cases}
    \1(G=\infty), & c=\text{never},\\
    \1\{G>\max(\g,t_1)\}, & c=\text{nyt},
  \end{cases}
  \qquad
  I_k := \1(D_k=1\ \text{or}\ C_k=1).
  \label{eq:cell_eligibility}
\end{equation}
We analyze cell $k$ on the subpopulation $I_k=1$, which consists of cohort $\g$ together with its admissible controls.
Write
\[
\E_k[\cdot]:=\E[\cdot\mid I_k=1],
\qquad
p_k:=\Pp(D_k=1\mid I_k=1).
\]
We impose the standard DiD identification assumptions for the differenced outcome $\Del Y_k$.
Cohort $\g$ is untreated in period $t_0$, and in a pre-treatment cell also in period $t_1$.
Without anticipation, its expected outcomes in these periods given $X$ equal the expected untreated potential outcomes.
Under staggered adoption, its admissible controls remain untreated in both periods.
Conditional parallel trends then states that, given $X$, the expected untreated change of the outcome between $t_0$ and $t_1$ is the same for cohort $\g$ and its controls.
In our framework, conditional parallel trends corresponds to a short model in which conditioning on $X$ identifies the effect of cell $k$.
Sensitivity analysis asks how conclusions change if parallel trends fails because of unobserved confounding.
To formalize this question, we allow for a possibly multivariate, cell-specific omitted variable $A_k$ that can affect both cohort membership and the change of the outcome between $t_0$ and $t_1$.
The long model treats $(X,A_k)$ as the conditioning set under which the identifying restriction would hold, while the short model conditions only on $X$.

The running example in equation~\eqref{eq:panel} fits this setting.
Differencing between $t_0$ and $t_1$ removes the unit effect $\alpha_i$ and leaves the term $\Del L_{ik}A_i$, where we call $\Del L_{ik}:=L_{i,t_1}-L_{i,t_0}$ the loading gap.
If the loadings are time-invariant, the loading gap is zero and parallel trends holds.
With time-varying loadings, parallel trends can fail because cohort membership depends on the factor $A_i$ given $X$, or because it depends on the loadings themselves, for example through self-selection.
In the first case, conditioning on $(X,A_i)$ restores parallel trends in every cell if the loading gap is mean independent of $(A_i,G_i)$ given $X$, that is, $\E[\Del L_{ik}\mid X,A_i,G_i]=\E[\Del L_{ik}\mid X]$, and the same factor $A_k=A_i$ is then the omitted variable of every cell.
In the second case, conditioning on $(X,A_i)$ does not in general restore parallel trends, and the omitted variable of cell $k$ can be taken as $A_k=\Del L_{ik}A_i$.
In this case, the omitted variable $A_k$ differs across cells, and the cellwise objects below allow for this.
Section~\ref{subsec:confounding_choice} uses this structure to guide the choice of the sensitivity inputs.

\subsection{Cellwise objects and quasi-Gaussian calibration}
\label{subsec:cellwise-objs}

Fix cell $k$ and the analysis population $I_k=1$.
Define the long and short regressions
\begin{align*}
    g_k(d,x,a)&:=\E_k[\Del Y_k\mid D_k=d, X=x, A_k=a],\\
    g_{s,k}(d,x)&:=\E_k[\Del Y_k\mid D_k=d, X=x].
\end{align*}
and the corresponding contrasts
\begin{align*}
    \tau_k(x,a)&:=g_k(1,x,a)-g_k(0,x,a),\\
    \tau_{s,k}(x)&:=g_{s,k}(1,x)-g_{s,k}(0,x).
\end{align*}
Fix a nonnegative weight function $\ell_k(D_k,X)$ normalized so that $\E_k[\ell_k(D_k,X)]=1$.
The corresponding long and short statistical estimands are
\begin{align*}
    \theta_k&:=\E_k[\tau_k(X,A_k)\,\ell_k(D_k,X)],\\
    \theta_{s,k}&:=\E_k[\tau_{s,k}(X)\,\ell_k(D_k,X)].
\end{align*}
The gap $\theta_k-\theta_{s,k}$ is the omitted-variable bias for cell $k$ induced by proceeding as if conditioning on $X$ were sufficient.
In a pre-treatment cell, both periods precede adoption, so $\tau_k(X,A_k)=0$ and $\theta_k=0$ when parallel trends holds given $(X,A_k)$.
The short parameter $\theta_{s,k}$ then equals the negative of the omitted-variable bias for cell $k$.
The DiD literature focuses primarily on the ATT, which corresponds to $\ell_k(D_k,X)=\1(D_k=1)/p_k$.
The same template covers ATE and ATU within a cell by using $\ell_k(D_k,X)=1$ and $\ell_k(D_k,X)=\1(D_k=0)/(1-p_k)$, provided that parallel trends also holds for the change under treatment.
As in Section~\ref{sec:setup}, $p_k$ is a population share. Estimating it by the treated share of the cell affects only inference, through the centering of the scores in Table~\ref{tab:orth_scores_bounds_intro}.

All formulas in Section~\ref{sec:setup} apply cell-by-cell after replacing $(Y,D)$ by $(\Del Y_k,D_k)$ and interpreting expectations as $\E_k[\cdot]$.
In particular, the cellwise representers have the same inverse-propensity form.
Let
\[
  p_k(X,A_k):=\Pp(D_k=1\mid X,A_k,I_k=1),
  \qquad
  p_k(X):=\Pp(D_k=1\mid X,I_k=1),
\]
and define the conditional weight averages
\[
\bar\ell_k(X,A_k):=\E_k[\ell_k(D_k,X)\mid X,A_k],
\qquad
\bar\ell_k(X):=\E_k[\ell_k(D_k,X)\mid X].
\]
Then the long and short representers for $\theta_k$ and $\theta_{s,k}$ are
\begin{align}
    \alpha_k(D_k,X,A_k)&= \bar\ell_k(X,A_k)\,\iota\big(p_k(X,A_k);D_k\big),\\
  \alpha_{s,k}(D_k,X)&= \bar\ell_k(X)\,\iota\big(p_k(X);D_k\big).
  \label{eq:alpha_k}
\end{align}

Because every object in Section~\ref{sec:setup} carries over once $(Y,D)$ is replaced by $(\Del Y_k,D_k)$ and expectations are read as $\E_k[\cdot]$, the omitted-variable-bias identity and bias bound of Theorem~\ref{thm:ovb_identity} apply within cell $k$ verbatim.
Sensitivity for cell $k$ is governed by the cellwise scale $S_k$ together with the same three sensitivity inputs as in Section~\ref{sec:setup},
\begin{equation}
\begin{aligned}
  R^2_{Y-g_s\sim g-g_s,k}
    &:= \frac{\E_k\!\big[(g_k-g_{s,k})^2\big]}{\E_k\!\big[(\Del Y_k-g_{s,k})^2\big]},
  \qquad
  R^2_{\alpha\sim\alpha_s,k}
    := \frac{\E_k[\alpha_{s,k}^2]}{\E_k[\alpha_k^2]},
  \\
  \rho_k
    &:= \Cor_k\big(g_k-g_{s,k},\,\alpha_k-\alpha_{s,k}\big),
  \\
  S_k
    &:= \sqrt{\E_k\!\big[(\Del Y_k-g_{s,k})^2\big]\,\E_k[\alpha_{s,k}^2]} .
\end{aligned}
\label{eq:R2_def_k}
\end{equation}
The scale $S_k$ is identified from $(\Del Y_k,D_k,X)$ on the cell population $I_k=1$, while the two $R^2$ inputs and $\rho_k$ need to be chosen by the analyst.
The cellwise bias is then
\begin{equation}
  \theta_k-\theta_{s,k}
  = \rho_k\,
    \sqrt{R^2_{Y-g_s\sim g-g_s,k}}\,
    \sqrt{\frac{1-R^2_{\alpha\sim\alpha_s,k}}{R^2_{\alpha\sim\alpha_s,k}}}\,
    S_k .
  \label{eq:ovb_identity_k}
\end{equation}

Quasi-Gaussian calibration applies within each cell as in Section~\ref{sec:calibration}.
A cellwise scalar $\mu^2_k\in[0,1)$ is plugged into the within-cell short propensity $p_k(X)$ to form the calibrated long propensity $p_k(X,A_k;\mu_k)$ and the induced representer $\alpha_k(\mu_k)$.
A single $\mu^2_k$ then pins down the treatment-side sensitivity input $R^2_{\alpha\sim\alpha_s,k}$ for every estimand variety in cell $k$, with $\mu^2_k$ interpreted as the share of within-cell latent-index variance explained by the omitted confounder $A_k$.
The parameter $\mu_k^2$ is a property of the cell population $I_k=1$. Cell membership depends on $G$, which the omitted confounder can affect, so a single adoption model for $G$ need not imply a common $\mu_k^2$ across cells, and with not-yet-treated controls the cell population changes with $t_1$. We therefore treat $\mu_k^2$ as a cell-level input, see Section~\ref{subsec:confounding_choice}.

\subsection{Practical Choices for Confounding Strength}
\label{subsec:confounding_choice}

Plausible values of the confounding strength are difficult to choose.
We therefore relate them to the observed data and to the running example~\eqref{eq:panel}, in which the confounder $A_i$ affects the outcome through the time-varying loading $L_{it}$ and also affects cohort membership.
The sensitivity inputs of these two channels are $R^2_{Y-g_s\sim g-g_s,k}$ and $\mu_k^2$.

Both inputs are shares of the variance that the observed variables leave unexplained, so the share that the observed variables explain is a reference point for them.
On the outcome side, this is the cross-fitted $R^2$ of the regression of $\Del Y_k$ on $(D_k,X)$.
If this $R^2$ is $0.50$, for example, a confounder with $R^2_{Y-g_s\sim g-g_s,k}=0.10$ raises the explained share of the variance of $\Del Y_k$ to $0.50+0.10\,(1-0.50)=0.55$.
On the treatment side, the reference point is the McKelvey--Zavoina $R^2$ in equation~\eqref{eq:mz_r2} for cell $k$, and Appendix~\ref{subsec:app:covariate_r2} describes its cross-fitted estimate $\hat\eta_k^2$.
If $\hat\eta_k^2=0.24$, a confounder with $\mu_k^2=0.15$ raises the explained share of the variance of the latent index to $0.24+0.15\,(1-0.24)\approx 0.35$.
An analyst can thus judge whether a potential omitted confounder is strong compared with the variation that the observed variables explain, although such a confounder can be stronger than the covariates.

The outcome-side strength depends on the two periods of a cell, because differencing leaves the loading gap times the factor, $\Del L_{ik}A_i$.
A constant bound $R^2_{Y-g_s\sim g-g_s,k}\le c_Y$ has to hold for the cell with the strongest confounding, so it is larger than necessary for the other cells.
It is compatible with bounded violations of parallel trends, such as seasonal or periodic deviations.
If the violation grows linearly over time, the outcome-side strength increases over the post-treatment periods.

On the treatment side, a common value $\mu_k^2=\mu^2$ is the natural default if a single selection mechanism operates with comparable strength across cohorts and horizons.
With never-treated controls, a common value for all cells of a cohort is reasonable, because the composition of the treatment and control groups is the same in these cells.
With not-yet-treated controls, units leave the control group when they adopt, and $\mu_k^2$ can increase with the length of the treatment window, as in our simulation designs.
Appendix~\ref{subsec:app:treatment_confounding} shows how the oracle $\mu_k^2$ varies across cells for different assignment designs and control groups.

The number of cells grows quickly with the number of cohorts and periods, so we recommend reporting bounds under a small set of common values $c_Y$ and $\mu^2$.
More detailed scenarios can let these values differ by cohort or increase with the length of the treatment window.
Sequential selection into treatment, for example, often implies stronger confounding for earlier cohorts in the comparison with never-treated units.

\subsection{Aggregated effects and the stacking simplification}
\label{subsec:agg-effects}
With multiple time periods and cohorts, researchers typically aggregate the cellwise effects into more interpretable summaries, such as event-study profiles or a single overall effect \citep{CALLAWAY2021200}. We show that estimators of these aggregated effects are directly compatible with the sensitivity framework of Section~\ref{sec:setup} and can be directly linked to the cell-wise elements.

For each $k\in\mathcal{K}$ fix an estimand variety and let $\theta_k$ denote the corresponding cellwise target defined above.
Let $(w_k)_{k\in\mathcal{K}}$ be aggregation weights with $w_k\ge 0$ and $\sum_{k\in\mathcal{K}} w_k = 1$.
The weights may depend on the population shares of the cohorts, as e.g. the cohort-share weights of event-study profiles. 
Appendix~\ref{app:aggregation_weights} lists the weights of the event-study, group, calendar-time and overall aggregations of \citet{CALLAWAY2021200}.
The aggregated target parameter is defined as
\begin{equation}
  \theta_{\mathrm{agg}} := \sum_{k\in\mathcal{K}} w_k\,\theta_k .
  \label{eq:theta_agg_def}
\end{equation}

Different choices of $w_k$ recover the summaries reported in applied DiD work, all from the same cellwise ATT parameters $\theta_k$.
An event-study profile at horizon $e$ applies weights $w_k$ based on $t_1-\g=e$, averaging the cells whose evaluation period $t_1$ lies $e$ periods after treatment adoption.
Horizons $e<0$ average pre-treatment cells.
Subgroup effects restrict the support of $w_k$ to cells belonging to the subgroup of interest.

A useful way to analyze sensitivity for $\theta_{\mathrm{agg}}$ is to recast the aggregation as a single binary-treatment problem in an augmented dataset.
Introduce an auxiliary index $K$ supported on $\mathcal{K}$ with $\Pp(K=k)=w_k$.
Consider the mixture distribution obtained by first drawing $K$ and then drawing a unit from the analysis population of cell $K$, that is conditional on $I_K=1$.
Under this mixture law, the observed data are $(\Del Y_K, D_K, X, K)$ and the omitted confounder is $A_K$.
Correspondingly, define $Z^{(K)}:=(D_K,X,A_K)$ and $Z_s^{(K)}:=(D_K,X)$ analogously to Section~\ref{sec:setup} for cell $K$.
With this notation,
\begin{equation}
    \label{eq:theta_agg_mixture}
    \begin{aligned}
      \theta_{\mathrm{agg}}&= \E\!\left[\tau_K(X,A_K)\,\ell_K\left(Z_s^{(K)}\right)\right],
      \\
      \theta_{\mathrm{agg},s}&= \E\!\left[\tau_{K,s}(X)\,\ell_K\left(Z_s^{(K)}\right)\right],
    \end{aligned}
\end{equation}
which has exactly the same form as the binary-treatment target in Section~\ref{subsec:targets_ovb} once $K$ is treated as part of the observed covariates. This augmented-model view lets us define the aggregate sensitivity ingredients without starting from cell-by-cell bookkeeping.

Let 
\begin{equation}
    \label{eq:agg_outcome_reg}
    \begin{aligned}
        g(d,x,k,a)&:=\E[\Del Y_K\mid D_K=d,X=x,K=k,A_K=a]
        \\
        g_s(d,x,k)&:=\E[\Del Y_K\mid D_K=d,X=x,K=k]
    \end{aligned}
\end{equation}
be the long and short regressions in the stacked model. The regressions $g$ and $g_s$ do not depend on the choice of the aggregation weights.
Let $\alpha_{\mathrm{agg}}$ and $\alpha_{\mathrm{agg},s}$ be the long and short representers for $\theta_{\mathrm{agg}}$ and $\theta_{\mathrm{agg},s}$.
Conditioning on $K=k$ selects cell $k$, so the stacked representers coincide with the realized cellwise representers,
\begin{equation}
    \label{eq:representer_agg_equals_cell}
    \begin{aligned}
          \alpha_{\mathrm{agg}}(D_K,X,K,A_K) &\equiv \alpha_K(D_K,X,A_K),
          \\
        \alpha_{\mathrm{agg},s}(D_K,X,K) &\equiv \alpha_{s,K}(D_K,X).
    \end{aligned}
\end{equation}

All definitions from Section~\ref{subsec:bias-envelope} now apply with $(Y,D)$ replaced by $(\Del Y_K,D_K)$ and with $K$ included among observables.
In particular, define the identified scales
\begin{align*}
  \sigma_{\mathrm{agg},s}^2 := \E\!\left[\left(\Del Y_K-g_s(D_K,X,K)\right)^2\right],
  \qquad
  \nu_{\mathrm{agg},s}^2 := \E\!\left[\alpha_{\mathrm{agg},s}(D_K,X,K)^2\right],
\end{align*}
with $S_{\mathrm{agg}} := \sqrt{\sigma_{\mathrm{agg},s}^2\,\nu_{\mathrm{agg},s}^2}$
and define the aggregate sensitivity inputs
\[
  R^2_{Y-g_s\sim g-g_s,\mathrm{agg}}
  := \frac{\E[(g-g_s)^2]}{\sigma_{\mathrm{agg},s}^2},
  \qquad
  R^2_{\alpha\sim\alpha_s,\mathrm{agg}}
  := \frac{\E[\alpha_{\mathrm{agg},s}^2]}{\E[\alpha_{\mathrm{agg}}^2]},
\]
and $\rho_{\mathrm{agg}} := \Cor(g-g_s,\alpha_{\mathrm{agg}}-\alpha_{\mathrm{agg},s})$, where all expectations and correlations are taken under the stacked mixture law.
With these definitions, the OVB identity and bias bound in Section~\ref{subsec:bias-envelope} apply to $\theta_{\mathrm{agg}}$ without modification. Explicitly, it holds
\begin{equation}
  |\theta_{\mathrm{agg}}-\theta_{\mathrm{agg},s}|
  \le
  |\rho_{\mathrm{agg}}|\,
  \sqrt{R^2_{Y-g_s\sim g-g_s,\mathrm{agg}}}
  \sqrt{\frac{1-R^2_{\alpha\sim\alpha_s,\mathrm{agg}}}{R^2_{\alpha\sim\alpha_s,\mathrm{agg}}}}
  S_{\mathrm{agg}}.
  \label{eq:ovb_agg}
\end{equation}
The corresponding bound endpoints are
\begin{equation}
\theta^{(1)}_{\mathrm{agg},\pm} = \theta_{\mathrm{agg},s} \pm b^{(1)}_{\mathrm{agg}},
  \label{eq:endp_agg}
\end{equation}
where $b^{(1)}_{\mathrm{agg}}$ denotes the right-hand side of \eqref{eq:ovb_agg} evaluated at the chosen inputs.
The mixture law is introduced solely to simplify the definition of the aggregate parameters and sensitivity inputs above, rather than to characterize the underlying sampling process.
The sample consists of i.i.d.\ units with data $(Y_1,\dots,Y_T,X,G)$, as in the setup above, and a unit enters every cell whose population contains it.
The observations in different cells are dependent, for instance through the common covariates $X$.
The mixture law depends only on the distribution of $(\Del Y_k,D_k,X,A_k)$ given $I_k=1$ in each cell and on the aggregation weights, and not on the joint distribution of the confounders $\{A_k:k\in\mathcal K\}$ across cells.
The dependence across cells of a unit therefore does not affect $\theta_{\mathrm{agg}}$, the aggregate sensitivity inputs or the endpoints in equation~\eqref{eq:endp_agg} and enters only the variance of their estimators, see Proposition~\ref{prop:agg_inference}.

\subsection{Aggregates expressed in cellwise objects}
\label{subsec:agg_cellwise}

We express the identified moments of the aggregate in cellwise quantities.
For each $k\in \mathcal{K}$, define the cellwise scales
\[
\sigma_{s,k}^2:=\E_k\!\left[\big(\Del Y_k-g_{s,k}(D_k,X)\big)^2\right],
\qquad
\nu_{s,k}^2:=\E_k[\alpha_{s,k}(D_k,X)^2].
\]
The same mixture law implies that the relevant population second moments aggregate as convex averages. Then
\begin{equation}
  \sigma_{\mathrm{agg},s}^2 = \E[(\Del Y_K-g_s)^2] = \sum_{k\in\mathcal K} w_k\,\sigma_{s,k}^2,
  \qquad
  \nu_{\mathrm{agg},s}^2 = \E[\alpha_{\mathrm{agg},s}^2]  = \sum_{k\in\mathcal K} w_k\,\nu_{s,k}^2.
  \label{eq:agg_second_moments}
\end{equation}
Each sensitivity strength then aggregates as an average of its cellwise counterparts, weighted by the identified short-regression scales in \eqref{eq:agg_second_moments}.

Consider first the outcome side, and define the cellwise outcome-side confounding strength
\[
R^2_{Y-g_s \sim g-g_s,k}:=\frac{\E_k\!\left[\big(g_k(D_k,X,A_k)-g_{s,k}(D_k,X)\big)^2\right]}{\sigma_{s,k}^2}.
\]
Under the stacking construction,
\begin{align*}
    \E[(g-g_s)^2]
    &=\sum_{k\in\mathcal K} w_k\,\E_k\!\left[\big(g_k(D_k,X,A_k)-g_{s,k}(D_k,X)\big)^2\right]
    \\
    &=\sum_{k\in\mathcal K} w_k\,\sigma_{s,k}^2\,R^2_{Y-g_s \sim g-g_s,k}.
\end{align*}
Hence, the aggregate outcome-side strength is the following residual-variance-weighted arithmetic mean
\begin{equation}
R^2_{Y-g_s\sim g-g_s,\mathrm{agg}}
=
\frac{\E[(g-g_s)^2]}{\sigma_{\mathrm{agg},s}^2}
=
\sum_{k\in\mathcal{K}} \tilde w_k\,R^2_{Y-g_s \sim g-g_s,k},
\quad
\tilde w_k:=\frac{w_k\,\sigma^2_{s,k}}{\sum_{j\in\mathcal{K}} w_j\,\sigma^2_{s,j}}.
\label{eq:RY_agg}
\end{equation}
The weights $\tilde w_k$ involve only the short residual variances $\sigma_{s,k}^2$, which are identified from the short regression on observables.
The treatment side follows the same logic, with one caveat.
Define the cellwise treatment-side confounding strength
\[
R^2_{\alpha\sim\alpha_s,k}:=\frac{\E_k[\alpha_{s,k}^2]}{\E_k[\alpha_k^2]}=\frac{\nu_{s,k}^2}{\nu_k^2},
\qquad \nu_k^2:=\E_k[\alpha_k^2].
\]
Proceeding as on the outcome side, the full representer moment aggregates as $\E[\alpha_{\mathrm{agg}}^2]=\sum_{k\in\mathcal K} w_k\,\nu_k^2$, so the aggregate strength is the ratio of the two stacked moments,
\[
  R^2_{\alpha\sim\alpha_s,\mathrm{agg}}
  =
  \frac{\E[\alpha_{\mathrm{agg},s}^2]}{\E[\alpha_{\mathrm{agg}}^2]}
  =
  \frac{\sum_{k\in\mathcal K} w_k\,\nu_{s,k}^2}{\sum_{k\in\mathcal K} w_k\,\nu_k^2}.
\]
To obtain weights expressed in identified quantities, substitute $\nu_k^2=\nu_{s,k}^2/R^2_{\alpha\sim\alpha_s,k}$ into the denominator.
The aggregate treatment-side strength is therefore a weighted harmonic mean of the cellwise strengths,
\begin{align}\label{eq:Ralpha_agg}
R^2_{\alpha\sim\alpha_s,\mathrm{agg}}
&=
\frac{\sum_{k\in\mathcal K} w_k\,\nu_{s,k}^2}{\sum_{k\in\mathcal K} w_k\,\nu_{s,k}^2/R^2_{\alpha\sim\alpha_s,k}}
=\Big(\sum_{k\in\mathcal K}\bar w_k\,(R^2_{\alpha\sim\alpha_s,k})^{-1}\Big)^{-1},\\
\text{with}\qquad
\bar w_k&:=\frac{w_k\,\nu_{s,k}^2}{\sum_{j\in\mathcal K} w_j\,\nu_{s,j}^2} \notag.
\end{align}
The two aggregations differ in form: an arithmetic mean on the outcome side and a harmonic mean on the treatment side, reflecting that the confounding enters the numerator of the outcome strength and the denominator of the treatment strength.
The correlation 
\begin{equation}
\rho_{\mathrm{agg}} = \frac{\sum_{k\in\mathcal{K}}w_k\,\rho_k\sqrt{R^2_{Y-g_s\sim g-g_s,k}}
\sqrt{(1-R^2_{\alpha\sim\alpha_s,k})/R^2_{\alpha\sim\alpha_s,k}}\;S_k}
{\sqrt{R^2_{Y-g_s\sim g-g_s,\mathrm{agg}}}
\sqrt{(1-R^2_{\alpha\sim\alpha_s,\mathrm{agg}})/R^2_{\alpha\sim\alpha_s,\mathrm{agg}}}\,
S_{\mathrm{agg}}}
\end{equation}
is a weighted sum of the $\rho_k$, and it is bounded by them, $|\rho_{\mathrm{agg}}|\le \max_{k:\,w_k>0}|\rho_k| \le 1$, as shown in \eqref{corr_bound_agg} in the appendix.

The OVB identity in the stacked model reproduces the aggregated bias exactly, $\theta_{\mathrm{agg}}-\theta_{\mathrm{agg},s}=\sum_{k\in\mathcal K}w_k(\theta_k-\theta_{s,k})$, so for given cellwise inputs stacking is an exact reparametrization of the cellwise biases. With cellwise inputs, the bound endpoints are
\begin{equation}
\theta^{(2)}_{\mathrm{agg},\pm} = \theta_{\mathrm{agg},s} \pm b^{(2)}_{\mathrm{agg}}, \qquad
b^{(2)}_{\mathrm{agg}} := |\sum_{k \in \mathcal{K}} w_k B_k|,
\label{eq:endp_agg_cellwise}
\end{equation}
where $B_k = \rho_k \sqrt{R^2_{Y-g_s \sim g-g_s,k}} \sqrt{(1-R^2_{\alpha \sim \alpha_s,k})/R^2_{\alpha \sim \alpha_s,k}}\, S_k$ is the bias implied by the cellwise inputs, which equals $\theta_k-\theta_{s,k}$ when these are set at the true cellwise sensitivity parameters.
Stacking thus yields an aggregate-level version of each sensitivity input, with the same interpretation as in a single comparison, and a single score for the aggregated bound endpoints. Proposition~\ref{prop:agg_inference} extends the inference of Theorem~\ref{thm:dml_calibrated_bounds_intro} to the aggregated bound endpoints.

\begin{proposition}[Aggregated bound endpoints]
\label{prop:agg_inference}
Let $\theta_{\mathrm{agg},\pm}$ denote either $\theta^{(1)}_{\mathrm{agg},\pm}$ in \eqref{eq:endp_agg}, with the bias bound set at the aggregate level, or $\theta^{(2)}_{\mathrm{agg},\pm}$ in \eqref{eq:endp_agg_cellwise} with the bound implied by cellwise inputs. Under Assumption \ref{ass:agg_inference} in Appendix \ref{app:prop:agg_inference}, the following statements hold for both endpoints.
\begin{enumerate}[label=(\roman*)]
\item The endpoint estimators are asymptotically linear over units,
\[
\sqrt n\big(\hat\theta_{\mathrm{agg},\pm}-\theta_{\mathrm{agg},\pm}\big)
=\frac{1}{\sqrt n}\sum_{i=1}^n\psi_{\theta_{\mathrm{agg},\pm}}(O_i)+o_p(1), \quad O_i=(Y_{i1},\dots,Y_{iT},X_i,G_i)
\]
with $\psi_{\theta_{\mathrm{agg},\pm}}$ from Table~\ref{tab:orth_scores_bounds_agg}. Hence $\sqrt n(\hat\theta_{\mathrm{agg},\pm}-\theta_{\mathrm{agg},\pm})$ is asymptotically normal with variance $V_{\pm}:=\E[\psi_{\theta_{\mathrm{agg},\pm}}(O)^2]$.
\item The plug-in variance $\hat V_\pm:=n^{-1}\sum_{i=1}^n\hat\psi_{\theta_{\mathrm{agg},\pm}}(O_i)^2$, formed from the estimated scores, is consistent for $V_\pm$.
\end{enumerate}
\end{proposition}
Proposition~\ref{prop:agg_inference} yields standard errors and confidence intervals for each endpoint of the aggregated identified set $[\theta_{\mathrm{agg},-},\theta_{\mathrm{agg},+}]$ and accounts for units entering several cells and for the estimation of the aggregation weights.
The score $\psi_{\theta_{\mathrm{agg},\pm}}$ is a function of the observations $O_i=(Y_{i1},\dots,Y_{iT},X_i,G_i)$ of a unit and sums the weighted cellwise scores over the cells that the unit enters.
Standard errors that treat each pair of a unit and a cell as an independent observation ignore the dependence across the cells of a unit and can be too small or too large.  Appendix~\ref{app:prop:agg_inference} states the regularity assumptions, proves the proposition and constructs the confidence intervals for the endpoints.

In practice, the sensitivity inputs are bounded rather than known.
Uniform cellwise bounds $R^2_{Y-g_s\sim g-g_s,k}\le c_Y$, $1-R^2_{\alpha\sim\alpha_s,k}\le c_\alpha$ and $|\rho_k|\le\bar\rho$ for all $k$ imply the same bounds on the aggregate inputs.
The first two hold because $R^2_{Y-g_s\sim g-g_s,\mathrm{agg}}$ is a weighted arithmetic mean by \eqref{eq:RY_agg} and $R^2_{\alpha\sim\alpha_s,\mathrm{agg}}$ a weighted harmonic mean by \eqref{eq:Ralpha_agg} of their cellwise counterparts, and the third follows by the bound on $|\rho_{\mathrm{agg}}|\le \max_{k:\,w_k>0}|\rho_k| \le 1$.
The endpoints in \eqref{eq:endp_agg} and \eqref{eq:endp_agg_cellwise} differ in their inputs, which bound only weighted averages over the cells in the first case and every cell in the second.
Because the signs of the $\rho_k$ are unknown, we enter them with a common sign, which yields the largest bound in~\eqref{eq:endp_agg_cellwise} and therefore covers every combination of signs.
The cellwise bound is at most as large as the aggregate bound,
\begin{align*}
\bar\rho\,\sqrt{c_Y}\,\sqrt{\tfrac{c_\alpha}{1-c_\alpha}}\,\sum_{k\in\mathcal K} w_k\,S_k
  &= \bar\rho\,\sqrt{c_Y}\,\sqrt{\tfrac{c_\alpha}{1-c_\alpha}}\,\sum_{k\in\mathcal K} w_k\,\sigma_{s,k}\,\nu_{s,k}
  \\
  &\le \bar\rho\,\sqrt{c_Y}\,\sqrt{\tfrac{c_\alpha}{1-c_\alpha}}\,\Big(\sum_{k\in\mathcal K} w_k\,\sigma_{s,k}^2\Big)^{1/2}\Big(\sum_{k\in\mathcal K} w_k\,\nu_{s,k}^2\Big)^{1/2}\\
  &= \bar\rho\,\sqrt{c_Y}\,\sqrt{\tfrac{c_\alpha}{1-c_\alpha}}\,S_{\mathrm{agg}},
\end{align*}
by the Cauchy--Schwarz inequality and \eqref{eq:agg_second_moments}, with equality if and only if $\sigma_{s,k}$ and $\nu_{s,k}$ are proportional across cells.
Bounding the aggregate inputs directly is therefore a weaker assumption than bounding every cell and requires only one set of inputs, but it generally leads to a wider bound, see Remark~\ref{rem:agg_instances}.

Finally, if one uses quasi-Gaussian calibration, for each cell $k$ a value $\mu_k^2$ is plugged into each cell's short propensity score $p_k(X)$ to construct the corresponding calibrated long propensity score and representer.
This applies to both endpoints, which then differ only in the inputs for the outcome side and the correlation.
Under stacking, the resulting calibrated second moments still aggregate as in \eqref{eq:agg_second_moments}, so the choices of $\mu_k^2$ deliver a coherent treatment-side calibration across estimand varieties.

\section{Monte Carlo Simulation}
\label{sec:mc_sim}

We study the finite-sample coverage of the confidence intervals for the bound endpoints in a staggered-adoption design.
The data follow the running example~\eqref{eq:panel},
\begin{equation*}
  Y_{it} = \alpha_i + \lambda_t + f_t(X_i) + \tau_{it}\, D_{it} + L_{it}\, A_i + \varepsilon_{it},
\end{equation*}
with the components specified in Section~\ref{subsec:dgp_description} below.
The covariate design follows DGP~1 of \citet{SANTANNA2020101}, and its extension to staggered adoption builds on the simulation design of \citet[Supplementary Appendix~SC]{CALLAWAY2021200}.
The sensitivity inputs are the oracle values of the cellwise sensitivity parameters, so the true effect of each cell lies on one endpoint of its identified set.
The study therefore checks whether the confidence intervals of Section~\ref{sec:intro_orth_scores} attain their nominal level when the inputs are exact.

\subsection{Design}
\label{subsec:dgp_description}

The panel has $T=5$ periods, which the simulation indexes as $t=0,\dots,4$.
Units adopt treatment in period $G_i\in\{2,3,4\}$ or never, $G_i=\infty$.
The outcome follows equation~\eqref{eq:panel} with four observed covariates $X_i\sim\mathcal N(0,I_4)$ and covariate effects $f_t(X_i)$ whose coefficients grow over time.
The unit effect $\alpha_i$ is normal with unit variance and a mean equal to the position of the cohort of unit $i$ in the adoption order, the time effect is $\lambda_t=t$, and the noise is normal with standard deviation $\sigma_\varepsilon=5$.
The treatment effect $\tau_{it}$ is zero before adoption, grows linearly with the time since adoption and varies with $X_{i1}$, so the ATE, the ATT and the ATU of a post-treatment cell differ.
A single unobserved factor $A_i\sim\mathcal N(0,1)$, independent of $X_i$, enters through bounded sinusoidal loadings $L_{it}$ of scale $\gamma$, whose unit-specific amplitudes depend on $X_i$.

Without selection on $A_i$, cohort membership follows a multinomial logit model in $X_i$ with clipped indices and probabilities.
Selection on $A_i$ enters through the quasi-Gaussian calibration of Section~\ref{sec:calibration} with design strength $\mu^2$.
Given $(X_i,A_i)$, the probability of cohort $\g$ relative to the never-treated group is the quasi-Gaussian transform with strength $\mu^2$ of a probability that depends only on $X_i$.
If $\mu^2=0$ or $\gamma=0$, conditional parallel trends holds in every cell.
We set $\mu^2=0.15$ and $\gamma=3.8$, and the main design uses never-treated controls.
Appendix~\ref{app:add_simulations} states the functional forms and the constants, a sequential assignment design and the designs with not-yet-treated controls.

The covariate effects are linear in $X_i$, and the cohort model without selection on $A_i$ is a logit model in $X_i$ up to the clipping.
The short regressions of the cells are not linear in $X_i$, and the short propensity scores are not logit probabilities, because they average over the distribution of $A_i$ given $X_i$ in the cell.
Least squares and logistic regression are therefore approximations, and Appendix~\ref{subsec:app:add_coverage} repeats the study with gradient-boosted learners.

The simulation uses the universal base period $t_0=\g-1$ of Section~\ref{sec:did}.
Each cohort then has one cell for every other period.
This yields six pre-treatment and six post-treatment cells with never-treated controls, and no cell at the horizon $e=-1$.

\subsection{Confounding Strength}
\label{subsec:sensitivity-params}

The factor $A_i$ creates confounding through two channels.
Differencing the outcome of a cell $k=(\g,t_0,t_1)$ with never-treated controls removes the unit effect,
\begin{equation*}
  \Del Y_{ik}
  = \lambda_{t_1}-\lambda_{t_0} + f_{t_1}(X_i)-f_{t_0}(X_i) + \tau_{it_1}D_{it_1} + \Del L_{ik}A_i + \varepsilon_{it_1}-\varepsilon_{it_0},
\end{equation*}
but keeps the term $\Del L_{ik}A_i$, so units with different values of $A_i$ follow different untreated trends whenever the loadings change between $t_0$ and $t_1$.
On the treatment side, the adoption date depends on $A_i$ given $X_i$, so the cohorts differ in their distribution of $A_i$ even among units with the same covariates.
Together, the two channels violate conditional parallel trends by
\begin{equation*}
  \E[\Del L_{ik}A_i\mid X_i,G_i=\g]-\E[\Del L_{ik}A_i\mid X_i,G_i=\infty],
\end{equation*}
which vanishes if the loadings do not change between $t_0$ and $t_1$ or if $A_i$ is independent of $G_i$ given $X_i$.

\begin{figure}[!t]
  \centering
  \includegraphics[width=0.62\linewidth]{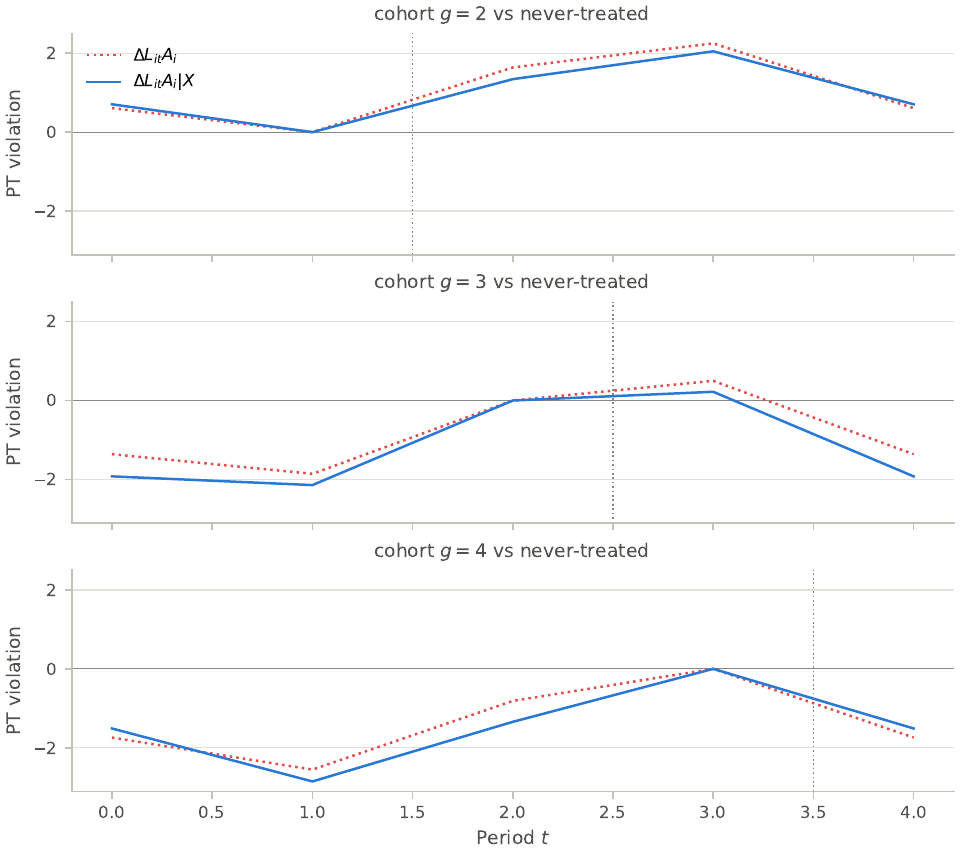}
  \caption{Violation of parallel trends for each treated cohort against the never-treated group, relative to the universal base period $t_0 = \g - 1$ ($\mu^2 = 0.15$, $\gamma = 3.8$).
  Dotted: average unconditional difference of $(L_{i,t} - L_{i,\g-1}) A_i$ between the groups.
  Solid: the difference conditional on $X$, averaged over the cohort.}
  \label{fig:pt_violation_nt}
\end{figure}

Figure~\ref{fig:pt_violation_nt} visualizes this violation for the cells $(\g,\g-1,t)$ of each cohort, averaged over the covariates of the cohort.

The two channels correspond to the cellwise sensitivity parameters of Section~\ref{subsec:cellwise-objs}.
The loadings depend only on $X_i$ and on noise that is independent of $(A_i,G_i)$ given $X_i$, so the omitted variable of every cell is the factor itself, $A_k=A_i$, as in the first case of Section~\ref{sec:did}.
The parameter $R^2_{Y-g_s\sim g-g_s,k}$ measures the outcome channel and varies across cells with the loading gap $\Del L_{ik}$, which depends on the distance between the two periods of the cell and on their calendar position.
The correlation $\rho_k$ changes sign across cells, so the omitted-variable biases of the cells have different signs.
The strength $\mu_k^2$ measures the treatment channel.
It is the same for all cells of a cohort, because all cells of a cohort compare the same cohort with the never-treated group, and it is close to the design value $\mu^2$.
It differs slightly from $\mu^2$ because the cell population is selected on $A_i$, so the distribution of $A_i$ in the cell is not standard normal.

Both $R^2_{Y-g_s\sim g-g_s,k}$ and $\mu_k^2$ are shares of the variance that the observed variables leave unexplained.
For every cell, Table~\ref{tab:covariate_r2_dgp1_nt} in Appendix~\ref{subsec:app:covariate_r2} reports the share that the observed variables explain and the share that they explain together with $A_i$.
In the cell $(\g,t_0,t_1)=(2,1,3)$, for example, $D_k$ and $X_i$ together explain $0.769$ of the variance of $\Del Y_{ik}$, and $D_k$, $X_i$ and $A_i$ together explain $0.819$.
The factor therefore explains the share
\begin{equation*}
  R^2_{Y-g_s\sim g-g_s,k}\approx\frac{0.819-0.769}{1-0.769}\approx 0.22
\end{equation*}
of the remaining variance.
On the treatment side, $X_i$ explains $0.237$ of the variance of the latent index in Definition~\ref{def:qg}, while $X_i$ and $A_i$ together explain $0.346$, which corresponds to
\begin{equation*}
  \mu_k^2\approx\frac{0.346-0.237}{1-0.237}\approx 0.14 .
\end{equation*}
The observed data identify only the shares without $A_i$, which serve as the reference points of Section~\ref{subsec:confounding_choice}.
Panel B of the table reports their cross-fitted estimates.

Appendix~\ref{subsec:app:oracle} computes the oracle values of $R^2_{Y-g_s\sim g-g_s,k}$, $R^2_{\alpha\sim\alpha_s,k}$, $\rho_k$ and $\mu_k^2$ on an independent draw of $500{,}000$ units, and Table~\ref{tab:oracle_params_dgp1_nt} in Appendix~\ref{subsec:app:treatment_confounding} reports them.
Appendix~\ref{subsec:app:confounding_structure} decomposes the violation in Figure~\ref{fig:pt_violation_nt}, and Appendix~\ref{subsec:app:treatment_confounding} compares $\mu_k^2$ across assignment designs and control groups.

\subsection{Simulation Results}
\label{subsec:sim_results}

We draw $2{,}000$ panels of $n=5{,}000$ units.
On each panel, we estimate the short parameters of all cells by cross-fitting, with least squares for the outcome regressions and logistic regression for the propensity scores, and we compute the event-study aggregates of Section~\ref{subsec:agg-effects} and the bound endpoints for the ATE, the ATT and the ATU.
The bound endpoints are evaluated at the oracle values $(R^2_{Y-g_s\sim g-g_s,k},\mu_k^2,\rho_k)$ of Section~\ref{subsec:sensitivity-params}.
The confidence intervals for the endpoints use the Neyman-orthogonal scores of Section~\ref{sec:intro_orth_scores} and Appendix~\ref{app:scores} and are one-sided at level $0.90$.
The standard confidence intervals are one-sided intervals at the same level for the short parameters and do not account for the omitted-variable bias.

\begin{figure}[!t]
  \centering
  \includegraphics[width=0.6\linewidth]{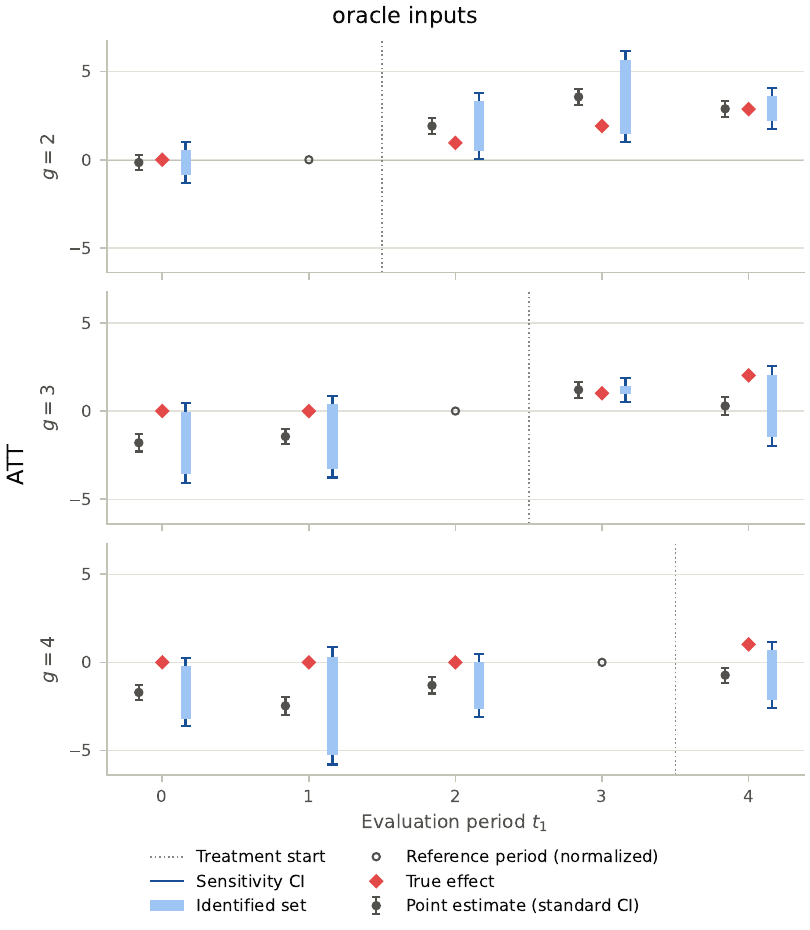}
  \caption{Cellwise ATT estimates for one simulated panel ($n = 5{,}000$, $\mu^2 = 0.15$, $\gamma = 3.8$, nuisance functions estimated by least squares and logistic regression, oracle inputs).
  For each cell: short point estimate with standard confidence interval (gray, left), estimated identified set (bar) with the limits of the one-sided confidence intervals for the lower and the upper endpoint (whiskers, right) and true effect (diamond).
  Dotted vertical lines mark the adoption period of each cohort.}
  \label{fig:cellwise_bounds_example}
\end{figure}

\begin{figure}[!t]
  \centering
  \includegraphics[width=0.68\linewidth]{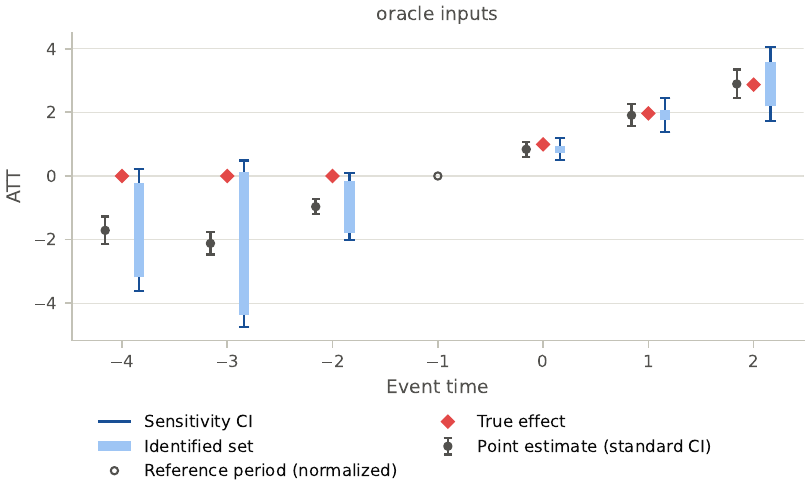}
  \caption{Event-study ATT aggregates for the panel of Figure~\ref{fig:cellwise_bounds_example}. The open circle marks the base period $e=-1$, which has no cell.}
  \label{fig:eventstudy_bounds_example}
\end{figure}

Figure~\ref{fig:cellwise_bounds_example} shows the cellwise ATT results for one panel.
The standard confidence intervals miss the true effect in most pre-treatment and most post-treatment cells.
In this panel, both one-sided confidence intervals for the endpoints contain the true effect in every cell.
Figure~\ref{fig:eventstudy_bounds_example} shows the event-study aggregates for the same panel.
The standard confidence intervals at the three pre-treatment horizons exclude zero, so a pre-trend test would detect the violation.
In this panel, both one-sided confidence intervals for the endpoints contain the true effect at every horizon.

Tables~\ref{tab:cellwise_coverage_dgp1_n5000_linear_nt_oracle_from_mu2} and~\ref{tab:aggregated_coverage_dgp1_n5000_linear_nt_oracle_from_mu2} report the one-sided coverage and the length of the sensitivity and the standard confidence intervals for every cell, event-study aggregate and estimand.
Because the bias bound at the oracle inputs equals the absolute omitted-variable bias, the true effect lies on one endpoint of the identified set.
The interval at this endpoint, the lower endpoint if the short parameter exceeds the true effect and the upper endpoint otherwise, targets the coverage $0.90$.
The interval at the opposite endpoint covers the true effect with probability close to one by construction.
In this design, the intervals at the endpoint on which the true effect lies cover it close to the nominal level in all cells and in all aggregates except the ATT aggregates at the horizons $e=0$ and $e=1$.
At these two horizons the cellwise biases nearly cancel, and the coverage exceeds the nominal level (Appendix~\ref{subsec:app:add_coverage}).
The standard intervals severely undercover the true effect in most cells and aggregates.
Appendix~\ref{subsec:app:add_coverage} summarizes the coverage for the other designs, for gradient-boosted learners and for a smaller sample size $n=500$.

\begin{table}[!t]
\caption{Cellwise Coverage (simultaneous assignment, never-treated controls, $n = 5{,}000$, least squares and logistic regression)}
\label{tab:cellwise_coverage_dgp1_n5000_linear_nt_oracle_from_mu2}
\small
\setlength{\tabcolsep}{3pt}
\renewcommand{\arraystretch}{0.9}
\begin{tabular}{lccccccccc}
\toprule
 &  & \multicolumn{2}{c}{Sens. coverage} & \multicolumn{2}{c}{Std. coverage} & \multicolumn{2}{c}{Sens. length} & Std. &  \\
\cmidrule(lr){3-4} \cmidrule(lr){5-6} \cmidrule(lr){7-8}
$(g, t_0, t_1)$ & Estimand & lower & upper & lower & upper & lower & upper & length & bias \\
\midrule
(2, 1, 0) & ATE & 0.899 & 1.000 & 0.261 & 1.000 & 1.092 & 1.092 & 0.442 & 0.662 \\
 & ATT & 0.895 & 1.000 & 0.285 & 1.000 & 1.197 & 1.198 & 0.489 & 0.702 \\
 & ATU & 0.894 & 1.000 & 0.363 & 0.999 & 1.075 & 1.075 & 0.491 & 0.618 \\
\midrule
(2, 1, 2) & ATE & 0.894 & 1.000 & 0.001 & 1.000 & 2.005 & 2.008 & 0.443 & 1.560 \\
 & ATT & 0.903 & 1.000 & 0.012 & 1.000 & 1.832 & 1.836 & 0.475 & 1.331 \\
 & ATU & 0.888 & 1.000 & 0.002 & 1.000 & 2.315 & 2.323 & 0.508 & 1.810 \\
\midrule
(2, 1, 3) & ATE & 0.890 & 1.000 & 0.000 & 1.000 & 2.699 & 2.704 & 0.468 & 2.236 \\
 & ATT & 0.895 & 1.000 & 0.001 & 1.000 & 2.592 & 2.597 & 0.502 & 2.042 \\
 & ATU & 0.877 & 1.000 & 0.000 & 1.000 & 2.974 & 2.983 & 0.536 & 2.447 \\
\midrule
(2, 1, 4) & ATE & 0.888 & 1.000 & 0.267 & 0.998 & 1.091 & 1.092 & 0.441 & 0.658 \\
 & ATT & 0.905 & 1.000 & 0.289 & 0.999 & 1.197 & 1.197 & 0.489 & 0.700 \\
 & ATU & 0.887 & 1.000 & 0.370 & 0.997 & 1.074 & 1.076 & 0.490 & 0.611 \\
\midrule
(3, 2, 0) & ATE & 1.000 & 0.907 & 1.000 & 0.000 & 2.047 & 2.046 & 0.459 & -1.556 \\
 & ATT & 1.000 & 0.919 & 1.000 & 0.000 & 2.466 & 2.462 & 0.508 & -1.881 \\
 & ATU & 1.000 & 0.901 & 1.000 & 0.019 & 1.687 & 1.691 & 0.482 & -1.201 \\
\midrule
(3, 2, 1) & ATE & 1.000 & 0.900 & 1.000 & 0.000 & 2.432 & 2.432 & 0.435 & -1.970 \\
 & ATT & 1.000 & 0.920 & 1.000 & 0.000 & 2.663 & 2.664 & 0.476 & -2.118 \\
 & ATU & 1.000 & 0.894 & 1.000 & 0.000 & 2.277 & 2.278 & 0.458 & -1.808 \\
\midrule
(3, 2, 3) & ATE & 0.887 & 1.000 & 0.513 & 0.997 & 0.823 & 0.823 & 0.420 & 0.414 \\
 & ATT & 0.894 & 0.998 & 0.720 & 0.980 & 0.675 & 0.674 & 0.448 & 0.241 \\
 & ATU & 0.876 & 1.000 & 0.339 & 0.999 & 1.049 & 1.052 & 0.459 & 0.604 \\
\midrule
(3, 2, 4) & ATE & 1.000 & 0.910 & 1.000 & 0.001 & 2.046 & 2.046 & 0.458 & -1.560 \\
 & ATT & 1.000 & 0.921 & 1.000 & 0.000 & 2.465 & 2.462 & 0.508 & -1.886 \\
 & ATU & 1.000 & 0.896 & 1.000 & 0.026 & 1.686 & 1.690 & 0.481 & -1.204 \\
\midrule
(4, 3, 0) & ATE & 1.000 & 0.905 & 1.000 & 0.001 & 2.083 & 2.084 & 0.423 & -1.644 \\
 & ATT & 1.000 & 0.902 & 1.000 & 0.001 & 1.945 & 1.951 & 0.436 & -1.498 \\
 & ATU & 1.000 & 0.904 & 1.000 & 0.000 & 2.272 & 2.268 & 0.454 & -1.788 \\
\midrule
(4, 3, 1) & ATE & 1.000 & 0.890 & 1.000 & 0.000 & 3.101 & 3.100 & 0.461 & -2.638 \\
 & ATT & 1.000 & 0.890 & 1.000 & 0.000 & 3.378 & 3.369 & 0.503 & -2.860 \\
 & ATU & 1.000 & 0.897 & 1.000 & 0.000 & 2.902 & 2.908 & 0.468 & -2.419 \\
\midrule
(4, 3, 2) & ATE & 1.000 & 0.894 & 1.000 & 0.045 & 1.389 & 1.389 & 0.425 & -0.982 \\
 & ATT & 1.000 & 0.895 & 1.000 & 0.003 & 1.800 & 1.789 & 0.459 & -1.351 \\
 & ATU & 1.000 & 0.895 & 1.000 & 0.307 & 1.040 & 1.043 & 0.438 & -0.618 \\
\midrule
(4, 3, 4) & ATE & 1.000 & 0.890 & 1.000 & 0.000 & 2.085 & 2.086 & 0.423 & -1.649 \\
 & ATT & 1.000 & 0.893 & 1.000 & 0.001 & 1.946 & 1.953 & 0.436 & -1.502 \\
 & ATU & 1.000 & 0.892 & 1.000 & 0.001 & 2.275 & 2.271 & 0.454 & -1.793 \\
\bottomrule
\end{tabular}
\begin{tablenotes}
Coverage of the true effect at level $0.90$ over $2{,}000$ replications, $\mu^2=0.15$, $\gamma=3.8$, oracle sensitivity inputs, $R^2_{\alpha\sim\alpha_s,k}$ estimated at $\mu_k^2$. Length: mean distance from the short estimate to the confidence limit.
\end{tablenotes}
\end{table}

\begin{table}[!t]
\caption{Event-Study Coverage (simultaneous assignment, never-treated controls, $n = 5{,}000$, least squares and logistic regression)}
\label{tab:aggregated_coverage_dgp1_n5000_linear_nt_oracle_from_mu2}
\small
\setlength{\tabcolsep}{3pt}
\renewcommand{\arraystretch}{0.9}
\begin{tabular}{lccccccccc}
\toprule
 &  & \multicolumn{2}{c}{Sens. coverage} & \multicolumn{2}{c}{Std. coverage} & \multicolumn{2}{c}{Sens. length} & Std. &  \\
\cmidrule(lr){3-4} \cmidrule(lr){5-6} \cmidrule(lr){7-8}
Event $e$ & Estimand & lower & upper & lower & upper & lower & upper & length & bias \\
\midrule
-4 & ATE & 1.000 & 0.905 & 1.000 & 0.001 & 2.083 & 2.084 & 0.423 & -1.644 \\
 & ATT & 1.000 & 0.902 & 1.000 & 0.001 & 1.945 & 1.951 & 0.436 & -1.498 \\
 & ATU & 1.000 & 0.904 & 1.000 & 0.000 & 2.272 & 2.268 & 0.454 & -1.788 \\
\midrule
-3 & ATE & 1.000 & 0.893 & 1.000 & 0.000 & 2.409 & 2.404 & 0.327 & -2.069 \\
 & ATT & 1.000 & 0.905 & 1.000 & 0.000 & 2.740 & 2.735 & 0.360 & -2.345 \\
 & ATU & 1.000 & 0.889 & 1.000 & 0.000 & 2.121 & 2.117 & 0.338 & -1.779 \\
\midrule
-2 & ATE & 1.000 & 0.902 & 1.000 & 0.000 & 0.983 & 0.977 & 0.216 & -0.756 \\
 & ATT & 1.000 & 0.905 & 1.000 & 0.000 & 1.175 & 1.167 & 0.246 & -0.908 \\
 & ATU & 1.000 & 0.906 & 1.000 & 0.018 & 0.850 & 0.849 & 0.234 & -0.602 \\
\midrule
0 & ATE & 0.893 & 0.999 & 0.612 & 0.989 & 0.378 & 0.381 & 0.212 & 0.167 \\
 & ATT & 0.913 & 0.984 & 0.807 & 0.952 & 0.325 & 0.326 & 0.232 & 0.074 \\
 & ATU & 0.888 & 1.000 & 0.427 & 0.998 & 0.515 & 0.519 & 0.242 & 0.274 \\
\midrule
1 & ATE & 0.895 & 1.000 & 0.488 & 0.994 & 0.667 & 0.673 & 0.329 & 0.338 \\
 & ATT & 0.939 & 0.983 & 0.842 & 0.945 & 0.527 & 0.527 & 0.359 & 0.078 \\
 & ATU & 0.900 & 1.000 & 0.177 & 0.999 & 0.995 & 0.999 & 0.362 & 0.621 \\
\midrule
2 & ATE & 0.888 & 1.000 & 0.267 & 0.998 & 1.091 & 1.092 & 0.441 & 0.658 \\
 & ATT & 0.905 & 1.000 & 0.289 & 0.999 & 1.197 & 1.197 & 0.489 & 0.700 \\
 & ATU & 0.887 & 1.000 & 0.370 & 0.997 & 1.074 & 1.076 & 0.490 & 0.611 \\
\bottomrule
\end{tabular}
\begin{tablenotes}
Coverage of the true effect at level $0.90$ over $2{,}000$ replications, $\mu^2=0.15$, $\gamma=3.8$, oracle sensitivity inputs, $R^2_{\alpha\sim\alpha_s,k}$ estimated at $\mu_k^2$. Length: mean distance from the short estimate to the confidence limit.
\end{tablenotes}
\end{table}

\clearpage
\section{Empirical Application}\label{sec:app_dobkin}

This section applies the sensitivity analysis to the effect of hospitalizations on out-of-pocket (OOP) medical spending, which \citet{dobkin2018} study with panel data from the Health and Retirement Study (HRS).
\citet{dobkin2018} and the later replications by \citet{sun2021}, \citet{chen2025} and \citet{ahrens2026} find that a first hospitalization during the observation period raises OOP spending in the survey wave that reports it, and that this effect is much smaller in later waves.
The credibility of these findings rests on parallel trends, and we assess how robust they are to violations of this assumption.
The cellwise parameters $\theta_k$ are the average treatment effects on the treated $ATT(g,t)$ of \citet{CALLAWAY2021200}, and the aggregates $\theta_{\mathrm{agg}}$ are their event-study aggregates.

\subsection{Data and Samples}
\label{subsec:app_data}

We use the RAND HRS data, Version~O \citep{chien2015rand}, provided in the replication files \citep{dobkin2018data} of \citet{dobkin2018}.
The HRS is sponsored by the National Institute on Aging (grant number NIA U01AG009740) and conducted by the University of Michigan.
The treatment is a person's first hospitalization, as reported in a biennial HRS survey wave, and the cohort $G$ is the corresponding wave.
The covariates $X$ are age, sex, race and ethnicity, and education.

We consider two settings.
The first setting follows \citet{ahrens2026} and uses their sample of $656$ individuals, who are all hospitalized during the observation period.
The second setting, our main specification, adds $1{,}982$ individuals who report no hospitalization in any HRS wave, for whom we set $G=\infty$.
In Appendix~\ref{sec:appdx_dobkin}, we provide further details on the empirical application, including a comparison of our design with those of the earlier studies, a description of both samples, diagnostics of the nuisance estimates, the overlap and the covariate balance, a comparison of the results across learners and with the approach of \citet{rambachan2023more}, and the results for the first setting.

\subsection{Parallel Trends and Potential Confounding}
\label{subsec:app_confounding}

Following \citet{ahrens2026}, we impose parallel trends conditional on the covariates $X$ and use the individuals who are not yet hospitalized at the evaluation wave as the control group.
In the main specification, this group includes the never-hospitalized individuals.
Let $Y_t(0)$ denote the OOP spending in wave $t$ if the individual is not hospitalized up to and including wave $t$.
Without anticipation, conditional parallel trends \citep[Assumption~5]{CALLAWAY2021200} then requires that, absent hospitalization and given $X$, the expected change in OOP spending from wave $g-1$ to wave $t$ is the same for the cohort hospitalized in wave $g$ as for this control group,
\begin{equation}
  \mathbb{E}\left[Y_t(0) - Y_{g-1}(0) \mid X, G = g\right] = \mathbb{E}\left[Y_t(0) - Y_{g-1}(0) \mid X, G > \max(g,t)\right].
  \label{eq:pt_dobkin}
\end{equation}

This assumption fails if an unobserved characteristic, such as latent health or frailty, affects both the timing of the first hospitalization and the trend in OOP spending.
\citet{dobkin2018} name the adverse health effects of a job loss as another example.
If the effect of latent health on OOP spending changes over time, differencing does not remove it, and the resulting bias can have either sign.
The relevant direction for the conclusions is a bias away from zero.
Under such a bias, health-related selection into early hospitalization would produce an instantaneous effect that the hospitalization did not cause.
The lower endpoints of the sensitivity bounds address this direction.

The never-hospitalized individuals make confounding more plausible, because latent health can also affect whether an individual is hospitalized at all.
For a similar reason, \citet{sun2021} restrict parallel trends to ever-hospitalized individuals.
In return, the never-hospitalized individuals enlarge the control group of every cell and keep the propensity scores of the hospitalized cohorts away from one.

\subsection{Estimation and Sensitivity Scenario}
\label{subsec:app_scenario}

We estimate each $ATT(g,t)$ with the DML DiD estimator \citep{10.1093/ectj/utaa001, SANTANNA2020101} and use gradient boosting for the outcome regression and the propensity score.

As a sensitivity scenario, we consider an omitted confounder that explains $2\%$ of the residual variation in both the trend of OOP spending and the latent cohort selection.
For simplicity, we set $\mu_k^2 = R^2_{Y-g_s\sim g-g_s,k} = 0.02$ in every cell and $\rho$ to the most conservative value $1$.

The observed covariates provide reference points for this scenario, as described in Section~\ref{subsec:confounding_choice}.
They explain on average less than $1\%$ of the variation in the change of OOP spending, so a confounder with a share of $2\%$ is strong on the outcome side.
On the treatment side, they explain on average $22\%$ of the variance of the latent index, which mainly reflects the age-based restriction of the sample (Table~\ref{tab:nuisance_dobkin}).
Adjusting for all covariates changes the estimate at event time $0$ by less than a confounder that explains $1\%$ of both residual variations could (Table~\ref{tab:eventstudy_estimates_dobkin}).
The $2\%$ scenario therefore permits a larger bias of this estimate than the change due to adjusting for all covariates $X$.

\subsection{Results}
\label{subsec:app_results}

\begin{figure}[htbp]
    \centering
    \includegraphics[width=0.8\linewidth]{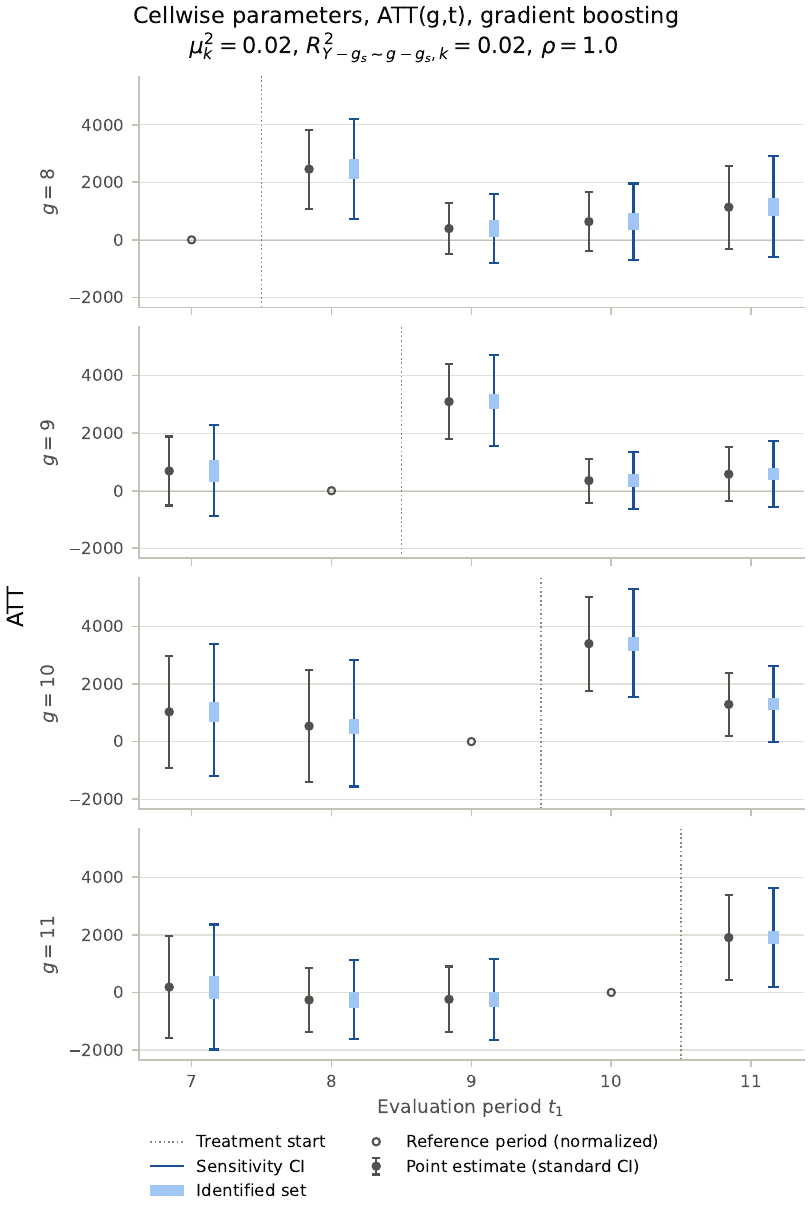}
    \caption{DML estimates, $95\%$ confidence intervals and sensitivity bounds with one-sided $97.5\%$ confidence bounds for the cellwise $ATT(g,t)$ of hospitalization on OOP spending, with never-hospitalized individuals in the control group. Scenario $\mu_k^2 = R^2_{Y-g_s\sim g-g_s,k} = 0.02$, $\rho = 1$.}
    \label{fig:rep_dobkin_cellwise}
\end{figure}

\begin{figure}[htbp]
    \centering
    \includegraphics[width=0.8\linewidth]{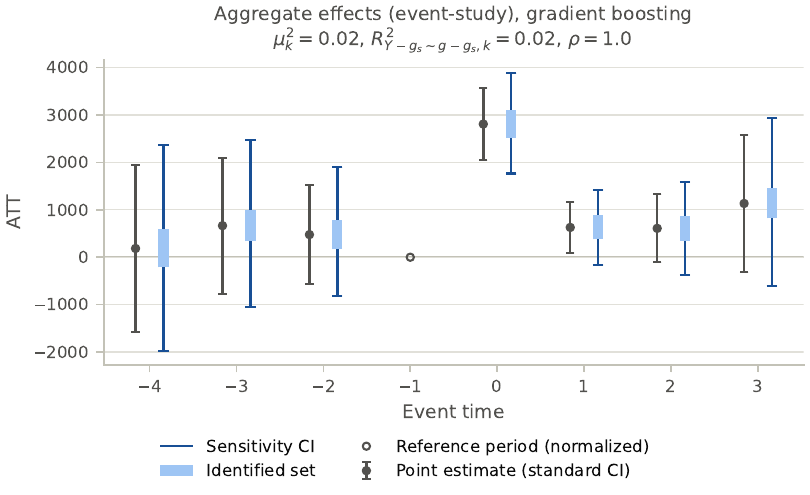}
    \caption{DML estimates, $95\%$ confidence intervals and sensitivity bounds with one-sided $97.5\%$ confidence bounds for the event-study aggregates, with never-hospitalized individuals in the control group. Scenario $\mu_k^2 = R^2_{Y-g_s\sim g-g_s,k} = 0.02$, $\rho = 1$.}
    \label{fig:rep_dobkin_aggregates}
\end{figure}

Figures~\ref{fig:rep_dobkin_cellwise} and~\ref{fig:rep_dobkin_aggregates} show the cellwise estimates and the event-study aggregates with their $95\%$ confidence intervals and sensitivity bounds.
The instantaneous effects range from $1{,}907$ dollars for $ATT(11,11)$ to $3{,}402$ dollars for $ATT(10,10)$ and are all statistically different from zero.
The aggregate estimate at event time $0$ equals $2{,}809$ dollars and is in line with the results of the earlier studies.
The aggregates at the later event times are smaller and mostly not statistically different from zero.
The pre-treatment aggregates at the event times $-4$ to $-2$ are not statistically different from zero.
The estimates are similar for alternative learners, including one that ignores the covariates.

The sensitivity bounds shift each estimate by the largest omitted variable bias that the scenario permits in either direction, and the confidence bounds extend the sensitivity bounds by the sampling uncertainty.
In the $2\%$ confounding scenario, the one-sided $97.5\%$ confidence bounds of all instantaneous effects and of the aggregate at event time $0$ exclude zero, whereas those at later event times include zero.

\begin{figure}[htbp]
    \centering
    \begin{subfigure}[t]{0.49\linewidth}
        \centering
        \includegraphics[width=\linewidth]{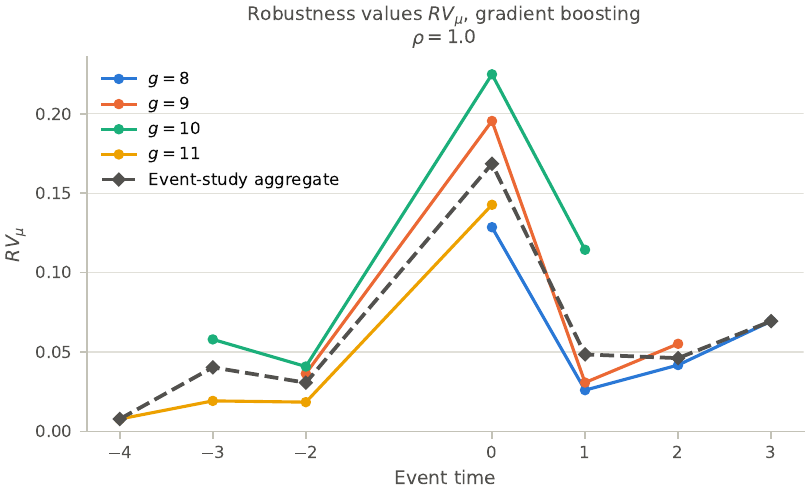}
        \caption{Robustness values $RV_\mu$ of the sensitivity bounds.}
        \label{fig:rep_dobkin_rv}
    \end{subfigure}
    \hfill
    \begin{subfigure}[t]{0.49\linewidth}
        \centering
        \includegraphics[width=\linewidth]{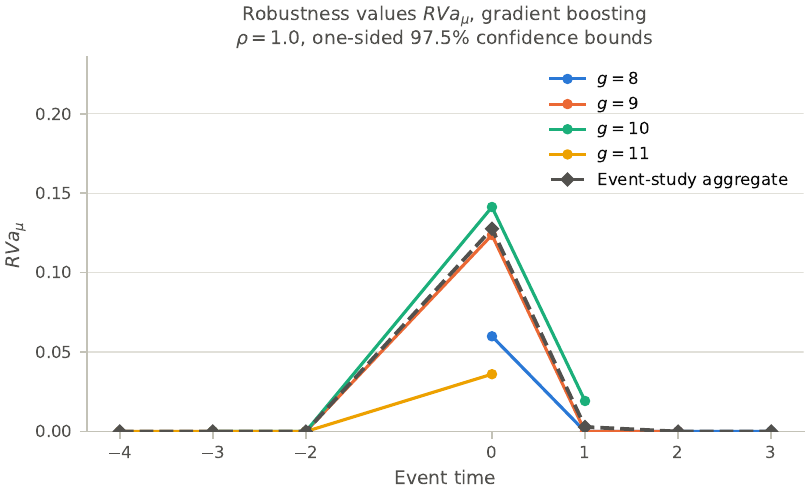}
        \caption{Robustness values $RVa_\mu$ of the one-sided $97.5\%$ confidence bounds.}
        \label{fig:rep_dobkin_rva}
    \end{subfigure}
    \caption{Robustness values for the cellwise estimates (solid lines, one color per cohort) and the event-study aggregates (dashed line), with never-hospitalized individuals in the control group, under $\rho = 1$.}
    \label{fig:rep_dobkin_rvs}
\end{figure}

Based on the idea in \citet{cinelli2020} and \citet{BiasBounds}, we compute robustness values $RV_{\mu}$ and $RVa_{\mu}$, the smallest common value of $\mu_k^2$ and $R^2_{Y-g_s\sim g-g_s,k}$ at which the sensitivity bound and the confidence bound of an estimate reach zero.
Figure~\ref{fig:rep_dobkin_rvs} reports these robustness values for the cellwise effects and the event-study aggregates.
For the instantaneous effects, $RV_{\mu}$ ranges from $0.129$ to $0.225$ and $RVa_{\mu}$ from $0.036$ to $0.141$.
For the aggregate at event time $0$, $RVa_{\mu}$ equals $0.128$, so its confidence bounds include zero only if the confounder explains at least $12.8\%$ of both residual variations.
At event time $1$, $RVa_{\mu}$ is close to zero.
Applying the approach of \citet{rambachan2023more}, we also find that the effect at event time $0$ remains positive under moderate violations of parallel trends.
Their approach requires pre-treatment estimates, whereas our sensitivity bounds also apply to cellwise effects without a pre-treatment period, such as $ATT(8,8)$.

We compare these results with those of the first setting, which follows \citet{ahrens2026}.
There, the aggregate at event time $0$ equals $2{,}920$ dollars and is close to the estimate of the main specification.
Its confidence bounds also exclude zero in the $2\%$ scenario, but its robustness value $RV_{\mu}$ is $0.042$, compared with $0.169$ in the main specification.
An important reason is the overlap.
Conditioning on age leads to propensity scores close to one in the first setting, and the same value of $\mu_k^2$ then permits a larger bias. 
Because we expect stronger confounding when never-hospitalized individuals are in the control group, the larger robustness value does not imply that the main specification is less exposed to confounding.
The sensitivity scenario and the robustness values should therefore be judged against the confounding that is plausible in the sample at hand, for which the diagnostics of the nuisance functions provide reference points.
The larger robustness value of the main specification reflects in part its better overlap and does not indicate weaker confounding.

\subsection{Summary}
\label{subsec:app_summary}

In the main specification, the instantaneous effect of a hospitalization on OOP spending is robust to a confounder that is considerably stronger than in the $2\%$ scenario, whereas the confidence bounds of the effects in later waves include zero already under weak confounding.
The application also shows that diagnostics of the nuisance functions are part of a credible sensitivity analysis.
They are easy to compute, provide reference points for plausible confounding and reveal a lack of overlap.

\section*{Acknowledgments}
We are grateful to Claude Opus 5.5 (Anthropic) for its help with this paper, and particularly with Appendix~\ref{app:scores}.
\clearpage
\bibliographystyle{aea}
\bibliography{references}

\appendix
\makeatletter\renewcommand\p@subsection{}\makeatother
\newcommand{\appendixnumbering}[1]{%
  \counterwithin*{#1}{section}%
  \expandafter\renewcommand\csname the#1\endcsname{\thesection\arabic{#1}}}
\appendixnumbering{assumption}
\appendixnumbering{definition}
\appendixnumbering{theorem}
\appendixnumbering{lemma}
\appendixnumbering{corollary}
\appendixnumbering{remark}
\appendixnumbering{proposition}

\clearpage
\section{Appendix~\thesection. Properties of Quasi--Gaussian Calibration}
\label{app:qg_properties}

Let $p(X)\in(0,1)$ be the observed propensity score.
Fix $\mu\in[0,1)$ and suppose treatment is generated by the latent-index model
\[
D = \1(D^\ast>0),
\qquad
D^\ast =  \Phinv(p(X)) - \mu A - \sqrt{1-\mu^2}\,\varepsilon,
\]
where $A$ and $\varepsilon$ are independent standard normal variables, both independent of $X$.
Define the induced long propensity score
\[
p(X,A;\mu) := \Pp(D=1\mid X,A)
=
\Phi\!\left(\frac{ \Phinv(p(X))-\mu A}{\sqrt{1-\mu^2}}\right).
\]
Fix any weight function $\ell(Z_s)=\ell(D,X)\ge 0$.
Define
\begin{align*}
 \bar\ell(X,A;\mu) :&= \ell(1,X)p(X,A;\mu)+\ell(0,X)\{1-p(X,A;\mu)\},
\\
\iota(q;D):&=\frac{D}{q}-\frac{1-D}{1-q},
\end{align*}
where $\iota(q;D)$ denotes the Bernoulli score with respect to the success probability $q$.

Further, let
\[
\alpha(Z;\mu) := \bar\ell(X,A;\mu)\,\iota\!\big(p(X,A;\mu);D\big).
\]

\begin{proposition}
\phantomsection\label{prop:qg_calibration_properties}
The following statements hold.

\smallskip
\noindent (i) Exact calibration.
It holds $\E[p(X,A;\mu)\mid X]=p(X)$.

\smallskip
\noindent (ii) Latent variance share.
By construction the latent index has unit conditional variance,
\[
\Var(D^\ast\mid X)=1,
\qquad
\Var(\E[D^\ast\mid X,A]\mid X)=\mu^2,
\]
Equivalently, $\mu^2$ is the $R^2$ from the linear regression of $D^\ast-\E[D^\ast\mid X]$ on $A$.

\smallskip
\noindent (iii) Monotone and strictly monotone representer second moments.
Then for any $0\le \mu_1\le \mu_2<1$,
\[
\E[\alpha(Z;\mu_2)^2\mid X]\ge \E[\alpha(Z;\mu_1)^2\mid X]\quad\text{almost surely},
\]
and hence
\[
\E[\alpha(Z;\mu_2)^2]\ge \E[\alpha(Z;\mu_1)^2].
\]

Moreover, if $\mu_1<\mu_2$, $\Pp(\ell(1,X)^2+\ell(0,X)^2>0)>0$, and $\E[\alpha(Z;\mu_1)^2]<\infty$, then
\[
\E[\alpha(Z;\mu_2)^2]>\E[\alpha(Z;\mu_1)^2].
\]
Consequently, with $\alpha_s:=\alpha(Z;0)$,
\[
R^2_{\alpha\sim\alpha_s}(\mu^2):=\frac{\E[\alpha_s^2]}{\E[\alpha(Z;\mu)^2]}
\]
is nonincreasing in $\mu$, and strictly decreasing on any region where $\E[\alpha(Z;\mu)^2]$ is finite.

\smallskip
\noindent (iv) A weak-overlap threshold at $\mu^2=1/2$.
If $\Pp(\ell(1,X)^2+\ell(0,X)^2>0)>0$, then
\[
\E[\alpha(Z;\mu)^2]=\infty \ \ \text{for every}\ \ \mu^2>\tfrac12,
\qquad\text{whence}\qquad
R^2_{\alpha\sim\alpha_s}(\mu^2)=0 \ \ \text{for}\ \ \mu^2>\tfrac12 .
\]
At $\mu^2=\tfrac12$, $\E[\alpha(Z;\mu)^2]=\infty$ whenever $\Pp(\ell(1,X)>0,\ p(X)\ge\tfrac12)>0$ or $\Pp(\ell(0,X)>0,\ p(X)\le\tfrac12)>0$, and in particular for two-sided weights with $\Pp(\ell(1,X)>0,\ \ell(0,X)>0)>0$.
Conversely, if $\mu^2<\tfrac12$ and the propensity index obeys the tail condition
\[
\E\!\left[\{\ell(1,X)^2+\ell(0,X)^2\}\,\exp\!\big(\kappa\,\Phinv(p(X))^2\big)\right]<\infty
\qquad\text{for some }\ \kappa>\frac{1}{2(1-2\mu^2)},
\]
then $\E[\alpha(Z;\mu)^2]<\infty$. This holds in particular under strict overlap, that is, when the index $\Phinv(p(X))$ is bounded.
Thus, for every target with $\Pp(\ell(1,X)^2+\ell(0,X)^2>0)>0$ that meets this tail condition, the threshold at $\mu^2=1/2$ is sharp.
\end{proposition}

\begin{proof}[Proof of Proposition~\ref{prop:qg_calibration_properties}]
\smallskip
\noindent (i) Conditional on $X$, the random variable $\mu A+\sqrt{1-\mu^2}\,\varepsilon$ is standard normal.
Hence $D^\ast\mid X\sim N(\Phinv(p(X)),1)$ and
\[
\Pp(D=1\mid X)=\Pp(D^\ast>0\mid X)=\Phi(\Phinv(p(X)))=p(X).
\]
Since $p(X,A;\mu)=\Pp(D=1\mid X,A)$, the tower property implies
$\E[p(X,A;\mu)\mid X]=\Pp(D=1\mid X)=p(X)$.

\smallskip
\noindent (ii) From the latent index,
\[
\E[D^\ast\mid X,A]=\Phinv(p(X))-\mu A,
\qquad
\Var(D^\ast\mid X,A)=1-\mu^2.
\]
Taking variances conditional on $X$ gives
\[
\Var(D^\ast\mid X)=\Var(\mu A\mid X)+(1-\mu^2)=\mu^2+(1-\mu^2)=1,
\]
and
\[
\Var(\E[D^\ast\mid X,A]\mid X)=\Var(\mu A\mid X)=\mu^2,
\]
which yields the stated variance-share identity and the $R^2$ interpretation.

\smallskip
\noindent (iii) Fix $X$.
Let $0\le\mu_1\le\mu_2<1$ and set $\rho:=\mu_1/\mu_2$ ($\mu_2=0$ implies $\mu_1=0$).
Let $A_1\sim N(0,1)$ and $V\sim N(0,1)$ be independent and define
\[
A_2:=\rho A_1+\sqrt{1-\rho^2}\,V.
\]
Then $A_2\sim N(0,1)$.
We claim that
\begin{equation}
\E\!\left[p(X,A_2;\mu_2)\mid X,A_1\right]=p(X,A_1;\mu_1).
\label{eq:martingale_propensity_identity}
\end{equation}
To see this, condition on $X$ and $A_1$ and write
\begin{align*}
p(X,A_2;\mu_2)
&=
\Phi\!\left(\frac{\Phinv(p(X))-\mu_2A_2}{\sqrt{1-\mu_2^2}}\right)
\\
&=
\Phi\!\left(\frac{\Phinv(p(X))-\mu_1A_1-\mu_2\sqrt{1-\rho^2}\,V}{\sqrt{1-\mu_2^2}}\right).
\end{align*}
Using the Gaussian identity
\[
\E\big[\Phi(m+sV)\big]=\Phi\!\left(\frac{m}{\sqrt{1+s^2}}\right),
\qquad V\sim N(0,1),
\]
with $m=(\Phinv(p(X))-\mu_1A_1)/\sqrt{1-\mu_2^2}$ and $s=-\mu_2\sqrt{1-\rho^2}/\sqrt{1-\mu_2^2}$,
and noting that $1+s^2=(1-\mu_1^2)/(1-\mu_2^2)$, yields \eqref{eq:martingale_propensity_identity}.

Next, conditional on $(X,A)$, $D$ is Bernoulli with success probability $p(X,A;\mu)$, hence the Fisher information is given as
\[
\E\!\left[\iota(p(X,A;\mu);D)^2\mid X,A\right]=\frac{1}{p(X,A;\mu)\{1-p(X,A;\mu)\}}.
\]
Therefore,
\[
\E[\alpha(Z;\mu)^2\mid X,A]
=
\frac{\bar\ell(X,A;\mu)^2}{p(X,A;\mu)\{1-p(X,A;\mu)\}}.
\]
For fixed $X$, define
\[
f_X(p):=\frac{\{\ell(1,X)p+\ell(0,X)(1-p)\}^2}{p(1-p)},
\qquad p\in(0,1).
\]
Then $\E[\alpha(Z;\mu)^2\mid X]=\E[f_X(p(X,A;\mu))\mid X]$.
A direct differentiation shows
\[
f_X''(p)=2\,\frac{\ell(0,X)^2}{p^3}+2\,\frac{\ell(1,X)^2}{(1-p)^3}\ge 0,
\]
so $f_X$ is convex on $(0,1)$, and it is strictly convex whenever $\ell(1,X)^2+\ell(0,X)^2>0$.

Now apply Jensen's inequality conditional on $(X,A_1)$:
\[
\E\!\left[f_X\!\big(p(X,A_2;\mu_2)\big)\mid X,A_1\right]
\ge
f_X\!\left(\E[p(X,A_2;\mu_2)\mid X,A_1]\right)
=
f_X\!\big(p(X,A_1;\mu_1)\big).
\]
Taking expectations conditional on $X$ gives
$\E[\alpha(Z;\mu_2)^2\mid X]\ge \E[\alpha(Z;\mu_1)^2\mid X]$ almost surely, and taking expectations over $X$ yields
$\E[\alpha(Z;\mu_2)^2]\ge \E[\alpha(Z;\mu_1)^2]$.
If $\mu_1<\mu_2$ and $\ell(1,X)^2+\ell(0,X)^2>0$, then $f_X$ is strictly convex and
$p(X,A_2;\mu_2)$ is non-degenerate conditional on $(X,A_1)$, so Jensen's inequality is strict almost surely.
If also $\E[\alpha(Z;\mu_1)^2]<\infty$, integrating the strict conditional inequality yields
$\E[\alpha(Z;\mu_2)^2]>\E[\alpha(Z;\mu_1)^2]$.
The monotonicity properties of $R^2_{\alpha\sim\alpha_s}(\mu^2)$ follow immediately from the definition with $\alpha_s=\alpha(Z;0)$.

\smallskip
\noindent (iv) Fix $X=x$ such that $\ell(1,x)^2+\ell(0,x)^2>0$ and write $z:=\Phinv(p(x))$.
Let
\[
c:=\frac{\mu}{\sqrt{1-\mu^2}},
\qquad
t:=\frac{z}{\sqrt{1-\mu^2}},
\qquad
p(x,A;\mu)=\Phi(t-cA),
\qquad A\sim N(0,1).
\]
With $f_x$ as in part~(iii) and $p=p(x,A;\mu)$, the identity $1/\{p(1-p)\}=1/p+1/(1-p)$ together with $(\ell(1,x)p+\ell(0,x)(1-p))^2\le 2\ell(1,x)^2p^2+2\ell(0,x)^2(1-p)^2$ gives the upper bound
\[
f_x(p)=\frac{\{\ell(1,x)p+\ell(0,x)(1-p)\}^2}{p(1-p)}
\le 2\ell(1,x)^2\,\frac{p}{1-p}+2\ell(0,x)^2\,\frac{1-p}{p},
\]
while dropping either nonnegative term in the numerator gives the matching lower bounds
\[
f_x(p)\ge \ell(0,x)^2\,\frac{1-p}{p}
\qquad\text{and}\qquad
f_x(p)\ge \ell(1,x)^2\,\frac{p}{1-p}.
\]
The conditional second moment $\E[\alpha(Z;\mu)^2\mid X=x]=\E_A[f_x(p(x,A;\mu))]$ is therefore governed by the odds moments
\[
I_-:=\E_A\!\left[\frac{1-p(x,A;\mu)}{p(x,A;\mu)}\right],
\qquad
I_+:=\E_A\!\left[\frac{p(x,A;\mu)}{1-p(x,A;\mu)}\right].
\]
By the upper bound it is finite if $I_-$ and $I_+$ are finite. By the lower bounds it is infinite if $\ell(0,x)>0$ and $I_-=\infty$, or if $\ell(1,x)>0$ and $I_+=\infty$.
The integrand of $I_-$ is bounded on compact $A$-sets, so its finiteness is decided by the right tail $A\to+\infty$, where $p(x,A;\mu)=\Phi(t-cA)\to0$ and $\{1-p(x,A;\mu)\}/p(x,A;\mu)\sim 1/\Phi(t-cA)$.
For $u>0$ the Mills bounds
\[
\frac{\phi(u)}{u+u^{-1}}\le \Phi(-u)\le \frac{\phi(u)}{u},
\qquad
\phi(u)=\frac{e^{-u^2/2}}{\sqrt{2\pi}},
\]
give $c_1\,u\,e^{u^2/2}\le 1/\Phi(-u)\le c_2\,u\,e^{u^2/2}$ for $u\ge1$ and constants $0<c_1\le c_2$.
Taking $u=cA-t$ and multiplying by $\phi(A)$, the $I_-$ integrand obeys, for $A$ large,
\[
\frac{1-p(x,A;\mu)}{p(x,A;\mu)}\,\phi(A)
\ \asymp\
(cA-t)\,\exp\!\left\{\tfrac12\big[(cA-t)^2-A^2\big]\right\}.
\]
Since $(cA-t)^2-A^2=(c^2-1)A^2-2ctA+t^2$, the exponent equals
\[
\frac{(c^2-1)A^2}{2}-ctA+\frac{t^2}{2},
\]
with leading term $(c^2-1)A^2/2$.
The integrand of $I_+$ satisfies the same estimate under $(A,t)\mapsto(-A,-t)$, hence has the same leading exponent.
If $c^2<1$ ($\mu^2<1/2$) the leading term is negative, both integrands decay super-exponentially, and $I_-,I_+<\infty$; by the upper bound $\E_A[f_x(p(x,A;\mu))]<\infty$.
If $c^2>1$ ($\mu^2>1/2$) the leading term is positive and $I_-=I_+=\infty$. Since $\ell(1,x)>0$ or $\ell(0,x)>0$, one of the lower bounds forces $\E_A[f_x(p(x,A;\mu))]=\infty$.
At $c^2=1$ ($\mu^2=1/2$) the quadratic term cancels and the $I_-$ exponent reduces to $-tA+t^2/2$, so its integrand grows like $(A-t)e^{-tA}$ as $A\to+\infty$, which is integrable if and only if $t>0$.
The mirror computation shows $I_+<\infty$ if and only if $t<0$, while $t=0$ makes both integrands grow like $|A|$ and diverge.
Since $t$ has the sign of $z$, at $\mu^2=1/2$ we have $I_+=\infty$ if $p(x)\ge1/2$ and $I_-=\infty$ if $p(x)\le1/2$. The lower bounds then give $\E_A[f_x(p(x,A;\mu))]=\infty$ if $\ell(1,x)>0$ and $p(x)\ge1/2$, or if $\ell(0,x)>0$ and $p(x)\le1/2$. If $\ell(1,x),\ell(0,x)>0$, one of the two holds for every value of $p(x)$.

Therefore, for every $x$ with $\ell(1,x)^2+\ell(0,x)^2>0$,
$\E[\alpha(Z;\mu)^2\mid X=x]$ is finite for $\mu^2<1/2$ and infinite for $\mu^2>1/2$, and at $\mu^2=1/2$ it is infinite under the conditions on $p(x)$ just derived.
Integrating over $X$ yields the claims of (iv) for $\mu^2\ge1/2$.
Conversely, suppose $\mu^2<1/2$ and the tail condition
\[
\E\!\left[\{\ell(1,X)^2+\ell(0,X)^2\}\,\exp\!\big(\kappa\,\Phinv(p(X))^2\big)\right]<\infty
\]
holds for some $\kappa>1/(2(1-2\mu^2))$.
A Laplace evaluation of the right-tail $A$-integral gives, recalling $z=\Phinv(p(x))$,
\[
I_-\ \asymp\ |z|\,\exp\!\left\{\frac{z^2}{2(1-2\mu^2)}\right\}\quad(z\to-\infty),
\]
while $I_-$ stays bounded as $z\to+\infty$. Analogously it holds for $I_+$ as $z\to+\infty$.
Since $\kappa>1/(2(1-2\mu^2))$ absorbs the polynomial factor, there is a constant $C(\kappa,\mu)<\infty$ with $I_-+I_+\le C(\kappa,\mu)\,\exp(\kappa z^2)$ for every $x$.
The conditional upper bound from the reduction step then gives $\E_A[f_x(p(x,A;\mu))]\le 2\{\ell(1,x)^2+\ell(0,x)^2\}(I_-+I_+)$, so integrating over $X$,
\[
\E[\alpha(Z;\mu)^2]\le 2C(\kappa,\mu)\,\E\!\left[\{\ell(1,X)^2+\ell(0,X)^2\}\exp\!\big(\kappa\,\Phinv(p(X))^2\big)\right]<\infty .
\]
A bounded index (strict overlap) makes the exponential factor bounded, so the condition holds for every $\mu^2<1/2$; without such control the conditional moment grows too fast as $p(X)\to0$ or $1$, and $\E[\alpha(Z;\mu)^2]$ can diverge even when $\mu^2<1/2$.
\end{proof}

\clearpage
\section{Appendix~\thesection. Neyman-orthogonal scores}
\label{app:scores}

This appendix includes Neyman-orthogonal scores for $R^2_{\alpha\sim\alpha_s}(\mu^2)$ and the aggregated bound endpoints.

\subsection{Neyman-orthogonal scores for $R^2_{\alpha\sim\alpha_s}(\mu^2)$}
\label{app:no_scores_R2mu}

This appendix derives Neyman-orthogonal scores for
\[
R^2_{\alpha\sim\alpha_s}(\mu^2)
:=
\frac{\E\!\left[\alpha_s(Z_s)^2\right]}{\E\!\left[\alpha(Z;\mu)^2\right]},
\]
viewed as a functional of the unknown propensity score $p(X)=\Pr(D=1\mid X)$.
Throughout, $\Phi$ and $\phi$ denote the standard normal distribution function and density.

Let $W=(Y,D,X)$ with $D\in\{0,1\}$ and let $p(X):=\E[D\mid X]\in(0,1)$.
The scores below depend on $W$ only through $(D,X)$, since $R^2_{\alpha\sim\alpha_s}(\mu^2)$ is a functional of the propensity score $p$ alone.
Fix $\mu\in[0,1)$.
Let $A\sim N(0,1)$ be independent of $W$ and define, for $p\in(0,1)$,
\begin{equation}
\begin{aligned}
  q_\mu(p,A)
  &:=
  \Phi\!\left(\frac{\Phi^{-1}(p)-\mu A}{\sqrt{1-\mu^2}}\right),
  \\
  \kappa_\mu(p,A)
  &:=
  \frac{\partial}{\partial p}q_\mu(p,A)
  =
  \frac{
    \phi\!\left(\frac{\Phi^{-1}(p)-\mu A}{\sqrt{1-\mu^2}}\right)
  }{
    \sqrt{1-\mu^2}\,\phi\!\left(\Phi^{-1}(p)\right)
  }.
\end{aligned}
  \label{eq:qmu_kappa_def}
\end{equation}
At $p=p(X)$, the function $q_\mu$ equals the calibrated long propensity of equation~\eqref{eq:qg_long_propensity}, $q_\mu(p(X),A)=p(X,A;\mu)$.
Let $\ell(D,X)\ge 0$ be a weighting function, known up to its normalization as in Section~\ref{sec:setup}.
Define the functions
\begin{equation}
\begin{aligned}
  f_X(p)
  &:=
  \frac{\{\ell(1,X)p+\ell(0,X)(1-p)\}^2}{p(1-p)},
  \\
  \dot f_X(p)
  &:=
  \frac{\partial}{\partial p} f_X(p)
  =
  \frac{\ell(1,X)^2}{(1-p)^2}-\frac{\ell(0,X)^2}{p^2},
\end{aligned}
  \label{eq:f_and_fdot_def}
\end{equation}
and the quasi-Gaussian averages
\begin{equation}
\begin{aligned}
  m_\mu(X,p)
  &:=
  \E_A\!\left[f_X\!\left(q_\mu(p,A)\right)\right],
  \\
  \dot m_\mu(X,p)
  &:=
  \frac{\partial}{\partial p}m_\mu(X,p)
  =
  \E_A\!\left[
    \dot f_X\!\left(q_\mu(p,A)\right)\kappa_\mu(p,A)
  \right],
\end{aligned}
  \label{eq:m_and_mdot_def}
\end{equation}
where $\E_A[\cdot]$ denotes expectation with respect to $A$.
At $p=p(X)$, with $\bar\ell$ as in \eqref{eq:barl_closed},
\[
f_X\big(p(X)\big)=\frac{\bar\ell(X)^2}{p(X)\{1-p(X)\}}=\E[\alpha_s(Z_s)^2\mid X].
\]
Likewise, $m_\mu(X,p(X))=\E[\alpha(Z;\mu)^2\mid X]$.
Let
\[
\nu_s^2:=\E\!\left[\alpha_s(Z_s)^2\right]=\E\!\left[f_X\!\big(p(X)\big)\right],
\ \
\nu^2(\mu):=\E\!\left[\alpha(Z;\mu)^2\right]=\E\!\left[m_\mu\!\big(X,p(X)\big)\right],\]
and
\[
r(\mu^2):=\frac{\nu_s^2}{\nu^2(\mu)}.
\]
The scale $\nu_s^2$ is the short representer scale of \eqref{eq:scales}; $\nu^2(\mu)$ is its long, $\mu$-calibrated counterpart, so $r(\mu^2)$ is exactly $R^2_{\alpha\sim\alpha_s}(\mu^2)$ in \eqref{eq:ralpha_mu}.
By Proposition~\ref{prop:qg_calibration_properties}(iv), $\nu^2(\mu)$ is infinite for $\mu^2>1/2$ and finite for $\mu^2<1/2$ under the tail condition stated there.

Both scales are functionals of the propensity score $p(X)$, and we estimate $r(\mu^2)$ by plugging in a cross-fitted propensity score $\hat p(X)$.
The denominator is identified \emph{only} through $p(X)$ in any case: the long representer $\alpha(Z;\mu)$ averages the calibrated propensity $p(X,A;\mu)$ of \eqref{eq:qg_long_propensity} over the unobserved $A$, so it admits no representer-form moment.
We therefore use the influence function tailored to a propensity functional for both scales.
Define the orthogonal signals
\begin{align}
  \Gamma_{\nu_s^2}(W)
  &:=
  f_X\!\big(p(X)\big)+\dot f_X\!\big(p(X)\big)\{D-p(X)\},
  \\
  \Gamma_{\nu}(W;\mu)
  &:=
  m_\mu\!\big(X,p(X)\big)+\dot m_\mu\!\big(X,p(X)\big)\{D-p(X)\}.
  \label{eq:Gamma_signals_def}
\end{align}

\begin{proposition}[Neyman-orthogonal score for $R^2_{\alpha\sim\alpha_s}(\mu^2)$]
\phantomsection\label{prop:no_score_R2mu}
Let $\mu^2<1/2$, let $p(X)$ take values in $[\underline p,1-\underline p]$ for some $\underline p\in(0,1/2)$, and let $\ell(1,X)$ and $\ell(0,X)$ be bounded. Then the following statements hold.

\smallskip
\noindent (i) $\E[\Gamma_{\nu_s^2}(W)]=\nu_s^2$ and $\E[\Gamma_{\nu}(W;\mu)]=\nu^2(\mu)$.

\smallskip
\noindent (ii) The influence functions
\begin{align*}
\psi_{\nu_s^2}(W)&:=\Gamma_{\nu_s^2}(W)-\nu_s^2\{2\ell(D,X)-1\},\\
\psi_{\nu^2}(W;\mu)&:=\Gamma_{\nu}(W;\mu)-\nu^2(\mu)\{2\ell(D,X)-1\}
\end{align*}
are Neyman-orthogonal with respect to perturbations of the nuisance function $p(\cdot)$ and of the normalizing share of $\ell$. The factor $2\ell(D,X)-1$ accounts for estimating that share by its sample mean and equals $1$ for the ATE.

\smallskip
\noindent (iii) A Neyman-orthogonal influence function for $r(\mu^2)=\nu_s^2/\nu^2(\mu)$ is
\begin{equation}
  \psi_r(W;\mu)
  :=
  \frac{1}{\nu^2(\mu)}\,\psi_{\nu_s^2}(W)
  -\frac{\nu_s^2}{\nu^2(\mu)^2}\,\psi_{\nu^2}(W;\mu).
  \label{eq:psir_def}
\end{equation}
Because $r(\mu^2)$ does not depend on the outcome regression $g_s$, orthogonality with respect to $g_s$ is automatic, so $\psi_r(W;\mu)$ is Neyman-orthogonal with respect to the full nuisance $(g_s,p)$.
\end{proposition}

\begin{proof}
We prove orthogonality for a generic functional of the propensity score and then apply it to both $\nu_s^2$ and $\nu^2(\mu)$.

Fix a map $h(X,p)$ and consider the parameter
\[
\theta:=\E\!\left[h\!\big(X,p(X)\big)\right].
\]
Assume $h(X,\cdot)\in C^2$ on a neighborhood of $p(X)$ with $\partial_p h$ and $\partial_{pp}h$ dominated by an integrable envelope, so that differentiation and expectation may be interchanged below.
The functions $f_X$ and $m_\mu$ satisfy this uniformly in $X$ on every closed subinterval of $(0,1)$, in particular on a neighborhood of $[\underline p,1-\underline p]$, by the argument in Step~2 of the proof in Appendix~\ref{app:proof_dml_bounds}, which uses $\mu^2<1/2$ and the bounded weights.
Define
\[
\Gamma_\theta(W):=h\!\big(X,p(X)\big)+\partial_p h\!\big(X,p(X)\big)\{D-p(X)\}.
\]
Unbiasedness follows from iterated expectations since $\E[D-p(X)\mid X]=0$, hence $\E[\Gamma_\theta(W)]=\theta$.

To verify Neyman orthogonality, consider a smooth path $p_t(\cdot)$ with $p_0(\cdot)=p(\cdot)$ and derivative $\dot p(X):=\left.\frac{d}{dt}p_t(X)\right|_{t=0}$.
Differentiate the moment $\E[\Gamma_\theta(W;p_t)]$ at $t=0$.
The derivative of the first term is
\[
\left.\frac{d}{dt}\E\!\left[h\!\big(X,p_t(X)\big)\right]\right|_{t=0}
=
\E\!\left[\partial_p h\!\big(X,p(X)\big)\dot p(X)\right].
\]
The derivative of the second term is
\begin{align*}
\left.\frac{d}{dt}\E\!\left[\partial_p h\!\big(X,p_t(X)\big)\{D-p_t(X)\}\right]\right|_{t=0}
&=
\E\!\left[\partial_{pp} h\!\big(X,p(X)\big)\dot p(X)\{D-p(X)\}\right] \\
& \quad-\E\!\left[\partial_p h\!\big(X,p(X)\big)\dot p(X)\right] \\
&=
-\E\!\left[\partial_p h\!\big(X,p(X)\big)\dot p(X)\right],
\end{align*}
because $\E[D-p(X)\mid X]=0$ implies the first expectation is zero.
The two derivatives cancel, so
\[
\left.\frac{d}{dt}\E[\Gamma_\theta(W;p_t)]\right|_{t=0}=0.
\]
Therefore $\psi_\theta(W):=\Gamma_\theta(W)-\theta$ is Neyman-orthogonal with respect to perturbations of $p(\cdot)$.

For the numerator $\nu_s^2$, take $h(X,p)=f_X(p)$, so $\Gamma_\theta=\Gamma_{\nu_s^2}$ and $\partial_p h=\dot f_X$.
For the denominator $\nu^2(\mu)$, take $h(X,p)=m_\mu(X,p)$, so $\Gamma_\theta=\Gamma_{\nu}(\cdot;\mu)$.
The derivative formula for $\dot m_\mu$ in \eqref{eq:m_and_mdot_def} follows from the chain rule and differentiation under the $A$-integral, the latter justified for $\mu^2<1/2$ by the integrable $A$-envelope in Step~2 of the proof in Appendix~\ref{app:proof_dml_bounds}:
\[
\partial_p m_\mu(X,p)
=
\E_A\!\left[\dot f_X\!\left(q_\mu(p,A)\right)\frac{\partial}{\partial p}q_\mu(p,A)\right]
=
\E_A\!\left[\dot f_X\!\left(q_\mu(p,A)\right)\kappa_\mu(p,A)\right].
\]
This yields the orthogonality of $\psi_{\nu_s^2}$ and $\psi_{\nu^2}(\cdot;\mu)$ with respect to $p(\cdot)$, since their centering does not involve $p(\cdot)$.
For the share, write $\ell=\tilde\ell/c$ with $c:=\E[\tilde\ell(Z_s)]$, and $\Gamma_{\nu_s^2}(W;c)$ for the signal computed with share $c$.
For the ATT and ATU, $f_X$ is proportional to $c^{-2}$, so $\E[\Gamma_{\nu_s^2}(W;c)]=\tilde\nu_s^2/c^2$ with $\tilde\nu_s^2$ free of $c$. At the true share, where $\tilde\nu_s^2/c^2=\nu_s^2$ and $\E[\tilde\ell(Z_s)]=c$,
\begin{align*}
\frac{\partial}{\partial c}\,\E\Big[\Gamma_{\nu_s^2}(W;c)-\nu_s^2\Big\{\frac{2\tilde\ell(Z_s)}{c}-1\Big\}\Big]
&=-\frac{2\tilde\nu_s^2}{c^3}+\frac{2\nu_s^2\,\E[\tilde\ell(Z_s)]}{c^2}\\
&=-\frac{2\nu_s^2}{c}+\frac{2\nu_s^2}{c}=0,
\end{align*}
and likewise for $\nu^2(\mu)$ with $m_\mu$ in place of $f_X$.
The centering terms $-2\nu_s^2\{\ell(D,X)-1\}$ and $-2\nu^2(\mu)\{\ell(D,X)-1\}$ cancel in \eqref{eq:psir_def}:
\[
\frac{-2\nu_s^2\{\ell(D,X)-1\}}{\nu^2(\mu)}
-\frac{\nu_s^2}{\nu^2(\mu)^2}\Big[-2\nu^2(\mu)\{\ell(D,X)-1\}\Big]=0 .
\]
Finally, \eqref{eq:psir_def} is the delta-method combination for a ratio: the coefficients $1/\nu^2(\mu)$ and $\nu_s^2/\nu^2(\mu)^2$ are evaluated at the true distribution, and since $\psi_{\nu_s^2}$ and $\psi_{\nu^2}(\cdot;\mu)$ are each Neyman-orthogonal, the Gâteaux derivative of the moment of $\psi_r$ in any nuisance direction vanishes, so $\psi_r$ is Neyman-orthogonal.
Because $\psi_{\nu_s^2}$ and $\psi_{\nu^2}(\cdot;\mu)$ are the efficient influence functions of their respective propensity functionals, $\psi_r$ is the efficient influence function for $r(\mu^2)$.
\end{proof}

Under the conditions of Proposition~\ref{prop:no_score_R2mu}, both scales are finite and both signals are bounded by Step~2 of the proof in Appendix~\ref{app:proof_dml_bounds}.
Hence the score second moments $\E[\Gamma_{\nu_s^2}(W)^2]$ and $\E[\Gamma_{\nu}(W;\mu)^2]$ are finite, as required for the asymptotic normality of Theorem~\ref{thm:dml_calibrated_bounds_intro}.

\begin{table}[t]
\caption{Building blocks for Proposition~\ref{prop:no_score_R2mu}.}
\centering
\small
\setlength{\tabcolsep}{6pt}
\renewcommand{\arraystretch}{1.35}
\begin{tabular}{lcccc}
\toprule
Estimand
& $f_X(p)$
& $\dot f_X(p)$
& $m_\mu(X,p)$
& $\dot m_\mu(X,p)$\\
\midrule
ATE
& $\dfrac{1}{p(1-p)}$
& $-\dfrac{1}{p^2}+\dfrac{1}{(1-p)^2}$
& $\E_A\!\left[\dfrac{1}{q_\mu(1-q_\mu)}\right]$
& $\E_A\!\left[\left\{-\dfrac{1}{q_\mu^2}+\dfrac{1}{(1-q_\mu)^2}\right\}\kappa_\mu\right]$
\\[4pt]
ATT
& $\dfrac{1}{p_1^2}\dfrac{p}{1-p}$
& $\dfrac{1}{p_1^2}\dfrac{1}{(1-p)^2}$
& $\dfrac{1}{p_1^2}\E_A\!\left[\dfrac{q_\mu}{1-q_\mu}\right]$
& $\dfrac{1}{p_1^2}\E_A\!\left[\dfrac{1}{(1-q_\mu)^2}\kappa_\mu\right]$
\\[4pt]
ATU
& $\dfrac{1}{p_0^2}\dfrac{1-p}{p}$
& $-\dfrac{1}{p_0^2}\dfrac{1}{p^2}$
& $\dfrac{1}{p_0^2}\E_A\!\left[\dfrac{1-q_\mu}{q_\mu}\right]$
& $-\dfrac{1}{p_0^2}\E_A\!\left[\dfrac{1}{q_\mu^2}\kappa_\mu\right]$
\\
\bottomrule
\end{tabular}
\begin{tablenotes}
In each row $p=p(X)$, $p_1:=\Pp(D=1)$, $p_0:=1-p_1$, $q_\mu=q_\mu(p(X),A)$, and $\kappa_\mu=\kappa_\mu(p(X),A)$ as defined in \eqref{eq:qmu_kappa_def}.
These yield the orthogonal signals of \eqref{eq:Gamma_signals_def}, $\Gamma_{\nu_s^2}=f_X(p(X))+\dot f_X(p(X))\{D-p(X)\}$ and $\Gamma_{\nu}=m_\mu(X,p(X))+\dot m_\mu(X,p(X))\{D-p(X)\}$. For ATT and ATU, $p_1$ and $p_0$ are replaced by their sample analogs, which the centering in Proposition~\ref{prop:no_score_R2mu}(ii) accounts for.
\end{tablenotes}
\label{tab:no_scores_ATE_ATT_ATU}
\end{table}

\subsection{Proof of Theorem~\ref{thm:dml_calibrated_bounds_intro}}
\label{app:proof_dml_bounds}
Write $\ell=\tilde\ell/c$ with normalizing share $c:=\E[\tilde\ell(D,X)]$ and its estimate $\hat c:=n^{-1}\sum_{i=1}^n\tilde\ell(D_i,X_i)$.
Steps 1 and 2 take $c$ as known and derive the known-share scores, marked by a superscript $\circ$. The centering terms in Table~\ref{tab:orth_scores_bounds_intro} and Proposition~\ref{prop:no_score_R2mu}(ii) then reduce to $\theta_s$, $\nu_s^2$ and $\nu^2(\mu)$.

\smallskip
\noindent\emph{Step 1.}
We first consider the scores for $\theta_s$ and $\sigma_s^2$. By $\bar\ell(X)+\{\ell(1,X)-\ell(0,X)\}\{D-p(X)\}=\ell(D,X)$, the score for $\theta_s$ is
\[
\psi^{\circ}_{\theta_s}(W)=\ell(D,X)\{g_s(1,X)-g_s(0,X)\}+\{Y-g_s(Z_s)\}\alpha_s(Z_s)-\theta_s.
\]
This score and $\psi_{\sigma_s^2}$, which does not involve $c$, coincide with the corresponding scores of \citet{BiasBounds} when the weight function is taken as known.

\smallskip
\noindent\emph{Step 2.}
The scales $\nu_s^2$ and $\nu^2(\mu)$ are propensity functionals $\E[h(X,p(X))]$, with $h=f_X$ from \eqref{eq:f_and_fdot_def} and $h=m_\mu$ from \eqref{eq:m_and_mdot_def}, both collected in Table~\ref{tab:no_scores_ATE_ATT_ATU} for the three estimand varieties. Their scores are Neyman-orthogonal by Proposition~\ref{prop:no_score_R2mu}.
Since $\E[D\mid X]=p(X)$ and $\hat p$ is cross-fitted, plugging in $\hat p$ leaves the second-order remainder
\[
R_n=-\tfrac12\,\E\Big[\partial_{pp}h\big(X,\tilde p(X)\big)\{\hat p(X)-p(X)\}^2\Big],
\qquad\tilde p(X)\text{ between }\hat p(X)\text{ and }p(X).
\]
By (i), $p(X)$ and $\hat p(X)$, and hence $\tilde p(X)$, lie in $\mathcal I:=[\underline p,1-\underline p]$, so
\[
|R_n|\le\tfrac12\,\sup_{x,\;p\in\mathcal I}\big|\partial_{pp}h(x,p)\big|\;\|\hat p-p\|_{L^2(P)}^2 .
\]
It remains to bound $h$ and its first two derivatives in $p$ on $\mathcal I$. By (i), $\ell(1,X)$ and $\ell(0,X)$ are bounded.
For $h=f_X$ this is immediate: $f_X$ is a rational function of $p$ with poles only at $0$ and $1$.
For $h=m_\mu$, overlap alone does not suffice, because $q_\mu(p,a)\to1$ as $a\to-\infty$ and $q_\mu(p,a)\to0$ as $a\to\infty$ for $\mu>0$.
Write $z:=\{\Phi^{-1}(p)-\mu a\}/\sqrt{1-\mu^2}$, so that $1-q_\mu=\Phi(-z)$. The Mills ratio bound $1/\Phi(-z)\le C(1+|z|)e^{z^2/2}$, together with $|\Phi^{-1}(p)|\le C$ on $\mathcal I$, yields for all $a$ and $p\in\mathcal I$
\[
f_X\big(q_\mu(p,a)\big)\,\phi(a)
\le C\,(1+|a|)\exp\Big[-\Big\{1-\frac{\mu^2}{1-\mu^2}\Big\}\frac{a^2}{2}+C|a|\Big],
\]
with a constant $C$ that depends only on $\underline p$, $\mu$ and the bound on $\ell$. The tail $a\to-\infty$ comes from the term $\ell(1,X)^2q/(1-q)$ of $f_X$ and the tail $a\to\infty$ from $\ell(0,X)^2(1-q)/q$.
Each derivative in $p$ contributes the factor $\kappa_\mu=\phi(z)/\{\sqrt{1-\mu^2}\,\phi(\Phi^{-1}(p))\}$ and one further factor of order $1/\{q_\mu(1-q_\mu)\}$. By the Mills ratio their product is of order $1+|z|$, so the integrands of $\dot m_\mu$ and $\partial_{pp}m_\mu$ satisfy the same bound with a higher power of $1+|a|$.
For $\mu^2<1/2$ the exponent is negative, so the integrands of $m_\mu$, $\dot m_\mu$ and $\partial_{pp}m_\mu$ are dominated, uniformly in $p\in\mathcal I$, by an integrable function of $a$. By dominated convergence, $m_\mu$ is twice continuously differentiable in $p$ on $\mathcal I$ with bounded derivatives, which also justifies the formula for $\dot m_\mu$ in \eqref{eq:m_and_mdot_def}. For $\mu^2\ge1/2$ the dominating function is not integrable.
Hence $R_n=O_p(\|\hat p-p\|_{L^2(P)}^2)=o_p(n^{-1/2})$ by (ii). Moreover, the known-share scores $\psi^\circ_{\nu^2}:=h(X,p(X))+\partial_ph(X,p(X))\{D-p(X)\}-\nu^2$, where $\nu^2$ stands for either $\nu_s^2$ or $\nu^2(\mu)$, have finite second moments, because their signals $h(X,p(X))+\partial_ph(X,p(X))\{D-p(X)\}$ are bounded by $\sup_{\mathcal I}|h|+\sup_{\mathcal I}|\partial_ph|$.
With Step 1, \citet[Theorem 3.1]{ChernozhukovEtAl2018DML} applies to the four linear scores jointly.

\smallskip
\noindent\emph{Step 3.}
We now account for the estimation of the normalizing share $c$.
Let $\psi^\circ_{\theta_s}$ and $\psi^\circ_{\nu^2}$ denote the known-share scores of Steps 1 and 2.
The signals for $\theta_s$, $\nu_s^2$ and $\nu^2(\mu)$ are proportional to $c^{-1}$, $c^{-2}$ and $c^{-2}$, and the score for $\sigma_s^2$ does not involve $c$. Hence the estimators rescale exactly:
\[
\hat\theta_s(\hat c)=\frac{c}{\hat c}\,\hat\theta_s(c),
\qquad
\hat\nu^2(\hat c)=\Big(\frac{c}{\hat c}\Big)^2\hat\nu^2(c).
\]
By the central limit theorem, $\hat c-c=O_p(n^{-1/2})$, and $\hat c\to c>0$. Since $\{\tilde\ell(D_i,X_i)-c\}/c=\ell(D_i,X_i)-1$, expanding the ratio yields
\[
\frac{c}{\hat c}-1
=-\frac{\hat c-c}{c}+\frac{(\hat c-c)^2}{c\,\hat c}
=-\frac1n\sum_{i=1}^n\{\ell(D_i,X_i)-1\}+O_p(n^{-1}).
\]
For the short target,
\begin{align*}
\hat\theta_s(\hat c)-\theta_s
&=\{\hat\theta_s(c)-\theta_s\}+\Big(\frac{c}{\hat c}-1\Big)\theta_s+\Big(\frac{c}{\hat c}-1\Big)\{\hat\theta_s(c)-\theta_s\}\\
&=\frac1n\sum_{i=1}^n\Big[\psi^\circ_{\theta_s}(W_i)-\theta_s\{\ell(D_i,X_i)-1\}\Big]+o_p(n^{-1/2}),
\end{align*}
because $\hat\theta_s(c)-\theta_s$ is asymptotically linear with score $\psi^\circ_{\theta_s}$ by Steps 1 and 2, and the last product is $O_p(n^{-1})$.
For the scales, the same decomposition with $(c/\hat c)^2$ in place of $c/\hat c$ yields
\begin{align*}
\hat\nu^2(\hat c)-\nu^2
&=\{\hat\nu^2(c)-\nu^2\}+\Big\{\Big(\frac{c}{\hat c}\Big)^2-1\Big\}\nu^2+\Big\{\Big(\frac{c}{\hat c}\Big)^2-1\Big\}\{\hat\nu^2(c)-\nu^2\}\\
&=\frac1n\sum_{i=1}^n\Big[\psi^\circ_{\nu^2}(W_i)-2\nu^2\{\ell(D_i,X_i)-1\}\Big]+o_p(n^{-1/2}).
\end{align*}
Here $\hat\nu^2(c)-\nu^2$ is asymptotically linear with score $\psi^\circ_{\nu^2}$ by Step 2, the last product is again $O_p(n^{-1})$, and by the expansion of the ratio
\[
\Big(\frac{c}{\hat c}\Big)^2-1
=2\Big(\frac{c}{\hat c}-1\Big)+\Big(\frac{c}{\hat c}-1\Big)^2
=-\frac2n\sum_{i=1}^n\{\ell(D_i,X_i)-1\}+O_p(n^{-1}).
\]
Both expansions agree with the correction term for a first-step estimate in \citet[Proposition~4]{newey1994asymptotic}, applied to the projection of $\tilde\ell$ on constants: the derivative of the target with respect to $c$, namely $-\theta_s/c$ and $-2\nu^2/c$, times the influence function $\tilde\ell(D,X)-c$ of $\hat c$.
The additional terms change the centering of the scores to
\begin{align*}
-\theta_s-\theta_s\{\ell(D,X)-1\}&=-\theta_s\,\ell(D,X),\\
-\nu^2-2\nu^2\{\ell(D,X)-1\}&=-\nu^2\{2\ell(D,X)-1\},
\end{align*}
which is the centering in Table~\ref{tab:orth_scores_bounds_intro} and Proposition~\ref{prop:no_score_R2mu}(ii). For $\theta_s$ it coincides with the centering that \citet{BiasBounds} derive for estimated weights. The score for $\sigma_s^2$ is unchanged, and the two scale terms cancel in $\psi_r$ of \eqref{eq:psir_def}, see the proof of Proposition~\ref{prop:no_score_R2mu}.

\smallskip
\noindent\emph{Step 4.}
It remains to combine the four expansions into the bound endpoints.
Let $\mu^2\in(0,1/2)$. By (iii), $\sigma_s^2>0$ and $\nu_s^2>0$, and by Step 2, $\nu^2(\mu)<\infty$.
Since $\E_A[q_\mu(p,A)]=p$ and $f_X$ is convex, Jensen's inequality yields $\nu^2(\mu)=\E[\E_A\{f_X(q_\mu(p(X),A))\}]\ge\E[f_X(p(X))]=\nu_s^2$, as in Proposition~\ref{prop:qg_calibration_properties}(iii). The inequality is strict: $q_\mu(p,A)$ is nondegenerate for $\mu>0$, and $\partial_{pp}f_X(p)=2\ell(1,X)^2/(1-p)^3+2\ell(0,X)^2/p^3>0$ whenever $\ell(1,X)$ or $\ell(0,X)$ is nonzero, which holds with positive probability because $\nu_s^2>0$. Hence $r=\nu_s^2/\nu^2(\mu)\in(0,1)$, where
\[
C_D(r)=\sqrt{\frac{1-r}{r}},
\qquad
C_D'(r)=-\frac{1}{2r^2C_D(r)}
\]
are continuous. The endpoint
\[
\theta_\pm=\theta_s\pm|\rho|\,C_Y\,C_D\big(\nu_s^2/\nu^2(\mu)\big)\sqrt{\sigma_s^2\nu_s^2}
\]
is therefore a continuously differentiable function of $(\theta_s,\sigma_s^2,\nu_s^2,\nu^2(\mu))$, whose estimators are jointly asymptotically linear by Steps 1 to 3. The delta method yields the influence function
\begin{align*}
\psi_{\theta_\pm}&=\psi_{\theta_s}\pm|\rho|\,C_Y\big\{C_D(r)\,\psi_S+S\,C_D'(r)\,\psi_r\big\},\\
\psi_S&=\frac{1}{2S}\big(\nu_s^2\,\psi_{\sigma_s^2}+\sigma_s^2\,\psi_{\nu_s^2}\big),
\qquad
\psi_r=\frac{\psi_{\nu_s^2}}{\nu^2(\mu)}-\frac{\nu_s^2\,\psi_{\nu^2}}{\nu^2(\mu)^2},
\end{align*}
which is the score in Table~\ref{tab:orth_scores_bounds_intro}, with $\psi_r$ as in \eqref{eq:psir_def}.
By Step 3, each score is its known-share version plus a share term. Abbreviating $\ell(D,X)$ by $\ell$,
\[
\psi_{\theta_s}=\psi^\circ_{\theta_s}-\theta_s\{\ell-1\},
\qquad
\psi_{\nu_s^2}=\psi^\circ_{\nu_s^2}-2\nu_s^2\{\ell-1\},
\qquad
\psi_{\nu^2}=\psi^\circ_{\nu^2}-2\nu^2(\mu)\{\ell-1\},
\]
while $\psi_{\sigma_s^2}$ does not involve the share. Let $\psi^\circ_S$, $\psi^\circ_r$ and $\psi^\circ_{\theta_\pm}$ denote $\psi_S$, $\psi_r$ and $\psi_{\theta_\pm}$ computed from the known-share scores. Inserting into the influence function above and collecting terms yields
\begin{align*}
\psi_{\theta_\pm}
&=\psi^\circ_{\theta_s}-\theta_s\{\ell-1\}
\pm|\rho|\,C_Y\,C_D(r)\Big[\psi^\circ_S+\frac{\sigma_s^2}{2S}\big(-2\nu_s^2\{\ell-1\}\big)\Big]\\
&\quad\pm|\rho|\,C_Y\,S\,C_D'(r)\Big[\psi^\circ_r-\frac{2\nu_s^2\{\ell-1\}}{\nu^2(\mu)}+\frac{\nu_s^2}{\nu^2(\mu)^2}\,2\nu^2(\mu)\{\ell-1\}\Big]\\
&=\underbrace{\psi^\circ_{\theta_s}\pm|\rho|\,C_Y\big\{C_D(r)\,\psi^\circ_S+S\,C_D'(r)\,\psi^\circ_r\big\}}_{\text{known share}}\\
&\quad\underbrace{-\,\theta_s\{\ell-1\}\mp|\rho|\,C_Y\,C_D(r)\,S\{\ell-1\}}_{\text{estimated share}}\\
&=\psi^\circ_{\theta_\pm}-\theta_\pm\{\ell-1\}.
\end{align*}
The empirical second moment of the cross-fitted scores is consistent for $\E[\psi_{\theta_\pm}^2]=\Var\{\psi_{\theta_\pm}\}$ as in \citet[Theorem~3.2]{ChernozhukovEtAl2018DML}, because $\hat c$ and all plug-in moments are consistent and the gradient above is continuous at the true values.

If $\mu^2=0$, then $q_0(p,A)=p$, so $m_0=f_X$ and the signals $\Gamma_\nu(\cdot;0)$ and $\Gamma_{\nu_s^2}$ coincide. Hence $\hat\nu^2(0)=\hat\nu_s^2$, $\hat r=r=1$ and $C_D(1)=0$, so $\hat\theta_\pm=\hat\theta_s$ in every sample, with influence function $\psi_{\theta_s}$. In the table score, $C_D'(r)$ diverges as $r\to1$ while $\psi_r\equiv0$, which is why the bias part of $\psi_{\theta_\pm}$ is set to zero in this case.

\subsection{Further Details on Aggregate Sensitivity Parameters and Aggregation Weights}
\label{app:agg_scores}

The stacking construction of Section~\ref{subsec:agg-effects} defines the aggregate parameters and sensitivity inputs through the mixture law of $(\Del Y_K,D_K,X,K)$.
In a DiD application, however, the data consist of units, and a unit can enter several cells.

As in the setup of Section~\ref{sec:did}, the data are $n$ i.i.d.\ units with 
$$O_i=(Y_{i1},\dots,Y_{iT},X_i,G_i).$$
Unit $i$ belongs to every cell $k$ with $I_{ik}=1$, see \eqref{eq:cell_eligibility}, and contributes the observation $W_{ik}:=(\Del Y_{ik},D_{ik},X_i)$ to each of these cells.
Inference for the aggregated bound endpoints therefore uses influence functions defined on the data of a unit.
A never-treated unit belongs to every cell, and a unit of cohort $\g$ belongs to every cell of that cohort. With not-yet-treated controls, a unit of cohort $\g'$ also belongs, as a control, to every cell $k=(\g,t_0,t_1,\text{nyt})$ with $\max(\g,t_1)<\g'$.
Cell membership depends only on the cohort, $I_k=\1(G\in\mathcal G_k)$, where $\mathcal G_k$ collects cohort $\g$ and the cohorts of the admissible controls of cell $k$ in \eqref{eq:cell_eligibility}.
With the population cohort shares $\varpi_\g:=\Pp(G=\g)$, the probability that a unit belongs to cell $k$ is $\pi_k:=\Pp(I_k=1)=\sum_{\g\in\mathcal G_k}\varpi_\g$.
Write $n_k:=\sum_{i=1}^nI_{ik}$ for the number of units in cell~$k$, and $\mathcal L_k$ for the law of $(\Del Y_k,D_k,X,A_k)$ given $I_k=1$, so that $\E_k$ is the expectation under $\mathcal L_k$.
\subsubsection{Aggregated confounding elements.}
By \eqref{eq:ovb_identity_k}, each cellwise bias is the product of the cellwise confounding strengths and the identified cellwise scale,
\[
\theta_k-\theta_{s,k}=\rho_k\,C_{Y,k}\,C_D(r_k)\,S_k,
\]
with $C_{Y,k}:=(R^2_{Y-g_s\sim g-g_s,k})^{1/2}$, $r_k:=R^2_{\alpha\sim\alpha_s,k}$, $C_D(r_k):=\sqrt{\frac{1-r_k}{r_k}}$ and $S_k=\sigma_{s,k}\,\nu_{s,k}$.
By \eqref{eq:theta_agg_def}, the aggregate targets are weighted averages of the cellwise targets. The aggregate bias is therefore the weighted average of the cellwise biases, and it decomposes into aggregate elements of the same general form. With all sums over $k\in\mathcal K$,
\begin{align}
\theta_{\mathrm{agg}}-\theta_{\mathrm{agg},s}
&=\sum_kw_k\,\rho_k\,C_{Y,k}\,C_D(r_k)\,S_k
\label{eq:agg_bias_weighted}\\
&=\underbrace{\frac{\sum_kw_k\,\rho_k\,C_{Y,k}\,C_D(r_k)\,S_k}{C_{Y,\mathrm{agg}}\,C_D(r_{\mathrm{agg}})\,S_{\mathrm{agg}}}}_{=:\,\rho_{\mathrm{agg}}}
\cdot
\Bigg(\underbrace{\frac{\sum_kw_k\,\sigma_{s,k}^2\,R^2_{Y-g_s\sim g-g_s,k}}{\sum_kw_k\,\sigma_{s,k}^2}}_{=:\,R^2_{Y-g_s\sim g-g_s,\mathrm{agg}}}\Bigg)^{1/2}
\notag\\
&\qquad\cdot
C_D\Bigg(\underbrace{\frac{\sum_kw_k\,\nu_{s,k}^2}{\sum_kw_k\,\nu_{s,k}^2/R^2_{\alpha\sim\alpha_s,k}}}_{=:\,r_{\mathrm{agg}}\,=\,R^2_{\alpha\sim\alpha_s,\mathrm{agg}}}\Bigg)
\cdot
\underbrace{\Big(\sum_kw_k\,\sigma_{s,k}^2\Big)^{1/2}\Big(\sum_kw_k\,\nu_{s,k}^2\Big)^{1/2}}_{=:\,S_{\mathrm{agg}}\,=\,\sigma_{\mathrm{agg},s}\,\nu_{\mathrm{agg},s}}
\label{eq:rho_agg_cellwise}\\
&=\rho_{\mathrm{agg}}\,C_{Y,\mathrm{agg}}\,C_D(r_{\mathrm{agg}})\,S_{\mathrm{agg}},
\label{eq:agg_bias_general}
\end{align}
where $C_{Y,\mathrm{agg}}:=(R^2_{Y-g_s\sim g-g_s,\mathrm{agg}})^{1/2}$. We assume $C_{Y,\mathrm{agg}}>0$, $C_D(r_{\mathrm{agg}})>0$ and $S_{\mathrm{agg}}>0$. If any of them is zero, we set $\rho_{\mathrm{agg}}:=0$.
The denominators $\sum_kw_k\,\sigma_{s,k}^2$ of $R^2_{Y-g_s\sim g-g_s,\mathrm{agg}}$ and $\sum_kw_k\,\nu_{s,k}^2/R^2_{\alpha\sim\alpha_s,k}$ of $r_{\mathrm{agg}}$ vanish only if every term of \eqref{eq:agg_bias_weighted} with $w_k>0$ vanishes.
The aggregate scales $\sigma_{\mathrm{agg},s}^2$ and $\nu_{\mathrm{agg},s}^2$ are those of \eqref{eq:agg_second_moments}. The outcome-side strength is the arithmetic mean of \eqref{eq:RY_agg} with weights proportional to $w_k\sigma_{s,k}^2$, and the treatment-side strength the harmonic mean of \eqref{eq:Ralpha_agg} with weights proportional to $w_k\nu_{s,k}^2$, so that $r_{\mathrm{agg}}=\nu_{\mathrm{agg},s}^2/\nu_{\mathrm{agg}}^2$ with $\nu_{\mathrm{agg}}^2:=\sum_kw_k\nu_k^2$.
Further, it holds
\begin{align}\label{corr_bound_agg}
|\rho_{\mathrm{agg}}|&=\left|\frac{\sum_kw_k\,\rho_k\,C_{Y,k}\,C_D(r_k)\,S_k}{C_{Y,\mathrm{agg}}\,C_D(r_{\mathrm{agg}})\,S_{\mathrm{agg}}}\right|\notag \\
    & \ \le \max_{k:\,w_k>0}|\rho_k| \frac{\sum_kw_k\,C_{Y,k}\,C_D(r_k)\,S_k}{C_{Y,\mathrm{agg}}\,C_D(r_{\mathrm{agg}})\,S_{\mathrm{agg}}}\notag \\
    & \ = \max_{k:\,w_k>0}|\rho_k| \sqrt{\frac{(\sum_kw_k\,C_{Y,k}\,C_D(r_k)\,S_k)^2}{(\sum_kw_k\,C_{Y,k}^2\sigma_{s,k}^2)(\sum_kw_k C_D(r_k)^2\nu_{s,k}^2)}} \notag \\
    & \ \le \max_{k:\,w_k>0}|\rho_k| \le 1
\end{align}
by Cauchy-Schwarz inequality using $w_k\ge0$, the definitions in \eqref{eq:rho_agg_cellwise} and $S_k=\sigma_{s,k}\nu_{s,k}$ for $C_{Y,\mathrm{agg}}\,C_D(r_{\mathrm{agg}})\,S_{\mathrm{agg}}> 0$. Hence, $|\rho_{\mathrm{agg}}|$ is bounded by cellwise correlations.

\subsubsection{Aggregation weights.} \label{app:aggregation_weights}
As noted in Section~\ref{subsec:agg-effects}, the weights may depend on the population shares of the cohorts, as in the aggregations of \citet{CALLAWAY2021200}.
The condition of Proposition~\ref{prop:agg_inference} on the weights is that $w_k=h_k(\varpi)$ with $h_k$ continuously differentiable at the vector $\varpi:=(\varpi_\g)_{\g\in\{2,\dots,T,\infty\}}$ of the cohort shares $\varpi_\g=\Pp(G=\g)$, see Assumption~\ref{ass:agg_inference}\ref{ass:agg_inference_weights}.
The weights are estimated by $\hat w_k:=h_k(\hat\varpi)$ with the sample cohort shares $\hat\varpi_\g:=n^{-1}\sum_{i=1}^n\1(G_i=\g)$, and their estimation enters the scores of the aggregates through the weight scores below.
Most aggregations of \citet{CALLAWAY2021200} use weights of the form
\begin{equation}
w_k=\frac{\varpi_{\g_k}\zeta_k}{\sum_{j\in\mathcal K}\varpi_{\g_j}\zeta_j},
\label{eq:agg_weights_form}
\end{equation}
with known constants $\zeta_k\ge0$,
where $\g_k$ denotes the cohort of cell $k$.
The constant $\zeta_k$ is zero for the cells outside the aggregate.
The right-hand side of~\eqref{eq:agg_weights_form} is continuously differentiable in $\varpi$ wherever its denominator is positive, so these weights satisfy the condition of Proposition~\ref{prop:agg_inference}.
Table~\ref{tab:agg_weights_cs} lists $\zeta_k$ and $w_k$ for six aggregations of \citet{CALLAWAY2021200} in our notation.
In the first four rows, $\zeta_k=1$ on the cells of the aggregate, and the weight of a cell is proportional to the share of its cohort.
An event-study horizon and a calendar period contain one cell per cohort, so that $w_k$ is the share of cohort $\g_k$ among the cohorts of the aggregate.
A group aggregation averages the cells of a single cohort, and $w_k=\zeta_k/\sum_j\zeta_j$ does not depend on $\varpi$.
The overall average of the cohort averages sets $\zeta_k=1/(T-\g_k+1)$, so that each cohort enters with its share among the treated cohorts, split equally over its post-treatment cells.
Averages of such aggregates, such as the mean over event-study horizons in the last row, do not have the form~\eqref{eq:agg_weights_form}, because the normalization differs across horizons.
Their weights are still continuously differentiable functions of $\varpi$, and Proposition~\ref{prop:agg_inference} covers them as well.

\begin{table}[t]
\caption{Aggregations of \citet{CALLAWAY2021200} as weights of the form~\eqref{eq:agg_weights_form}, for a cell $k=(\g,t_0,t_1,c)$.}
\centering
\small
\setlength{\tabcolsep}{6pt}
\renewcommand{\arraystretch}{1.6}
\begin{tabular}{p{0.27\linewidth} p{0.17\linewidth} p{0.13\linewidth} p{0.31\linewidth}}
\toprule
Aggregate & Cells with $\zeta_k>0$ & $\zeta_k$ & Weight $w_k$ \\
\midrule
Event-study horizon $e\ge0$ & $t_1-\g=e$ & $1$ & $\Pp(G=\g\mid G\le T-e)$ \\
Calendar period $\tilde t$ & $t_1=\tilde t\ge\g$ & $1$ & $\Pp(G=\g\mid G\le\tilde t)$ \\
Group aggregation, cohort $\tilde\g$ & $\g=\tilde\g\le t_1$ & $1$ & $1/(T-\tilde\g+1)$ \\
Simple overall average & $t_1\ge\g$ & $1$ & $\varpi_\g\big/\sum_{\g'=2}^{T}(T-\g'+1)\varpi_{\g'}$ \\
Overall average of the cohort averages & $t_1\ge\g$ & $1/(T-\g+1)$ & $\Pp(G=\g\mid G\le T)/(T-\g+1)$ \\
Mean over the horizons $e=0,\dots,T-2$ & $t_1\ge\g$ & none & $\Pp(G=\g\mid G\le T-e)/(T-1)$ with $e=t_1-\g$ \\
\bottomrule
\end{tabular}
\begin{tablenotes}
Each aggregate contains one cell for each pair $(\g,t_1)$ in the second column, with one rule for the base period $t_0$ and one control group $c$.
As in \citet[Section~3]{CALLAWAY2021200}, never-treated units exist, so that every pair with $2\le\g\le t_1\le T$ has a cell.
For $e<0$, the event-study row with $\zeta_k=1$ averages the pre-treatment cells at horizon $e$.
The weights in the last row are not of the form~\eqref{eq:agg_weights_form}.
\end{tablenotes}
\label{tab:agg_weights_cs}
\end{table}

\smallskip
\noindent\emph{Weight scores.}
Let $\vartheta_{\mathrm{agg}}:=\sum_kw_k\vartheta_k$ be an additive aggregate of cellwise parameters $\vartheta_k$, such as $\theta_{\mathrm{agg},s}$, $\sigma_{\mathrm{agg},s}^2$ or $B_{\mathrm{agg}}=\sum_kw_kB_k$. Its estimation error splits into three parts,
\[
\begin{aligned}
\sum_{k\in\mathcal K}\hat w_k\hat\vartheta_k-\sum_{k\in\mathcal K}w_k\vartheta_k
&=\sum_{k\in\mathcal K}w_k(\hat\vartheta_k-\vartheta_k)
+\sum_{k\in\mathcal K}\vartheta_k(\hat w_k-w_k)\\
&\quad+\sum_{k\in\mathcal K}(\hat w_k-w_k)(\hat\vartheta_k-\vartheta_k).
\end{aligned}
\]
The first sum of the right hand side yields the cell terms of the scores in Table~\ref{tab:orth_scores_bounds_agg}. The third sum is a product of two terms of order $n^{-1/2}$ and is negligible. The second sum is the contribution of the estimated weights, and it requires an expansion of $\hat w_k-w_k$ over units.
The sample shares are averages of the cohort indicators,
\[
\hat\varpi_\g-\varpi_\g=\frac1n\sum_{i=1}^n\big\{\1(G_i=\g)-\varpi_\g\big\},
\]
and a first-order Taylor expansion of $h_k$ at $\varpi$ yields
\[
\begin{aligned}
\hat w_k-w_k=h_k(\hat\varpi)-h_k(\varpi)
&=\sum_\g\frac{\partial h_k}{\partial\varpi_\g}(\varpi)\,(\hat\varpi_\g-\varpi_\g)+o_p(n^{-1/2})\\
&=\frac1n\sum_{i=1}^n\xi_k(G_i)+o_p(n^{-1/2}),
\end{aligned}
\]
with the weight scores
\begin{equation}
\xi_k(G):=\sum_{\g}\frac{\partial h_k}{\partial\varpi_\g}(\varpi)\,\big\{\1(G=\g)-\varpi_\g\big\}.
\label{eq:agg_weight_score}
\end{equation}
Step 3 of the proof of Proposition~\ref{prop:agg_inference} in Appendix \ref{app:prop:agg_inference} states this expansion with its conditions.
The weight score $\xi_k$ is the influence function of $\hat w_k$. It depends on a unit only through its cohort $G$, it is bounded because the cohort indicators are bounded, and it has mean zero because $\Pp(G=\g)=\varpi_\g$. If the weights sum to one for every $\varpi$, as in \eqref{eq:agg_weights_form}, their derivatives sum to zero over $k$, and hence $\sum_k\xi_k\equiv0$.
Inserting the expansion into the second sum of the decomposition yields $n^{-1}\sum_i\sum_k\vartheta_k\xi_k(G_i)$, so the estimated weights add $\sum_k\vartheta_k\xi_k(G_i)$ to the score of unit~$i$.

Let $\varpi_{\mathrm{agg}}:=\sum_{j\in\mathcal K}\varpi_{\g_j}\zeta_j$ denote the denominator in \eqref{eq:agg_weights_form}, so that $h_k(\varpi)=\varpi_{\g_k}\zeta_k/\varpi_{\mathrm{agg}}$. For an event-study horizon, $\varpi_{\mathrm{agg}}$ is the share of the units in the cohorts of the aggregate.
The numerator of $h_k$ depends only on the share of the cohort of cell $k$, and the denominator on the shares of all cohorts of the aggregate:
\[
\frac{\partial(\varpi_{\g_k}\zeta_k)}{\partial\varpi_\g}=\zeta_k\1(\g=\g_k),
\qquad
\frac{\partial\varpi_{\mathrm{agg}}}{\partial\varpi_\g}=\sum_{j\in\mathcal K}\zeta_j\1(\g=\g_j).
\]
The quotient rule, together with $\varpi_{\g_k}\zeta_k/\varpi_{\mathrm{agg}}=w_k$, yields
\[
\begin{aligned}
\frac{\partial h_k}{\partial\varpi_\g}(\varpi)
&=\frac{\zeta_k\1(\g_k=\g)}{\varpi_{\mathrm{agg}}}-\frac{\varpi_{\g_k}\zeta_k}{\varpi_{\mathrm{agg}}^2}\sum_{j\in\mathcal K}\zeta_j\1(\g_j=\g)\\
&=\frac{\zeta_k\1(\g_k=\g)-w_k\sum_{j\in\mathcal K}\zeta_j\1(\g_j=\g)}{\varpi_{\mathrm{agg}}}.
\end{aligned}
\]
In \eqref{eq:agg_weight_score}, the indicator $\1(\g_k=\g)$ selects the cohort of cell $k$ from the sum over $\g$, that is $\sum_\g\1(\g_k=\g)\{\1(G=\g)-\varpi_\g\}=\1(G=\g_k)-\varpi_{\g_k}$, and likewise for each $j$. Hence
\[
\xi_k(G)=\frac{\zeta_k\{\1(G=\g_k)-\varpi_{\g_k}\}-w_k\sum_{j\in\mathcal K}\zeta_j\{\1(G=\g_j)-\varpi_{\g_j}\}}{\varpi_{\mathrm{agg}}}.
\]
The first term is the effect of the share of cohort $\g_k$ on the numerator of $\hat w_k$. The second is the effect through the normalization, which applies to every cell of the aggregate.
Multiplying $\xi_k$ by $\vartheta_k$ and summing over $k$ yields
\begin{align}
\sum_{k\in\mathcal K}\vartheta_k\,\xi_k(G)
&=\frac{1}{\varpi_{\mathrm{agg}}}\sum_{k\in\mathcal K}\zeta_k\vartheta_k\{\1(G=\g_k)-\varpi_{\g_k}\}\notag\\
&\quad-\frac{\vartheta_{\mathrm{agg}}}{\varpi_{\mathrm{agg}}}\sum_{j\in\mathcal K}\zeta_j\{\1(G=\g_j)-\varpi_{\g_j}\}\notag\\
&=\frac{1}{\varpi_{\mathrm{agg}}}\sum_{k\in\mathcal K}\zeta_k\big(\vartheta_k-\vartheta_{\mathrm{agg}}\big)\{\1(G=\g_k)-\varpi_{\g_k}\}.
\label{eq:agg_weight_term_additive}
\end{align}
The first equality uses $\sum_kw_k\vartheta_k=\vartheta_{\mathrm{agg}}$ for the coefficient of the second sum. The second equality renames the index of the second sum from $j$ to $k$ and combines the two sums.
The centering terms $-\varpi_{\g_k}$ do not contribute to \eqref{eq:agg_weight_term_additive}: since $\zeta_k\varpi_{\g_k}/\varpi_{\mathrm{agg}}=w_k$, they sum to $-\sum_kw_k(\vartheta_k-\vartheta_{\mathrm{agg}})=0$. Hence
\[
\sum_{k\in\mathcal K}\vartheta_k\,\xi_k(G)=\frac{1}{\varpi_{\mathrm{agg}}}\sum_{k\in\mathcal K}\zeta_k\big(\vartheta_k-\vartheta_{\mathrm{agg}}\big)\1(G=\g_k).
\]
For a unit of cohort $\g$, the term equals $\sum_{k:\g_k=\g}\zeta_k(\vartheta_k-\vartheta_{\mathrm{agg}})/\varpi_{\mathrm{agg}}$. It is zero for a unit whose cohort has no cell in $\mathcal K$, such as a never-treated unit. For an event-study horizon, with one cell per cohort and $\zeta_k=1$, it equals $(\vartheta_k-\vartheta_{\mathrm{agg}})/\varpi_{\mathrm{agg}}$ for a unit of cohort $\g_k$.
The term vanishes in two cases. In a group aggregation, all cells belong to one cohort $\g$, so $\1(G=\g_j)-\varpi_{\g_j}=\1(G=\g)-\varpi_\g$ for every $j$ and $w_k=\zeta_k/\sum_j\zeta_j$. The two terms of $\xi_k$ then cancel, and $\xi_k\equiv0$, in line with weights that do not depend on $\varpi$. If the cellwise parameters are equal across the cells of the aggregate, then $\vartheta_k=\vartheta_{\mathrm{agg}}$ for every $k$, and every summand of \eqref{eq:agg_weight_term_additive} is zero.

\subsection{Inference for Aggregated Bound Endpoints}
\label{app:prop:agg_inference}
This section presents the regularity assumptions and the proof of Proposition~\ref{prop:agg_inference}, and the confidence intervals for the aggregated bound endpoints that it implies. We first introduce some notation and discuss the challenges that arise in constructing valid confidence intervals for aggregated targets due to dependence across cells.

The aggregate targets, sensitivity inputs and bound endpoints depend on the population only through the laws $\mathcal L_k$ of $(\Del Y_k,D_k,X,A_k)$ given $I_k=1$ and through the cohort shares $\varpi$, see Section~\ref{subsec:agg-effects}.
The joint distribution of the observations of a unit across cells therefore enters only the variance of the aggregate estimators.
Each aggregate score derived below has the form
\begin{equation}
\psi(O)=\sum_{k\in\mathcal K}\frac{I_k}{\pi_k}\,\psi_k(W_k)+\psi_G(G),
\qquad
\psi_G(G):=\sum_{k\in\mathcal K}c_k\,\xi_k(G),
\label{eq:agg_if_form}
\end{equation}
where each $\psi_k$ is a linear combination of the cellwise scores of cell~$k$ with constant coefficients and has mean zero under $\mathcal L_k$, the $c_k$ are constants, and $\xi_k$ is the weight score in equation~\eqref{eq:agg_weight_score}.
The term $\psi_G$ collects the contributions of the estimated weights and has mean zero.
The second moment of the score in equation~\eqref{eq:agg_if_form} is
\begin{equation}
\begin{aligned}
\E[\psi(O)^2]={}&\sum_{k\in\mathcal K}\frac{\E_k[\psi_k^2]}{\pi_k}+\E[\psi_G(G)^2]\\
&+\sum_{k\neq j}\frac{\E[I_kI_j\,\psi_k(W_k)\psi_j(W_j)]}{\pi_k\pi_j}+2\sum_{k\in\mathcal K}\frac{\E[I_k\,\psi_k(W_k)\,\psi_G(G)]}{\pi_k},
\end{aligned}
\label{eq:agg_var_expansion}
\end{equation}
where the first term uses $I_k^2=I_k$ and $\E[I_k\psi_k^2]=\pi_k\E_k[\psi_k^2]$.
The first two terms depend only on $(\mathcal L_k)_{k\in\mathcal K}$ and $\varpi$, because $\psi_G$ is a function of the cohort alone.
The third term involves the joint distribution of the observations of a unit across cells, which the cellwise laws do not determine.
The fourth term involves the joint law of $W_k$ and $G$ within cell $k$, which $\mathcal L_k$ determines when $G$ is a function of $D_k$ within the cell, as with never-treated controls.

The running example \eqref{eq:panel} illustrates the third term.
Let the loadings be common across units, $L_{it}=L_t$, and let the errors $\varepsilon_{it}$ be i.i.d.\ over $t$ with variance $\sigma_\varepsilon^2$ and independent of $(X_i,A_i,G_i)$.
Consider a never-treated unit $i$ that belongs to the two cells $k=(\g,t_0,t_1,c)$ and $j=(\g',t_0',t_1',c)$.
The unit effect $\alpha_i$ cancels in both differences, and
\[
\begin{aligned}
\Del Y_{ik}={}&\lambda_{t_1}-\lambda_{t_0}+f_{t_1}(X_i)-f_{t_0}(X_i)\\
&+(L_{t_1}-L_{t_0})A_i+\varepsilon_{it_1}-\varepsilon_{it_0},
\end{aligned}
\]
so that
\begin{equation}
\begin{aligned}
&\mathrm{Cov}\big(\Del Y_{ik},\Del Y_{ij}\mid X_i,G_i\big)\\
&\quad=(L_{t_1}-L_{t_0})(L_{t_1'}-L_{t_0'})\,\Var(A_i\mid X_i,G_i)\\
&\qquad+\sigma_\varepsilon^2\big\{\1(t_1=t_1')-\1(t_1=t_0')-\1(t_0=t_1')+\1(t_0=t_0')\big\}.
\end{aligned}
\label{eq:agg_cross_cell_cov}
\end{equation}
Given $(X_i,G_i)$, the residuals $\Del Y_{ik}-g_{s,k}$ and $\Del Y_{ij}-g_{s,j}$ have this covariance, which therefore enters $\E[I_kI_j\,\psi_k\psi_j]$.
In the scores for $\theta_{s,k}$ and $\theta_{s,j}$, the covariance is multiplied by $\alpha_{s,k}\alpha_{s,j}$, which is positive when the unit is treated in both comparisons or a control in both, so that the conditional-covariance part of the contribution of such a unit has the sign of the covariance in \eqref{eq:agg_cross_cell_cov}. The remaining part, the product of the conditional means of the two scores given $(X_i,G_i)$, has no fixed sign.
The first term of this covariance arises because the same omitted confounder $A_i$ enters every cell of the unit. This dependence leaves the bound unchanged, see the discussion after equation~\eqref{eq:endp_agg}, and it enters the variance through the third term of equation~\eqref{eq:agg_var_expansion}.
The second term is positive when the two differences share their base or their evaluation period, and negative when the evaluation period of one is the base period of the other.
For adjacent differences, such as the first post-treatment cells $(\g,t_0,t_1)=(2,1,2)$ and $(3,2,3)$, which enter the same event-study horizon and have $t_1=t_0'$, it equals $-\sigma_\varepsilon^2$.
For differences with a common base period, such as the cells $(2,1,3)$ and $(2,1,4)$ of one cohort with $t_0=t_0'$, it equals $\sigma_\varepsilon^2$.\footnote{With loadings $L_{it}$ that vary across units, as in the design of Section~\ref{sec:mc_sim}, the first term becomes $\mathrm{Cov}\big((L_{it_1}-L_{it_0})A_i,(L_{it_1'}-L_{it_0'})A_i\mid X_i,G_i\big)$, and the second term is unchanged.}
The aggregate scores below are therefore functions of the data $O_i$ of a unit.

For cell $k$, let $\psi_{\theta_{s,k}}$, $\psi_{\sigma_{s,k}^2}$, $\psi_{\nu_{s,k}^2}$, $\psi_{S_k}$ and $\psi_{\nu_k^2}(\cdot;\mu_k)$ be the scores of Table~\ref{tab:orth_scores_bounds_intro} and Proposition~\ref{prop:no_score_R2mu}(ii) applied to cell~$k$, including the centering terms for the estimated normalizing share of $\ell_k$, and let $\psi_{r_k}$ be the ratio score \eqref{eq:psir_def} for cell~$k$.
Each cellwise score contributes $(I_{ik}/\pi_k)\,\psi(W_{ik})$ to the aggregate score of unit $i$, multiplied by its coefficient in the aggregate, which is $w_k$ for the additive aggregates, and summed over the cells.
The estimated weights add $\xi_k(G_i)$ times the derivative of the aggregate in $w_k$, which is the cellwise moment for the additive aggregates.
The resulting scores are listed in Table \ref{tab:orth_scores_bounds_agg}. Each of them has the form of the score in Equation \eqref{eq:agg_if_form}. For $\psi_{\theta_{\mathrm{agg},s}}$, for instance, $\psi_k=w_k\psi_{\theta_{s,k}}$ and $c_k=\theta_{s,k}$, and for the bias score $\psi_b$, $\psi_k=\sum_{\vartheta_k}(\partial b/\partial\vartheta_k)\,\psi_{\vartheta_k}$ for $k\notin\mathcal K_0$, $\psi_k=0$ for $k\in\mathcal K_0$, and $c_k=\partial b/\partial w_k$. Further details are provided below.

\subsubsection{Bias functions.}
To present the regularity conditions for Proposition~\ref{prop:agg_inference} in Assumption \ref{ass:agg_inference}, we introduce a bias function $b$ in terms of which the endpoints of the aggregated bounds can be expressed. Specifically, 
these endpoints take the form
\begin{equation}
\theta_{\mathrm{agg},\pm}=\theta_{\mathrm{agg},s}\pm b(M,w),
\qquad
\theta_{\mathrm{agg},s}=\sum_{k\in\mathcal K}w_k\,\theta_{s,k},
\label{eq:agg_endpoints_general}
\end{equation}
where $M:=(\theta_{s,k},\sigma_{s,k}^2,\nu_{s,k}^2,\nu_k^2)_{k\in\mathcal K}$ 
collect the cellwise moments
and $w:=(w_k)_{k\in\mathcal K}$. Further, we write $\mathcal K_w:=\{k:w_k>0\}$.
The bias function $b\ge0$ is a known function of $(M,w)$ that depends on the sensitivity inputs fixed by the analyst.
The inputs can set the bias of some cells to zero. 
We collect these cells in $\mathcal K_0\subseteq\mathcal K_w$ and define $b$ such that it does not depend on the moments of the cells in $\mathcal K_0$.
The estimated endpoints are $\hat\theta_{\mathrm{agg},\pm}:=\sum_{k\in\mathcal K}\hat w_k\hat\theta_{s,k}\pm b(\hat M,\hat w)$, where $\hat M$ collects the estimators of Theorem~\ref{thm:dml_calibrated_bounds_intro} applied to each cell and $\hat w$ the estimated weights of \eqref{eq:agg_weights_form}.
We derive the inference result for every bias function that is continuously differentiable near $(M,w)$, see Assumption~\ref{ass:agg_inference}\ref{ass:agg_inference_smooth}.

\subsubsection{Cellwise and aggregate inputs.}

The analyst either bounds each cell separately or bounds the aggregate confounding elements directly. With cellwise inputs $(\rho_k,R^2_{Y-g_s\sim g-g_s,k},\mu_k^2)_{k\in\mathcal K}$, the treatment side is calibrated through $\nu_k^2=\nu_k^2(\mu_k):=\E_k[\alpha_k(\mu_k)^2]$ and $r_k:=R^2_{\alpha\sim\alpha_s,k}=\nu_{s,k}^2/\nu_k^2(\mu_k)$. Inserting the inputs into the cellwise biases of \eqref{eq:agg_bias_weighted} yields the bias function $b^{(2)}_{\mathrm{agg}}(M,w):=|\sum_{k\in\mathcal K}w_kB_k|$ with the cellwise bias terms $B_k$ of \eqref{eq:endp_agg_cellwise}. 
Let $\mathcal K_0$ collect the cells $k\in\mathcal K_w$ with $\mu_k^2=0$ or $\rho_kR^2_{Y-g_s\sim g-g_s,k}=0$. Their bias terms vanish in every sample, since $\hat r_k=1$ if $\mu_k^2=0$, and we set $B_k:=0$ for these cells. 
The treatment side is calibrated cell by cell through $(\mu_k^2)_{k\in\mathcal K}$, for instance with a common value $\mu_k^2=\mu^2$. Then, $r_{\mathrm{agg}}$ and $S_{\mathrm{agg}}$ are aggregates of \eqref{eq:rho_agg_cellwise}, and \eqref{eq:agg_bias_general} gives $b^{(1)}_{\mathrm{agg}}(M,w):=|\rho_{\mathrm{agg}}|\,C_{Y,\mathrm{agg}}\,C_D(r_{\mathrm{agg}})\,S_{\mathrm{agg}}$, where $S_{\mathrm{agg}}$ and $r_{\mathrm{agg}}$ are functions of $(M,w)$. This aggregated bound is given in \eqref{eq:endp_agg}. With aggregate inputs, the analyst fixes $|\rho_{\mathrm{agg}}|$ and $R^2_{Y-g_s\sim g-g_s,\mathrm{agg}}$ directly.
 
If $\mu_k^2=0$ for every $k\in\mathcal K_w$, then $r_{\mathrm{agg}}=\hat r_{\mathrm{agg}}=1$ and $b^{(1)}_{\mathrm{agg}}$ vanishes in every sample. In this case, we set $\mathcal K_0:=\mathcal K_w$ and $b^{(1)}_{\mathrm{agg}}:=0$, and otherwise $\mathcal K_0:=\emptyset$. Unlike $b^{(2)}_{\mathrm{agg}}$, the bias function does not involve a signed sum, so the cellwise biases cannot cancel out, and it depends on the cells only through the weighted sums $\sigma_{\mathrm{agg},s}^2$, $\nu_{\mathrm{agg},s}^2$ and $\nu_{\mathrm{agg}}^2$. The two bias functions coincide when the aggregate inputs are set to the values implied by the cellwise inputs. Even then their scores differ, because the implied values of $\rho_{\mathrm{agg}}$ and $R^2_{Y-g_s\sim g-g_s,\mathrm{agg}}$ depend on the cellwise scales through \eqref{eq:rho_agg_cellwise} and \eqref{eq:RY_agg} and therefore vary with their estimates, whereas $b^{(1)}_{\mathrm{agg}}$ holds the aggregate inputs fixed.

\begin{table}[t]
\caption{Neyman-orthogonal scores for the aggregated calibrated bias bounds, as functions of the data $O_i$ of unit $i$.}
\centering
\small
\setlength{\tabcolsep}{6pt}
\renewcommand{\arraystretch}{1.6}
\begin{tabular}{p{0.24\linewidth} p{0.66\linewidth}}
\toprule
Aggregated object & Neyman-orthogonal score $\psi(\cdot)$ with $\E[\psi]=0$ \\
\midrule
Weight $w_k=h_k(\varpi)$
&
$\xi_k(G_i)$ from \eqref{eq:agg_weight_score}, with the explicit form below it for weights of the form \eqref{eq:agg_weights_form}. For fixed weights, $\xi_k\equiv0$.
\\[3pt]
Short target $\theta_{\mathrm{agg},s}$
&
$\psi_{\theta_{\mathrm{agg},s}}(O_i):=\displaystyle\sum_{k\in\mathcal K}\Big\{w_k\,\frac{I_{ik}}{\pi_k}\,\psi_{\theta_{s,k}}(W_{ik})+\xi_k(G_i)\,\theta_{s,k}\Big\}$.
\\[3pt]
Residual scale $\sigma_{\mathrm{agg},s}^2$
&
$\psi_{\sigma_{\mathrm{agg},s}^2}(O_i):=\displaystyle\sum_{k\in\mathcal K}\Big\{w_k\,\frac{I_{ik}}{\pi_k}\,\psi_{\sigma_{s,k}^2}(W_{ik})+\xi_k(G_i)\,\sigma_{s,k}^2\Big\}$.
\\[3pt]
Representer scale $\nu_{\mathrm{agg},s}^2$
&
$\psi_{\nu_{\mathrm{agg},s}^2}(O_i):=\displaystyle\sum_{k\in\mathcal K}\Big\{w_k\,\frac{I_{ik}}{\pi_k}\,\psi_{\nu_{s,k}^2}(W_{ik})+\xi_k(G_i)\,\nu_{s,k}^2\Big\}$.
\\[3pt]
Calibrated scale $\nu_{\mathrm{agg}}^2=\sum_kw_k\nu_k^2(\mu_k)$
&
$\psi_{\nu_{\mathrm{agg}}^2}(O_i;\mu):=\displaystyle\sum_{k\in\mathcal K}\Big\{w_k\,\frac{I_{ik}}{\pi_k}\,\psi_{\nu_k^2}(W_{ik};\mu_k)+\xi_k(G_i)\,\nu_k^2(\mu_k)\Big\}$.
\\[3pt]
Sensitivity $r_{\mathrm{agg}}=\nu_{\mathrm{agg},s}^2/\nu_{\mathrm{agg}}^2$
&
$\psi_{r_{\mathrm{agg}}}(O_i;\mu):=\dfrac{1}{\nu_{\mathrm{agg}}^2}\,\psi_{\nu_{\mathrm{agg},s}^2}(O_i)-\dfrac{\nu_{\mathrm{agg},s}^2}{(\nu_{\mathrm{agg}}^2)^2}\,\psi_{\nu_{\mathrm{agg}}^2}(O_i;\mu)$.
\\[3pt]
Product scale $S_{\mathrm{agg}}=\sqrt{\sigma_{\mathrm{agg},s}^2\,\nu_{\mathrm{agg},s}^2}$
&
$\psi_{S_{\mathrm{agg}}}(O_i):=\dfrac{1}{2S_{\mathrm{agg}}}\Big\{\nu_{\mathrm{agg},s}^2\,\psi_{\sigma_{\mathrm{agg},s}^2}(O_i)+\sigma_{\mathrm{agg},s}^2\,\psi_{\nu_{\mathrm{agg},s}^2}(O_i)\Big\}$.
\\[3pt]
Bound endpoints $\theta_{\mathrm{agg},\pm}$, general form \eqref{eq:agg_endpoints_general}
&
$\psi_{\theta_{\mathrm{agg},\pm}}(O_i):=\psi_{\theta_{\mathrm{agg},s}}(O_i)\pm\psi_b(O_i)$, with bias score
\\
& $\psi_b(O_i):=\displaystyle\sum_{k\in\mathcal K_w\setminus\mathcal K_0}\sum_{\vartheta_k}\frac{\partial b}{\partial \vartheta_k}\,\frac{I_{ik}}{\pi_k}\,\psi_{\vartheta_k}(W_{ik})+\sum_{k\in\mathcal K}\frac{\partial b}{\partial w_k}\,\xi_k(G_i)$,
\\
& where the inner sum is over $\vartheta_k\in\{\theta_{s,k},\sigma_{s,k}^2,\nu_{s,k}^2,\nu_k^2\}$, and the derivatives are evaluated at $(M,w)$.
\\[3pt]
Bias score, cellwise inputs~\eqref{eq:endp_agg_cellwise}
&
$\psi_{b^{(2)}_{\mathrm{agg}}}(O_i)=\operatorname{sgn}(B_{\mathrm{agg}})\displaystyle\Big\{\sum_{k\in\mathcal K_w\setminus\mathcal K_0}w_k\,\frac{I_{ik}}{\pi_k}\,\psi_{B_k}(W_{ik})+\sum_{k\in\mathcal K}\xi_k(G_i)\,B_k\Big\}$,
\\
& with $\psi_{B_k}(W):=\rho_k\,C_{Y,k}\,\big[C_D(r_k)\,\psi_{S_k}(W)+S_k\,C_D'(r_k)\,\psi_{r_k}(W;\mu_k)\big]$.
\\[3pt]
Bias score, aggregate inputs~\eqref{eq:endp_agg}
&
$\psi_{b^{(1)}_{\mathrm{agg}}}(O_i)=|\rho_{\mathrm{agg}}|\,C_{Y,\mathrm{agg}}\,\big[C_D(r_{\mathrm{agg}})\,\psi_{S_{\mathrm{agg}}}(O_i)+S_{\mathrm{agg}}\,C_D'(r_{\mathrm{agg}})\,\psi_{r_{\mathrm{agg}}}(O_i;\mu)\big]$.
\\
\bottomrule
\end{tabular}
\begin{tablenotes}
The cellwise scores $\psi_{\theta_{s,k}}$, $\psi_{\sigma_{s,k}^2}$, $\psi_{\nu_{s,k}^2}$, $\psi_{S_k}$, $\psi_{\nu_k^2}$ and $\psi_{r_k}$ are those of Table~\ref{tab:orth_scores_bounds_intro} and Proposition~\ref{prop:no_score_R2mu} applied to cell~$k$, with $(\Del Y_k,D_k)$ in place of $(Y,D)$, the cellwise nuisances $(g_{s,k},p_k,\alpha_{s,k},\ell_k)$, and $\E_k$ in place of $\E$.
They include the centering terms for the estimated normalizing share of $\ell_k$, have mean zero under $\mathcal L_k$, and are evaluated at the observation $W_{ik}$ of unit $i$, so that they vanish outside the cell through $I_{ik}$.
Because $C_D'(r)$ diverges as $r\to1$, the cells in $\mathcal K_0$ have no cell terms. If $\mathcal K_0=\mathcal K_w$, then $b\equiv0$ and $\psi_b=0$, as for a single target in Theorem~\ref{thm:dml_calibrated_bounds_intro}. We use $\operatorname{sgn}(0):=0$.
\end{tablenotes}
\label{tab:orth_scores_bounds_agg}
\end{table}

\subsubsection{Assumptions and proof of Proposition~\ref{prop:agg_inference}.}
\begin{assumption}[Aggregated inference]
\phantomsection\label{ass:agg_inference}
\leavevmode
\begin{enumerate}[label=(\roman*)]
\item\label{ass:agg_inference_cells} For every $k\in\mathcal K_w$, $\mu_k^2<1/2$ and conditions (i) to (iii) of Theorem~\ref{thm:dml_calibrated_bounds_intro} hold for cell $k$, with $\E_k$ in place of $\E$, the cellwise propensity $p_k(X)$, and cross-fitting over the units of cell $k$.
\item\label{ass:agg_inference_weights} The cell probabilities satisfy $\pi_k>0$ for every $k\in\mathcal K_w$, the weights are $w_k=h_k(\varpi)$ with $h_k$ continuously differentiable at $\varpi$, and $\hat w_k=0$ almost surely for every $k\notin\mathcal K_w$.
\item\label{ass:agg_inference_smooth} The bias function $b$ is continuously differentiable near $(M,w)$.
\end{enumerate}
\end{assumption}
\smallskip
\noindent 

Condition \ref{ass:agg_inference_cells} implies $\nu_k^2(\mu_k)<\infty$ for every $k\in\mathcal K_w$, and the signals for $\nu_{s,k}^2$ and $\nu_k^2$ are bounded by Step~2 of the proof in Appendix~\ref{app:proof_dml_bounds}. Overlap and bounded weights in condition (i) of Theorem~\ref{thm:dml_calibrated_bounds_intro}, together with the regularity conditions in  (ii), imply finite second moments of all cellwise scores under $\mathcal L_k$. Condition \ref{ass:agg_inference_cells} restricts only the fold split within each cell, so the fold splits of different cells may be dependent.
Condition~\ref{ass:agg_inference_weights} always holds for weights of the form~\eqref{eq:agg_weights_form}, since $w_k>0$ implies $\pi_k\ge\varpi_{\g_k}>0$ and $w_k=0$ implies $\hat w_k=0$ almost surely.
Condition \ref{ass:agg_inference_smooth} requires differentiability only in $w$ and in the moments of the cells in $\mathcal K_w\setminus\mathcal K_0$, since $b$ does not depend on the moments of the cells in $\mathcal K_0$. If $\mu_k^2>0$, then $\nu_{s,k}^2<\nu_k^2$ by Proposition~\ref{prop:qg_calibration_properties}(iii), because $\nu_{s,k}^2>0$ follows from $S_k>0$. Together with $\nu_k^2<\infty$, this yields $r_k\in(0,1)$, where $C_D$ is continuously differentiable.
The condition always holds for aggregate inputs, and for cellwise inputs it can fail only if the nonzero cellwise biases $B_k$ cancel in $B_{\mathrm{agg}}$.
Such cancellation requires nonzero $\rho_k$ of both signs, a case we treat in Remark~\ref{rem:agg_cancellation}.
\ \\

\begin{proof}[Proof of Proposition~\ref{prop:agg_inference}]
Consider a fixed aggregated target $\theta_{\mathrm{agg}} = \sum_{k\in\mathcal{K}} w_k\,\theta_k$
with aggregation weights $(w_k)_{k\in\mathcal{K}}$ and cellwise targets $\theta_k$.
By Assumption~\ref{ass:agg_inference}\ref{ass:agg_inference_weights}, cells outside $\mathcal K_w$ have $\hat w_k=w_k=0$ almost surely and do not enter the endpoints or their estimators.
For each $k\in\mathcal K_w$, let $\vartheta_k\in\{\theta_{s,k},\sigma_{s,k}^2,\nu_{s,k}^2,\nu_k^2\}$ denote any of the four cellwise moments.
Let $\hat\vartheta_k$ be the estimator of Theorem~\ref{thm:dml_calibrated_bounds_intro} applied to the units of cell~$k$, and $\psi_{\vartheta_k}$ the corresponding cellwise score.

The estimated ratios $\hat r_k$ and $\hat r_{\mathrm{agg}}$ are capped at $1$ and floored at a positive constant, so that $C_D$ is defined at them, and $\hat\nu_{s,k}^2$ is floored at a positive constant, so that $\hat S_k$ is defined.
Each floor lies below the corresponding true value, and the cap leaves a ratio equal to $1$, as at $\mu_k^2=0$, unchanged.
Hence, the clipping binds with probability tending to zero, and we work with the unclipped estimators.
For the ratios, a floor below the unknown $r_k$ and $r_{\mathrm{agg}}$ serves only as a device for the proof, and in practice a small fixed constant takes its place, which also has to lie below these ratios.\footnote{With $p_k:=\Pp_k(D_k=1)$, the Riesz representation implies $\E_k[\alpha_{s,k}\mid D_k=1]=1/p_k$ and $\E_k[\alpha_{s,k}\mid D_k=0]=-1/(1-p_k)$, so that $\nu_{s,k}^2\ge1/p_k+1/(1- p_k)\ge4$. Hence, for $\hat\nu_{s,k}^2$, any fixed floor below $4$ is valid.}

\smallskip
\noindent\emph{Step 1.}
We show that the cellwise expansion of Theorem~\ref{thm:dml_calibrated_bounds_intro} holds although the cell size $n_k$ is random.

Let $\mathbf I_k:=(I_{1k},\dots,I_{nk})$. 
Because the units are i.i.d.\ and $I_{ik}$ is a function of $G_i$, conditionally on $\mathbf I_k$ the observations of cell~$k$ are $n_k$ i.i.d.\ draws from $\mathcal L_k$.
The estimator $\hat\vartheta_k$ of each cellwise moment $\vartheta_k\in\{\theta_{s,k},\sigma_{s,k}^2,\nu_{s,k}^2,\nu_k^2\}$ uses only these observations.
Its nuisance functions are cross-fitted on folds drawn within the cell, possibly stratified on $D_k$, and the share $p_k$ in the weights $\ell_k$ of the ATT and the ATU is estimated by the share of treated units in the cell.

Conditionally on $\mathbf I_k$, the estimator $\hat\vartheta_k$ is therefore the procedure of Theorem~\ref{thm:dml_calibrated_bounds_intro} applied to $n_k$ i.i.d.\ draws from $\mathcal L_k$, and its conditional law depends on $\mathbf I_k$ only through $n_k$.
By Assumption~\ref{ass:agg_inference}\ref{ass:agg_inference_cells}, Theorem~\ref{thm:dml_calibrated_bounds_intro} and Steps 1 to 3 of its proof in Appendix~\ref{app:proof_dml_bounds},
\[
\sqrt{n_k}\,(\hat\vartheta_k-\vartheta_k)=\frac1{\sqrt{n_k}}\sum_{i:\,I_{ik}=1}\psi_{\vartheta_k}(W_{ik})+R_{\vartheta_k},
\]
where $f_\epsilon(N):=\Pp(|R_{\vartheta_k}|>\epsilon\mid n_k=N)\to0$ as $N\to\infty$, for every $\epsilon>0$.
By the law of large numbers, $n_k/n\to\pi_k>0$ in probability, so $n_k\to\infty$ and $f_\epsilon(n_k)\to0$ in probability.
Since $f_\epsilon\le1$, bounded convergence yields
\[
\Pp\big(|R_{\vartheta_k}|>\epsilon\big)=\sum_{N=0}^{n}\Pp(n_k=N)\,f_\epsilon(N)=\E\big[f_\epsilon(n_k)\big]\to0.
\]
Hence, $R_{\vartheta_k}=o_p(1)$.

\smallskip
\noindent\emph{Step 2.}
We rewrite and rescale the expansion of Step 1 as an average over all $n$ units.
Multiplying by $(n/n_k)^{1/2}$ yields
\[
\sqrt n\,(\hat\vartheta_k-\vartheta_k)=\frac{n}{n_k}\,\frac1{\sqrt n}\sum_{i=1}^nI_{ik}\,\psi_{\vartheta_k}(W_{ik})+\Big(\frac{n}{n_k}\Big)^{1/2}R_{\vartheta_k}.
\]
The cellwise score has mean zero under $\mathcal L_k$, including its centering for the estimated share, because $\E_k[\ell_k(D_k,X)]=1$. Hence,
\[
\E\big[I_k\psi_{\vartheta_k}(W_k)\big]=\pi_k\,\E_k[\psi_{\vartheta_k}]=0,
\qquad
\E\big[I_k\psi_{\vartheta_k}^2\big]=\pi_k\,\E_k[\psi_{\vartheta_k}^2]<\infty
\]
by Assumption~\ref{ass:agg_inference}\ref{ass:agg_inference_cells}.
By the central limit theorem, $n^{-1/2}\sum_iI_{ik}\psi_{\vartheta_k}(W_{ik})=O_p(1)$ and therefore
\begin{equation}
\begin{aligned}
\sqrt n\,(\hat\vartheta_k-\vartheta_k)
&=\frac1{\sqrt n}\sum_{i=1}^n\frac{I_{ik}}{\pi_k}\,\psi_{\vartheta_k}(W_{ik})\\
&\quad+\underbrace{\Big(\frac{n}{n_k}-\frac1{\pi_k}\Big)}_{o_p(1)}\,\underbrace{\frac1{\sqrt n}\sum_{i=1}^nI_{ik}\,\psi_{\vartheta_k}(W_{ik})}_{O_p(1)}
+\underbrace{\Big(\frac{n}{n_k}\Big)^{1/2}}_{O_p(1)}\,\underbrace{R_{\vartheta_k}}_{o_p(1)}\\
&=\frac1{\sqrt n}\sum_{i=1}^n\frac{I_{ik}}{\pi_k}\,\psi_{\vartheta_k}(W_{ik})+o_p(1).
\end{aligned}
\label{eq:agg_proof_unit}
\end{equation}

\smallskip
\noindent\emph{Step 3.}
We expand $\hat w_k$ over units to account for the estimation of the weights.
For every cohort $\g$, the sample share satisfies
\[
\sqrt n(\hat\varpi_\g-\varpi_\g)=\frac1{\sqrt n}\sum_{i=1}^n\big\{\1(G_i=\g)-\varpi_\g\big\},
\]
a normalized sum of bounded i.i.d.\ terms with mean zero, which is $O_p(1)$ by the central limit theorem. Since there are finitely many cohorts, the vector $\sqrt n(\hat\varpi-\varpi)$ is $O_p(1)$ as well.
By Assumption~\ref{ass:agg_inference}\ref{ass:agg_inference_weights}, the function $h_k$ is differentiable in a neighborhood of $\varpi$, and the delta method yields
\[
\begin{aligned}
\sqrt n(\hat w_k-w_k)
&=\sqrt n\big(h_k(\hat\varpi)-h_k(\varpi)\big) \\
&=\sum_\g\frac{\partial h_k}{\partial\varpi_\g}(\varpi)\,\sqrt n(\hat\varpi_\g-\varpi_\g)+o_p(1)\\
&=\frac1{\sqrt n}\sum_{i=1}^n\sum_\g\frac{\partial h_k}{\partial\varpi_\g}(\varpi)\big\{\1(G_i=\g)-\varpi_\g\big\}+o_p(1)\\
&=\frac1{\sqrt n}\sum_{i=1}^n\xi_k(G_i)+o_p(1),
\end{aligned}
\]
where the last equality is the definition \eqref{eq:agg_weight_score} of $\xi_k$.
For weights of the form \eqref{eq:agg_weights_form}, the partial derivatives of $h_k$, the explicit form of $\xi_k$ and the additive term \eqref{eq:agg_weight_term_additive} are derived in the section on aggregation weights in \ref{app:aggregation_weights}.

\smallskip
\noindent\emph{Step 4.}
We combine Steps 2 and 3 into one expansion. Let
\[
\Psi(O):=\Big(\big(\tfrac{I_k}{\pi_k}\,\psi_{\vartheta_k}(W_k)\big)_{k\in\mathcal K_w,\,\vartheta_k},\ \big(\xi_k(G)\big)_{k\in\mathcal K_w}\Big).
\]
This vector has finite dimension and mean zero, by Step~2 and because $\xi_k(G)$ has mean zero.
Its second moments are finite, because $\E[(I_k/\pi_k)^2\psi_{\vartheta_k}^2]=\E_k[\psi_{\vartheta_k}^2]/\pi_k<\infty$ by Step~2 and $\pi_k>0$ by Assumption~\ref{ass:agg_inference}\ref{ass:agg_inference_weights}, and because $\xi_k(G)$ takes finitely many values.
Each remainder in \eqref{eq:agg_proof_unit} and in Step~3 is $o_p(1)$, so the expansions hold jointly,
\[
\sqrt n\,\big(\hat\vartheta_k-\vartheta_k,\ \hat w_k-w_k\big)_{k\in\mathcal K_w,\,\vartheta_k}=\frac1{\sqrt n}\sum_{i=1}^n\Psi(O_i)+o_p(1),
\]
and by the multivariate central limit theorem the limit is normal with covariance $\E[\Psi\Psi']$.

\smallskip
\noindent\emph{Step 5.}
Using the delta method, we derive the influence function of the endpoints for a general bias function.
By \eqref{eq:agg_endpoints_general}, each endpoint is
\[
\theta_{\mathrm{agg},\pm}=H(M,w):=T(M,w)\pm b(M,w),\qquad T(M,w):=\sum_{k\in\mathcal K_w}w_k\theta_{s,k},
\]
and its estimator is $H(\hat M,\hat w)$.
By Assumption~\ref{ass:agg_inference}\ref{ass:agg_inference_smooth}, the function $H$ is differentiable at $(M,w)$.
The function $H$ depends on $(M,w)$ and $(\hat M,\hat w)$ only through the coordinates of the cells in $\mathcal K_w$, and by Step~4 these coordinates converge jointly in distribution.
The delta method and Step 4 then yield
\[
\begin{aligned}
\sqrt n\big(H(\hat M,\hat w)-H(M,w)\big)
&=\nabla H(M,w)'\,\sqrt n\big(\hat\vartheta_k-\vartheta_k,\ \hat w_k-w_k\big)_{k\in\mathcal K_w,\,\vartheta_k}+o_p(1)\\
&=\nabla H(M,w)'\Big(\frac1{\sqrt n}\sum_{i=1}^n\Psi(O_i)+o_p(1)\Big)+o_p(1)\\
&=\frac1{\sqrt n}\sum_{i=1}^n\nabla H(M,w)'\,\Psi(O_i)+o_p(1).
\end{aligned}
\]
The last equality holds because the inner product is linear and the gradient $\nabla H(M,w)$ is nonrandom, so its product with the $o_p(1)$ remainder of Step~4 is again $o_p(1)$.

We compute the gradient entry by entry. It has one entry for each moment $\vartheta_k$ and one for each weight $w_k$, with $k\in\mathcal K_w$, in the order of $\Psi$.
The short target $T$ is linear in $\theta_{s,k}$ with coefficient $w_k$, does not depend on $\sigma_{s,k}^2$, $\nu_{s,k}^2$ or $\nu_k^2$, and is linear in $w_k$ with coefficient $\theta_{s,k}$.
The bias function $b$ does not depend on the moments of the cells in $\mathcal K_0$, so $\partial b/\partial\vartheta_k=0$ for $k\in\mathcal K_0$.
With all derivatives evaluated at $(M,w)$, the entries of $\nabla H$ are therefore
\[
\begin{aligned}
\frac{\partial H}{\partial\theta_{s,k}}&=w_k\pm\frac{\partial b}{\partial\theta_{s,k}},\qquad
\frac{\partial H}{\partial w_k}=\theta_{s,k}\pm\frac{\partial b}{\partial w_k},\\
\frac{\partial H}{\partial\vartheta_k}&=\pm\frac{\partial b}{\partial\vartheta_k}\quad\text{for }\vartheta_k\in\{\sigma_{s,k}^2,\nu_{s,k}^2,\nu_k^2\}.
\end{aligned}
\]
Multiplying each entry by the corresponding coordinate of $\Psi(O_i)$ and summing yields
\[
\begin{aligned}
\nabla H(M,w)'\,\Psi(O_i)
&=\sum_{k\in\mathcal K_w}\sum_{\vartheta_k}\frac{\partial H}{\partial\vartheta_k}\,\frac{I_{ik}}{\pi_k}\,\psi_{\vartheta_k}(W_{ik})+\sum_{k\in\mathcal K_w}\frac{\partial H}{\partial w_k}\,\xi_k(G_i)\\
&=\sum_{k\in\mathcal K_w}\Big\{w_k\,\frac{I_{ik}}{\pi_k}\,\psi_{\theta_{s,k}}(W_{ik})+\theta_{s,k}\,\xi_k(G_i)\Big\}\\
&\quad\pm\Big\{\sum_{k\in\mathcal K_w\setminus\mathcal K_0}\sum_{\vartheta_k}\frac{\partial b}{\partial\vartheta_k}\,\frac{I_{ik}}{\pi_k}\,\psi_{\vartheta_k}(W_{ik})+\sum_{k\in\mathcal K_w}\frac{\partial b}{\partial w_k}\,\xi_k(G_i)\Big\}\\
& =\psi_{\theta_{\mathrm{agg},s}}(O_i)\pm\psi_b(O_i)=\psi_{\theta_{\mathrm{agg},\pm}}(O_i),
\end{aligned}
\]
see Table~\ref{tab:orth_scores_bounds_agg}. A cell outside $\mathcal K_w$ has $w_k=0$, and $\xi_k(G)=0$ almost surely by Step~3, because $\hat w_k=w_k=0$ almost surely. The sums over $\mathcal K_w$ therefore equal the sums over $\mathcal K$.
This proves the first statement of the proposition.\\

By Step~4, the summands $\psi_{\theta_{\mathrm{agg},\pm}}(O_i)$ are i.i.d.\ with mean zero and finite variance $V_\pm$, and the central limit theorem yields asymptotic normality.
Collecting the terms of each cell shows that this influence function has the form of the score in equation~\eqref{eq:agg_if_form}, with $\psi_k=\sum_{\vartheta_k}(\partial H/\partial\vartheta_k)\,\psi_{\vartheta_k}$, $c_k=\partial H/\partial w_k$ and $\psi_G(G)=\sum_kc_k\,\xi_k(G)$.

\smallskip
\noindent\emph{Step 6.}
We compute $\nabla b(M,w)$ for the two bias functions and insert it into the general row $\psi_b=\nabla b(M,w)'\Psi$ of Step~5.
\begin{enumerate}[label=(\alph*)]
\item \emph{Cellwise inputs.}
Consider first a single cell $k\in\mathcal K_w\setminus\mathcal K_0$. By the discussion of Assumption~\ref{ass:agg_inference}\ref{ass:agg_inference_smooth}, $r_k\in(0,1)$ and $S_k>0$, so
\[
B_k=\rho_k\,C_{Y,k}\,C_D(r_k)\,S_k,\qquad r_k=\frac{\nu_{s,k}^2}{\nu_k^2},\qquad S_k=\big(\sigma_{s,k}^2\nu_{s,k}^2\big)^{1/2},
\]
is a continuously differentiable function of the moments of cell $k$ near their true values, with the inputs $\rho_k$ and $C_{Y,k}$ held fixed.
The cell bias $B_k$ does not depend on $\theta_{s,k}$, and the inner functions have the partial derivatives
\[
\begin{aligned}
\frac{\partial S_k}{\partial\sigma_{s,k}^2}&=\frac{\nu_{s,k}^2}{2S_k},&\qquad
\frac{\partial S_k}{\partial\nu_{s,k}^2}&=\frac{\sigma_{s,k}^2}{2S_k},\\
\frac{\partial r_k}{\partial\nu_{s,k}^2}&=\frac1{\nu_k^2},&\qquad
\frac{\partial r_k}{\partial\nu_k^2}&=-\frac{\nu_{s,k}^2}{\nu_k^4},
\end{aligned}
\]
and zero in the remaining moments. By the chain rule,
\[
\frac{\partial B_k}{\partial\vartheta_k}=\rho_k\,C_{Y,k}\Big[C_D(r_k)\,\frac{\partial S_k}{\partial\vartheta_k}+S_k\,C_D'(r_k)\,\frac{\partial r_k}{\partial\vartheta_k}\Big],
\]
and summing over the moments against the cellwise scores yields
\[
\begin{aligned}
\sum_{\vartheta_k}\frac{\partial B_k}{\partial\vartheta_k}\,\psi_{\vartheta_k}
&=\rho_k\,C_{Y,k}\Big[C_D(r_k)\sum_{\vartheta_k}\frac{\partial S_k}{\partial\vartheta_k}\,\psi_{\vartheta_k}+S_k\,C_D'(r_k)\sum_{\vartheta_k}\frac{\partial r_k}{\partial\vartheta_k}\,\psi_{\vartheta_k}\Big]\\
&=\rho_k\,C_{Y,k}\big[C_D(r_k)\,\psi_{S_k}+S_k\,C_D'(r_k)\,\psi_{r_k}\big]=\psi_{B_k},
\end{aligned}
\]
since the two inner sums are $\psi_{S_k}=(\nu_{s,k}^2\psi_{\sigma_{s,k}^2}+\sigma_{s,k}^2\psi_{\nu_{s,k}^2})/(2S_k)$ and $\psi_{r_k}=\psi_{\nu_{s,k}^2}/\nu_k^2-\nu_{s,k}^2\psi_{\nu_k^2}/\nu_k^4$.

Now turn to the aggregate. As a function of $(M,w)$, the signed sum is $B_{\mathrm{agg}}=\sum_{k\in\mathcal K_w\setminus\mathcal K_0}w_kB_k$, because $B_k=0$ for $k\in\mathcal K_0$.
By Assumption~\ref{ass:agg_inference}\ref{ass:agg_inference_smooth}, either $B_{\mathrm{agg}}\neq0$ or $\mathcal K_0=\mathcal K_w$.
If $B_{\mathrm{agg}}\neq0$, the continuous function $B_{\mathrm{agg}}$ keeps its sign near $(M,w)$, so that $b^{(2)}_{\mathrm{agg}}=\operatorname{sgn}(B_{\mathrm{agg}})\,B_{\mathrm{agg}}$ there, and
\[
\frac{\partial b^{(2)}_{\mathrm{agg}}}{\partial\vartheta_k}=\operatorname{sgn}(B_{\mathrm{agg}})\,w_k\,\frac{\partial B_k}{\partial\vartheta_k}\ \ \text{for }k\in\mathcal K_w\setminus\mathcal K_0,\qquad
\frac{\partial b^{(2)}_{\mathrm{agg}}}{\partial w_k}=\operatorname{sgn}(B_{\mathrm{agg}})\,B_k .
\]
Inserting these derivatives into the general row yields
\[
\begin{aligned}
\psi_b(O_i)
&=\operatorname{sgn}(B_{\mathrm{agg}})\Big\{\sum_{k\in\mathcal K_w\setminus\mathcal K_0}w_k\,\frac{I_{ik}}{\pi_k}\sum_{\vartheta_k}\frac{\partial B_k}{\partial\vartheta_k}\,\psi_{\vartheta_k}(W_{ik})+\sum_{k\in\mathcal K}B_k\,\xi_k(G_i)\Big\}\\
&=\operatorname{sgn}(B_{\mathrm{agg}})\Big\{\sum_{k\in\mathcal K_w\setminus\mathcal K_0}w_k\,\frac{I_{ik}}{\pi_k}\,\psi_{B_k}(W_{ik})+\sum_{k\in\mathcal K}\xi_k(G_i)\,B_k\Big\}\\
&=\psi_{b^{(2)}_{\mathrm{agg}}}(O_i).
\end{aligned}
\]
If $\mathcal K_0=\mathcal K_w$, then $b^{(2)}_{\mathrm{agg}}\equiv0$, so all derivatives vanish and $\psi_b=0$. This agrees with $\psi_{b^{(2)}_{\mathrm{agg}}}$, because $B_{\mathrm{agg}}=0$ and $\operatorname{sgn}(0)=0$.
\item \emph{Aggregate inputs.}
If $\mathcal K_0=\mathcal K_w$, then $b^{(1)}_{\mathrm{agg}}\equiv0$ and $\psi_b=0$. Otherwise $\mathcal K_0=\emptyset$, so $\mu_k^2>0$ for some $k\in\mathcal K_w$.
By Proposition~\ref{prop:qg_calibration_properties}(iii), $\nu_{s,k}^2\le\nu_k^2$ for every cell, with strict inequality for this $k$.
Together with $S_k>0$ for every cell, this yields $r_{\mathrm{agg}}\in(0,1)$ and $S_{\mathrm{agg}}>0$.
The bias function $b^{(1)}_{\mathrm{agg}}$ depends on $(M,w)$ only through the three weighted sums
\[
A_\vartheta(M,w):=\sum_{k\in\mathcal K_w}w_k\vartheta_k,\qquad \vartheta\in\{\sigma_s^2,\nu_s^2,\nu^2\},
\]
which are $\sigma_{\mathrm{agg},s}^2$, $\nu_{\mathrm{agg},s}^2$ and $\nu_{\mathrm{agg}}^2$. Each of them has the partial derivatives $w_k$ in $\vartheta_k$ and $\vartheta_k$ in $w_k$, and zero in all other coordinates, so that
\[
\nabla A_\vartheta(M,w)'\,\Psi(O_i)=\sum_{k\in\mathcal K}\Big\{w_k\,\frac{I_{ik}}{\pi_k}\,\psi_{\vartheta_k}(W_{ik})+\xi_k(G_i)\,\vartheta_k\Big\},
\]
which is the corresponding additive row of Table~\ref{tab:orth_scores_bounds_agg}, with weight part \eqref{eq:agg_weight_term_additive}.
With $|\rho_{\mathrm{agg}}|$ and $C_{Y,\mathrm{agg}}$ held fixed, the chain rule through $S_{\mathrm{agg}}=(\sigma_{\mathrm{agg},s}^2\nu_{\mathrm{agg},s}^2)^{1/2}$ and $r_{\mathrm{agg}}=\nu_{\mathrm{agg},s}^2/\nu_{\mathrm{agg}}^2$ yields
\[
\begin{aligned}
\nabla S_{\mathrm{agg}}&=\frac{1}{2S_{\mathrm{agg}}}\big(\nu_{\mathrm{agg},s}^2\,\nabla A_{\sigma_s^2}+\sigma_{\mathrm{agg},s}^2\,\nabla A_{\nu_s^2}\big),\\
\nabla r_{\mathrm{agg}}&=\frac{1}{\nu_{\mathrm{agg}}^2}\,\nabla A_{\nu_s^2}-\frac{\nu_{\mathrm{agg},s}^2}{(\nu_{\mathrm{agg}}^2)^2}\,\nabla A_{\nu^2},\\
\nabla b^{(1)}_{\mathrm{agg}}&=|\rho_{\mathrm{agg}}|\,C_{Y,\mathrm{agg}}\big[C_D(r_{\mathrm{agg}})\,\nabla S_{\mathrm{agg}}+S_{\mathrm{agg}}\,C_D'(r_{\mathrm{agg}})\,\nabla r_{\mathrm{agg}}\big],
\end{aligned}
\]
with all gradients evaluated at $(M,w)$.
Multiplying by $\Psi(O_i)$ replaces each $\nabla A_\vartheta$ by its additive row, so $\nabla S_{\mathrm{agg}}'\Psi=\psi_{S_{\mathrm{agg}}}$, $\nabla r_{\mathrm{agg}}'\Psi=\psi_{r_{\mathrm{agg}}}$, and
\[
\begin{aligned}
\psi_b(O_i)&=|\rho_{\mathrm{agg}}|\,C_{Y,\mathrm{agg}}\big[C_D(r_{\mathrm{agg}})\,\psi_{S_{\mathrm{agg}}}(O_i)+S_{\mathrm{agg}}\,C_D'(r_{\mathrm{agg}})\,\psi_{r_{\mathrm{agg}}}(O_i;\mu)\big]\\
&=\psi_{b^{(1)}_{\mathrm{agg}}}(O_i).
\end{aligned}
\]
\end{enumerate}

\smallskip
\noindent\emph{Step 7.}
We show that the plug-in variance is consistent.
The estimated score replaces $\Psi$ and the gradient by their estimates,
\[
\begin{aligned}
\hat\psi_{\theta_{\mathrm{agg},\pm}}(O_i)&:=\nabla H(\hat M,\hat w)'\,\hat\Psi(O_i),\\
\hat\Psi(O_i)&:=\Big(\big(\tfrac{n}{n_k}\,I_{ik}\,\hat\psi_{\vartheta_k}(W_{ik})\big)_{k\in\mathcal K_w,\,\vartheta_k},\ \big(\hat\xi_k(G_i)\big)_{k\in\mathcal K_w}\Big).
\end{aligned}
\]
Relative to the score $\psi_{\theta_{\mathrm{agg},\pm}}=\nabla H(M,w)'\Psi$, the estimated score replaces four unknown quantities by estimates.
In $\hat\Psi$, the cell probabilities $\pi_k$ are replaced by the cell fractions $n_k/n$, the cohort shares $\varpi$ in $\xi_k$ by the sample shares $\hat\varpi$, and each cellwise score $\psi_{\vartheta_k}$ by its estimate $\hat\psi_{\vartheta_k}$, which uses the cross-fitted nuisances, the estimated normalizing share of $\ell_k$ and $\hat\vartheta_k$.
The gradient is evaluated at $(\hat M,\hat w)$ instead of $(M,w)$.
We bound the error of each replacement separately and then combine the bounds.
Throughout, we measure a function $f$ of the data of a unit, scalar or vector valued, by its empirical root mean square
\[
\|f\|_n:=\Big(\frac1n\sum_{i=1}^n\big\|f(O_i)\big\|^2\Big)^{1/2},
\qquad\text{so that}\qquad
\hat V_\pm=\big\|\hat\psi_{\theta_{\mathrm{agg},\pm}}\big\|_n^2 .
\]
\begin{enumerate}[label=(\alph*)]
\item \emph{Cell terms.}
Fix $k\in\mathcal K_w$ and a moment $\vartheta_k$. The difference of the cell coordinates splits into two terms,
\begin{align*}
&\frac{n}{n_k}\,I_{ik}\,\hat\psi_{\vartheta_k}(W_{ik})-\frac{I_{ik}}{\pi_k}\,\psi_{\vartheta_k}(W_{ik})\\
&\qquad=\frac{n}{n_k}\,I_{ik}\big(\hat\psi_{\vartheta_k}-\psi_{\vartheta_k}\big)(W_{ik})+\Big(\frac{n}{n_k}-\frac1{\pi_k}\Big)I_{ik}\,\psi_{\vartheta_k}(W_{ik}).
\end{align*}
By Minkowski's inequality, it suffices to show that both terms are $o_p(1)$ in $\|\cdot\|_n$. Their squared norms are
\[
\frac{n}{n_k}\cdot\frac1{n_k}\sum_{i:\,I_{ik}=1}\big(\hat\psi_{\vartheta_k}-\psi_{\vartheta_k}\big)^2(W_{ik})
\quad\text{and}\quad
\Big(\frac{n}{n_k}-\frac1{\pi_k}\Big)^2\cdot\frac1n\sum_{i=1}^nI_{ik}\,\psi_{\vartheta_k}^2(W_{ik}).
\]
For the second term, Step~2 and the law of large numbers yield
\[
\frac{n}{n_k}-\frac1{\pi_k}\to0
\quad\text{and}\quad
\frac1n\sum_{i=1}^nI_{ik}\,\psi_{\vartheta_k}^2(W_{ik})\to\pi_k\,\E_k\big[\psi_{\vartheta_k}^2\big]<\infty
\]
in probability, so its squared norm is $o_p(1)$.
For the first term, the factor $n/n_k$ is $O_p(1)$, and under the conditions of Theorem~\ref{thm:dml_calibrated_bounds_intro} the average over the cell satisfies
\[
\frac1{n_k}\sum_{i:\,I_{ik}=1}\big(\hat\psi_{\vartheta_k}-\psi_{\vartheta_k}\big)^2(W_{ik})=o_p(1).
\]
For the parts with the cross-fitted nuisances, this follows as in the proof of \citet[Theorem~3.2]{ChernozhukovEtAl2018DML}.
The centering terms converge because the estimated share and $\hat\vartheta_k$ are consistent, as in Step~4 of the proof in Appendix~\ref{app:proof_dml_bounds}.
This convergence holds conditionally on $\mathbf I_k$, and hence unconditionally by the argument of Step~1.
\item \emph{Weight terms.}
The estimated weight score $\hat\xi_k$ is \eqref{eq:agg_weight_score} with $\hat\varpi$ in place of $\varpi$.
It is a finite sum whose coefficients $\partial h_k/\partial\varpi_\g$ are continuous at $\varpi$ by Assumption~\ref{ass:agg_inference}\ref{ass:agg_inference_weights}.
Since $\hat\varpi\to\varpi$ in probability by Step~3, the continuous mapping theorem yields
\[
\big\|\hat\xi_k(G)-\xi_k(G)\big\|_n\le\max_\g\big|\hat\xi_k(\g)-\xi_k(\g)\big|\to0\quad\text{in probability.}
\]
Since $\Psi$ has finitely many coordinates, the cell and weight terms together yield
\[
\Delta_n:=\big\|\hat\Psi-\Psi\big\|_n=o_p(1).
\]
\item \emph{Gradient.}
By Assumption~\ref{ass:agg_inference}\ref{ass:agg_inference_smooth}, the gradient $\nabla H$ is continuous at $(M,w)$, and by Step~4, $(\hat M,\hat w)\to(M,w)$ in probability.
The continuous mapping theorem yields
\[
\nabla H(\hat M,\hat w)\to\nabla H(M,w)\quad\text{in probability.}
\]
For cellwise inputs with $B_{\mathrm{agg}}\neq0$, the estimated gradient uses the sign of $\hat B_{\mathrm{agg}}$. Since $\hat B_{\mathrm{agg}}\to B_{\mathrm{agg}}$ in probability, this sign equals $\operatorname{sgn}(B_{\mathrm{agg}})$ with probability tending to one.
\item \emph{Assembly.}
We abbreviate $\psi:=\psi_{\theta_{\mathrm{agg},\pm}}$ and $\hat\psi:=\hat\psi_{\theta_{\mathrm{agg},\pm}}$. Adding and subtracting $\nabla H(M,w)'\hat\Psi(O_i)$ yields
\begin{align*}
\hat\psi(O_i)-\psi(O_i)&=\big(\nabla H(\hat M,\hat w)-\nabla H(M,w)\big)'\,\hat\Psi(O_i)\\
&\quad+\nabla H(M,w)'\big(\hat\Psi(O_i)-\Psi(O_i)\big).
\end{align*}
The Cauchy--Schwarz inequality for each unit and Minkowski's inequality for the average yield
\[
\|\hat\psi-\psi\|_n\le\big\|\nabla H(\hat M,\hat w)-\nabla H(M,w)\big\|\,\|\hat\Psi\|_n+\big\|\nabla H(M,w)\big\|\,\Delta_n .
\]
The factor $\|\hat\Psi\|_n$ is bounded in probability. By Minkowski's inequality and the law of large numbers,
\[
\|\hat\Psi\|_n\le\Delta_n+\|\Psi\|_n,
\qquad
\|\Psi\|_n^2\to\E\|\Psi\|^2<\infty,
\]
where the moment is finite by Step~4. Hence $\|\hat\Psi\|_n\le o_p(1)+O_p(1)=O_p(1)$.
The first term of the bound is therefore $o_p(1)$, and so is the second, because $\nabla H(M,w)$ is nonrandom. Hence $\|\hat\psi-\psi\|_n=o_p(1)$.
Finally, the reverse triangle inequality and the law of large numbers yield
\[
\big|\hat V_\pm^{1/2}-\|\psi\|_n\big|\le\|\hat\psi-\psi\|_n=o_p(1),
\qquad
\|\psi\|_n^2\to\E\big[\psi(O)^2\big]=V_\pm .
\]
Hence $\hat V_\pm\to V_\pm$ in probability, which proves part~(ii).
\end{enumerate}
\end{proof}

\subsubsection{Confidence intervals and remarks.}
By Proposition~\ref{prop:agg_inference}, an asymptotically valid standard error for $\hat\theta_{\mathrm{agg},\pm}$ is
\[
\widehat{\mathrm{se}}_\pm
=
\sqrt{\hat V_\pm/n},
\qquad
\hat V_\pm=\frac1n\sum_{i=1}^n\hat\psi_{\theta_{\mathrm{agg},\pm}}(O_i)^2,
\]
where the average is over all $n$ units, including the units outside the cells of the aggregate. Their cell terms are zero, and for weights of the form \eqref{eq:agg_weights_form} their weight terms vanish as well, because their cohort has no cell in $\mathcal K$.
The estimated scores have sample mean zero by construction, because each cellwise estimator solves the empirical moment equation of its score in the cell and the sample shares $\hat\varpi$ sum to one, so $\hat V_\pm$ coincides with their empirical variance.
The score of unit $i$ sums the contributions of all its stacked observations, so $\hat V_\pm$ is a variance of the stacked observations clustered by unit, see Remark~\ref{rem:agg_dependence}.

For $\alpha\in(0,1/2)$, let $z_\alpha$ be the $(1-\alpha)$-quantile of the standard normal distribution.
By Proposition~\ref{prop:agg_inference}, if $V_\pm>0$, the interval
\[
\Big[\hat\theta_{\mathrm{agg},-} - z_\alpha\,\widehat{\mathrm{se}}_-,\;\;
\hat\theta_{\mathrm{agg},+} + z_\alpha\,\widehat{\mathrm{se}}_+\Big]
\]
has the one-sided covering property of \citet[Theorem~4]{BiasBounds},
\[
\Pp\big(\theta_{\mathrm{agg},-}\ge\hat\theta_{\mathrm{agg},-} - z_\alpha\,\widehat{\mathrm{se}}_-\big)\to1-\alpha,
\qquad
\Pp\big(\theta_{\mathrm{agg},+}\le\hat\theta_{\mathrm{agg},+} + z_\alpha\,\widehat{\mathrm{se}}_+\big)\to1-\alpha.
\]
By the union bound, the interval contains the identified set $[\theta_{\mathrm{agg},-},\theta_{\mathrm{agg},+}]$ with asymptotic probability at least $1-2\alpha$.
If the sensitivity inputs bound the true ones, the identified set contains $\theta_{\mathrm{agg}}$ under the aggregate inputs, and under cellwise inputs whose nonzero $\rho_k$ have the same sign, so the same bound holds for $\theta_{\mathrm{agg}}$.
With cellwise inputs whose $\rho_k$ have both signs, the cellwise bias terms partly cancel in $B_{\mathrm{agg}}$, and the identified set contains $\theta_{\mathrm{agg}}$ if the inputs equal the true cellwise sensitivity parameters.
If only the magnitudes of the $\rho_k$ are bounded and their signs are unknown, the inputs are entered with a common sign, and the triangle inequality then implies that the identified set contains $\theta_{\mathrm{agg}}$.

For the parameter itself the bound is conservative. If the identified set has positive length, $\theta_{\mathrm{agg}}$ cannot lie at both endpoints, so at most one of the one-sided bounds fails with probability that does not vanish, and the interval covers $\theta_{\mathrm{agg}}$ with asymptotic probability at least $1-\alpha$.
This guarantee holds only pointwise. If the length of the set is small relative to the standard errors, both bounds can fail, and the coverage of $\theta_{\mathrm{agg}}$ falls toward $1-2\alpha$.
Uniformly valid intervals for $\theta_{\mathrm{agg}}$ can be obtained with the adjustment of \citet{stoye2009more}, as in \citet{BiasBounds}.
Since all aggregates share one asymptotically linear representation over units, the one-sided bounds extend to several aggregates at once, such as the horizons of an event study.

\begin{corollary}[Simultaneous bounds across aggregates]
\phantomsection\label{cor:agg_simultaneous}
Let $\mathcal E$ be a finite set of aggregates with endpoints $\theta_{e,\pm}$, estimators $\hat\theta_{e,\pm}$, influence functions $\psi_{e,\pm}$ from Table~\ref{tab:orth_scores_bounds_agg}, plug-in variances $\hat V_{e,\pm}$ and standard errors $\widehat{\mathrm{se}}_{e,\pm}=(\hat V_{e,\pm}/n)^{1/2}$ for $e\in\mathcal E$.
Suppose that Assumption~\ref{ass:agg_inference} holds for every $e\in\mathcal E$ and that $V_{e,\pm}:=\E[\psi_{e,\pm}(O)^2]>0$.
Let $U_1,\dots,U_n$ be i.i.d.\ standard normal and independent of the data, let
\[
Z^\ast_{e,\pm}:=\frac1{\sqrt n}\sum_{i=1}^nU_i\,\hat\psi_{e,\pm}(O_i),
\qquad
Q^\ast:=\max_{e\in\mathcal E}\max\Big\{\frac{Z^\ast_{e,-}}{\hat V_{e,-}^{1/2}},\,-\frac{Z^\ast_{e,+}}{\hat V_{e,+}^{1/2}}\Big\},
\]
and let $\hat q$ be the $(1-\alpha)$-quantile of the conditional distribution of $Q^\ast$ given the data. Then
\[
\Pp\big(\theta_{e,-}\ge\hat\theta_{e,-}-\hat q\,\widehat{\mathrm{se}}_{e,-}\ \text{and}\ \theta_{e,+}\le\hat\theta_{e,+}+\hat q\,\widehat{\mathrm{se}}_{e,+}\ \text{for all}\ e\in\mathcal E\big)\to1-\alpha.
\]
\end{corollary}

\begin{proof}
Fix the finite set $\mathcal E$.
For $e\in\mathcal E$, the weights of aggregate $e$ are $w_e:=(w_{e,k})_{k\in\mathcal K}$ with $w_{e,k}=h_{e,k}(\varpi)$, their weight scores \eqref{eq:agg_weight_score} are $\xi_{e,k}$, and $\mathcal K_{w,e}:=\{k:w_{e,k}>0\}$.
Let $\mathcal K_w^{\mathcal E}:=\bigcup_{e\in\mathcal E}\mathcal K_{w,e}$, a finite set of cells.
The endpoints form $2|\mathcal E|$ coordinates, which we index by $a=(e,\pm)$.
By Step~7 of the proof of Proposition~\ref{prop:agg_inference}, applied to each aggregate, $\hat V_a\to V_a>0$ in probability, so the event $A_n$ that $\hat V_a>0$ for all $a$ has probability tending to one.
The studentized quantities below are defined on $A_n$, and we set them to zero outside $A_n$. Since $\Pp(A_n)\to1$, this changes no limit.

\smallskip
\noindent\emph{Step 1: joint expansion.}
We show that the endpoints of all aggregates in $\mathcal E$ are jointly asymptotically linear over units.
\begin{enumerate}[label=(\alph*)]
\item \emph{Moments and weights.}
Let
\[
\Psi_{\mathcal E}(O):=\Big(\big(\tfrac{I_k}{\pi_k}\,\psi_{\vartheta_k}(W_k)\big)_{k\in\mathcal K_w^{\mathcal E},\,\vartheta_k},\ \big(\xi_{e,k}(G)\big)_{e\in\mathcal E,\,k\in\mathcal K_{w,e}}\Big).
\]
Steps 1 and 2 of the proof of Proposition~\ref{prop:agg_inference} concern a single cell and do not depend on the aggregate, so they hold for every $k\in\mathcal K_w^{\mathcal E}$ by Assumption~\ref{ass:agg_inference}\ref{ass:agg_inference_cells} for an aggregate that contains $k$.
Step~3 holds for every $h_{e,k}$ by Assumption~\ref{ass:agg_inference}\ref{ass:agg_inference_weights} for aggregate $e$.
As in Step~4, the vector $\Psi_{\mathcal E}$ has finite dimension, mean zero and finite second moments, and since each of its finitely many remainders is $o_p(1)$,
\[
\sqrt n\,\big(\hat M-M,\ (\hat w_e-w_e)_{e\in\mathcal E}\big)=\frac1{\sqrt n}\sum_{i=1}^n\Psi_{\mathcal E}(O_i)+o_p(1),
\]
with $M$ restricted to the cells in $\mathcal K_w^{\mathcal E}$.
\item \emph{Endpoints.}
Let $\Psi_e$ be the subvector of $\Psi_{\mathcal E}$ with the cell coordinates for $k\in\mathcal K_{w,e}$ and the weight scores $\xi_{e,k}$. It is the vector $\Psi$ of Step~4 for aggregate $e$.
As in Step~5, each endpoint is $\theta_{e,\pm}=H_{e,\pm}(M,w_e)$, and $H_{e,\pm}$ is differentiable at $(M,w_e)$ by Assumption~\ref{ass:agg_inference}\ref{ass:agg_inference_smooth} for aggregate $e$.
Steps 5 and 6, applied to each aggregate, yield
\[
\sqrt n\,(\hat\theta_{e,\pm}-\theta_{e,\pm})=\frac1{\sqrt n}\sum_{i=1}^n\nabla H_{e,\pm}(M,w_e)'\,\Psi_e(O_i)+o_p(1),
\]
where $\nabla H_{e,\pm}(M,w_e)'\,\Psi_e=\psi_{e,\pm}$.
Stack the endpoints into the vector $\theta:=(\theta_a)_a$, with estimator $\hat\theta$ and influence function $\psi:=(\psi_a)_a$.
Let $J$ be the nonrandom matrix whose row $(e,\pm)$ contains the entries of $\nabla H_{e,\pm}(M,w_e)$ in the coordinates of $\Psi_e$ and zeros elsewhere, so that $\psi=J\,\Psi_{\mathcal E}$.
Since $J$ has finitely many rows, the remainders are jointly $o_p(1)$, and the multivariate central limit theorem yields
\[
\begin{aligned}
\sqrt n(\hat\theta-\theta)&=\frac1{\sqrt n}\sum_{i=1}^n\psi(O_i)+o_p(1)\ \to\ Z\sim N(0,\Sigma),\\
\Sigma&:=\E\big[\psi(O)\psi(O)'\big]=J\,\E\big[\Psi_{\mathcal E}\Psi_{\mathcal E}'\big]\,J'.
\end{aligned}
\]
The diagonal entries of $\Sigma$ are the variances $V_a>0$.
The matrix $\Sigma$ need not be invertible, for instance $\psi_{e,-}=\psi_{e,+}$ if the bias function of aggregate $e$ vanishes identically, and the argument below does not use invertibility.
\end{enumerate}

\smallskip
\noindent\emph{Step 2: limit of the studentized maximum.}
We write the event in the corollary in terms of a single statistic and derive the limit of that statistic.
\begin{enumerate}[label=(\alph*)]
\item \emph{The event.}
On $A_n$, every $\widehat{\mathrm{se}}_a$ is positive, so for every $q\in\mathbb R$,
\[
\begin{aligned}
\theta_{e,-}\ge\hat\theta_{e,-}-q\,\widehat{\mathrm{se}}_{e,-}
&\iff
\frac{\hat\theta_{e,-}-\theta_{e,-}}{\widehat{\mathrm{se}}_{e,-}}\le q,\\
\theta_{e,+}\le\hat\theta_{e,+}+q\,\widehat{\mathrm{se}}_{e,+}
&\iff
\frac{\theta_{e,+}-\hat\theta_{e,+}}{\widehat{\mathrm{se}}_{e,+}}\le q.
\end{aligned}
\]
All $2|\mathcal E|$ inequalities hold if and only if their maximum is at most $q$. With
\[
Q_n:=\max_{e\in\mathcal E}\max\Big\{\frac{\hat\theta_{e,-}-\theta_{e,-}}{\widehat{\mathrm{se}}_{e,-}},\,\frac{\theta_{e,+}-\hat\theta_{e,+}}{\widehat{\mathrm{se}}_{e,+}}\Big\},
\]
the event in the corollary therefore coincides with $\{Q_n\le\hat q\}$ on $A_n$.
\item \emph{The limit.}
For $z\in\mathbb R^{2|\mathcal E|}$ and $v\in(0,\infty)^{2|\mathcal E|}$, let
\[
\Lambda(z,v):=\max_{e\in\mathcal E}\max\Big\{\frac{z_{e,-}}{v_{e,-}^{1/2}},\,-\frac{z_{e,+}}{v_{e,+}^{1/2}}\Big\},
\]
which is continuous as the maximum of finitely many continuous functions.
Since $\widehat{\mathrm{se}}_a=(\hat V_a/n)^{1/2}$, multiplying numerator and denominator by $\sqrt n$ yields $Q_n=\Lambda\big(\sqrt n(\hat\theta-\theta),\hat v\big)$ with $\hat v:=(\hat V_a)_a$.
By Step~1, $\sqrt n(\hat\theta-\theta)\to Z$ in distribution, and $\hat v\to v:=(V_a)_a$ in probability, with a constant limit.
Slutsky's lemma yields $\big(\sqrt n(\hat\theta-\theta),\hat v\big)\to(Z,v)$ jointly in distribution, and the continuous mapping theorem yields
\[
Q_n\to Q:=\Lambda(Z,v)\quad\text{in distribution.}
\]
Let $F$ denote the distribution function of $Q$.
\end{enumerate}

\smallskip
\noindent\emph{Step 3: covariance estimator.}
We show that the empirical second-moment matrix of the estimated scores is consistent for $\Sigma$.
Let $\hat\psi:=(\hat\psi_a)_a$ collect the estimated scores of Step~7 of the proof of Proposition~\ref{prop:agg_inference}, formed for each aggregate, and let
\[
\hat\Sigma:=\frac1n\sum_{i=1}^n\hat\psi(O_i)\,\hat\psi(O_i)',
\]
whose diagonal entries are the plug-in variances $\hat V_a$.
Step~7, applied to each aggregate, yields $\|\hat\psi_a-\psi_a\|_n=o_p(1)$ for every $a$. By the law of large numbers, $\|\psi_a\|_n=O_p(1)$, and hence $\|\hat\psi_a\|_n\le\|\hat\psi_a-\psi_a\|_n+\|\psi_a\|_n=O_p(1)$.
Fix two coordinates $a$ and $a'$. Adding and subtracting $\psi_a\hat\psi_{a'}$ and applying the Cauchy--Schwarz inequality to each average yields
\[
\begin{aligned}
\Big|\hat\Sigma_{aa'}-\frac1n\sum_{i=1}^n\psi_a(O_i)\,\psi_{a'}(O_i)\Big|
&\le\frac1n\sum_{i=1}^n\big|(\hat\psi_a-\psi_a)(O_i)\,\hat\psi_{a'}(O_i)\big|\\
&\quad+\frac1n\sum_{i=1}^n\big|\psi_a(O_i)\,(\hat\psi_{a'}-\psi_{a'})(O_i)\big|\\
&\le\|\hat\psi_a-\psi_a\|_n\,\|\hat\psi_{a'}\|_n+\|\psi_a\|_n\,\|\hat\psi_{a'}-\psi_{a'}\|_n=o_p(1).
\end{aligned}
\]
Since $\E|\psi_a\psi_{a'}|\le(V_aV_{a'})^{1/2}<\infty$, the law of large numbers yields convergence of the average $n^{-1}\sum_i\psi_a(O_i)\psi_{a'}(O_i)$ to $\Sigma_{aa'}$ in probability. Hence $\hat\Sigma\to\Sigma$ in probability.

\smallskip
\noindent\emph{Step 4: bootstrap distribution.}
We show that the conditional distribution function $\hat F$ of $Q^\ast$ given the data converges uniformly to $F$.
\begin{enumerate}[label=(\alph*)]
\item \emph{Conditional law.}
Given the data, the scores $\hat\psi(O_i)$ are fixed, and $Z^\ast:=(Z^\ast_a)_a=n^{-1/2}\sum_iU_i\,\hat\psi(O_i)$ is a linear combination of the independent standard normal $U_i$.
Conditionally on the data, $Z^\ast$ is therefore exactly normal with mean zero and covariance $n^{-1}\sum_i\hat\psi(O_i)\hat\psi(O_i)'=\hat\Sigma$.
On $A_n$, $Q^\ast=\Lambda(Z^\ast,\hat v)$, and $\hat v$ is the diagonal of $\hat\Sigma$ by Step~3.
For a positive semidefinite matrix $S$ with positive diagonal entries, let $F_S$ be the distribution function of $\Lambda(Y_S,\operatorname{diag}S)$ with $Y_S\sim N(0,S)$.
Then $\hat F=F_{\hat\Sigma}$ on $A_n$ and $F=F_\Sigma$.
Since the diagonal entries of $S$ are positive, each term in $\Lambda(Y_S,\operatorname{diag}S)$ is a coordinate of $Y_S$, up to sign, divided by its positive standard deviation, and hence standard normal. As the maximum of finitely many standard normal variables, $\Lambda(Y_S,\operatorname{diag}S)$ has a continuous distribution function $F_S$, also if $S$ is singular.
In particular, $F$ is continuous, because the diagonal entries $V_a$ of $\Sigma$ are positive, and so is $\hat F$ on $A_n$, where the diagonal entries $\hat V_a$ of $\hat\Sigma$ are positive.
\item \emph{Pointwise convergence.}
Let $(S_m)$ be a deterministic sequence of positive semidefinite matrices with $S_m\to\Sigma$.
The characteristic functions $t\mapsto\exp(-t'S_mt/2)$ of $Y_{S_m}$ converge pointwise to that of $Y_\Sigma$, so $Y_{S_m}\to Y_\Sigma$ in distribution by L\'evy's continuity theorem.
Since $\operatorname{diag}S_m\to\operatorname{diag}\Sigma$, whose entries are positive, Slutsky's lemma and the continuous mapping theorem yield $\Lambda(Y_{S_m},\operatorname{diag}S_m)\to\Lambda(Y_\Sigma,\operatorname{diag}\Sigma)$ in distribution.
Since $F$ is continuous by (a), $F_{S_m}(x)\to F_\Sigma(x)=F(x)$ for every $x$.
The map $S\mapsto F_S(x)$ is therefore continuous at $\Sigma$, and by Step~3 and the continuous mapping theorem,
\[
\hat F(x)=F_{\hat\Sigma}(x)\to F(x)\quad\text{in probability, for every }x\in\mathbb R.
\]
\item \emph{Uniform convergence.}
The following argument is P\'olya's theorem, which we spell out because the convergence in (b) holds in probability.
Fix $\varepsilon>0$. Since $F$ is continuous with limits $0$ and $1$, there exist points $x_1<\dots<x_m$ with $F(x_1)\le\varepsilon$, $F(x_m)\ge1-\varepsilon$ and $F(x_{j+1})-F(x_j)\le\varepsilon$ for all $j$.
For $x\in[x_j,x_{j+1}]$, the monotonicity of $\hat F$ and $F$ yields
\[
\begin{aligned}
\hat F(x)-F(x)&\le\hat F(x_{j+1})-F(x_j)\le\hat F(x_{j+1})-F(x_{j+1})+\varepsilon,\\
\hat F(x)-F(x)&\ge\hat F(x_j)-F(x_{j+1})\ge\hat F(x_j)-F(x_j)-\varepsilon.
\end{aligned}
\]
For $x<x_1$, both $\hat F(x)\le\hat F(x_1)\le|\hat F(x_1)-F(x_1)|+\varepsilon$ and $F(x)\le\varepsilon$, and for $x>x_m$ the same bounds hold for $1-\hat F$ and $1-F$ at $x_m$. Hence
\[
\sup_{x\in\mathbb R}|\hat F(x)-F(x)|\le\max_{j=1,\dots,m}|\hat F(x_j)-F(x_j)|+\varepsilon.
\]
The maximum is over finitely many points and converges to zero in probability by (b). Since $\varepsilon$ is arbitrary, $\sup_x|\hat F(x)-F(x)|\to0$ in probability.
\end{enumerate}

\smallskip
\noindent\emph{Step 5: the critical value.}
We show that $F(\hat q)\to1-\alpha$ in probability.
The quantile is $\hat q:=\inf\{x:\hat F(x)\ge1-\alpha\}$.
On $A_n$, the distribution function $\hat F$ is continuous by Step~4(a), so $\hat F(\hat q)=1-\alpha$, and by Step~4(c),
\[
\big|F(\hat q)-(1-\alpha)\big|=\big|F(\hat q)-\hat F(\hat q)\big|\le\sup_{x\in\mathbb R}|\hat F(x)-F(x)|\to0\quad\text{in probability.}
\]

\smallskip
\noindent\emph{Step 6: coverage.}
We combine Steps 2 and 5.
Fix $\delta\in(0,\min\{\alpha,1-\alpha\})$. Since $F$ is continuous, there exist points $x_\delta$ and $y_\delta$ with $F(x_\delta)=1-\alpha-\delta$ and $F(y_\delta)=1-\alpha+\delta$.
Since $F$ is nondecreasing, $\hat q<x_\delta$ implies $F(\hat q)\le1-\alpha-\delta$, and $\hat q>y_\delta$ implies $F(\hat q)\ge1-\alpha+\delta$. By Step~5,
\[
\Pp(\hat q<x_\delta)\le\Pp\{F(\hat q)\le1-\alpha-\delta\}\to0,
\qquad
\Pp(\hat q>y_\delta)\le\Pp\{F(\hat q)\ge1-\alpha+\delta\}\to0.
\]
The inclusions
\[
\{Q_n\le x_\delta\}\subseteq\{Q_n\le\hat q\}\cup\{\hat q<x_\delta\},
\qquad
\{Q_n\le\hat q\}\subseteq\{Q_n\le y_\delta\}\cup\{\hat q>y_\delta\}
\]
yield
\[
\Pp(Q_n\le x_\delta)-\Pp(\hat q<x_\delta)\le\Pp(Q_n\le\hat q)\le\Pp(Q_n\le y_\delta)+\Pp(\hat q>y_\delta).
\]
By Step~2(b) and the continuity of $F$, $\Pp(Q_n\le x_\delta)\to1-\alpha-\delta$ and $\Pp(Q_n\le y_\delta)\to1-\alpha+\delta$, so
\[
1-\alpha-\delta\le\liminf_{n\to\infty}\Pp(Q_n\le\hat q)\le\limsup_{n\to\infty}\Pp(Q_n\le\hat q)\le1-\alpha+\delta.
\]
Since $\delta$ is arbitrary, $\Pp(Q_n\le\hat q)\to1-\alpha$.
By Step~2(a), the event in the corollary differs from $\{Q_n\le\hat q\}$ only outside $A_n$, and $\Pp(A_n)\to1$, which proves the claim.
\end{proof}

With Gaussian multipliers $U_i$, one per unit, this is a version of the multiplier bootstrap in \citet[Algorithm~1]{CALLAWAY2021200} for the influence functions of Table~\ref{tab:orth_scores_bounds_agg}.
For a fixed number of aggregates, the corollary can also be derived from \citet[Theorem~3.2]{chernozhukov2013gaussian}, applied to the standardized influence functions. Under additional moment and rate conditions, their results allow the number of aggregates to grow with $n$. This would require bounded higher moments of the standardized influence functions, such as fourth moments, a bound on the growth of the number of aggregates, and control of the remainders and the score errors uniformly over the aggregates, at a rate faster than $(\log|\mathcal E|)^{-1/2}$.
If clusters of units, such as households or regions, are sampled independently, the scores of the units are summed within clusters before the variance is computed, and the bootstrap draws one multiplier per cluster, as in \citet{CALLAWAY2021200}. This extension goes beyond the i.i.d.\ sampling of Proposition~\ref{prop:agg_inference}.
The interval above and the corollary use the plug-in scores and therefore require Assumption~\ref{ass:agg_inference}\ref{ass:agg_inference_smooth}, for every aggregate in $\mathcal E$ in the case of the corollary, which excludes the cancellation of cellwise biases.
For cellwise inputs whose nonzero $\rho_k$ have both signs, Remark~\ref{rem:agg_cancellation} replaces $\hat V_\pm$ by a variance that does not depend on the estimated sign of $B_{\mathrm{agg}}$.

\begin{remark}[Dependence across cells]
\phantomsection\label{rem:agg_dependence}
If the aggregate consists of the single cell $k$, then $w_k=1$ and $\xi_k\equiv0$, and the score reduces to $(I_k/\pi_k)\,\psi_{\theta_\pm}(W_k)$, with $\psi_{\theta_\pm}$ from Table~\ref{tab:orth_scores_bounds_intro} for cell $k$.
Its variance divided by $n$ is $\E_k[\psi_{\theta_\pm}^2]/(n\pi_k)$. With $\pi_k$ replaced by $n_k/n$, the plug-in standard error is
\[
\big(\hat V_\pm/n\big)^{1/2}=\Big\{\frac{1}{n_k^{2}}\sum_{i:\,I_{ik}=1}\hat\psi_{\theta_\pm}(W_{ik})^2\Big\}^{1/2},
\]
which is the standard error of Theorem~\ref{thm:dml_calibrated_bounds_intro} for cell $k$ computed from the mean of the squared scores.
For several cells, the covariances across cells enter, with the signs described after \eqref{eq:agg_cross_cell_cov} for units on the same side of both comparisons.
If the stacked observations $(\Del Y_{K_i},D_{K_i},X_i,K_i)$ are treated as independent draws from the mixture law, the standard error ignores these covariances and the terms from the estimated weights, and it can be too small or too large.
\end{remark}

\begin{remark}[Aggregate and cellwise inputs]
\phantomsection\label{rem:agg_instances}
Suppose that the analyst bounds the three sensitivity inputs by $\bar\rho$, $c_Y$ and $c_\mu>0$.
Under cellwise inputs, $|\rho_k|\le\bar\rho$, $R^2_{Y-g_s\sim g-g_s,k}\le c_Y$ and $\mu_k^2\le c_\mu$ hold in every cell.
Under aggregate inputs, $|\rho_{\mathrm{agg}}|\le\bar\rho$ and $R^2_{Y-g_s\sim g-g_s,\mathrm{agg}}\le c_Y$ hold for the aggregate, and $\mu_k^2\le c_\mu$ again holds in every cell, because both specifications calibrate the treatment side cell by cell.
The cellwise bounds imply the aggregate bounds, by \eqref{eq:RY_agg} and the Cauchy--Schwarz argument after \eqref{eq:agg_bias_general}, so the cellwise specification is the stronger assumption.
This remark shows that its bound is narrower by a factor that is identified.

Both bias functions are largest at the same calibration.
By Proposition~\ref{prop:qg_calibration_properties}(iii), the ratio $r_k$ is nonincreasing in $\mu_k^2$, so $C_D(r_k)$ is nondecreasing in $\mu_k^2$, and so is $C_D(r_{\mathrm{agg}})$, because $C_D(r_{\mathrm{agg}})^2\nu_{\mathrm{agg},s}^2=\sum_kw_k\,C_D(r_k)^2\,\nu_{s,k}^2$. The scales $S_k$ and $S_{\mathrm{agg}}$ do not depend on the calibration.
Both bias functions are therefore largest at $\mu_k^2=c_\mu$ for all $k$, where we evaluate $r_k$ and $r_{\mathrm{agg}}$ from now on, so that $r_{\mathrm{agg}}<1$. Define
\[
\beta:=\frac{\sum_{k\in\mathcal K}w_k\,C_D(r_k)\,S_k}{C_D(r_{\mathrm{agg}})\,S_{\mathrm{agg}}}.
\]
The factor $\beta$ is the ratio of the weighted sum of the cellwise bias bounds to the aggregate bias bound, both without the outcome-side factor.
By the Cauchy--Schwarz argument after \eqref{eq:agg_bias_general}, $\beta\in(0,1]$, and $\beta=1$ if and only if $\sigma_{s,k}$ is proportional to $C_D(r_k)\,\nu_{s,k}$ across the cells with $w_k>0$.

The largest cellwise bias $\bar b^{(2)}_{\mathrm{agg}}$ is attained at $\rho_k=\bar\rho$ and $R^2_{Y-g_s\sim g-g_s,k}=c_Y$, and the largest aggregate bias $\bar b^{(1)}_{\mathrm{agg}}$ at $|\rho_{\mathrm{agg}}|=\bar\rho$ and $R^2_{Y-g_s\sim g-g_s,\mathrm{agg}}=c_Y$. Hence
\[
\bar b^{(2)}_{\mathrm{agg}}=\bar\rho\,\sqrt{c_Y}\sum_{k\in\mathcal K}w_k\,C_D(r_k)\,S_k=\beta\,\bar\rho\,\sqrt{c_Y}\,C_D(r_{\mathrm{agg}})\,S_{\mathrm{agg}}=\beta\,\bar b^{(1)}_{\mathrm{agg}}.
\]
The aggregate bound is therefore wider by the factor $1/\beta$, which is the price of the weaker assumption, and the two bounds coincide only if $\beta=1$.
This is the comparison of Section~\ref{subsec:agg_cellwise}, where the treatment side is bounded by $1-R^2_{\alpha\sim\alpha_s,k}\le c_\alpha$ instead of calibrated, with $C_D(r_k)\,\nu_{s,k}$ in place of $\nu_{s,k}\{c_\alpha/(1-c_\alpha)\}^{1/2}$.
For a fixed calibration $(\mu_k^2)_{k\in\mathcal K}$, the same comparison holds with $r_k$ and $r_{\mathrm{agg}}$ evaluated at that calibration.

The gap arises because the aggregate bounds restrict only weighted averages of the cellwise inputs, so that $R^2_{Y-g_s\sim g-g_s,k}>c_Y$ is admissible in some cells.
The aggregate worst case concentrates the outcome-side confounding in the cells where the treatment-side factor $C_D(r_k)\,\nu_{s,k}$ is large relative to $\sigma_{s,k}$.
Indeed, let $\rho_k=\bar\rho$ and let $C_{Y,k}$ be proportional to $C_D(r_k)\,\nu_{s,k}/\sigma_{s,k}$, scaled such that $R^2_{Y-g_s\sim g-g_s,\mathrm{agg}}=c_Y$. Then the Cauchy--Schwarz inequality holds with equality, so that $|\rho_{\mathrm{agg}}|=\bar\rho$ and $\sum_kw_kB_k=\bar b^{(1)}_{\mathrm{agg}}$, provided that $R^2_{Y-g_s\sim g-g_s,k}\le1$ in every cell.

The factor $\beta$ depends only on the weights, the short-regression scales $\sigma_{s,k}^2$ and $\nu_{s,k}^2$ and the calibrated moments $\nu_k^2(c_\mu)$, which are identified.
It can be estimated by plug-in and reported with the two bounds, which shows how much of the width of the aggregate bound is due to the weaker assumption.
At equal input values, the same factor relates the two bias functions. With $\rho_k=\rho_{\mathrm{agg}}$ and $R^2_{Y-g_s\sim g-g_s,k}=R^2_{Y-g_s\sim g-g_s,\mathrm{agg}}$ for all $k$, the cellwise bound $b^{(2)}_{\mathrm{agg}}$ equals $\beta\,b^{(1)}_{\mathrm{agg}}$, so the two specifications are not reparametrizations of each other, and the choice between them is a choice of assumption.
\end{remark}

\begin{remark}[Cancellation of cellwise biases]
\phantomsection\label{rem:agg_cancellation}
Proposition~\ref{prop:agg_inference} does not apply to cellwise inputs whose nonzero $\rho_k$ have both signs and whose cellwise biases cancel in $B_{\mathrm{agg}}$. With a common sign, the biases cannot cancel, because every nonzero $B_k$ has the sign of $\rho_k$.
The problem is the kink of the absolute value in $\theta_{\mathrm{agg},\pm}=\theta_{\mathrm{agg},s}\pm|B_{\mathrm{agg}}|$. If $B_{\mathrm{agg}}$ is of order $n^{-1/2}$ or smaller, the estimated sign $\operatorname{sgn}(\hat B_{\mathrm{agg}})$ in the plug-in scores of Table~\ref{tab:orth_scores_bounds_agg} is wrong with nonvanishing probability, and the endpoint estimators are not asymptotically normal. A wrong sign selects the variance of the other endpoint, which can be too small, so the plug-in bounds can undercover.

A standard error without the estimated sign avoids this. Let $\psi_{B_{\mathrm{agg}}}$ be the bias score $\psi_{b^{(2)}_{\mathrm{agg}}}$ of Table~\ref{tab:orth_scores_bounds_agg} without its sign, let $V^{(\pm)}:=\E[\{\psi_{\theta_{\mathrm{agg},s}}\pm\psi_{B_{\mathrm{agg}}}\}^2]$ with plug-in estimators $\hat V^{(\pm)}$, and
\[
\widetilde{\mathrm{se}}:=\big\{\max(\hat V^{(+)},\hat V^{(-)})/n\big\}^{1/2}.
\]
Heuristically, the bounds $\hat\theta_{\mathrm{agg},-}-z_\alpha\widetilde{\mathrm{se}}$ and $\hat\theta_{\mathrm{agg},+}+z_\alpha\widetilde{\mathrm{se}}$ are valid whatever the value of $B_{\mathrm{agg}}$, uniformly over the inputs for a fixed data-generating process and fixed $(\mu_k^2)_{k\in\mathcal K}$.
For a sign $s$ with $s\,B_{\mathrm{agg}}\ge0$, the inequality $|\hat B_{\mathrm{agg}}|\ge s\,\hat B_{\mathrm{agg}}$ places each estimated endpoint outside the auxiliary endpoint $\hat\theta_{\mathrm{agg},s}\pm s\,\hat B_{\mathrm{agg}}$. The auxiliary endpoint has no kink and is asymptotically normal with variance $V^{(+)}$ or $V^{(-)}$, so a bound with standard error $\widetilde{\mathrm{se}}$ covers it.

The standard error $\widetilde{\mathrm{se}}$ is conservative for one of the endpoints, also when $B_{\mathrm{agg}}$ is far from zero. A pretest returns to the plug-in standard errors $\widehat{\mathrm{se}}_\pm$ of Proposition~\ref{prop:agg_inference} if $\hat t:=|\hat B_{\mathrm{agg}}|/\widehat{\mathrm{se}}_B>\kappa_n$, where $\widehat{\mathrm{se}}_B$ is the standard error of $\hat B_{\mathrm{agg}}$ computed from $\psi_{B_{\mathrm{agg}}}$.
The rule is analogous to the moment selection $t$-test in the generalized moment selection procedure of \citet[Section~4.1]{andrews2010inference}, their function $\varphi^{(1)}$, which treats a moment inequality as slack if its $t$-statistic exceeds $\kappa_n$. Here $|B_{\mathrm{agg}}|$ takes the role of the slack.
As in their Assumptions GMS2 and GMS4, $\kappa_n\to\infty$ with $\kappa_n/\sqrt n\to0$, and we use their choice $\kappa_n=(\log n)^{1/2}$.
The rule uses a wrong sign only if the estimation error of $\hat B_{\mathrm{agg}}$ exceeds $\kappa_n$ standard errors, which has vanishing probability because $\kappa_n\to\infty$. If $B_{\mathrm{agg}}\neq0$ is fixed, $\hat t$ grows at the rate $\sqrt n$, and because $\kappa_n/\sqrt n\to0$ the rule selects the plug-in standard errors with probability tending to one.
\end{remark}

\clearpage
\section{Appendix~\thesection. Monte Carlo Design and Additional Results}
\label{app:add_simulations}

This appendix states the data-generating process of Section~\ref{sec:mc_sim}, the computation of the oracle sensitivity parameters and the implementation of the estimators.
It also summarizes the coverage for three further designs, for gradient-boosted learners and for $n=500$.

\subsection{Designs and Constants}
\label{subsec:app:designs}

The simulation has four designs.
The main design of Section~\ref{sec:mc_sim} assigns the cohorts simultaneously and compares each cohort with the never-treated group.
The other three designs replace the never-treated controls by not-yet-treated controls, the simultaneous assignment by the sequential assignment of Appendix~\ref{subsec:app:assignment}, or both.
All four designs share the outcome model of Appendix~\ref{subsec:app:dgp_design_details} and the design values $\mu^2=0.15$ and $\gamma=3.8$, which set the confounding strength.
In the main design, these values imply oracle values of $R^2_{Y-g_s\sim g-g_s,k}$ from $0.10$ to $0.27$ and of $1-R^2_{\alpha\sim\alpha_s,k}$ from $0.16$ to $0.32$ (Table~\ref{tab:oracle_params_dgp1_nt}).
Table~\ref{tab:app:constants} collects the constants of the designs and of the estimation.

\begin{table}[!t]
\caption{Constants of the Monte Carlo Designs and of the Estimation}
\label{tab:app:constants}
\small
\begin{tabular}{@{}>{\raggedright\arraybackslash}p{0.37\linewidth}>{\raggedright\arraybackslash}p{0.32\linewidth}l@{}}
\toprule
Constant & Value & Defined in \\
\midrule
Periods & $T=5$, $t=0,\dots,4$ & Appendix~\ref{subsec:app:dgp_design_details} \\
Treated cohorts & $\g\in\{2,3,4\}$ & Appendix~\ref{subsec:app:dgp_design_details} \\
Covariates & $X_i\sim\mathcal N(0,I_4)$ & Appendix~\ref{subsec:app:dgp_design_details} \\
Noise standard deviation & $\sigma_\varepsilon=5$ & Appendix~\ref{subsec:app:dgp_design_details} \\
Loading scale and base phase & $\gamma=3.8$, $\varphi_0=\pi/8$ & Appendix~\ref{subsec:app:dgp_design_details} \\
Design strength & $\mu^2=0.15$ & Appendix~\ref{subsec:app:assignment} \\
Clipping of the covariate assignment model & indices $[-2.5,2.5]$, probabilities $[0.05,0.95]$ & Appendix~\ref{subsec:app:assignment} \\
\midrule
Number of units & $n=5{,}000$ & Section~\ref{subsec:sim_results} \\
Replications & $2{,}000$ & Section~\ref{subsec:sim_results} \\
Confidence level & $0.90$, one-sided at each endpoint & Section~\ref{subsec:sim_results} \\
Cross-fitting folds & $5$ & Appendix~\ref{subsec:app:implementation} \\
Clipping of the estimated propensity scores & $[0.05,0.95]$ & Appendix~\ref{subsec:app:implementation} \\
Clipping of the long propensity & $\underline q=0.01$ & Appendix~\ref{subsec:app:implementation} \\
Lower limits of $\hat\nu_s^2$ and $\hat r$ & $10^{-3}$, $0.01$ & Appendix~\ref{subsec:app:implementation} \\
Gauss--Hermite nodes & $64$ (calibration map), $32$ (oracle) & Appendices~\ref{subsec:app:implementation} and~\ref{subsec:app:oracle} \\
Sign rule for the aggregates & $\kappa_n=(\log n)^{1/2}$ & Appendix~\ref{subsec:app:implementation} \\
Oracle draw & $500{,}000$ units & Appendix~\ref{subsec:app:oracle} \\
\bottomrule
\end{tabular}
\end{table}

\subsection{Outcome Model}
\label{subsec:app:dgp_design_details}

The panel has $T=5$ periods $t=0,\dots,4$, the cohorts are $\g\in\{2,3,4,\infty\}$, and the covariates are $X_i=(X_{i1},\dots,X_{i4})^\top\sim\mathcal N(0,I_4)$.
The covariate effect on the untreated outcome in period $t$ is
\begin{equation*}
  f_t(X_i)=210+\frac{t+1}{T}\bigl(27.4\,X_{i1}+13.7\,X_{i2}+13.7\,X_{i3}+13.7\,X_{i4}\bigr).
\end{equation*}
Its covariate index is the outcome index of DGP~1 in \citet{SANTANNA2020101}, and its coefficients grow linearly in $t$, as the covariate coefficients $\beta_t=t$ in \citet[Supplementary Appendix~SC]{CALLAWAY2021200}.
The unit effect $\alpha_i\sim\mathcal N(j_i,1)$ is centered at the position $j_i\in\{0,1,2,3\}$ of the cohort of unit $i$ in the adoption order, with the never-treated group last.
The time effect is $\lambda_t=t$, and the noise terms $\varepsilon_{it}$ are independent $\mathcal N(0,\sigma_\varepsilon^2)$ draws with $\sigma_\varepsilon=5$.

The factor $A_i\sim\mathcal N(0,1)$ is a time-invariant unit trait, independent of $X_i$, and the loading $L_{it}$ is its effect on the outcome in period $t$.
The loading follows a cycle over the panel, so the violation of parallel trends that it creates is bounded and changes sign over calendar time, like the periodic violations in Section~\ref{subsec:confounding_choice}.
All units share the cycle but differ in how strongly and when it affects them.
A sine component, with a positive amplitude that increases in $X_{i1}$ and decreases in $X_{i2}$, determines how strongly the cycle affects a unit.
A cosine component, with an amplitude of mean zero that depends on $X_{i3}$, shifts the cycle earlier or later for each unit.
The design maps calendar time to $u_t=t/(T-1)\in[0,1]$ and draws two amplitudes for each unit,
\begin{align*}
  a_i &= \tfrac{1}{2}\Bigl(1 + \tanh\bigl(0.8 + 0.6\,X_{i1} - 0.5\,X_{i2} + 0.15\,\nu_{i1}\bigr)\Bigr) \in (0, 1),
  \\
  c_i &= \tanh\bigl(1.2\,X_{i3} + 0.15\,\nu_{i2}\bigr) \in (-1, 1),
\end{align*}
where $\nu_{i1}$ and $\nu_{i2}$ are independent $\mathcal N(0,1)$ draws, independent of $(X_i,A_i)$.
The loading is
\begin{equation}\label{eq:dgp_loading}
  L_{it}
  = \frac{\gamma}{\sqrt{2}}
    \Bigl( a_i \sin\bigl(2\pi u_t + \varphi_0\bigr)
         + c_i \cos\bigl(2\pi u_t + \varphi_0\bigr) \Bigr),
  \qquad \varphi_0 = \pi/8 .
\end{equation}
Because $a_i^2+c_i^2<2$, the loading is bounded, $|L_{it}|<\gamma$.
The base phase $\varphi_0$ ensures $\sin(2\pi u_{t_1}+\varphi_0)\neq\sin(2\pi u_{t_0}+\varphi_0)$ in every cell, so the sine component changes in every cell, in the same direction for all units.

The treatment effect is
\begin{equation*}
  \tau_{it}=(1+0.1\,X_{i1})\,(t-G_i+1)\,\1(t\ge G_i),
\end{equation*}
which adds heterogeneity in $X_{i1}$ to the dynamic effect $t-G_i+1$ of \citet[Supplementary Appendix~SC]{CALLAWAY2021200}.
It is zero before adoption, equals $1+0.1\,X_{i1}$ in the adoption period and grows linearly with the time since adoption.
The potential and observed outcomes are
\begin{align*}
  Y_{it}(0)
  &= \alpha_i+\lambda_t+f_t(X_i)+L_{it} A_i+\varepsilon_{it},
  \qquad
  Y_{it}(1) = Y_{it}(0) + \tau_{it},
  \\
  Y_{it}
  &= Y_{it}(1)\,\1(t \geq G_i) + Y_{it}(0)\,\1(t < G_i),
\end{align*}
which is the model~\eqref{eq:panel} with $D_{it}=\1(t\ge G_i)$.

\subsection{Treatment Assignment}
\label{subsec:app:assignment}

The two designs differ in the conditional probability to which the quasi-Gaussian calibration is applied and in the order in which cohort membership is drawn.
Both are governed by the single strength $\mu^2\in[0,1/2)$.

\subsubsection{Covariate Assignment Probabilities}

Both assignment designs start from covariate assignment probabilities $p_{i,\g}$, which follow a multinomial logit model in $X_i$ with cohort-specific indices.
With $\operatorname{clip}_{[a,b]}(x)=\min\{\max\{x,a\},b\}$, the index of cohort $\g$ is
\begin{equation*}
  \chi_{i,\g}=\operatorname{clip}_{[-2.5,\,2.5]}\Bigl(0.75\Bigl(1-\frac{\g-2}{6}\Bigr)X_i^\top\beta_{\g}\Bigr),
  \qquad \g\in\{2,3,4\},
  \qquad \chi_{i,\infty}=0,
\end{equation*}
with the coefficient vectors
\begin{align*}
  \beta_2&=(-1,\,0.5,\,-0.25,\,-0.2)^\top,
  \\
  \beta_3&=(-0.2,\,-1,\,0.5,\,-0.25)^\top,
  \\
  \beta_4&=(-0.25,\,-0.2,\,-1,\,0.5)^\top.
\end{align*}
The probabilities are the clipped softmax probabilities, renormalized to sum to one over $\g'\in\{2,3,4,\infty\}$,
\begin{equation*}
  p_{i,\g}\propto\operatorname{clip}_{[0.05,\,0.95]}\Biggl(\frac{\exp(\chi_{i,\g})}{\sum_{\g'}\exp(\chi_{i,\g'})}\Biggr).
\end{equation*}
The never-treated group is the reference category with index zero.
Each treated cohort selects most strongly on a different covariate, and the factor $1-(\g-2)/6$ lowers the selection on $X_i$ from the first to the last treated cohort.
The logit scale $0.75$ and the vector $\beta_2$ follow the propensity score of DGP~1 in \citet{SANTANNA2020101}, whose last coefficient is $-0.1$ instead of $-0.2$.
The cohort-specific indices of a multinomial logit model follow \citet[Supplementary Appendix~SC]{CALLAWAY2021200}.
The probabilities $p_{i,\g}$ depend only on $X_i$.
They differ from the short probabilities $\Pp(G_i=\g\mid X_i)$, which average the long probabilities below over $A_i$.

\subsubsection{Simultaneous Assignment}

Under simultaneous assignment, each unit draws its cohort once, in a single multinomial draw before the first period.
The design applies the quasi-Gaussian calibration to the comparison of each treated cohort with the never-treated group and combines the calibrated comparisons into one multinomial distribution over all cohorts.
Each comparison is then a quasi-Gaussian transform of a probability that depends only on $X_i$, as equation~\eqref{eq:cellwise_propensity} below states.
For each treated cohort $\g\neq\infty$, define the covariate cell propensity against the never-treated group,
\begin{equation*}
    \tilde p^{\mathrm{short}}_{\mathrm{cell},i,\g} = \frac{p_{i,\g}}{p_{i,\g} + p_{i,\infty}},
\end{equation*}
and transform it by the calibration map in equation~\eqref{eq:qg_long_propensity} into the long cell propensity,
\begin{equation*}
    p^{\mathrm{long}}_{\mathrm{cell},i,\g}
    = \Phi\!\left(\frac{\Phinv\!\big(\tilde p^{\mathrm{short}}_{\mathrm{cell},i,\g}\big)-\mu A_i}{\sqrt{1-\mu^2}}\right).
\end{equation*}
The long cell propensities are then converted back into multinomial assignment probabilities, with the never-treated group as the reference category.
The long odds of cohort $\g$ relative to never-treatment are
\begin{equation*}
  \mathrm{odds}^{\mathrm{long}}_{i,\g} = \frac{p^{\mathrm{long}}_{\mathrm{cell},i,\g}}{1 - p^{\mathrm{long}}_{\mathrm{cell},i,\g}},
\end{equation*}
and normalizing these odds yields the long cohort probabilities
\begin{equation}
\begin{aligned}
    \Pp(G_i=\g\mid X_i, A_i)
        &= \frac{\mathrm{odds}^{\mathrm{long}}_{i,\g}}{1 +\sum_{\g'\neq\infty}\mathrm{odds}^\mathrm{long}_{i,\g'}},
        \\
    \Pp(G_i=\infty\mid X_i, A_i)
        &= \frac{1}{1 + \sum_{\g'\neq\infty}\mathrm{odds}^\mathrm{long}_{i,\g'}}.
\end{aligned}
\label{eq:app_sim_long_multinomial}
\end{equation}
Cohort membership is drawn from this distribution.
The comparison of cohort $\g$ with the never-treated group conditions on $G_i\in\{\g,\infty\}$.
In this conditional probability, the common denominator $1+\sum_{\g'\neq\infty}\mathrm{odds}^{\mathrm{long}}_{i,\g'}$ of equation~\eqref{eq:app_sim_long_multinomial} cancels, so the odds of the other cohorts drop out,
\begin{equation}\label{eq:cellwise_propensity}
\begin{aligned}
  \Pp\bigl(G_i = \g \bigm| G_i \in \{\g, \infty\}, X_i, A_i\bigr)
  &= \frac{\Pp(G_i=\g\mid X_i,A_i)}{\Pp(G_i=\g\mid X_i,A_i)+\Pp(G_i=\infty\mid X_i,A_i)}
  \\
  &= \frac{\mathrm{odds}^{\mathrm{long}}_{i,\g}}{\mathrm{odds}^{\mathrm{long}}_{i,\g}+1}
  = p^{\mathrm{long}}_{\mathrm{cell},i,\g}.
\end{aligned}
\end{equation}
The comparison of cohort $\g$ with the never-treated group therefore follows the quasi-Gaussian transform of $\tilde p^{\mathrm{short}}_{\mathrm{cell},i,\g}$ with strength $\mu^2$, whatever the probabilities of the other cohorts.
By the calibration invariant, $\tilde p^{\mathrm{short}}_{\mathrm{cell},i,\g}$ is the average of $p^{\mathrm{long}}_{\mathrm{cell},i,\g}$ over $A_i\sim\mathcal N(0,1)$, whereas the short propensity $p_k(X_i)$ of the cell averages it over the distribution of $A_i$ given $X_i$ in the cell population.
Because the cell population is selected on $A_i$, the cell does not follow the quasi-Gaussian model with strength $\mu^2$ exactly, and its strength $\mu_k^2$ in general differs from $\mu^2$.
In the main design, the difference is small (Table~\ref{tab:oracle_params_dgp1_nt}).

\subsubsection{Sequential Assignment}

Under sequential assignment, cohort membership is drawn in adoption order.
At each treated cohort, only the units that have not adopted earlier can adopt.
The quasi-Gaussian calibration is therefore applied to the adoption hazard, the conditional probability of adoption at a cohort given no earlier adoption, not to the comparison of two cohorts.

In the covariate assignment model, a unit that has not adopted before period $\g$ adopts in period $\g$ with the conditional probability
\begin{equation*}
  \tilde h^{\mathrm{short}}_{i,\g} = \frac{p_{i,\g}}{\sum_{\g'\ge \g}p_{i,\g'}},
\end{equation*}
where the sum is over the treated cohorts that adopt in period $\g$ or later and the never-treated group.
The covariate assignment probabilities factor into these sequential decisions,
\begin{equation*}
  p_{i,\g} = \tilde h^{\mathrm{short}}_{i,\g}\prod_{\g'<\g}\bigl(1-\tilde h^{\mathrm{short}}_{i,\g'}\bigr),
\end{equation*}
the probability of no adoption before period $\g$ times the probability of adoption in period $\g$.
Because it is formed from the covariate assignment probabilities, $\tilde h^{\mathrm{short}}_{i,\g}$ depends only on $X_i$ and does not change with the units that adopted at earlier cohorts.
The calibration map transforms it into
\begin{equation*}
    h^{\mathrm{long}}_{i,\g} = \Phi\!\left(\frac{\Phinv\!\big(\tilde h^{\mathrm{short}}_{i,\g}\big)-\mu A_i}{\sqrt{1-\mu^2}}\right).
\end{equation*}
Assignment then proceeds cohort by cohort, and all units are eligible at the first treated cohort.
At cohort $\g$, a unit that has not adopted yet adopts with probability $h^{\mathrm{long}}_{i,\g}$ and otherwise remains eligible for the next cohort.
Units that have not adopted after the last treated cohort form the never-treated group.
The realized cohort is the first cohort at which a unit adopts, in line with the definition of $G_i$ as the first treated period.
The long cohort probabilities are
\begin{equation*}
\begin{aligned}
    \Pp(G_i = \g\mid X_i,A_i)
    &= h^{\mathrm{long}}_{i,\g} \prod_{\g'<\g}\big(1-h^{\mathrm{long}}_{i,\g'}\big),
    \\
    \Pp(G_i = \infty\mid X_i,A_i)
    &= \prod_{\g'\neq\infty}\big(1-h^{\mathrm{long}}_{i,\g'}\big),
\end{aligned}
\end{equation*}
the sequential counterpart of equation~\eqref{eq:app_sim_long_multinomial}.
Both designs therefore have long cohort probabilities $\Pp(G_i = \g\mid X_i,A_i)$ in closed form.

\subsection{Confounding Structure}
\label{subsec:app:confounding_structure}

\begin{figure}[!t]
  \centering
  \includegraphics[width=0.62\linewidth]{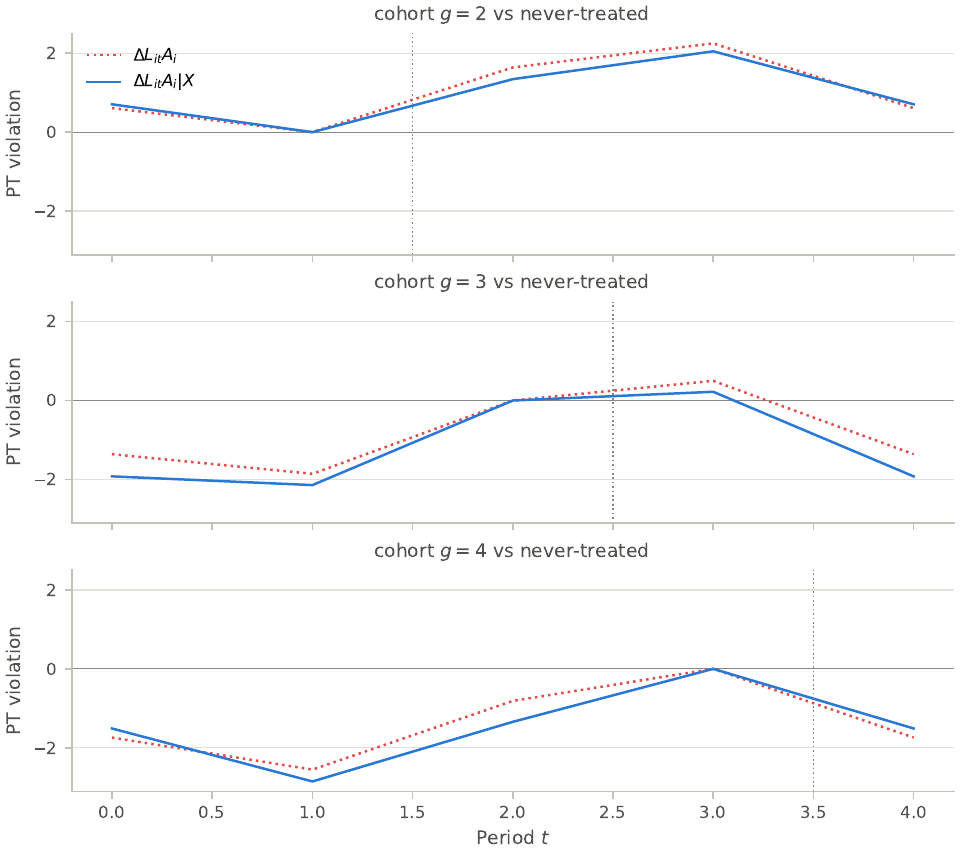}
  \caption{Violation of parallel trends for each treated cohort against the never-treated group, relative to the universal base period $t_0 = \g - 1$ ($\mu^2 = 0.15$, $\gamma = 3.8$), repeated from Figure~\ref{fig:pt_violation_nt}.
  Dotted: unconditional violation.
  Solid: conditional violation averaged over the cohort, the negative of the omitted-variable bias of the ATT.}
  \label{fig:app:pt_violation_nt}
\end{figure}

Figure~\ref{fig:app:pt_violation_nt} visualizes the violation of parallel trends of each treated cohort against the never-treated group in the cells $k=(\g,\g-1,t)$, relative to the universal base period $\g-1$.
Differencing removes the unit effect and leaves the term $\Del L_{ik}A_i$ of Section~\ref{subsec:sensitivity-params}.
The dotted line is the unconditional violation of parallel trends,
\begin{equation*}
  V_{\g}(t)
  := \E\bigl[\Del L_{ik} A_i \mid G_i = \g\bigr]
  - \E\bigl[\Del L_{ik} A_i \mid G_i = \infty\bigr].
\end{equation*}
The solid line is the conditional violation, averaged over the covariate distribution of the cohort,
\begin{equation*}
  \E\Bigl[\E\bigl[\Del L_{ik} A_i \mid X_i, G_i = \g\bigr]
  - \E\bigl[\Del L_{ik} A_i \mid X_i, G_i = \infty\bigr]\Bigm| G_i = \g\Bigr].
\end{equation*}
Because the ATT averages the conditional violation over cohort $\g$, the solid line at $t$ equals $\theta_{s,k}-\theta_k$, the negative of the omitted-variable bias of the ATT of cell $k$.
The two lines differ because the treated cohorts and the never-treated group have different covariate distributions.

To separate the conditional violation from the part that the difference in covariate distributions adds, write the loading in equation~\eqref{eq:dgp_loading} as $L_{it} = \gamma\bigl(a_i\, b_1(u_t) + c_i\, b_2(u_t)\bigr)$ with the time factors
\begin{equation*}
  b_1(u) = \tfrac{1}{\sqrt{2}}\sin\bigl(2\pi u + \varphi_0\bigr),
  \qquad
  b_2(u) = \tfrac{1}{\sqrt{2}}\cos\bigl(2\pi u + \varphi_0\bigr).
\end{equation*}
For a cell $k=(\g,t_0,t_1)$, the loading gap is then
\begin{equation*}
  \Del L_{ik}
  = \gamma\bigl(a_i\, \Del b_{1,k} + c_i\, \Del b_{2,k}\bigr),
  \qquad
  \Del b_{m,k} := b_m(u_{t_1}) - b_m(u_{t_0}).
\end{equation*}
Write $\varphi_t=2\pi u_t+\varphi_0$ for the phase of the cycle in period $t$, and $\bar\varphi_k=(\varphi_{t_0}+\varphi_{t_1})/2$ for the phase at the midpoint of the two periods of the cell.
By the formulas for differences of sines and of cosines,
\begin{equation}\label{eq:dgp_cell_confounder}
\begin{aligned}
  \Del b_{1,k} &= \sqrt{2}\,\sin\Bigl(\pi\,\frac{t_1-t_0}{T-1}\Bigr)\cos\bar\varphi_k,
  \\
  \Del b_{2,k} &= -\sqrt{2}\,\sin\Bigl(\pi\,\frac{t_1-t_0}{T-1}\Bigr)\sin\bar\varphi_k.
\end{aligned}
\end{equation}
Both time factors share the first factor, which ties the size of the confounding to the distance $|t_1-t_0|$ between the two periods.
It is largest at $|t_1-t_0| = (T-1)/2$ and smaller for shorter and for longer distances.
The second factor depends on the phase $\bar\varphi_k$ at the midpoint of the two periods and changes sign across cells, and the amplitudes $a_i$ and $c_i$ weight the two time factors by unit.

In the cells $k=(\g,\g-1,t)$ of the figure, the time factors are common to all units, so the unconditional violation is linear in them, with two scalars for each cohort,
\begin{equation}\label{eq:pt_violation_shape}
\begin{aligned}
  V_{\g}(t)
  &= \gamma\, \Del b_{1,k}\bigl(\E[a_i A_i \mid G_i = \g] - \E[a_i A_i \mid G_i = \infty]\bigr)
  \\
  &\quad
   + \gamma\, \Del b_{2,k}\bigl(\E[c_i A_i \mid G_i = \g] - \E[c_i A_i \mid G_i = \infty]\bigr).
\end{aligned}
\end{equation}

The amplitude noise terms $\nu_{i1}$ and $\nu_{i2}$ are independent of $(A_i, G_i)$ given $X_i$.
By the law of iterated expectations and this conditional independence, the sine scalar is
\begin{align*}
  &\E[a_i A_i \mid G_i = \g] - \E[a_i A_i \mid G_i = \infty]\\
  &\quad= \E\bigl[\E[a_i A_i \mid X_i, G_i = \g]\bigm| G_i = \g\bigr]
   - \E\bigl[\E[a_i A_i \mid X_i, G_i = \infty]\bigm| G_i = \infty\bigr]
  \\
  &\quad= \E\bigl[\E[a_i\mid X_i]\, \E[A_i \mid X_i, G_i = \g]\bigm| G_i = \g\bigr]
  \\
  &\quad\qquad - \E\bigl[\E[a_i\mid X_i]\, \E[A_i \mid X_i, G_i = \infty]\bigm| G_i = \infty\bigr].
\end{align*}
Adding and subtracting $\E\bigl[\E[a_i\mid X_i]\, \E[A_i \mid X_i, G_i = \infty]\bigm| G_i = \g\bigr]$ splits it into
\begin{equation}
  \label{eq:pt_violation_split}
  \begin{aligned}
  &\E\Bigl[\E[a_i\mid X_i] \bigl(\E[A_i \mid X_i, G_i = \g] - \E[A_i \mid X_i, G_i = \infty]\bigr)\Bigm| G_i = \g\Bigr]
  \\
  &\quad + \E\bigl[\E[a_i\mid X_i]\, \E[A_i \mid X_i, G_i = \infty]\bigm| G_i = \g\bigr]
  \\
  &\quad - \E\bigl[\E[a_i\mid X_i]\, \E[A_i \mid X_i, G_i = \infty]\bigm| G_i = \infty\bigr].
  \end{aligned}
\end{equation}
The first line of~\eqref{eq:pt_violation_split} is the contribution of the conditional violation of parallel trends to the sine scalar, and the difference of the two terms below it arises because the covariate distributions of the two groups differ.
The same decomposition holds for the cosine scalar.
Only the conditional term enters the omitted-variable bias of the ATT, so the bias can differ from the unconditional violation in the dotted line.

The conditional expectations are population quantities of the data-generating process.
For example,
\begin{equation*}
  \E[A_i \mid X_i, G_i = \g]
  = \frac{\E_{A_i}\bigl[A_i\, \Pp(G_i = \g \mid X_i, A_i)\bigr]}
         {\E_{A_i}\bigl[\Pp(G_i = \g \mid X_i, A_i)\bigr]},
\end{equation*}
where $\Pp(G_i = \g \mid X_i, A_i)$ is the long cohort probability in equation~\eqref{eq:app_sim_long_multinomial}.
For Figure~\ref{fig:app:pt_violation_nt}, both integrals over $A_i\sim\mathcal N(0,1)$ are computed by Gauss--Hermite quadrature with $32$ nodes, and the denominator is bounded below by $10^{-2}$.
The same holds for $\E[A_i \mid X_i, G_i = \infty]$.
The conditional mean amplitudes $\E[a_i \mid X_i]$ and $\E[c_i \mid X_i]$ are computed by Gauss--Hermite quadrature with $64$ nodes over the amplitude noise.
Both lines of Figure~\ref{fig:app:pt_violation_nt} are computed on a sample of $100{,}000$ units.
The dotted line is $V_{\g}(t)$ with the group means replaced by sample means.
The solid line replaces the sine and cosine scalars in equation~\eqref{eq:pt_violation_shape} by their conditional parts~\eqref{eq:pt_violation_split}, with the conditional expectations from the quadratures above and the outer expectation replaced by the average over the units of cohort $\g$ in the sample.

\subsection{Oracle Sensitivity Parameters}
\label{subsec:app:oracle}

The oracle values of the cellwise sensitivity parameters are population quantities of the data-generating process.
We compute them on a draw of $500{,}000$ units that is independent of the simulated panels.
For each cell, the long regression and the long propensity condition on $A_k=A_i$.
The long propensity follows from the long cohort probabilities of Appendix~\ref{subsec:app:assignment} at the realized $A_i$, truncated to $[0.01,0.99]$ as in the calibration map, and the long regression follows from the potential outcomes.
The short propensity and the conditional mean $\E[A_i\mid D_k,X_i]$ in the short regression are ratios of two averages over $A_i\sim\mathcal N(0,1)$, computed by Gauss--Hermite quadrature with $32$ nodes, with the denominator of the conditional mean bounded below by $10^{-2}$.
Sample moments over the cell population then yield $R^2_{Y-g_s\sim g-g_s,k}$, $R^2_{\alpha\sim\alpha_s,k}$ and $\rho_k$ in equation~\eqref{eq:R2_def_k}.
The cellwise strength $\mu_k^2$ solves $r(\mu_k^2)=R^2_{\alpha\sim\alpha_s,k}$, where the calibration map $r$ of equation~\eqref{eq:ralpha_mu} is computed as in the estimator of Appendix~\ref{subsec:app:implementation}.
The true cellwise effects are the means of $(1+0.1\,X_{i1})(t_1-\g+1)\,\1(t_1\ge\g)$ over the cell population of the same draw, taken over cohort $\g$ for the ATT, over its controls for the ATU and over both for the ATE.

\subsubsection{Oracle Strength across Designs}
\label{subsec:app:treatment_confounding}

Tables~\ref{tab:oracle_params_dgp1_nt} and~\ref{tab:oracle_params_dgp1_nyt}--\ref{tab:oracle_params_dgp1_seq_nyt} show that $\mu_k^2$ depends on the binary comparison that the assignment design and the control group define in each cell.
In the main design, each cell compares a cohort with the never-treated group, which is the comparison to which the design applies the calibration, and $\mu_k^2$ stays close to the design value $\mu^2=0.15$.
It differs from $\mu^2$ because the cell population is selected on $A_i$.

With not-yet-treated controls, the control group of a cell contains the cohorts that adopt after $\max(\g,t_1)$.
These cohorts are selected on $A_i$ by the same mechanism as cohort $\g$, so the comparison contains less differential selection on $A_i$, and $\mu_k^2$ lies below its value with never-treated controls.
All pre-treatment cells of a cohort share the control group of its adoption period and therefore the same $\mu_k^2$.
As $\max(\g,t_1)$ increases, later cohorts leave the control group, and $\mu_k^2$ rises to its value with never-treated controls, which it attains once only never-treated units remain.

Under sequential assignment, $\mu_k^2$ reflects the accumulation of selection over the cohort-specific assignment decisions.
A unit is never treated only if it is not selected at any cohort, and the same $A_i$ enters each of these decisions.
The comparison of an early cohort with the never-treated group therefore reflects more decisions on $A_i$, so $\mu_k^2$ is largest for the first cohort and declines along the adoption order.
With not-yet-treated controls, later cohorts remain in the control group until they adopt, which limits this accumulation.
As $\max(\g,t_1)$ increases, the comparison approaches the comparison with never-treated controls, and $\mu_k^2$ increases toward its value with never-treated controls.

\begin{table}[!t]
\caption{Oracle Sensitivity Parameters (simultaneous assignment, never-treated controls)}
\label{tab:oracle_params_dgp1_nt}
\small
\setlength{\tabcolsep}{3pt}
\renewcommand{\arraystretch}{0.9}
\begin{tabular}{lccccccccc}
\toprule
$(g, t_0, t_1)$ & Estimand & $R^2_{Y-g_s\sim g-g_s,k}$ & $1-R^2_{\alpha\sim\alpha_s,k}$ & $\rho_k$ & $\mu^2_k$ & $\sigma_{s,k}^2$ & $\nu_{s,k}^2$ & $\nu_k^2$ & $n_k$ \\
\midrule
(2, 1, 0) & ATE & 0.108 & 0.209 & -0.231 & 0.141 & 56.335 & 5.040 & 6.376 & 250766 \\
 & ATT &  & 0.318 & -0.170 & 0.143 &  & 6.090 & 8.926 &  \\
 & ATU &  & 0.289 & -0.157 & 0.140 &  & 6.041 & 8.500 &  \\
\midrule
(2, 1, 2) & ATE & 0.122 & 0.209 & -0.515 & 0.141 & 57.047 & 5.040 & 6.376 & 250766 \\
 & ATT &  & 0.318 & -0.302 & 0.143 &  & 6.090 & 8.926 &  \\
 & ATU &  & 0.289 & -0.440 & 0.140 &  & 6.041 & 8.500 &  \\
\midrule
(2, 1, 3) & ATE & 0.219 & 0.209 & -0.516 & 0.141 & 64.094 & 5.040 & 6.376 & 250766 \\
 & ATT &  & 0.318 & -0.326 & 0.143 &  & 6.090 & 8.926 &  \\
 & ATU &  & 0.289 & -0.414 & 0.140 &  & 6.041 & 8.500 &  \\
\midrule
(2, 1, 4) & ATE & 0.108 & 0.209 & -0.231 & 0.141 & 56.338 & 5.040 & 6.376 & 250766 \\
 & ATT &  & 0.318 & -0.170 & 0.143 &  & 6.090 & 8.926 &  \\
 & ATU &  & 0.289 & -0.157 & 0.140 &  & 6.041 & 8.500 &  \\
\midrule
(3, 2, 0) & ATE & 0.235 & 0.194 & 0.383 & 0.152 & 65.406 & 4.694 & 5.826 & 250297 \\
 & ATT &  & 0.308 & 0.318 & 0.153 &  & 5.416 & 7.822 &  \\
 & ATU &  & 0.281 & 0.217 & 0.151 &  & 5.327 & 7.413 &  \\
\midrule
(3, 2, 1) & ATE & 0.165 & 0.194 & 0.598 & 0.152 & 60.039 & 4.694 & 5.826 & 250297 \\
 & ATT &  & 0.308 & 0.442 & 0.153 &  & 5.416 & 7.822 &  \\
 & ATU &  & 0.281 & 0.403 & 0.151 &  & 5.327 & 7.413 &  \\
\midrule
(3, 2, 3) & ATE & 0.097 & 0.194 & -0.165 & 0.152 & 55.452 & 4.694 & 5.826 & 250297 \\
 & ATT &  & 0.308 & -0.063 & 0.153 &  & 5.416 & 7.822 &  \\
 & ATU &  & 0.281 & -0.181 & 0.151 &  & 5.327 & 7.413 &  \\
\midrule
(3, 2, 4) & ATE & 0.235 & 0.194 & 0.383 & 0.152 & 65.408 & 4.694 & 5.826 & 250297 \\
 & ATT &  & 0.308 & 0.318 & 0.153 &  & 5.416 & 7.822 &  \\
 & ATU &  & 0.281 & 0.217 & 0.151 &  & 5.327 & 7.413 &  \\
\midrule
(4, 3, 0) & ATE & 0.130 & 0.163 & 0.655 & 0.148 & 57.640 & 4.435 & 5.296 & 238083 \\
 & ATT &  & 0.260 & 0.423 & 0.149 &  & 4.812 & 6.498 &  \\
 & ATU &  & 0.263 & 0.503 & 0.148 &  & 4.924 & 6.680 &  \\
\midrule
(4, 3, 1) & ATE & 0.268 & 0.163 & 0.663 & 0.148 & 68.314 & 4.435 & 5.296 & 238083 \\
 & ATT &  & 0.260 & 0.510 & 0.149 &  & 4.812 & 6.498 &  \\
 & ATU &  & 0.263 & 0.429 & 0.148 &  & 4.924 & 6.680 &  \\
\midrule
(4, 3, 2) & ATE & 0.127 & 0.163 & 0.386 & 0.148 & 57.311 & 4.435 & 5.296 & 238083 \\
 & ATT &  & 0.260 & 0.379 & 0.149 &  & 4.812 & 6.498 &  \\
 & ATU &  & 0.263 & 0.170 & 0.148 &  & 4.924 & 6.680 &  \\
\midrule
(4, 3, 4) & ATE & 0.131 & 0.163 & 0.655 & 0.148 & 57.483 & 4.435 & 5.296 & 238083 \\
 & ATT &  & 0.260 & 0.423 & 0.149 &  & 4.812 & 6.498 &  \\
 & ATU &  & 0.263 & 0.503 & 0.148 &  & 4.924 & 6.680 &  \\
\bottomrule
\end{tabular}
\begin{tablenotes}
Computed on one draw of $500{,}000$ units with $\mu^2=0.15$, $\gamma=3.8$ and $\sigma_\varepsilon=5$.
\end{tablenotes}
\end{table}

\begin{table}[!t]
\caption{Oracle Sensitivity Parameters (simultaneous assignment, not-yet-treated controls)}
\label{tab:oracle_params_dgp1_nyt}
\small
\setlength{\tabcolsep}{3pt}
\renewcommand{\arraystretch}{0.9}
\begin{tabular}{lccccccccc}
\toprule
$(g, t_0, t_1)$ & Estimand & $R^2_{Y-g_s\sim g-g_s,k}$ & $1-R^2_{\alpha\sim\alpha_s,k}$ & $\rho_k$ & $\mu^2_k$ & $\sigma_{s,k}^2$ & $\nu_{s,k}^2$ & $\nu_k^2$ & $n_k$ \\
\midrule
(2, 1, 0) & ATE & 0.120 & 0.041 & -0.130 & 0.016 & 56.901 & 8.131 & 8.479 & 500000 \\
 & ATT &  & 0.044 & -0.140 & 0.035 &  & 6.865 & 7.180 &  \\
 & ATU &  & 0.055 & -0.098 & 0.016 &  & 10.388 & 10.988 &  \\
\midrule
(2, 1, 2) & ATE & 0.145 & 0.041 & -0.326 & 0.016 & 58.640 & 8.131 & 8.479 & 500000 \\
 & ATT &  & 0.044 & -0.302 & 0.035 &  & 6.865 & 7.180 &  \\
 & ATU &  & 0.055 & -0.259 & 0.016 &  & 10.388 & 10.988 &  \\
\midrule
(2, 1, 3) & ATE & 0.258 & 0.075 & -0.396 & 0.044 & 67.443 & 5.843 & 6.318 & 369276 \\
 & ATT &  & 0.085 & -0.317 & 0.056 &  & 5.975 & 6.532 &  \\
 & ATU &  & 0.116 & -0.297 & 0.043 &  & 7.417 & 8.392 &  \\
\midrule
(2, 1, 4) & ATE & 0.108 & 0.209 & -0.231 & 0.141 & 56.338 & 5.040 & 6.376 & 250766 \\
 & ATT &  & 0.318 & -0.170 & 0.143 &  & 6.090 & 8.926 &  \\
 & ATU &  & 0.289 & -0.157 & 0.140 &  & 6.041 & 8.500 &  \\
\midrule
(3, 2, 0) & ATE & 0.219 & 0.069 & 0.363 & 0.040 & 64.198 & 5.834 & 6.265 & 368807 \\
 & ATT &  & 0.105 & 0.441 & 0.069 &  & 5.905 & 6.594 &  \\
 & ATU &  & 0.100 & 0.185 & 0.036 &  & 7.420 & 8.244 &  \\
\midrule
(3, 2, 1) & ATE & 0.156 & 0.069 & 0.536 & 0.040 & 59.368 & 5.834 & 6.265 & 368807 \\
 & ATT &  & 0.105 & 0.528 & 0.069 &  & 5.905 & 6.594 &  \\
 & ATU &  & 0.100 & 0.334 & 0.036 &  & 7.420 & 8.244 &  \\
\midrule
(3, 2, 3) & ATE & 0.121 & 0.069 & -0.101 & 0.040 & 56.961 & 5.834 & 6.265 & 368807 \\
 & ATT &  & 0.105 & 0.018 & 0.069 &  & 5.905 & 6.594 &  \\
 & ATU &  & 0.100 & -0.122 & 0.036 &  & 7.420 & 8.244 &  \\
\midrule
(3, 2, 4) & ATE & 0.235 & 0.194 & 0.383 & 0.152 & 65.408 & 4.694 & 5.826 & 250297 \\
 & ATT &  & 0.308 & 0.318 & 0.153 &  & 5.416 & 7.822 &  \\
 & ATU &  & 0.281 & 0.217 & 0.151 &  & 5.327 & 7.413 &  \\
\midrule
(4, 3, 0) & ATE & 0.130 & 0.163 & 0.655 & 0.148 & 57.640 & 4.435 & 5.296 & 238083 \\
 & ATT &  & 0.260 & 0.423 & 0.149 &  & 4.812 & 6.498 &  \\
 & ATU &  & 0.263 & 0.503 & 0.148 &  & 4.924 & 6.680 &  \\
\midrule
(4, 3, 1) & ATE & 0.268 & 0.163 & 0.663 & 0.148 & 68.314 & 4.435 & 5.296 & 238083 \\
 & ATT &  & 0.260 & 0.510 & 0.149 &  & 4.812 & 6.498 &  \\
 & ATU &  & 0.263 & 0.429 & 0.148 &  & 4.924 & 6.680 &  \\
\midrule
(4, 3, 2) & ATE & 0.127 & 0.163 & 0.386 & 0.148 & 57.311 & 4.435 & 5.296 & 238083 \\
 & ATT &  & 0.260 & 0.379 & 0.149 &  & 4.812 & 6.498 &  \\
 & ATU &  & 0.263 & 0.170 & 0.148 &  & 4.924 & 6.680 &  \\
\midrule
(4, 3, 4) & ATE & 0.131 & 0.163 & 0.655 & 0.148 & 57.483 & 4.435 & 5.296 & 238083 \\
 & ATT &  & 0.260 & 0.423 & 0.149 &  & 4.812 & 6.498 &  \\
 & ATU &  & 0.263 & 0.503 & 0.148 &  & 4.924 & 6.680 &  \\
\bottomrule
\end{tabular}
\begin{tablenotes}
Computed on one draw of $500{,}000$ units with $\mu^2=0.15$, $\gamma=3.8$ and $\sigma_\varepsilon=5$.
\end{tablenotes}
\end{table}

\begin{table}[!t]
\caption{Oracle Sensitivity Parameters (sequential assignment, never-treated controls)}
\label{tab:oracle_params_dgp1_seq_nt}
\small
\setlength{\tabcolsep}{3pt}
\renewcommand{\arraystretch}{0.9}
\begin{tabular}{lccccccccc}
\toprule
$(g, t_0, t_1)$ & Estimand & $R^2_{Y-g_s\sim g-g_s,k}$ & $1-R^2_{\alpha\sim\alpha_s,k}$ & $\rho_k$ & $\mu^2_k$ & $\sigma_{s,k}^2$ & $\nu_{s,k}^2$ & $\nu_k^2$ & $n_k$ \\
\midrule
(2, 1, 0) & ATE & 0.101 & 0.543 & -0.197 & 0.355 & 55.636 & 4.785 & 10.468 & 261173 \\
 & ATT &  & 0.669 & -0.139 & 0.351 &  & 5.580 & 16.879 &  \\
 & ATU &  & 0.673 & -0.139 & 0.359 &  & 5.548 & 16.981 &  \\
\midrule
(2, 1, 2) & ATE & 0.115 & 0.543 & -0.453 & 0.355 & 56.532 & 4.785 & 10.468 & 261173 \\
 & ATT &  & 0.669 & -0.270 & 0.351 &  & 5.580 & 16.879 &  \\
 & ATU &  & 0.673 & -0.373 & 0.359 &  & 5.548 & 16.981 &  \\
\midrule
(2, 1, 3) & ATE & 0.206 & 0.543 & -0.450 & 0.355 & 63.171 & 4.785 & 10.468 & 261173 \\
 & ATT &  & 0.669 & -0.282 & 0.351 &  & 5.580 & 16.879 &  \\
 & ATU &  & 0.673 & -0.355 & 0.359 &  & 5.548 & 16.981 &  \\
\midrule
(2, 1, 4) & ATE & 0.101 & 0.543 & -0.197 & 0.355 & 55.687 & 4.785 & 10.468 & 261173 \\
 & ATT &  & 0.669 & -0.139 & 0.351 &  & 5.580 & 16.879 &  \\
 & ATU &  & 0.673 & -0.139 & 0.359 &  & 5.548 & 16.981 &  \\
\midrule
(3, 2, 0) & ATE & 0.215 & 0.364 & 0.292 & 0.259 & 63.869 & 4.610 & 7.253 & 253706 \\
 & ATT &  & 0.490 & 0.260 & 0.254 &  & 5.190 & 10.167 &  \\
 & ATU &  & 0.515 & 0.158 & 0.264 &  & 5.252 & 10.834 &  \\
\midrule
(3, 2, 1) & ATE & 0.151 & 0.364 & 0.517 & 0.259 & 58.891 & 4.610 & 7.253 & 253706 \\
 & ATT &  & 0.490 & 0.397 & 0.254 &  & 5.190 & 10.167 &  \\
 & ATU &  & 0.515 & 0.337 & 0.264 &  & 5.252 & 10.834 &  \\
\midrule
(3, 2, 3) & ATE & 0.088 & 0.364 & -0.209 & 0.259 & 55.051 & 4.610 & 7.253 & 253706 \\
 & ATT &  & 0.490 & -0.100 & 0.254 &  & 5.190 & 10.167 &  \\
 & ATU &  & 0.515 & -0.191 & 0.264 &  & 5.252 & 10.834 &  \\
\midrule
(3, 2, 4) & ATE & 0.216 & 0.364 & 0.292 & 0.259 & 63.853 & 4.610 & 7.253 & 253706 \\
 & ATT &  & 0.490 & 0.260 & 0.254 &  & 5.190 & 10.167 &  \\
 & ATU &  & 0.515 & 0.158 & 0.264 &  & 5.252 & 10.834 &  \\
\midrule
(4, 3, 0) & ATE & 0.116 & 0.144 & 0.653 & 0.133 & 56.702 & 4.444 & 5.192 & 241397 \\
 & ATT &  & 0.223 & 0.436 & 0.136 &  & 4.799 & 6.176 &  \\
 & ATU &  & 0.243 & 0.488 & 0.132 &  & 4.924 & 6.502 &  \\
\midrule
(4, 3, 1) & ATE & 0.240 & 0.144 & 0.658 & 0.133 & 65.802 & 4.444 & 5.192 & 241397 \\
 & ATT &  & 0.223 & 0.525 & 0.136 &  & 4.799 & 6.176 &  \\
 & ATU &  & 0.243 & 0.420 & 0.132 &  & 4.924 & 6.502 &  \\
\midrule
(4, 3, 2) & ATE & 0.111 & 0.144 & 0.375 & 0.133 & 56.563 & 4.444 & 5.192 & 241397 \\
 & ATT &  & 0.223 & 0.387 & 0.136 &  & 4.799 & 6.176 &  \\
 & ATU &  & 0.243 & 0.167 & 0.132 &  & 4.924 & 6.502 &  \\
\midrule
(4, 3, 4) & ATE & 0.116 & 0.144 & 0.653 & 0.133 & 56.900 & 4.444 & 5.192 & 241397 \\
 & ATT &  & 0.223 & 0.436 & 0.136 &  & 4.799 & 6.176 &  \\
 & ATU &  & 0.243 & 0.488 & 0.132 &  & 4.924 & 6.502 &  \\
\bottomrule
\end{tabular}
\begin{tablenotes}
Computed on one draw of $500{,}000$ units with $\mu^2=0.15$, $\gamma=3.8$ and $\sigma_\varepsilon=5$.
\end{tablenotes}
\end{table}

\begin{table}[!t]
\caption{Oracle Sensitivity Parameters (sequential assignment, not-yet-treated controls)}
\label{tab:oracle_params_dgp1_seq_nyt}
\small
\setlength{\tabcolsep}{3pt}
\renewcommand{\arraystretch}{0.9}
\begin{tabular}{lccccccccc}
\toprule
$(g, t_0, t_1)$ & Estimand & $R^2_{Y-g_s\sim g-g_s,k}$ & $1-R^2_{\alpha\sim\alpha_s,k}$ & $\rho_k$ & $\mu^2_k$ & $\sigma_{s,k}^2$ & $\nu_{s,k}^2$ & $\nu_k^2$ & $n_k$ \\
\midrule
(2, 1, 0) & ATE & 0.113 & 0.335 & -0.154 & 0.147 & 56.456 & 7.340 & 11.043 & 500000 \\
 & ATT &  & 0.185 & -0.223 & 0.142 &  & 6.493 & 7.966 &  \\
 & ATU &  & 0.425 & -0.118 & 0.147 &  & 9.055 & 15.736 &  \\
\midrule
(2, 1, 2) & ATE & 0.138 & 0.335 & -0.335 & 0.147 & 58.070 & 7.340 & 11.043 & 500000 \\
 & ATT &  & 0.185 & -0.411 & 0.142 &  & 6.493 & 7.966 &  \\
 & ATU &  & 0.425 & -0.270 & 0.147 &  & 9.055 & 15.736 &  \\
\midrule
(2, 1, 3) & ATE & 0.236 & 0.408 & -0.420 & 0.233 & 65.578 & 5.491 & 9.268 & 374432 \\
 & ATT &  & 0.397 & -0.346 & 0.243 &  & 5.620 & 9.320 &  \\
 & ATU &  & 0.544 & -0.318 & 0.231 &  & 6.682 & 14.646 &  \\
\midrule
(2, 1, 4) & ATE & 0.101 & 0.543 & -0.197 & 0.355 & 55.687 & 4.785 & 10.468 & 261173 \\
 & ATT &  & 0.669 & -0.139 & 0.351 &  & 5.580 & 16.879 &  \\
 & ATU &  & 0.673 & -0.139 & 0.359 &  & 5.548 & 16.981 &  \\
\midrule
(3, 2, 0) & ATE & 0.200 & 0.259 & 0.204 & 0.141 & 62.578 & 5.774 & 7.795 & 366965 \\
 & ATT &  & 0.217 & 0.382 & 0.143 &  & 5.779 & 7.377 &  \\
 & ATU &  & 0.372 & 0.092 & 0.141 &  & 7.160 & 11.398 &  \\
\midrule
(3, 2, 1) & ATE & 0.141 & 0.259 & 0.428 & 0.141 & 58.219 & 5.774 & 7.795 & 366965 \\
 & ATT &  & 0.217 & 0.545 & 0.143 &  & 5.779 & 7.377 &  \\
 & ATU &  & 0.372 & 0.275 & 0.141 &  & 7.160 & 11.398 &  \\
\midrule
(3, 2, 3) & ATE & 0.107 & 0.259 & -0.206 & 0.141 & 56.277 & 5.774 & 7.795 & 366965 \\
 & ATT &  & 0.217 & -0.086 & 0.143 &  & 5.779 & 7.377 &  \\
 & ATU &  & 0.372 & -0.189 & 0.141 &  & 7.160 & 11.398 &  \\
\midrule
(3, 2, 4) & ATE & 0.216 & 0.364 & 0.292 & 0.259 & 63.853 & 4.610 & 7.253 & 253706 \\
 & ATT &  & 0.490 & 0.260 & 0.254 &  & 5.190 & 10.167 &  \\
 & ATU &  & 0.515 & 0.158 & 0.264 &  & 5.252 & 10.834 &  \\
\midrule
(4, 3, 0) & ATE & 0.116 & 0.144 & 0.653 & 0.133 & 56.702 & 4.444 & 5.192 & 241397 \\
 & ATT &  & 0.223 & 0.436 & 0.136 &  & 4.799 & 6.176 &  \\
 & ATU &  & 0.243 & 0.488 & 0.132 &  & 4.924 & 6.502 &  \\
\midrule
(4, 3, 1) & ATE & 0.240 & 0.144 & 0.658 & 0.133 & 65.802 & 4.444 & 5.192 & 241397 \\
 & ATT &  & 0.223 & 0.525 & 0.136 &  & 4.799 & 6.176 &  \\
 & ATU &  & 0.243 & 0.420 & 0.132 &  & 4.924 & 6.502 &  \\
\midrule
(4, 3, 2) & ATE & 0.111 & 0.144 & 0.375 & 0.133 & 56.563 & 4.444 & 5.192 & 241397 \\
 & ATT &  & 0.223 & 0.387 & 0.136 &  & 4.799 & 6.176 &  \\
 & ATU &  & 0.243 & 0.167 & 0.132 &  & 4.924 & 6.502 &  \\
\midrule
(4, 3, 4) & ATE & 0.116 & 0.144 & 0.653 & 0.133 & 56.900 & 4.444 & 5.192 & 241397 \\
 & ATT &  & 0.223 & 0.436 & 0.136 &  & 4.799 & 6.176 &  \\
 & ATU &  & 0.243 & 0.488 & 0.132 &  & 4.924 & 6.502 &  \\
\bottomrule
\end{tabular}
\begin{tablenotes}
Computed on one draw of $500{,}000$ units with $\mu^2=0.15$, $\gamma=3.8$ and $\sigma_\varepsilon=5$.
\end{tablenotes}
\end{table}

\clearpage
\subsubsection{Explanatory Power of the Observed Variables}
\label{subsec:app:covariate_r2}

Table~\ref{tab:covariate_r2_dgp1_nt} relates the confounding strengths of the main design to the explanatory power of the observed variables.
Following \citet{BiasBounds}, let $\eta^2_{V\sim W}:=\Var(\E[V\mid W])/\Var(V)$ denote the nonparametric $R^2$ of $W$ for $V$, where all moments are taken over the cell population.

For the outcome, $\eta^2_{\Del Y_k\sim D_kX}$ is the share of the variance of $\Del Y_k$ that $D_k$ and $X$ explain, and $\eta^2_{\Del Y_k\sim D_kXA_k}$ is the share that $D_k$, $X$ and $A_k$ explain.
For the treatment, let $D_k^\ast$ denote the latent index of Definition~\ref{def:qg} with the short propensity $p_k(X)$ and the strength $\mu_k^2$, and let $v_k:=\Var(\Phinv(p_k(X)))$.
Because $D_k^\ast$ has unit variance given $X$, the shares are
\begin{equation*}
  \eta^2_{D_k^\ast\sim X}=\frac{v_k}{1+v_k},
  \qquad
  \eta^2_{D_k^\ast\sim XA_k}=\frac{v_k+\mu_k^2}{1+v_k}.
\end{equation*}
The share $\eta^2_{D_k^\ast\sim X}$ is the McKelvey--Zavoina $R^2$ in equation~\eqref{eq:mz_r2} for cell $k$.
Each confounding strength is the partial $R^2$ of $A_k$, which is the share of the remaining variance that $A_k$ explains,
\begin{equation*}
  R^2_{Y-g_s\sim g-g_s,k}
  =\frac{\eta^2_{\Del Y_k\sim D_kXA_k}-\eta^2_{\Del Y_k\sim D_kX}}{1-\eta^2_{\Del Y_k\sim D_kX}},
  \qquad
  \mu_k^2
  =\frac{\eta^2_{D_k^\ast\sim XA_k}-\eta^2_{D_k^\ast\sim X}}{1-\eta^2_{D_k^\ast\sim X}}.
\end{equation*}
Panel A of Table~\ref{tab:covariate_r2_dgp1_nt} reports the population values of these shares and strengths for every cell.
We compute the shares without $A_k$ on the draw of Appendix~\ref{subsec:app:oracle} and obtain the shares with $A_k$ from the equations above at the oracle strengths.
On the treatment side, the share with $A_k$ therefore refers to the quasi-Gaussian calibration, which approximates the assignment model of the cell.

Panel B compares the cross-fitted learners of Appendix~\ref{subsec:app:implementation} with the population values.
For the outcome, it reports the $R^2$ of the cross-fitted predictions of $\Del Y_k$.
For the treatment, it reports two measures.
The pseudo-$R^2$ of \citet{mcfadden1974conditional} is one minus the ratio of the log-likelihood at the cross-fitted propensity score to the log-likelihood at the treated share of the cell, and it serves to compare the learners.
The second measure, $\hat\eta_k^2$ of Section~\ref{subsec:confounding_choice}, estimates $\eta^2_{D_k^\ast\sim X}$ and is on the scale of $\mu_k^2$.
It equals $\hat v_k/(1+\hat v_k)$, where $\hat v_k$ is the variance of the fitted index in the probit regression of $D_k$ on $\Phinv(\hat p_k(X))$.
The probit regression discounts the variation in $\hat p_k(X)$ that does not predict $D_k$, and we set a negative slope to zero.
The propensity score has to be cross-fitted, because in-sample predictions inflate $\hat\eta_k^2$.
At $n=5{,}000$, the averages in Panel B lie at most $0.004$ below the population values for the linear learners and at most $0.023$ below them for the gradient-boosted learners.

\begin{table}[!t]
\caption{Explanatory Power of the Observed Variables and Confounding Strength (simultaneous assignment, never-treated controls)}
\label{tab:covariate_r2_dgp1_nt}
\small
\setlength{\tabcolsep}{4pt}
\renewcommand{\arraystretch}{0.9}
\begin{tabular}{lcccccc}
\toprule
\multicolumn{7}{l}{Panel A: Population} \\
\midrule
 & \multicolumn{3}{c}{Outcome} & \multicolumn{3}{c}{Treatment} \\
\cmidrule(lr){2-4} \cmidrule(lr){5-7}
$(g, t_0, t_1)$ & $D_k, X$ & $D_k, X, A$ & $R^2_{Y-g_s\sim g-g_s,k}$ & $X$ & $X, A$ & $\mu^2_k$ \\
\midrule
(2, 1, 0) & 0.487 & 0.543 & 0.108 & 0.237 & 0.346 & 0.143 \\
(2, 1, 2) & 0.476 & 0.541 & 0.122 &  &  &  \\
(2, 1, 3) & 0.769 & 0.819 & 0.219 &  &  &  \\
(2, 1, 4) & 0.895 & 0.907 & 0.108 &  &  &  \\
\addlinespace
(3, 2, 0) & 0.756 & 0.813 & 0.235 & 0.180 & 0.305 & 0.153 \\
(3, 2, 1) & 0.461 & 0.550 & 0.165 &  &  &  \\
(3, 2, 3) & 0.495 & 0.544 & 0.097 &  &  &  \\
(3, 2, 4) & 0.765 & 0.820 & 0.235 &  &  &  \\
\addlinespace
(4, 3, 0) & 0.889 & 0.903 & 0.130 & 0.129 & 0.258 & 0.149 \\
(4, 3, 1) & 0.754 & 0.820 & 0.268 &  &  &  \\
(4, 3, 2) & 0.487 & 0.552 & 0.127 &  &  &  \\
(4, 3, 4) & 0.475 & 0.543 & 0.131 &  &  &  \\
\bottomrule
\end{tabular}

\medskip
\begin{tabular}{lccccccccc}
\toprule
\multicolumn{10}{l}{Panel B: Cross-fitted learners} \\
\midrule
 & \multicolumn{3}{c}{Outcome $R^2$, by $|t_1-t_0|$} & \multicolumn{3}{c}{McFadden, by $g$} & \multicolumn{3}{c}{McKelvey--Zavoina, by $g$} \\
\cmidrule(lr){2-4} \cmidrule(lr){5-7} \cmidrule(lr){8-10}
 & $1$ & $2$ & $3$ & $2$ & $3$ & $4$ & $2$ & $3$ & $4$ \\
\midrule
Population & 0.480 & 0.761 & 0.892 & 0.121 & 0.089 & 0.062 & 0.237 & 0.180 & 0.129 \\
Linear & 0.477 & 0.759 & 0.892 & 0.119 & 0.087 & 0.060 & 0.235 & 0.177 & 0.125 \\
Boosted & 0.470 & 0.752 & 0.884 & 0.110 & 0.079 & 0.053 & 0.215 & 0.160 & 0.110 \\
\bottomrule
\end{tabular}
\begin{tablenotes}
Panel A reports population values. The outcome columns report the share of $\Var(\Del Y_k)$ that is explained by $D_k$ and $X$ and by $D_k$, $X$ and $A$. The treatment columns report the share of the variance of the latent index of the quasi-Gaussian calibration with strength $\mu^2_k$ that is explained by $X$ and by $X$ and $A$. Each confounding strength is the share of the remaining variance that $A$ explains: the second share minus the first, divided by one minus the first. The treatment columns are equal for all cells of a cohort, and $\mu^2_k$ refers to the ATT. Panel B reports averages over $2{,}000$ replications with $n=5{,}000$ units and over the cells with the same $|t_1-t_0|$ or the same cohort.
\end{tablenotes}
\end{table}

\clearpage
\subsection{Implementation}
\label{subsec:app:implementation}

We fit the short models of all cells with the \texttt{DoubleML} package \citep{Bach_DoubleML_-_Double}, with five-fold cross-fitting and the universal base period.
The estimated propensity scores are clipped to $[0.05,0.95]$.
The linear learners are least squares for the outcome regressions and logistic regression for the propensity scores.
The nonlinear learners are gradient-boosted trees from the \texttt{LightGBM} package \citep{NIPS2017_6449f44a}.
Their hyperparameters are tuned once for each sample size and nuisance function by five-fold cross-validation on independent panels from the main design, with seeds disjoint from those of the replications, and are held fixed across replications and designs.

The covariate effects $f_t$ are linear in $X_i$, and the covariate assignment probabilities are logit probabilities up to the clipping.
The nuisance functions of a cell are nonetheless nonlinear in $X_i$ for two reasons.
First, the short regression of $\Del Y_k$ on $(D_k,X_i)$ contains the term $\E[\Del L_{ik}A_i\mid D_k,X_i]=\E[\Del L_{ik}\mid X_i]\,\E[A_i\mid D_k,X_i]$, in which both factors are nonlinear in $X_i$.
Second, the short propensity of a cell is not a logit probability, because it averages the long propensity over the distribution of $A_i$ given $X_i$ in the cell population (Appendix~\ref{subsec:app:assignment}).
Least squares and logistic regression therefore approximate the nuisance functions, and the gradient-boosted learners do not impose a functional form.

We estimate $R^2_{\alpha\sim\alpha_s,k}$ at the input $\mu_k^2$ by the ratio $\hat r=\hat\nu_s^2/\hat\nu^2(\mu)$ of the cell averages of the signals in equation~\eqref{eq:Gamma_signals_def}, evaluated at the cross-fitted propensity score $\hat p(X)$, and $\psi_r$ in equation~\eqref{eq:psir_def} enters the score of the bound endpoints.
The averages over $A$ in equation~\eqref{eq:m_and_mdot_def} are computed by Gauss--Hermite quadrature with $64$ nodes.
For the aggregates, the sign rule of Remark~\ref{rem:agg_cancellation} uses $\kappa_n=(\log n)^{1/2}$, where $n$ is the number of units.

Besides the estimated propensity scores, the implementation clips in two places, and only the first changes the sensitivity parameter.
Under the quasi-Gaussian calibration, the long propensity $q_\mu(p,A)$ of equation~\eqref{eq:qmu_kappa_def} approaches $0$ or $1$ for large $|A|$, where the long Riesz representer grows like $1/\{q_\mu(1-q_\mu)\}$.
Its second moment $\nu^2(\mu)$ is therefore dominated by the tails of $A$ and is infinite for $\mu^2>1/2$ (Proposition~\ref{prop:qg_calibration_properties}(iv)), and its estimate is unstable well below this threshold.
We clip $q_\mu(p,A)$ to $[\underline q,1-\underline q]$ with $\underline q=0.01$ before the average over $A$, and write $r_{\underline q}(\mu^2)$ for the resulting calibration map.
The clipped map treats the long propensity as if the omitted confounder could not move the treatment probability of a unit closer than $\underline q$ to $0$ or $1$.
For a given $\mu^2$, the treatment-side confounding strength $1-r_{\underline q}(\mu^2)$ is smaller than $1-r(\mu^2)$, and the bias bound is narrower, most of all in cells with many propensity scores near $0.05$ or $0.95$.
The oracle values $\mu_k^2$ are computed from the same map $r_{\underline q}$ (Appendix~\ref{subsec:app:oracle}).
Under sequential assignment, the clipping binds for more units of the first cohort, and its oracle value $\mu_k^2$ lies above the value under $r$.

The second clipping step keeps the estimator defined in small cells and does not change the target.
Because $\hat\nu_s^2$ and $\hat\nu^2(\mu)$ are estimated separately, $\hat\nu_s^2$ can be negative and the estimate $\hat\nu^2(\mu)-\hat\nu_s^2$ of $\E[(\alpha-\alpha_s)^2]$ can be negative, which would imply $\hat r>1$, where $C_D$ is not defined.
We bound this difference from below by $0.099$, so that the estimated confounding strength $1-\hat r$ is always positive.
If $\hat\nu_s^2$ falls below $10^{-3}$, we set it to $10^{-3}$ and $\hat r$ to $0.01$.
In the score of the bound endpoints, we also bound $\hat r$ from above by $0.99$, because $C_D'(r)$ diverges as $r\to1$.
In all cells of the four designs, the population values lie strictly within these limits, so the limits bind with probability tending to zero, as the clipping in Appendix~\ref{app:agg_scores}.
For $\mu^2$ close to zero, the lower limit of $0.099$ can bind also in large samples and then widens the bound.

\clearpage
\subsection{Additional Coverage Results}
\label{subsec:app:add_coverage}

Table~\ref{tab:coverage_summary_n5000} summarizes the coverage at the endpoint on which the true effect lies for the four designs and both sets of learners at $n=5{,}000$, and Table~\ref{tab:coverage_summary_n500} does the same at $n=500$.
In Panel~A of each table, the input is the oracle value of $\mu_k^2$ and $R^2_{\alpha\sim\alpha_s,k}$ is estimated, as in Section~\ref{subsec:sim_results}.
In Panel~B, the input is the oracle value of $R^2_{\alpha\sim\alpha_s,k}$ itself.
Both inputs describe the same confounder, so the two panels differ only in the estimation of $R^2_{\alpha\sim\alpha_s,k}$.
Table~\ref{tab:cellwise_coverage_dgp1_n5000_nonlinear_nt_oracle_from_mu2} reports the cells of the main design with gradient-boosted learners in the format of Table~\ref{tab:cellwise_coverage_dgp1_n5000_linear_nt_oracle_from_mu2}.
The replication package generates the cellwise and aggregate tables for every design, sample size and set of learners.\footnote{The replication package is available at \url{https://github.com/SvenKlaassen/sensitivity-for-did}.}

With least squares and logistic regression, the average coverage at the endpoint on which the true effect lies is close to the nominal level in all four designs, in the cells, the event-study aggregates and the group aggregates.
The minimum over the cells is $0.87$ under simultaneous assignment and $0.85$ under sequential assignment.
The standard intervals miss the true effect in most cells, less often with not-yet-treated controls, in line with the smaller values of $\mu_k^2$ in Appendix~\ref{subsec:app:treatment_confounding}.
At the event-study horizons $e=0$ and $e=1$, the cellwise biases of different cohorts nearly cancel in some designs, and the sign rule of Remark~\ref{rem:agg_cancellation} then selects in most replications the standard error that does not depend on the sign of the aggregated bias.
With gradient-boosted learners, the average coverage is between $0.86$ and $0.91$ in the cells and the group aggregates, and between $0.90$ and $0.95$ in the event-study aggregates.
The coverage varies more across the cells than with least squares and logistic regression, and its minimum is $0.78$.

At $n=5{,}000$, the average coverage in the cells and the group aggregates is lower in Panel~A than in Panel~B, by $0.02$ to $0.03$ with gradient-boosted learners and by less than $0.01$ with least squares and logistic regression.
The two panels share $\hat\theta_{s,k}$ and $\hat S$, so this difference comes from $\hat r$, which depends on the nuisance functions only through the propensity score $\hat p$.
If $R^2_{\alpha\sim\alpha_s,k}$ equals its oracle value, the gradient-boosted learners lead to a lower minimum coverage over the cells, and their estimated standard errors of the endpoints are slightly smaller than the Monte Carlo standard deviations, whereas at $n=5{,}000$ they match them with least squares and logistic regression.
The estimated standard errors of $\hat\theta_{s,k}$ fall short of the Monte Carlo standard deviations by about the same ratio, which suggests that the shortfall at the endpoints comes from the estimator of the short parameter.
With gradient-boosted learners, the estimated standard errors are closer to the Monte Carlo standard deviations at $n=5{,}000$ than at $n=500$, and the minimum coverage over the cells is similar at both sample sizes (Table~\ref{tab:coverage_summary_n500}).

\begin{table}[!t]
\caption{Coverage across Designs ($n = 5{,}000$)}
\label{tab:coverage_summary_n5000}
\small
\setlength{\tabcolsep}{3pt}
\renewcommand{\arraystretch}{0.9}
\begin{tabular}{lccccccccccc}
\toprule
 & \multicolumn{2}{c}{} & \multicolumn{9}{c}{Sensitivity confidence interval} \\
\cmidrule(lr){4-12}
 & \multicolumn{2}{c}{Unadjusted} & \multicolumn{3}{c}{Cells} & \multicolumn{3}{c}{Event-study} & \multicolumn{3}{c}{Group} \\
\cmidrule(lr){2-3} \cmidrule(lr){4-6} \cmidrule(lr){7-9} \cmidrule(lr){10-12}
Learner & Mean & se/sd & Mean & Min. & se/sd & Mean & Min. & se/sd & Mean & Min. & se/sd \\
\midrule
\multicolumn{12}{l}{Panel A: $R^2_{\alpha\sim\alpha_s,k}$ estimated at $\mu_k^2$} \\
\midrule
\multicolumn{12}{l}{Simultaneous assignment, never-treated controls} \\
\quad Linear & 0.106 & 1.007 & 0.897 & 0.876 & 1.012 & 0.900 & 0.887 & 1.017 & 0.895 & 0.877 & 0.996 \\
\quad Boosted & 0.112 & 0.965 & 0.879 & 0.816 & 0.964 & 0.917 & 0.891 & 0.975 & 0.866 & 0.850 & 0.954 \\
\multicolumn{12}{l}{Simultaneous assignment, not-yet-treated controls} \\
\quad Linear & 0.200 & 1.004 & 0.896 & 0.872 & 1.007 & 0.901 & 0.883 & 1.012 & 0.893 & 0.874 & 0.998 \\
\quad Boosted & 0.201 & 0.948 & 0.874 & 0.802 & 0.949 & 0.896 & 0.855 & 0.958 & 0.866 & 0.848 & 0.954 \\
\multicolumn{12}{l}{Sequential assignment, never-treated controls} \\
\quad Linear & 0.039 & 0.999 & 0.892 & 0.849 & 1.002 & 0.894 & 0.850 & 1.002 & 0.892 & 0.849 & 0.995 \\
\quad Boosted & 0.042 & 0.969 & 0.880 & 0.778 & 0.969 & 0.917 & 0.877 & 0.969 & 0.871 & 0.845 & 0.967 \\
\multicolumn{12}{l}{Sequential assignment, not-yet-treated controls} \\
\quad Linear & 0.059 & 1.002 & 0.892 & 0.853 & 1.001 & 0.894 & 0.853 & 1.002 & 0.893 & 0.857 & 1.000 \\
\quad Boosted & 0.058 & 0.958 & 0.867 & 0.784 & 0.949 & 0.904 & 0.843 & 0.957 & 0.865 & 0.844 & 0.948 \\
\midrule
\multicolumn{12}{l}{Panel B: $R^2_{\alpha\sim\alpha_s,k}$ at its oracle value} \\
\midrule
\multicolumn{12}{l}{Simultaneous assignment, never-treated controls} \\
\quad Linear & 0.106 & 1.007 & 0.903 & 0.878 & 1.009 & 0.901 & 0.883 & 1.012 & 0.901 & 0.885 & 0.992 \\
\quad Boosted & 0.112 & 0.965 & 0.908 & 0.841 & 0.967 & 0.938 & 0.914 & 0.977 & 0.896 & 0.863 & 0.958 \\
\multicolumn{12}{l}{Simultaneous assignment, not-yet-treated controls} \\
\quad Linear & 0.200 & 1.004 & 0.901 & 0.878 & 1.003 & 0.905 & 0.887 & 1.007 & 0.901 & 0.879 & 0.990 \\
\quad Boosted & 0.201 & 0.948 & 0.899 & 0.812 & 0.948 & 0.914 & 0.869 & 0.958 & 0.893 & 0.864 & 0.959 \\
\multicolumn{12}{l}{Sequential assignment, never-treated controls} \\
\quad Linear & 0.039 & 0.999 & 0.894 & 0.848 & 1.000 & 0.895 & 0.853 & 1.001 & 0.894 & 0.849 & 0.995 \\
\quad Boosted & 0.042 & 0.969 & 0.904 & 0.794 & 0.970 & 0.934 & 0.893 & 0.969 & 0.892 & 0.861 & 0.969 \\
\multicolumn{12}{l}{Sequential assignment, not-yet-treated controls} \\
\quad Linear & 0.059 & 1.002 & 0.897 & 0.853 & 1.001 & 0.895 & 0.853 & 0.998 & 0.896 & 0.871 & 0.996 \\
\quad Boosted & 0.058 & 0.958 & 0.894 & 0.794 & 0.957 & 0.921 & 0.850 & 0.954 & 0.889 & 0.866 & 0.950 \\
\bottomrule
\end{tabular}
\begin{tablenotes}
Coverage of the one-sided confidence intervals at level $0.9$ at the endpoint on which the true effect lies, over $2{,}000$ replications. Cells, event-study aggregates and group aggregates each pool the ATE, the ATT and the ATU. Unadjusted: mean coverage of the standard confidence interval in the cells, and se/sd of the estimated short parameter. se/sd: median over the units of the ratio of the mean estimated standard error of the estimated endpoint (under Unadjusted, of the estimated short parameter) to its Monte Carlo standard deviation. Event-study aggregates whose interval uses the standard error that does not depend on the sign of the aggregated bias in at least half of the replications (at most 5 per design) are left out.
\end{tablenotes}
\end{table}

\begin{table}[!t]
\caption{Coverage across Designs ($n = 500$)}
\label{tab:coverage_summary_n500}
\small
\setlength{\tabcolsep}{3pt}
\renewcommand{\arraystretch}{0.9}
\begin{tabular}{lccccccccccc}
\toprule
 & \multicolumn{2}{c}{} & \multicolumn{9}{c}{Sensitivity confidence interval} \\
\cmidrule(lr){4-12}
 & \multicolumn{2}{c}{Unadjusted} & \multicolumn{3}{c}{Cells} & \multicolumn{3}{c}{Event-study} & \multicolumn{3}{c}{Group} \\
\cmidrule(lr){2-3} \cmidrule(lr){4-6} \cmidrule(lr){7-9} \cmidrule(lr){10-12}
Learner & Mean & se/sd & Mean & Min. & se/sd & Mean & Min. & se/sd & Mean & Min. & se/sd \\
\midrule
\multicolumn{12}{l}{Panel A: $R^2_{\alpha\sim\alpha_s,k}$ estimated at $\mu_k^2$} \\
\midrule
\multicolumn{12}{l}{Simultaneous assignment, never-treated controls} \\
\quad Linear & 0.541 & 1.012 & 0.918 & 0.899 & 1.287 & 0.914 & 0.898 & 1.266 & 0.925 & 0.899 & 1.305 \\
\quad Boosted & 0.557 & 0.928 & 0.894 & 0.787 & 0.926 & 0.940 & 0.911 & 0.937 & 0.868 & 0.803 & 0.925 \\
\multicolumn{12}{l}{Simultaneous assignment, not-yet-treated controls} \\
\quad Linear & 0.621 & 1.007 & 0.908 & 0.884 & 1.105 & 0.911 & 0.895 & 1.238 & 0.912 & 0.903 & 1.208 \\
\quad Boosted & 0.624 & 0.908 & 0.884 & 0.777 & 0.908 & 0.903 & 0.795 & 0.915 & 0.863 & 0.795 & 0.924 \\
\multicolumn{12}{l}{Sequential assignment, never-treated controls} \\
\quad Linear & 0.444 & 1.019 & 0.899 & 0.880 & 1.332 & 0.903 & 0.886 & 1.281 & 0.902 & 0.889 & 1.254 \\
\quad Boosted & 0.456 & 0.944 & 0.892 & 0.791 & 0.938 & 0.936 & 0.909 & 0.942 & 0.877 & 0.835 & 0.950 \\
\multicolumn{12}{l}{Sequential assignment, not-yet-treated controls} \\
\quad Linear & 0.491 & 1.015 & 0.901 & 0.874 & 1.140 & 0.910 & 0.888 & 1.248 & 0.901 & 0.882 & 1.269 \\
\quad Boosted & 0.493 & 0.933 & 0.881 & 0.802 & 0.929 & 0.923 & 0.882 & 0.925 & 0.870 & 0.840 & 0.938 \\
\midrule
\multicolumn{12}{l}{Panel B: $R^2_{\alpha\sim\alpha_s,k}$ at its oracle value} \\
\midrule
\multicolumn{12}{l}{Simultaneous assignment, never-treated controls} \\
\quad Linear & 0.541 & 1.012 & 0.909 & 0.897 & 1.559 & 0.905 & 0.898 & 1.592 & 0.914 & 0.901 & 1.572 \\
\quad Boosted & 0.557 & 0.928 & 0.915 & 0.811 & 0.928 & 0.952 & 0.926 & 0.932 & 0.888 & 0.810 & 0.930 \\
\multicolumn{12}{l}{Simultaneous assignment, not-yet-treated controls} \\
\quad Linear & 0.621 & 1.007 & 0.903 & 0.885 & 1.061 & 0.906 & 0.896 & 1.460 & 0.905 & 0.891 & 1.553 \\
\quad Boosted & 0.624 & 0.908 & 0.901 & 0.805 & 0.909 & 0.910 & 0.800 & 0.916 & 0.883 & 0.810 & 0.927 \\
\multicolumn{12}{l}{Sequential assignment, never-treated controls} \\
\quad Linear & 0.444 & 1.019 & 0.903 & 0.889 & 1.388 & 0.907 & 0.892 & 1.673 & 0.908 & 0.894 & 1.335 \\
\quad Boosted & 0.456 & 0.944 & 0.914 & 0.808 & 0.940 & 0.951 & 0.927 & 0.943 & 0.895 & 0.854 & 0.953 \\
\multicolumn{12}{l}{Sequential assignment, not-yet-treated controls} \\
\quad Linear & 0.491 & 1.015 & 0.901 & 0.883 & 1.121 & 0.906 & 0.891 & 1.169 & 0.906 & 0.894 & 1.379 \\
\quad Boosted & 0.493 & 0.933 & 0.903 & 0.826 & 0.930 & 0.935 & 0.893 & 0.928 & 0.892 & 0.860 & 0.940 \\
\bottomrule
\end{tabular}
\begin{tablenotes}
Coverage of the one-sided confidence intervals at level $0.9$ at the endpoint on which the true effect lies, over $2{,}000$ replications. Cells, event-study aggregates and group aggregates each pool the ATE, the ATT and the ATU. Unadjusted: mean coverage of the standard confidence interval in the cells, and se/sd of the estimated short parameter. se/sd: median over the units of the ratio of the mean estimated standard error of the estimated endpoint (under Unadjusted, of the estimated short parameter) to its Monte Carlo standard deviation. Event-study aggregates whose interval uses the standard error that does not depend on the sign of the aggregated bias in at least half of the replications (at most 8 per design) are left out.
\end{tablenotes}
\end{table}

\begin{table}[!t]
\caption{Cellwise Coverage (simultaneous assignment, never-treated controls, $n = 5{,}000$, gradient-boosted learners)}
\label{tab:cellwise_coverage_dgp1_n5000_nonlinear_nt_oracle_from_mu2}
\small
\setlength{\tabcolsep}{3pt}
\renewcommand{\arraystretch}{0.9}
\begin{tabular}{lccccccccc}
\toprule
 &  & \multicolumn{2}{c}{Sens. coverage} & \multicolumn{2}{c}{Std. coverage} & \multicolumn{2}{c}{Sens. length} & Std. &  \\
\cmidrule(lr){3-4} \cmidrule(lr){5-6} \cmidrule(lr){7-8}
$(g, t_0, t_1)$ & Estimand & lower & upper & lower & upper & lower & upper & length & bias \\
\midrule
(2, 1, 0) & ATE & 0.816 & 1.000 & 0.184 & 1.000 & 1.024 & 1.026 & 0.411 & 0.721 \\
 & ATT & 0.818 & 1.000 & 0.203 & 1.000 & 1.099 & 1.102 & 0.441 & 0.756 \\
 & ATU & 0.816 & 1.000 & 0.249 & 1.000 & 1.002 & 1.005 & 0.438 & 0.683 \\
\midrule
(2, 1, 2) & ATE & 0.857 & 1.000 & 0.001 & 1.000 & 1.883 & 1.879 & 0.412 & 1.511 \\
 & ATT & 0.857 & 1.000 & 0.012 & 1.000 & 1.694 & 1.686 & 0.433 & 1.290 \\
 & ATU & 0.851 & 1.000 & 0.001 & 1.000 & 2.153 & 2.148 & 0.449 & 1.752 \\
\midrule
(2, 1, 3) & ATE & 0.873 & 1.000 & 0.000 & 1.000 & 2.552 & 2.541 & 0.442 & 2.132 \\
 & ATT & 0.867 & 1.000 & 0.001 & 1.000 & 2.412 & 2.392 & 0.464 & 1.941 \\
 & ATU & 0.855 & 1.000 & 0.000 & 1.000 & 2.781 & 2.767 & 0.482 & 2.339 \\
\midrule
(2, 1, 4) & ATE & 0.947 & 1.000 & 0.414 & 0.994 & 1.057 & 1.051 & 0.423 & 0.495 \\
 & ATT & 0.944 & 1.000 & 0.412 & 0.994 & 1.137 & 1.127 & 0.455 & 0.534 \\
 & ATU & 0.941 & 1.000 & 0.503 & 0.992 & 1.038 & 1.031 & 0.455 & 0.451 \\
\midrule
(3, 2, 0) & ATE & 1.000 & 0.916 & 1.000 & 0.001 & 1.980 & 1.986 & 0.444 & -1.486 \\
 & ATT & 1.000 & 0.908 & 1.000 & 0.000 & 2.344 & 2.351 & 0.483 & -1.813 \\
 & ATU & 1.000 & 0.918 & 1.000 & 0.034 & 1.633 & 1.645 & 0.458 & -1.129 \\
\midrule
(3, 2, 1) & ATE & 1.000 & 0.872 & 1.000 & 0.000 & 2.333 & 2.337 & 0.419 & -1.932 \\
 & ATT & 1.000 & 0.873 & 1.000 & 0.000 & 2.512 & 2.517 & 0.448 & -2.077 \\
 & ATU & 1.000 & 0.877 & 1.000 & 0.000 & 2.182 & 2.191 & 0.433 & -1.774 \\
\midrule
(3, 2, 3) & ATE & 0.891 & 1.000 & 0.542 & 0.994 & 0.795 & 0.794 & 0.404 & 0.379 \\
 & ATT & 0.899 & 0.995 & 0.751 & 0.967 & 0.642 & 0.640 & 0.425 & 0.201 \\
 & ATU & 0.884 & 1.000 & 0.349 & 0.998 & 1.010 & 1.009 & 0.431 & 0.572 \\
\midrule
(3, 2, 4) & ATE & 1.000 & 0.843 & 1.000 & 0.000 & 1.986 & 1.978 & 0.444 & -1.629 \\
 & ATT & 1.000 & 0.836 & 1.000 & 0.000 & 2.352 & 2.334 & 0.479 & -1.954 \\
 & ATU & 1.000 & 0.826 & 1.000 & 0.010 & 1.645 & 1.641 & 0.462 & -1.274 \\
\midrule
(4, 3, 0) & ATE & 1.000 & 0.931 & 1.000 & 0.001 & 2.081 & 2.091 & 0.430 & -1.574 \\
 & ATT & 1.000 & 0.936 & 1.000 & 0.002 & 1.939 & 1.956 & 0.442 & -1.427 \\
 & ATU & 1.000 & 0.929 & 1.000 & 0.001 & 2.254 & 2.267 & 0.456 & -1.720 \\
\midrule
(4, 3, 1) & ATE & 1.000 & 0.886 & 1.000 & 0.000 & 3.035 & 3.044 & 0.459 & -2.592 \\
 & ATT & 1.000 & 0.874 & 1.000 & 0.000 & 3.284 & 3.291 & 0.492 & -2.819 \\
 & ATU & 1.000 & 0.891 & 1.000 & 0.000 & 2.828 & 2.848 & 0.467 & -2.368 \\
\midrule
(4, 3, 2) & ATE & 1.000 & 0.883 & 1.000 & 0.051 & 1.355 & 1.357 & 0.419 & -0.963 \\
 & ATT & 1.000 & 0.870 & 1.000 & 0.003 & 1.742 & 1.740 & 0.445 & -1.337 \\
 & ATU & 1.000 & 0.892 & 1.000 & 0.322 & 1.014 & 1.019 & 0.430 & -0.594 \\
\midrule
(4, 3, 4) & ATE & 1.000 & 0.855 & 1.000 & 0.000 & 2.033 & 2.029 & 0.417 & -1.666 \\
 & ATT & 1.000 & 0.851 & 1.000 & 0.001 & 1.894 & 1.893 & 0.427 & -1.518 \\
 & ATU & 1.000 & 0.850 & 1.000 & 0.001 & 2.205 & 2.197 & 0.443 & -1.813 \\
\bottomrule
\end{tabular}
\begin{tablenotes}
Coverage of the true effect at level $0.90$ over $2{,}000$ replications, $\mu^2=0.15$, $\gamma=3.8$, oracle sensitivity inputs, $R^2_{\alpha\sim\alpha_s,k}$ estimated at $\mu_k^2$. Length: mean distance from the short estimate to the confidence limit.
\end{tablenotes}
\end{table}

\clearpage
\section{Appendix~\thesection. Details: Empirical Application}\label{sec:appdx_dobkin}

This appendix complements Section~\ref{sec:app_dobkin}.
Appendix~\ref{subsec:appdx_dobkin_studies} compares the earlier studies of the HRS data with our analysis and describes the two samples.
Appendix~\ref{subsec:appdx_dobkin_nuisance} describes the estimation of the nuisance functions and the overlap and balance diagnostics for the second setting.
Appendix~\ref{subsec:appdx_dobkin_learners} compares the results of the main specification considered in Section~\ref{sec:app_dobkin} across learners.
Appendix~\ref{subsec:appdx_dobkin_honestdid} compares them with the confidence sets of \citet{rambachan2023more}, and Appendix~\ref{subsec:appdx_dobkin_first} reports the results for the first setting.

\subsection{Earlier Studies and Samples}\label{subsec:appdx_dobkin_studies}

The earlier studies of the HRS data differ in their estimators, control groups and parallel-trends assumptions.
\citet{dobkin2018} restrict their main sample to insured adults hospitalized at ages $50$ to $59$ and use the variation in the timing of the hospitalization among individuals who are eventually hospitalized.
Their identifying assumption is that, conditional on a hospital admission during the observation window and on the included controls, the timing of the admission is uncorrelated with deviations of the outcome from a linear trend in event time.
The baseline HRS specification of \citet{dobkin2018} is a parametric event study with a linear pre-trend in event time, which controls for calendar time and HRS cohort-by-wave indicators.
Individual fixed effects and demographic covariates enter only in alternative specifications \citep[Table~4]{dobkin2018}.
\citet{sun2021} and \citet{chen2025} use the cohort hospitalized in wave $11$ as the control group and restrict the analysis to the waves $7$ to $10$, so that this cohort takes the role of a never-treated group.
The sample of \citet{sun2021} also contains uninsured individuals.
The efficient estimator of \citet{chen2025} also uses the other cohorts in the waves before their own hospitalization as a comparison, and all pre-treatment waves as base periods, which requires parallel trends for all cohorts and in all waves.
\citet{chen2025}, following \citet{sun2021}, argue that unconditional parallel trends and no anticipation appear plausible in this application.
\citet{ahrens2026} use all individuals who are not yet hospitalized at the evaluation period, so their control group consists of later-hospitalized cohorts and, at the last evaluation period, of the wave-$11$ cohort alone.
They impose parallel trends conditional on pre-treatment characteristics such as age, gender, race and education, and they report that adjusting for these covariates changes the estimates.
In each of these studies, the treated cohorts are compared with individuals who are themselves hospitalized later in the observation period.
Our first setting keeps the sample and the control group of \citet{ahrens2026}.
Our second setting, the main specification of Section~\ref{sec:app_dobkin}, adds never-hospitalized individuals to the control group.
In the first setting, conditional parallel trends compares the cohort hospitalized in wave $g$ with the individuals hospitalized after wave $\max(g,t)$, so that the right-hand side of Equation~\eqref{eq:pt_dobkin} conditions on $\max(g,t) < G < \infty$.
For the cohorts hospitalized in the waves $8$ to $10$ and the waves up to $10$, the two settings therefore target the same cohort--time effects, but they impose parallel trends and overlap for different control groups.

The sample of the second setting contains $2{,}638$ individuals, i.e., the $656$ individuals of the first setting and $1{,}982$ never-hospitalized individuals.
Both samples are balanced panels of individuals who are observed in all waves from $7$ to $11$.
The covariates of a cell are measured in the earlier of its two waves.
The cohorts hospitalized in the waves $8$, $9$, $10$ and $11$ contain $252$, $176$, $163$ and $65$ individuals.
Since never-hospitalized individuals have no hospitalization age, we restrict them to individuals younger than $60$ in wave $7$, which corresponds to the restriction of the hospitalized cohorts to a hospitalization before age $60$ in \citet{dobkin2018}.
The never-hospitalized control group identifies seven cohort--time effects that the first setting does not identify, namely the instantaneous effect $ATT(11,11)$, the pre-treatment effects of the cohort hospitalized in wave $11$ and the effects in wave $11$ of the earlier cohorts.
The effects in wave $11$ extend the event study to event time $3$.
These additional effects rest on the comparison with never-hospitalized individuals alone.

\subsection{Diagnostics: Nuisance Estimation and Overlap}\label{subsec:appdx_dobkin_nuisance}

In each cohort--time cell, we estimate the outcome regression and the propensity score with the gradient boosting learners of \texttt{CatBoost} \citep{catboost}.
We tune their hyperparameters once by cross-validation and minimize the cross-validated loss averaged over the cells.
We cross-fit the nuisance functions with ten folds and one random split, and clip the estimated short propensity scores to $[0.01, 0.99]$.
The sensitivity bounds are computed as in Appendix~\ref{subsec:app:implementation}, except for the clipping of the long propensity.
The long Riesz representer of the ATT is unbounded only where the long propensity approaches one, so that we clip the long propensity from above at $0.99$ and not from below.
The lower limit of $0.099$ for the difference between the second moments of the long and the short representer binds in the four cells of the cohort hospitalized in wave $8$ in the $2\%$ scenario and widens their bias bounds by at most $6$ dollars.
The confidence bounds are one-sided with level $97.5\%$ for each bound endpoint, so that they coincide with the $95\%$ confidence interval if there is no confounding.

Table~\ref{tab:nuisance_dobkin} compares the cross-fitted predictive performance of \texttt{CatBoost} with that of linear and logistic regression and with that of a constant learner, which ignores the covariates and predicts the mean outcome change of the treated units, the mean outcome change of the control units and the treated share of the cell.
The table reports averages over the cells, and we set negative $R^2$ values of a cell to zero.
For the outcome, the table reports the reference point of Section~\ref{subsec:confounding_choice}, the cross-fitted $R^2$ of the regression of $\Delta Y_k$ on $(D_k,X)$.
No learner exceeds the average of $0.004$ that the constant learner attains, which is the share that $D_k$ alone explains.

Table~\ref{tab:nuisance_r2_dy_eventtime_dobkin} reports this $R^2$ by event time for \texttt{CatBoost}, written as $R^2_{\Delta Y\sim D,X}$, together with the $R^2$ of $D$ alone and the partial $R^2$ of $X$ given $D$, which measures the explanatory power that the covariates add to $D$.
The cells of each event time are combined with the event-study weights.
The partial $R^2$ of $X$ given $D$ is below $0.001$ at every event time for all learners.
The explained variation in $\Delta Y$ stems from the treatment indicator at event time $0$, where $D$ alone explains $1.5\%$ of the variation in $\Delta Y$, whereas its $R^2$ is at most $0.001$ at the other event times.
At every event time, a confounder with $R^2_{Y-g_s\sim g-g_s,k} = 0.02$ would explain more of this variation than $D$ and $X$ together.

For the propensity score, Table~\ref{tab:nuisance_dobkin} reports two measures, which Appendix~\ref{subsec:app:covariate_r2} defines.
The pseudo-$R^2$ of \citet{mcfadden1974conditional} serves to compare the learners.
The cross-fitted McKelvey--Zavoina $R^2$, $\hat\eta_k^2$, is the share of the variance of the latent index that the covariates explain, and it is on the scale of $\mu_k^2$.
\texttt{CatBoost} attains a McFadden pseudo-$R^2$ of $0.092$, compared with $0.010$ for logistic regression.
Its McKelvey--Zavoina $R^2$ equals $0.224$, compared with $0.023$ for logistic regression, and ranges from $0.140$ to $0.291$ across the cells.
The covariates thus explain about a fifth of the variance of the latent index.
This share mainly reflects age and the sampling rule.
If the propensity score is estimated without age, the McKelvey--Zavoina $R^2$ of \texttt{CatBoost} equals $0.004$.
Age predicts the cohort because all hospitalized individuals in the sample are hospitalized before age $60$, so that the maximum age in wave $7$ decreases from $59$ for the cohort hospitalized in wave $8$ to $53$ for the cohort hospitalized in wave $11$.
To compare the covariates with the omitted confounder, we express both as shares of the total variance of the latent index under the quasi-Gaussian calibration, where the confounder explains $(1-\hat\eta_k^2)\,\mu_k^2$.
At the robustness values $RV_{\mu}$ of the instantaneous effects, which range from $0.129$ to $0.225$, the confounder explains between $11\%$ and $18\%$ of the total variance, compared with $14\%$ to $28\%$ for all covariates together in the same cells.

\begin{table}
\caption{Cross-fitted predictive performance by learner in the second setting, averaged over the cohort--time cells. The outcome $R^2$ refers to the change $\Delta Y$ given $D$ and $X$, and the other two columns refer to the propensity score. The constant learner ignores the covariates, so that its outcome $R^2$ is the $R^2$ of $D$ alone. The outcome $R^2$ and the pseudo-$R^2$ of a cell are set to zero if they are negative.}
\label{tab:nuisance_dobkin}
\small
\begin{tabular}{lccc}
\toprule
Learner & Outcome $R^2$ & McFadden pseudo-$R^2$ & McKelvey--Zavoina $R^2$ \\
\midrule
Constant & 0.004 & 0.000 & 0.000 \\
Linear and logistic & 0.002 & 0.010 & 0.023 \\
CatBoost & 0.003 & 0.092 & 0.224 \\
\bottomrule
\end{tabular}
\end{table}

\begin{table}
\caption{Cross-fitted $R^2$ of the change $\Delta Y$ by event time in the second setting: given $D$ alone, given $D$ and $X$, and partial $R^2$ of $X$ given $D$. The outcome regressions use \texttt{CatBoost}, and the cells of each event time are averaged with the event-study weights. Negative values of a cell are set to zero before averaging.}
\label{tab:nuisance_r2_dy_eventtime_dobkin}
\small
\begin{tabular}{lccc}
\toprule
 & & \multicolumn{2}{c}{CatBoost} \\
\cmidrule(lr){3-4}
Event time & $R^2_{\Delta Y \sim D}$ & $R^2_{\Delta Y \sim D, X}$ & $R^2_{\Delta Y \sim X \mid D}$ \\
\midrule
$-4$ & 0.000 & 0.000 & 0.000 \\
$-3$ & 0.000 & 0.000 & 0.000 \\
$-2$ & 0.000 & 0.000 & 0.000 \\
$0$ & 0.015 & 0.012 & 0.000 \\
$1$ & 0.001 & 0.000 & 0.000 \\
$2$ & 0.000 & 0.000 & 0.000 \\
$3$ & 0.000 & 0.000 & 0.000 \\
\bottomrule
\end{tabular}
\end{table}

\begin{figure}[htbp]
    \centering
    \includegraphics[width=\linewidth]{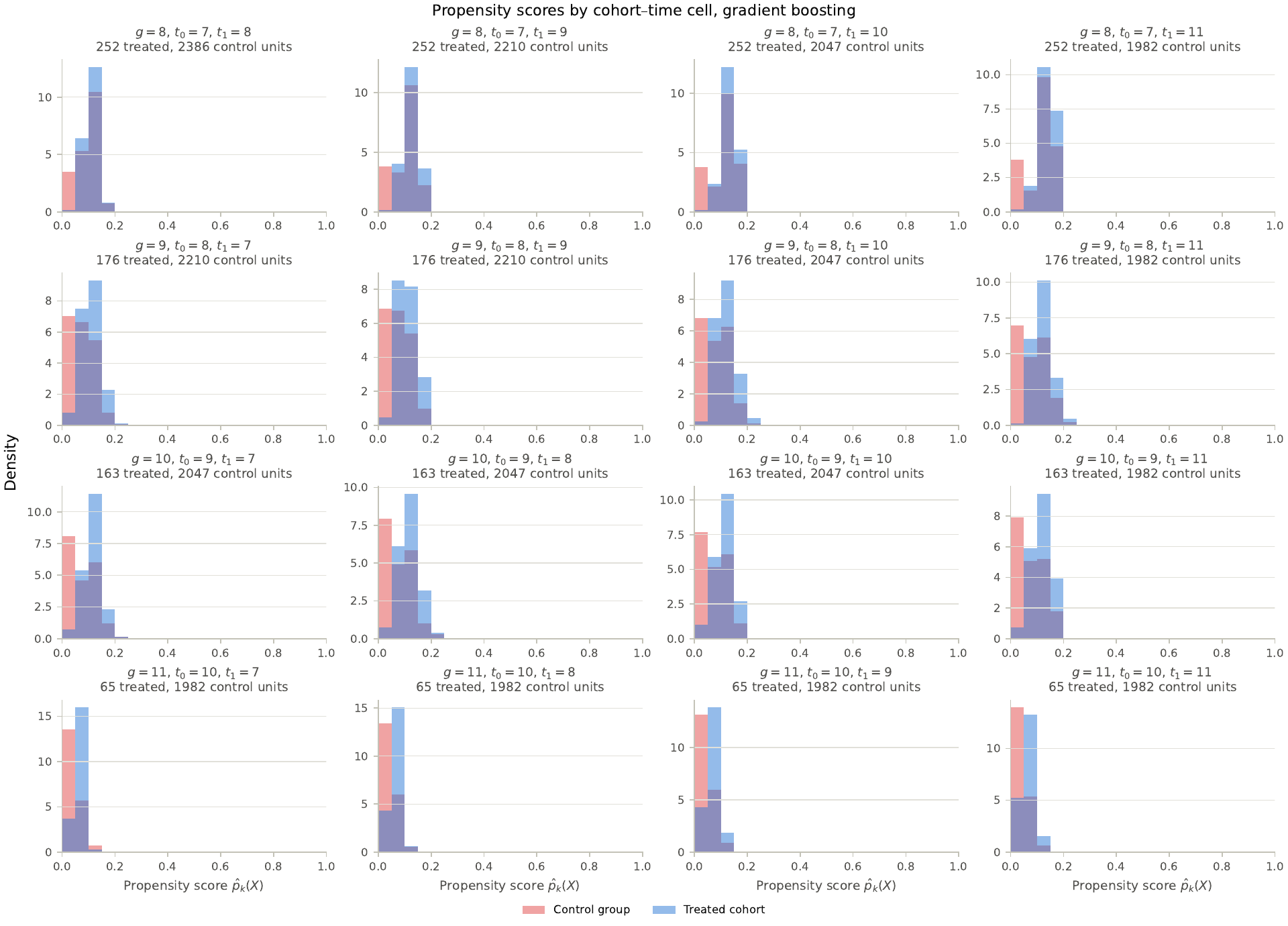}
    \caption{Cross-fitted propensity scores of the treated cohort (blue) and the control group (red) in each cohort--time cell, second setting, \texttt{CatBoost}.}
    \label{fig:dobkin_overlap}
\end{figure}

Figure~\ref{fig:dobkin_overlap} shows the cross-fitted propensity scores $\hat p_k(X)$ of the treated cohort and of the control group in each cell.
In all $16$ cells, the propensity scores lie below $0.25$ and are thus bounded away from one.

\begin{figure}[htbp]
    \centering
    \includegraphics[width=\linewidth]{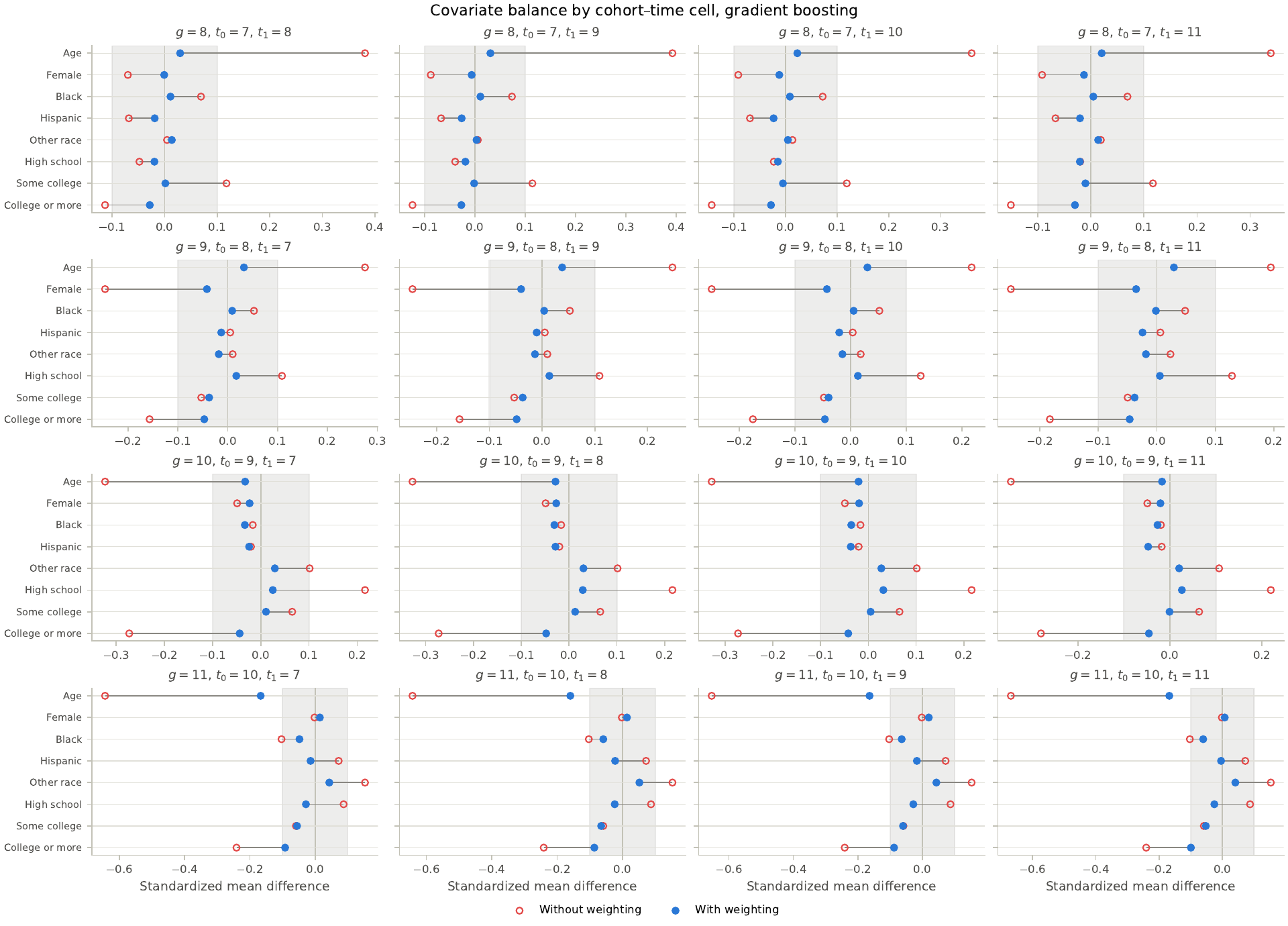}
    \caption{Standardized mean differences of the covariates between the treated cohort and the control group in each cohort--time cell, second setting, without weighting (red circles) and with the weights of the doubly robust score under the \texttt{CatBoost} propensity scores (blue dots). The shaded band ranges from $-0.1$ to $0.1$.}
    \label{fig:dobkin_balance}
\end{figure}

Figure~\ref{fig:dobkin_balance} reports the standardized mean differences of the covariates between the treated cohort and the control group of each cell.
The standardized mean difference of a covariate is the difference between its mean among the treated units and its mean among the control units, divided by the square root of the average of the two within-group variances.
The weighted version replaces the control mean by its mean under the weights $\hat p_k(X)/(1-\hat p_k(X))$, which the doubly robust score of the $ATT(g,t)$ assigns to the control units, and keeps the same denominator.
Before weighting, the treated cohorts differ from the control group mostly in age and education.
After weighting, the standardized mean differences of all covariates lie within the band from $-0.1$ to $0.1$ in the cells of the cohorts hospitalized in the waves $8$ to $10$.
The cohort hospitalized in wave $11$ is younger than the never-hospitalized control group, and in its cells the weighted standardized mean difference of age remains below $-0.1$.

\subsection{Alternative Learners}\label{subsec:appdx_dobkin_learners}

\begin{figure}[htbp]
    \centering
    \includegraphics[width=\linewidth]{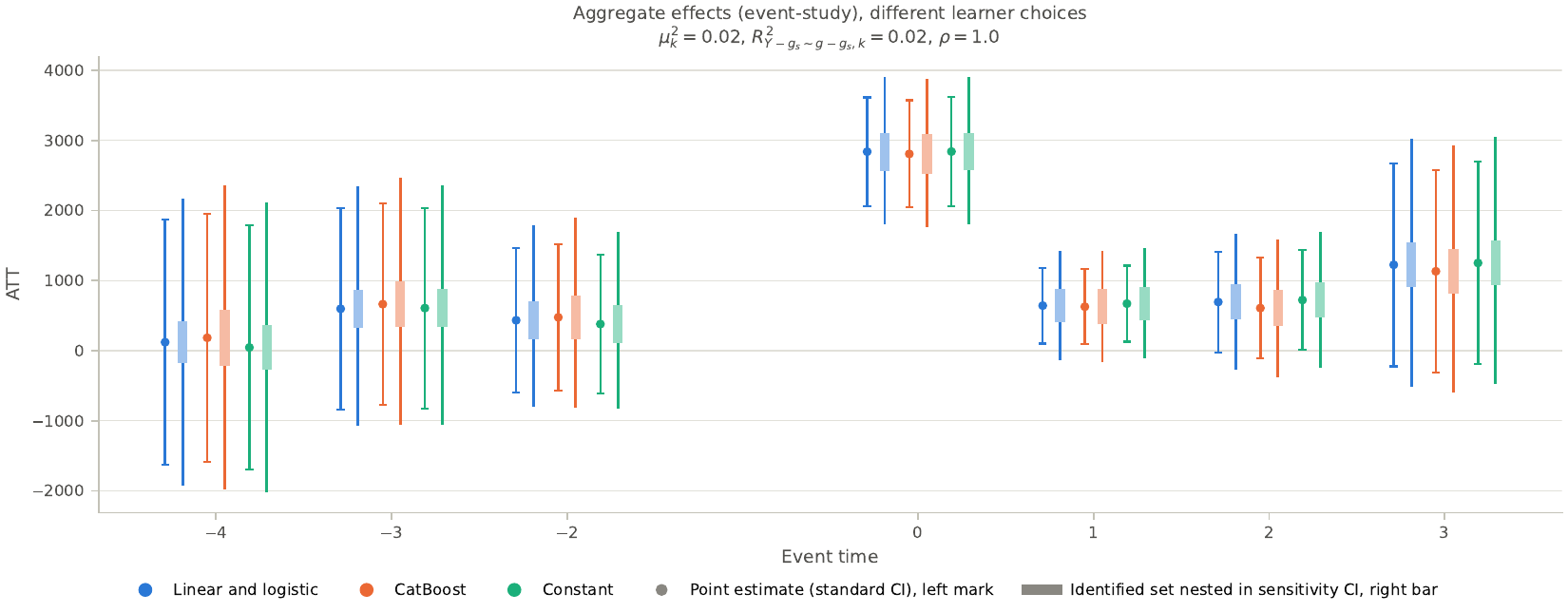}
    \caption{Event-study aggregates of the second setting for the constant learner, linear and logistic regression and \texttt{CatBoost}. For each learner, the left mark shows the DML estimate and its $95\%$ confidence interval, the right thick bar shows the estimated identified set, and the right thin line shows the one-sided $97.5\%$ confidence bounds. Scenario $\mu_k^2 = R^2_{Y-g_s\sim g-g_s,k} = 0.02$, $\rho = 1$.}
    \label{fig:dobkin_learners}
\end{figure}

Figure~\ref{fig:dobkin_learners} compares the event-study aggregates and their sensitivity bounds across the three learners of Table~\ref{tab:nuisance_dobkin}, in the scenario $\mu_k^2 = R^2_{Y-g_s\sim g-g_s,k} = 0.02$ with $\rho = 1$.
The aggregate at event time $0$ equals $2{,}842$ dollars for the constant learner, $2{,}840$ dollars for linear and logistic regression and $2{,}809$ dollars for \texttt{CatBoost}.
Its robustness value $RV_{\mu}$ equals $0.186$, $0.184$ and $0.169$ for the three learners.
Tables~\ref{tab:cellwise_estimates_dobkin} and~\ref{tab:eventstudy_estimates_dobkin} report the cellwise estimates and the event-study aggregates with their standard errors and robustness values for all learners.
The instantaneous effect for the cohort hospitalized in wave $11$ is smaller than those for the earlier cohorts.
Its robustness value $RV_{\mu} = 0.143$ exceeds the value $0.129$ of $ATT(8,8)$, whereas its value $RVa_{\mu} = 0.036$ is the smallest among the instantaneous effects.
The pre-treatment effects of this cohort are not statistically different from zero.
Since the covariates hardly predict the outcome change, adjusting for them changes every event-study aggregate of the second setting by less than a third of its standard error and its robustness value $RV_{\mu}$ by at most $0.017$.

The estimate of the constant learner is, up to cross-fitting, the difference between the mean outcome changes of the treated and the control units, which estimates $ATT(g,t)$ under unconditional parallel trends.
If parallel trends holds only conditional on the covariates, the covariates are a confounder omitted from this estimate.
The tables also report the equivalent confounding strength of the covariates, the smallest common value of $\mu_k^2$ and $R^2_{Y-g_s\sim g-g_s,k}$ at which, under $\rho = 1$, the bias bound of the constant learner reaches the difference between the estimates under unconditional and conditional parallel trends.
It summarizes in one number the gain metrics and the correlation that \citet{BiasBounds} report for observed covariates in their benchmarking analysis, here for all covariates together.
A small value indicates that conditioning on the covariates changes the estimate by no more than a weak omitted confounder could.
For \texttt{CatBoost}, it equals $0.3\%$ at event time $0$, and it is below $1\%$ at every event time for both learners.
Since $\rho = 1$ is the most adverse case, the covariates themselves can explain more of the cohort selection or of the outcome change than this value suggests.
For the equivalent confounding strength, the lower limit of $0.099$ applies only if the estimated difference is not positive, because it would otherwise understate the value.

\begin{table}
\caption{Estimates of the cohort--time effects $ATT(g,t)$ in the second setting by learner, with standard errors (SE) and robustness values $RV_\mu$ and $RVa_\mu$. The equivalent confounding strength of the covariates $X$ is defined in Appendix~\ref{subsec:appdx_dobkin_learners}. Estimates and standard errors are in dollars. The first column states the cohort $g$, the base period $t_0$ and the evaluation period $t_1$ of each cell.}
\label{tab:cellwise_estimates_dobkin}
\footnotesize\renewcommand{\arraystretch}{0.9}
\begin{tabular}{llccccc}
\toprule
$(g, t_0, t_1)$ & Learner & ATT & SE & $RV_\mu$ & $RVa_\mu$ & Equiv.\ strength of $X$ \\
\midrule
$(8, 7, 8)$ & Constant & 2634 & 703 & 0.143 & 0.074 & -- \\
 & Linear and logistic & 2586 & 705 & 0.139 & 0.069 & 0.003 \\
 & CatBoost & 2457 & 701 & 0.129 & 0.060 & 0.011 \\
\addlinespace[1.5pt]
$(8, 7, 9)$ & Constant & 546 & 460 & 0.038 & 0.000 & -- \\
 & Linear and logistic & 456 & 460 & 0.031 & 0.000 & 0.006 \\
 & CatBoost & 393 & 453 & 0.026 & 0.000 & 0.011 \\
\addlinespace[1.5pt]
$(8, 7, 10)$ & Constant & 753 & 521 & 0.052 & 0.000 & -- \\
 & Linear and logistic & 721 & 523 & 0.050 & 0.000 & 0.002 \\
 & CatBoost & 634 & 522 & 0.042 & 0.000 & 0.009 \\
\addlinespace[1.5pt]
$(8, 7, 11)$ & Constant & 1253 & 738 & 0.081 & 0.000 & -- \\
 & Linear and logistic & 1227 & 740 & 0.079 & 0.000 & 0.002 \\
 & CatBoost & 1134 & 738 & 0.069 & 0.000 & 0.008 \\
\addlinespace[1.5pt]
$(9, 8, 7)$ & Constant & 530 & 596 & 0.033 & 0.000 & -- \\
 & Linear and logistic & 630 & 603 & 0.038 & 0.000 & 0.006 \\
 & CatBoost & 686 & 611 & 0.036 & 0.000 & 0.010 \\
\addlinespace[1.5pt]
$(9, 8, 9)$ & Constant & 2983 & 652 & 0.213 & 0.131 & -- \\
 & Linear and logistic & 3012 & 660 & 0.213 & 0.133 & 0.003 \\
 & CatBoost & 3095 & 667 & 0.195 & 0.124 & 0.010 \\
\addlinespace[1.5pt]
$(9, 8, 10)$ & Constant & 323 & 386 & 0.033 & 0.000 & -- \\
 & Linear and logistic & 313 & 386 & 0.032 & 0.000 & 0.001 \\
 & CatBoost & 352 & 390 & 0.031 & 0.000 & 0.003 \\
\addlinespace[1.5pt]
$(9, 8, 11)$ & Constant & 682 & 474 & 0.075 & 0.000 & -- \\
 & Linear and logistic & 661 & 476 & 0.072 & 0.000 & 0.003 \\
 & CatBoost & 574 & 481 & 0.055 & 0.000 & 0.013 \\
\addlinespace[1.5pt]
$(10, 9, 7)$ & Constant & 941 & 996 & 0.062 & 0.000 & -- \\
 & Linear and logistic & 940 & 1000 & 0.061 & 0.000 & 0.000 \\
 & CatBoost & 1034 & 996 & 0.058 & 0.000 & 0.006 \\
\addlinespace[1.5pt]
$(10, 9, 8)$ & Constant & 496 & 991 & 0.045 & 0.000 & -- \\
 & Linear and logistic & 517 & 990 & 0.046 & 0.000 & 0.002 \\
 & CatBoost & 537 & 993 & 0.041 & 0.000 & 0.004 \\
\addlinespace[1.5pt]
$(10, 9, 10)$ & Constant & 3393 & 830 & 0.249 & 0.159 & -- \\
 & Linear and logistic & 3407 & 830 & 0.249 & 0.158 & 0.001 \\
 & CatBoost & 3402 & 834 & 0.225 & 0.141 & 0.001 \\
\addlinespace[1.5pt]
$(10, 9, 11)$ & Constant & 1246 & 559 & 0.126 & 0.015 & -- \\
 & Linear and logistic & 1292 & 559 & 0.131 & 0.023 & 0.005 \\
 & CatBoost & 1291 & 562 & 0.114 & 0.019 & 0.005 \\
\addlinespace[1.5pt]
$(11, 10, 7)$ & Constant & 47 & 888 & 0.000 & 0.000 & -- \\
 & Linear and logistic & 122 & 891 & 0.003 & 0.000 & 0.005 \\
 & CatBoost & 185 & 902 & 0.008 & 0.000 & 0.009 \\
\addlinespace[1.5pt]
$(11, 10, 8)$ & Constant & $-224$ & 542 & 0.021 & 0.000 & -- \\
 & Linear and logistic & $-257$ & 545 & 0.025 & 0.000 & 0.003 \\
 & CatBoost & $-260$ & 562 & 0.019 & 0.000 & 0.003 \\
\addlinespace[1.5pt]
$(11, 10, 9)$ & Constant & $-313$ & 565 & 0.030 & 0.000 & -- \\
 & Linear and logistic & $-299$ & 570 & 0.031 & 0.000 & 0.001 \\
 & CatBoost & $-241$ & 583 & 0.018 & 0.000 & 0.007 \\
\addlinespace[1.5pt]
$(11, 10, 11)$ & Constant & 1886 & 745 & 0.168 & 0.044 & -- \\
 & Linear and logistic & 1938 & 747 & 0.179 & 0.051 & 0.006 \\
 & CatBoost & 1907 & 753 & 0.143 & 0.036 & 0.002 \\
\bottomrule
\end{tabular}
\end{table}

\begin{table}
\caption{Event-study aggregates in the second setting by learner, with standard errors (SE) and robustness values $RV_\mu$ and $RVa_\mu$. The equivalent confounding strength of the covariates $X$ is defined in Appendix~\ref{subsec:appdx_dobkin_learners}. Estimates and standard errors are in dollars. The first column states the event time $e$.}
\label{tab:eventstudy_estimates_dobkin}
\footnotesize\renewcommand{\arraystretch}{0.9}
\begin{tabular}{llccccc}
\toprule
$e$ & Learner & ATT & SE & $RV_\mu$ & $RVa_\mu$ & Equiv.\ strength of $X$ \\
\midrule
$-4$ & Constant & 47 & 888 & 0.000 & 0.000 & -- \\
 & Linear and logistic & 122 & 891 & 0.003 & 0.000 & 0.005 \\
 & CatBoost & 185 & 902 & 0.008 & 0.000 & 0.009 \\
\addlinespace[1.5pt]
$-3$ & Constant & 609 & 730 & 0.044 & 0.000 & -- \\
 & Linear and logistic & 599 & 733 & 0.044 & 0.000 & 0.001 \\
 & CatBoost & 665 & 732 & 0.040 & 0.000 & 0.004 \\
\addlinespace[1.5pt]
$-2$ & Constant & 381 & 508 & 0.029 & 0.000 & -- \\
 & Linear and logistic & 435 & 523 & 0.033 & 0.000 & 0.004 \\
 & CatBoost & 477 & 534 & 0.031 & 0.000 & 0.007 \\
\addlinespace[1.5pt]
$0$ & Constant & 2842 & 395 & 0.186 & 0.141 & -- \\
 & Linear and logistic & 2840 & 395 & 0.184 & 0.140 & 0.000 \\
 & CatBoost & 2809 & 390 & 0.169 & 0.128 & 0.003 \\
\addlinespace[1.5pt]
$1$ & Constant & 673 & 277 & 0.057 & 0.006 & -- \\
 & Linear and logistic & 644 & 276 & 0.054 & 0.004 & 0.003 \\
 & CatBoost & 629 & 275 & 0.049 & 0.003 & 0.004 \\
\addlinespace[1.5pt]
$2$ & Constant & 724 & 365 & 0.059 & 0.000 & -- \\
 & Linear and logistic & 696 & 366 & 0.057 & 0.000 & 0.002 \\
 & CatBoost & 609 & 367 & 0.046 & 0.000 & 0.010 \\
\addlinespace[1.5pt]
$3$ & Constant & 1253 & 738 & 0.081 & 0.000 & -- \\
 & Linear and logistic & 1227 & 740 & 0.079 & 0.000 & 0.002 \\
 & CatBoost & 1134 & 738 & 0.069 & 0.000 & 0.008 \\
\bottomrule
\end{tabular}
\end{table}

\subsection{Comparison with Restrictions on Violations of Parallel Trends}\label{subsec:appdx_dobkin_honestdid}

This subsection compares the sensitivity analysis of the second setting with the approach of \citet{rambachan2023more}, who restrict how the violation of parallel trends after the treatment may differ from its pre-treatment path.
Their confidence sets require an event study with pre-treatment estimates and the covariance matrix of all event-study estimates.
We estimate the cohort--time effects of \citet{CALLAWAY2021200} with the doubly robust estimator of \citet{SANTANNA2020101}, a logistic propensity score and a linear outcome regression in the covariates $X$.
The control groups are those of Section~\ref{sec:app_dobkin}, and the base period of each cohort is the wave before its hospitalization.
The aggregate at event time $0$ equals $2{,}830$ dollars, close to the DML estimate of $2{,}809$ dollars, and the aggregates at the event times $1$, $2$ and $3$ equal $660$, $695$ and $1{,}221$ dollars.

Let $\delta_e$ denote the bias of the event-study aggregate at event time $e$ that arises from a violation of parallel trends, with $\delta_{-1} = 0$ at the base period.
Under the restriction on relative magnitudes, the change $|\delta_{e+1} - \delta_e|$ for every $e \ge -1$ is at most $\bar M$ times the largest such change for $e \le -2$.
Under the smoothness restriction, the change in slope $|(\delta_{e+1} - \delta_e) - (\delta_e - \delta_{e-1})|$ is at most $M$ dollars at every event time.
For each restriction and each post-treatment event time, we compute the $95\%$ confidence sets of \citet{rambachan2023more} with the default settings of their \texttt{HonestDiD} package.

\begin{figure}[htbp]
    \centering
    \includegraphics[width=\linewidth]{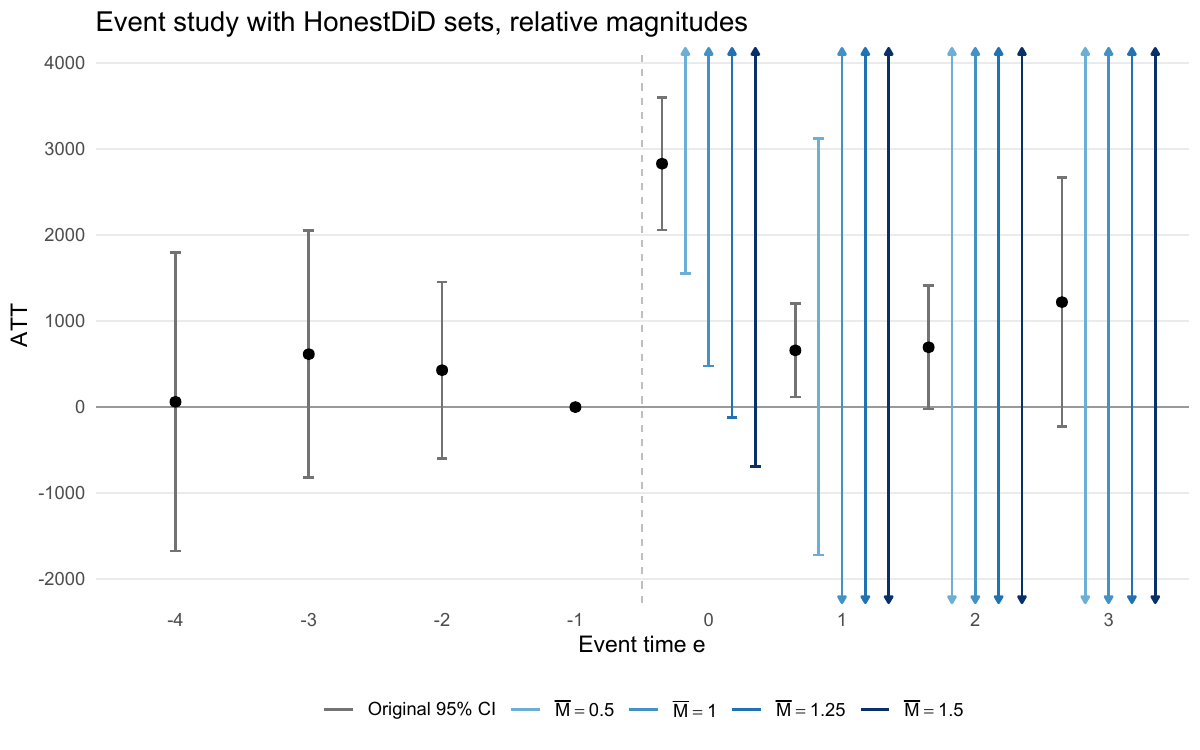}
    \caption{Event-study aggregates of the second setting from the doubly robust estimator of \citet{SANTANNA2020101} with their $95\%$ confidence intervals (grey), and $95\%$ confidence sets of \citet{rambachan2023more} under the restriction on relative magnitudes for $\bar M \in \{0.5, 1, 1.25, 1.5\}$ (blue). Arrows mark sets that extend beyond the plotted range.}
    \label{fig:dobkin_honestdid_rm}
\end{figure}

\begin{figure}[htbp]
    \centering
    \includegraphics[width=\linewidth]{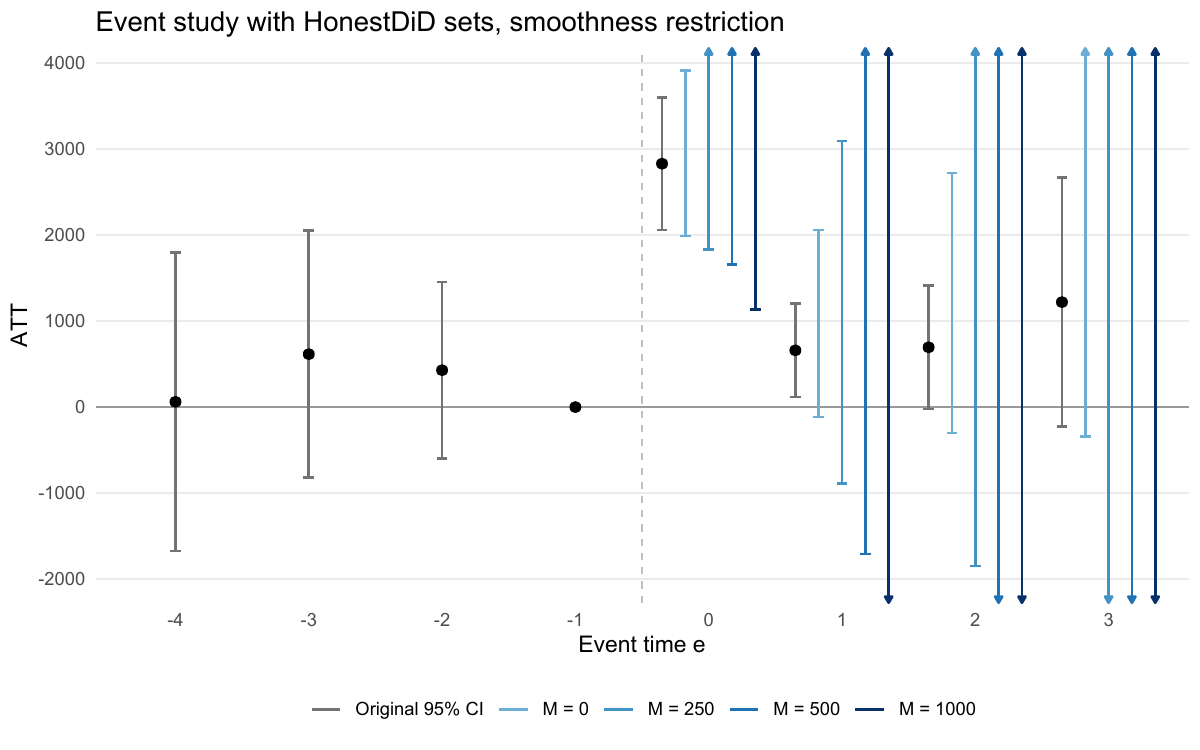}
    \caption{Event-study aggregates of the second setting from the doubly robust estimator of \citet{SANTANNA2020101} with their $95\%$ confidence intervals (grey), and $95\%$ confidence sets of \citet{rambachan2023more} under the smoothness restriction for $M \in \{0, 250, 500, 1{,}000\}$ dollars (blue). Arrows mark sets that extend beyond the plotted range.}
    \label{fig:dobkin_honestdid_sd}
\end{figure}

Figure~\ref{fig:dobkin_honestdid_rm} shows the confidence sets under the restriction on relative magnitudes.
For the aggregate at event time $0$, the confidence set ranges from $479$ to $5{,}402$ dollars for $\bar M = 1$ and includes zero for $\bar M = 1.25$.
The instantaneous effect therefore remains positive if, from the base period onward, the violation of parallel trends changes between consecutive waves by no more than the largest change between the pre-treatment waves.
For the aggregate at event time $1$, the confidence set includes zero already at $\bar M = 0.22$, the smallest positive value on the default grid.
At the event times $2$ and $3$, the original $95\%$ confidence intervals include zero.
Figure~\ref{fig:dobkin_honestdid_sd} shows the confidence sets under the smoothness restriction.
For the aggregate at event time $0$, the confidence set excludes zero for all values of $M$ up to $1{,}970$ dollars and includes zero at $M = 2{,}364$ dollars.
For the aggregate at event time $1$, the confidence set includes zero already for $M = 0$, which allows a linear trend extrapolated from the pre-treatment estimates.

The two approaches agree that the instantaneous effect remains positive under moderate violations of parallel trends, namely up to $\bar M = 1$ or $M = 1{,}970$ dollars, or under an omitted confounder with $\mu_k^2 = R^2_{Y-g_s\sim g-g_s,k} < RVa_{\mu} = 0.128$.
For the later event times, the confidence sets and the confidence bounds include zero already under small violations.
The two approaches restrict different objects.
The restrictions of \citet{rambachan2023more} bound the path of the violation over event time and take the pre-treatment estimates as the benchmark.
Our sensitivity parameters bound the strength of an omitted confounder in each cell, and the observed covariates serve as the benchmark.

\subsection{Results for the First Setting}\label{subsec:appdx_dobkin_first}

This subsection reports the results for the first setting of Section~\ref{sec:app_dobkin}, the balanced panel of $656$ individuals of \citet{sun2021}, who are first hospitalized in one of the waves $8$ to $11$.
The control group of the cohort hospitalized in wave $g$ at wave $t$ consists of the individuals hospitalized after wave $\max(g,t)$, as in \citet{ahrens2026}.
Since every individual of this sample is hospitalized by wave $11$, the first setting identifies no effect in wave $11$ and no effect for the cohort hospitalized in wave $11$, which enters only the control group.
The covariates, the learners and the sensitivity scenario $\mu_k^2 = R^2_{Y-g_s\sim g-g_s,k} = 0.02$ with $\rho = 1$ are the same as in the second setting.
In contrast to the second setting, many propensity scores are close to one.
For $ATT(8,10)$, $56\%$ of the treated units but only $1$ of the $65$ control units have a propensity score above $0.9$.
The reason is the age restriction, under which the later cohorts are younger, so that the older treated units have hardly any comparable control units.
For them, the estimates rely on the extrapolation of the outcome regression.
In this setting, the McKelvey--Zavoina $R^2$ of the \texttt{CatBoost} propensity score equals $0.360$ (Table~\ref{tab:nuisance_dobkin_first}), compared with $0.224$ in the second setting.
Without age, it equals $0.001$.

\begin{figure}[htbp]
    \centering
    \includegraphics[width=0.8\linewidth]{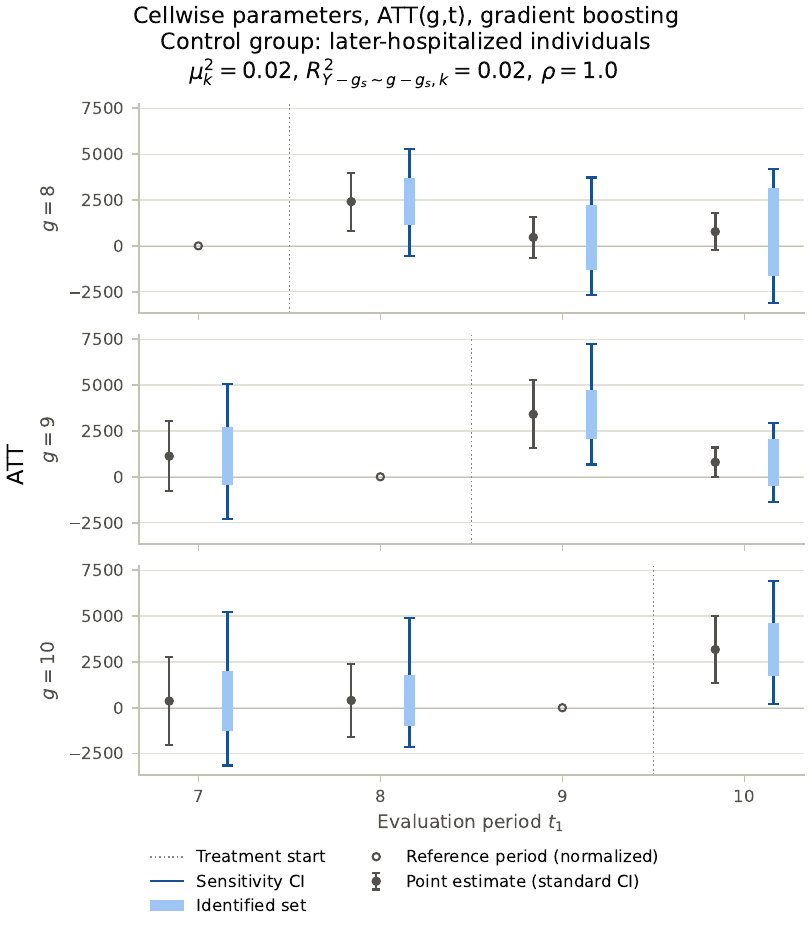}
    \caption{DML estimates, $95\%$ confidence intervals and sensitivity bounds with one-sided $97.5\%$ confidence bounds for the cellwise $ATT(g,t)$ of hospitalization on OOP spending in the first setting, with later-hospitalized cohorts as the control group. Scenario $\mu_k^2 = R^2_{Y-g_s\sim g-g_s,k} = 0.02$, $\rho = 1$.}
    \label{fig:dobkin_first_cellwise}
\end{figure}

\begin{figure}[htbp]
    \centering
    \includegraphics[width=0.8\linewidth]{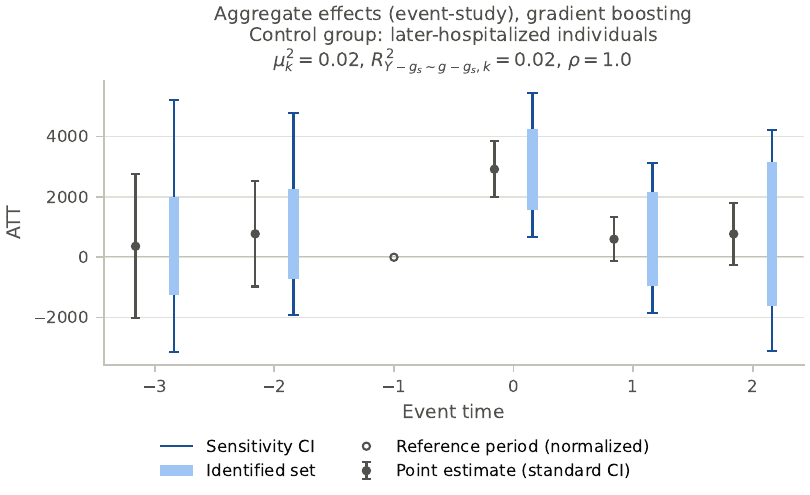}
    \caption{DML estimates, $95\%$ confidence intervals and sensitivity bounds with one-sided $97.5\%$ confidence bounds for the event-study aggregates in the first setting, with later-hospitalized cohorts as the control group. Scenario $\mu_k^2 = R^2_{Y-g_s\sim g-g_s,k} = 0.02$, $\rho = 1$.}
    \label{fig:dobkin_first_aggregates}
\end{figure}

Figures~\ref{fig:dobkin_first_cellwise} and~\ref{fig:dobkin_first_aggregates} show the cellwise estimates and the event-study aggregates with their $95\%$ confidence intervals and sensitivity bounds.
The estimates of the instantaneous effects range from $2{,}413$ to $3{,}408$ dollars and are all statistically different from zero.
The aggregate estimate at event time $0$ equals $2{,}920$ dollars and is close to that of the main specification.
The aggregate estimates at the later event times and before the hospitalization are not statistically different from zero.

\begin{figure}[htbp]
    \centering
    \includegraphics[width=\linewidth]{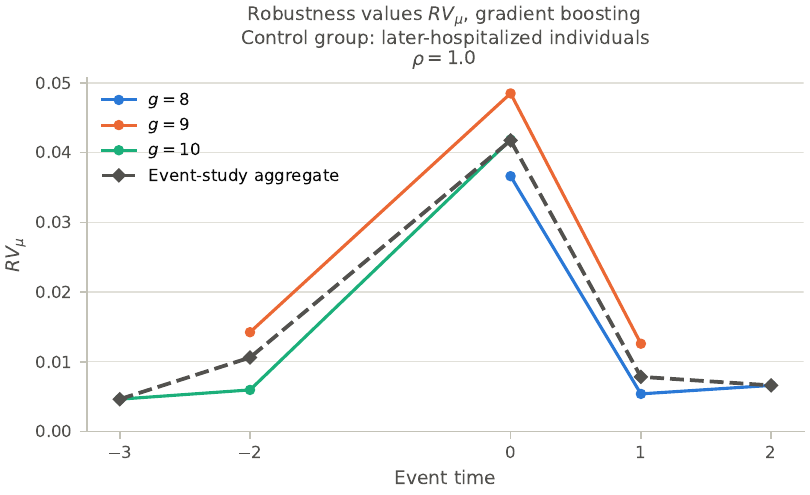}
    \caption{Robustness values $RV_\mu$ for the cellwise estimates (solid lines, one color per cohort) and the event-study aggregates (dashed line) in the first setting.}
    \label{fig:dobkin_first_rvs}
\end{figure}

In the considered confounding scenario, the confidence bounds of the instantaneous effects exclude zero except for $ATT(8,8)$, and those of the aggregate at event time $0$ exclude zero.
For the instantaneous effects, the robustness values $RV_{\mu}$ in Figure~\ref{fig:dobkin_first_rvs} range from $0.037$ to $0.048$.

Tables~\ref{tab:cellwise_estimates_dobkin_first} and~\ref{tab:eventstudy_estimates_dobkin_first} report the results for all learners.
Adjusting for the covariates changes the estimate at event time $0$ by less than half a standard error, but it reveals the lack of overlap.
With propensity scores close to one, the same value of $\mu_k^2$ permits a larger bias, and the robustness value $RV_{\mu}$ decreases from $0.113$ for the constant learner to $0.042$ for \texttt{CatBoost}.
For \texttt{CatBoost}, the equivalent confounding strength of the covariates equals $0.9\%$ at event time $0$ and exceeds $2\%$ in four of the nine cells.
In single cells, the estimates depend more strongly on the learner.
For $ATT(9,10)$, they equal $89$ dollars for the constant learner, $2{,}385$ dollars for linear and logistic regression and $795$ dollars for \texttt{CatBoost}.

\begin{table}
\caption{Cross-fitted predictive performance by learner in the first setting, averaged over the cohort--time cells. The outcome $R^2$ refers to the change $\Delta Y$ given $D$ and $X$, and the other two columns refer to the propensity score. The constant learner ignores the covariates, so that its outcome $R^2$ is the $R^2$ of $D$ alone. The outcome $R^2$ and the pseudo-$R^2$ of a cell are set to zero if they are negative.}
\label{tab:nuisance_dobkin_first}
\small
\begin{tabular}{lccc}
\toprule
Learner & Outcome $R^2$ & McFadden pseudo-$R^2$ & McKelvey--Zavoina $R^2$ \\
\midrule
Constant & 0.005 & 0.000 & 0.000 \\
Linear and logistic & 0.000 & 0.128 & 0.240 \\
CatBoost & 0.007 & 0.179 & 0.360 \\
\bottomrule
\end{tabular}
\end{table}

\begin{table}
\caption{Estimates of the cohort--time effects $ATT(g,t)$ in the first setting by learner, with standard errors (SE) and robustness values $RV_\mu$ and $RVa_\mu$. The equivalent confounding strength of the covariates $X$ is defined in Appendix~\ref{subsec:appdx_dobkin_learners}. Estimates and standard errors are in dollars. The first column states the cohort $g$, the base period $t_0$ and the evaluation period $t_1$ of each cell.}
\label{tab:cellwise_estimates_dobkin_first}
\footnotesize\renewcommand{\arraystretch}{0.9}
\begin{tabular}{llccccc}
\toprule
$(g, t_0, t_1)$ & Learner & ATT & SE & $RV_\mu$ & $RVa_\mu$ & Equiv.\ strength of $X$ \\
\midrule
$(8, 7, 8)$ & Constant & 3035 & 914 & 0.113 & 0.049 & -- \\
 & Linear and logistic & 2287 & 842 & 0.057 & 0.016 & 0.030 \\
 & CatBoost & 2413 & 808 & 0.037 & 0.012 & 0.025 \\
\addlinespace[1.5pt]
$(8, 7, 9)$ & Constant & 1245 & 864 & 0.055 & 0.000 & -- \\
 & Linear and logistic & $-120$ & 710 & 0.001 & 0.000 & 0.060 \\
 & CatBoost & 463 & 568 & 0.005 & 0.000 & 0.035 \\
\addlinespace[1.5pt]
$(8, 7, 10)$ & Constant & 777 & 1022 & 0.025 & 0.000 & -- \\
 & Linear and logistic & 741 & 624 & 0.086 & 0.000 & 0.001 \\
 & CatBoost & 774 & 522 & 0.007 & 0.000 & 0.000 \\
\addlinespace[1.5pt]
$(9, 8, 7)$ & Constant & 157 & 1136 & 0.002 & 0.000 & -- \\
 & Linear and logistic & 1586 & 1345 & 0.024 & 0.000 & 0.052 \\
 & CatBoost & 1126 & 972 & 0.014 & 0.000 & 0.036 \\
\addlinespace[1.5pt]
$(9, 8, 9)$ & Constant & 3315 & 961 & 0.136 & 0.089 & -- \\
 & Linear and logistic & 4195 & 1604 & 0.078 & 0.040 & 0.040 \\
 & CatBoost & 3408 & 945 & 0.048 & 0.031 & 0.004 \\
\addlinespace[1.5pt]
$(9, 8, 10)$ & Constant & 89 & 660 & 0.003 & 0.000 & -- \\
 & Linear and logistic & 2385 & 524 & 0.089 & 0.030 & 0.124 \\
 & CatBoost & 795 & 409 & 0.013 & 0.000 & 0.043 \\
\addlinespace[1.5pt]
$(10, 9, 7)$ & Constant & 585 & 1282 & 0.016 & 0.000 & -- \\
 & Linear and logistic & 1482 & 1174 & 0.033 & 0.000 & 0.025 \\
 & CatBoost & 364 & 1220 & 0.005 & 0.000 & 0.006 \\
\addlinespace[1.5pt]
$(10, 9, 8)$ & Constant & 410 & 1028 & 0.012 & 0.000 & -- \\
 & Linear and logistic & 299 & 1060 & 0.007 & 0.000 & 0.003 \\
 & CatBoost & 399 & 1013 & 0.006 & 0.000 & 0.000 \\
\addlinespace[1.5pt]
$(10, 9, 10)$ & Constant & 3094 & 1001 & 0.094 & 0.046 & -- \\
 & Linear and logistic & 4045 & 983 & 0.120 & 0.068 & 0.032 \\
 & CatBoost & 3175 & 927 & 0.042 & 0.023 & 0.003 \\
\bottomrule
\end{tabular}
\end{table}

\begin{table}
\caption{Event-study aggregates in the first setting by learner, with standard errors (SE) and robustness values $RV_\mu$ and $RVa_\mu$. The equivalent confounding strength of the covariates $X$ is defined in Appendix~\ref{subsec:appdx_dobkin_learners}. Estimates and standard errors are in dollars. The first column states the event time $e$.}
\label{tab:eventstudy_estimates_dobkin_first}
\footnotesize\renewcommand{\arraystretch}{0.9}
\begin{tabular}{llccccc}
\toprule
$e$ & Learner & ATT & SE & $RV_\mu$ & $RVa_\mu$ & Equiv.\ strength of $X$ \\
\midrule
$-3$ & Constant & 585 & 1282 & 0.016 & 0.000 & -- \\
 & Linear and logistic & 1482 & 1174 & 0.033 & 0.000 & 0.025 \\
 & CatBoost & 364 & 1220 & 0.005 & 0.000 & 0.006 \\
\addlinespace[1.5pt]
$-2$ & Constant & 278 & 950 & 0.006 & 0.000 & -- \\
 & Linear and logistic & 967 & 1122 & 0.020 & 0.000 & 0.023 \\
 & CatBoost & 776 & 891 & 0.011 & 0.000 & 0.016 \\
\addlinespace[1.5pt]
$0$ & Constant & 3135 & 538 & 0.113 & 0.081 & -- \\
 & Linear and logistic & 3340 & 588 & 0.079 & 0.058 & 0.008 \\
 & CatBoost & 2920 & 477 & 0.042 & 0.029 & 0.009 \\
\addlinespace[1.5pt]
$1$ & Constant & 770 & 573 & 0.039 & 0.000 & -- \\
 & Linear and logistic & 910 & 478 & 0.016 & 0.000 & 0.007 \\
 & CatBoost & 599 & 373 & 0.008 & 0.000 & 0.009 \\
\addlinespace[1.5pt]
$2$ & Constant & 777 & 1022 & 0.025 & 0.000 & -- \\
 & Linear and logistic & 741 & 624 & 0.086 & 0.000 & 0.001 \\
 & CatBoost & 774 & 522 & 0.007 & 0.000 & 0.000 \\
\bottomrule
\end{tabular}
\end{table}

\end{document}